\documentclass[superscriptaddress, 10pt, amsmath,amssymb, aps, pra, twocolumn,preprintnumbers,nofootinbib]{revtex4-2}

\usepackage[utf8]{inputenc}
\usepackage[T1]{fontenc}
\usepackage[english]{babel}
\usepackage{amsmath}
\usepackage{amsfonts}
\usepackage{amssymb}
\usepackage{amsthm}
\usepackage{dsfont}
\usepackage{graphicx}
\usepackage[dvipsnames]{xcolor}
\usepackage{enumitem}
\usepackage{hyperref}
\usepackage{physics}
\usepackage{bbm}
\usepackage{indentfirst}
\usepackage{thmtools}
\usepackage{thm-restate}
\usepackage{soul}
\usepackage{comment}
\setstcolor{red}
\usepackage{mathtools}
\usepackage{titletoc}
\usepackage{chngcntr}
\usepackage[normalem]{ulem}
\usepackage{mathrsfs}

\usepackage{tikz}

\numberwithin{equation}{section}

\usetikzlibrary{decorations.pathreplacing,arrows.meta,calc,positioning}

\definecolor{nearcol}{RGB}{158,202,225}       
\definecolor{ucol}{RGB}{254,224,144}          
\definecolor{corecol}{RGB}{244,165,130}        
\definecolor{oncol}{RGB}{216,191,216}         
\definecolor{rdcol}{RGB}{120,198,121}         
\definecolor{offcol}{RGB}{253,208,162}        
\definecolor{koffcol}{RGB}{251,180,174}       
\definecolor{gatehi}{RGB}{120,198,121}        
\definecolor{gatelo}{RGB}{239,138,98}         
\definecolor{barbg}{RGB}{242,242,242}
\definecolor{notecol}{RGB}{70,70,70}

\definecolor{wrkcol}{RGB}{222,235,247}      
\definecolor{cmpcol}{RGB}{186,228,179}      
\definecolor{holdcol}{RGB}{216,191,216}     
\definecolor{rstcol}{RGB}{253,208,162}      
\definecolor{rstoncol}{RGB}{251,180,174}    
\definecolor{qcol}{RGB}{255,255,179}        
\definecolor{postcol}{RGB}{200,200,255}     
\definecolor{tailcol}{RGB}{230,230,230}     
\definecolor{gatecmp}{RGB}{120,198,121}     
\definecolor{gaterst}{RGB}{239,138,98}      
\definecolor{gateq}{RGB}{245,215,95}        
\definecolor{gatepost}{RGB}{170,170,220}    

\definecolor{selcol}{RGB}{255,255,179}      
\definecolor{mixcol}{RGB}{200,200,255}      

\definecolor{halfcol}{RGB}{242,242,242}
\definecolor{outpcol}{RGB}{222,235,247}     
\definecolor{outcol}{RGB}{186,228,179}      
\definecolor{targetcol}{RGB}{254,224,144}   
\definecolor{gatecol}{RGB}{120,198,121}     
\definecolor{accoldcol}{RGB}{216,191,216}   
\definecolor{accnewcol}{RGB}{200,200,255}   
\definecolor{auxcol}{RGB}{253,208,162}      

\newcommand{\Joutp}{I_{\mathrm{out}}^{+}}

\newcommand{\bracebelow}[4]{%
  \draw[decorate,decoration={brace,mirror,amplitude=4pt},line width=0.4pt]
    (#1,#3) -- (#2,#3)
    node[midway,below=5pt,font=\scriptsize,align=center] {#4};}

\newcommand{\braceabove}[4]{%
  \draw[decorate,decoration={brace,amplitude=4pt},line width=0.4pt]
    (#1,#3) -- (#2,#3)
    node[midway,above=5pt,font=\scriptsize,align=center] {#4};}

\newcommand{\axisbreak}[1]{%
  \draw[line width=0.75pt] ({#1-0.010},{\yAxis-0.14}) -- ({#1-0.002},{\yAxis+0.14});
  \draw[line width=0.75pt] ({#1+0.002},{\yAxis-0.14}) -- ({#1+0.010},{\yAxis+0.14});}

\newcommand{\phaseaxis}{%
  \draw[very thick] (\xT,\yAxis) -- (\xTp,\yAxis);
  \foreach \x/\lab in {\xT/{$0$},\xTp/{$1$}}{
    \draw[very thick] (\x,0.11) -- (\x,-0.11);
    \node[above=2pt,font=\normalsize] at (\x,0.11) {\lab};
  }
  \node[anchor=east,font=\normalsize] at (-0.035,\yAxis) {Internal time};
  \node[above=3pt,font=\small] at (0.50,0.16) {$\vartheta(t)\bmod 1\in\mathbb R/\mathbb Z$};}

\newcommand{\phaseaxisaux}{%
  \draw[very thick] (\xT,\yAxis) -- ({\xBreak-0.018},\yAxis);
  \draw[very thick] ({\xBreak+0.018},\yAxis) -- (\xTp,\yAxis);
  \axisbreak{\xBreak}
  \draw[very thick] (\xT,0.11) -- (\xT,-0.11);
  \node[above=2pt,font=\normalsize] at (\xT,0.11) {$T_j^\vartheta$};
  \draw[very thick] (\xS,0.11) -- (\xS,-0.11);
  \node[above=2pt,font=\normalsize] at (\xS,0.11) {$S_j^\vartheta$};
  \draw[very thick] (\xTp,0.11) -- (\xTp,-0.11);
  \node[above=2pt,font=\normalsize] at (\xTp,0.11) {$T_{j+1}^\vartheta$};
  \node[anchor=east,font=\normalsize] at (-0.035,\yAxis)
    {Internal time};
  \node[above=3pt,font=\small] at ({(\xT+\xS)/2},0.16) {First half-cycle};}

\newcommand{\track}[1]{%
  \fill[barbg] (\xT,#1) rectangle (\xTp,{#1+\barH});
  \draw[line width=0.45pt] (\xT,#1) rectangle (\xTp,{#1+\barH});}

\newcommand{\trackaux}[1]{%
  \fill[barbg] (\xT,#1) rectangle (\xS,{#1+\barH});
  \fill[rstcol] (\xJrstL,#1) rectangle (\xJrstR,{#1+\barH});
  \fill[rstoncol] (\xJrstonL,#1) rectangle (\xJrstonR,{#1+\barH});
  \fill[gaterst] (\xJrstonL,{#1+\gateInset}) rectangle
    (\xJrstonR,{#1+\gateInset+\gateH});
  \draw[line width=0.40pt] (\xJrstonL,{#1+\gateInset}) rectangle
    (\xJrstonR,{#1+\gateInset+\gateH});
  \node[font=\tiny] at ({(\xJrstonL+\xJrstonR)/2},{#1+\gateInset+\gateH/2})
    {$g^{\mathrm{rst}}$};
  \draw[line width=0.45pt] (\xT,#1) rectangle (\xS,{#1+\barH});}

\newcommand{\fullsegment}[4]{%
  \fill[#3] (#1,#4) rectangle (#2,{#4+\barH});}

\newcommand{\insetbox}[5]{%
  \fill[#3] (#1,{#4+\gateInset}) rectangle (#2,{#4+\gateInset+\gateH});
  \draw[line width=0.40pt] (#1,{#4+\gateInset}) rectangle (#2,{#4+\gateInset+\gateH});
  \node[font=\scriptsize,align=center] at ({(#1+#2)/2},{#4+\gateInset+\gateH/2}) {#5};}

\newcommand{\stagebar}[9]{%
  \node[anchor=east,font=\normalsize,align=right,text width=4.7cm]
    at (-0.035,{#1+\barH/2}) {#2};
  \trackaux{#1}
  \fullsegment{#3}{#4}{wrkcol}{#1}
  \fullsegment{#5}{#6}{cmpcol}{#1}
  \fullsegment{#7}{#8}{holdcol}{#1}
  \draw[line width=0.45pt] (\xT,#1) rectangle (\xS,{#1+\barH});
  \insetbox{#5}{#6}{gatecmp}{#1}{$g_{#9}^{\mathrm{cmp}}$}
  \bracebelow{#5}{#6}{#1-0.06}{$J_{#9}^{\mathrm{cmp}}$}
  \bracebelow{#7}{#8}{#1-0.06}{$I_{#9}^{\mathrm{hold}}$}
  \bracebelow{#3}{#4}{#1-1.00}{$I_{#9}^{\mathrm{work}}$}}

\newcommand{\dotsrow}[1]{%
  \node[font=\Huge,scale=1.8,yshift=4pt] at (-0.035,#1) {$\vdots$};}

\newcommand{\cycleaxis}{%
  \draw[very thick] (\xT,\yAxis) -- (\xTp,\yAxis);
  \foreach \x/\lab in {
    \xT/{$T_j^\vartheta$},
    \xS/{$S_j^\vartheta$},
    \xTp/{$T_{j+1}^\vartheta$}
  }{
    \draw[very thick] (\x,0.11) -- (\x,-0.11);
    \node[above=2pt,font=\normalsize] at (\x,0.11) {\lab};
  }
  \node[above=3pt,font=\small] at (0.25,0.16) {First half-cycle};
  \node[above=3pt,font=\small] at (0.75,0.16) {Second half-cycle};
  \node[anchor=east,font=\normalsize] at (-0.035,\yAxis) {Internal time};}

\newcommand{\chainbar}[9]{%
  \node[anchor=east,font=\normalsize] at (-0.035,{#1+\barH/2}) {#2};

  \fill[barbg] (\xT,#1) rectangle (\xTp,{#1+\barH});
  \draw[line width=0.45pt] (\xT,#1) rectangle (\xTp,{#1+\barH});

  \fill[wrkcol]   (#3,#1) rectangle (#4,{#1+\barH});
  \fill[cmpcol]   (#5,#1) rectangle (#6,{#1+\barH});
  \fill[holdcol]  (#7,#1) rectangle (#8,{#1+\barH});
  \fill[rstcol]   (\xJrstL,#1) rectangle (\xJrstR,{#1+\barH});
  \fill[rstoncol] (\xJrstonL,#1) rectangle (\xJrstonR,{#1+\barH});

  \draw[line width=0.45pt] (\xT,#1) rectangle (\xTp,{#1+\barH});

  \fill[gatecmp] (#5,{#1+\gateInset}) rectangle (#6,{#1+\gateInset+\gateH});
  \draw[line width=0.40pt] (#5,{#1+\gateInset}) rectangle (#6,{#1+\gateInset+\gateH});
  \node[font=\scriptsize,align=center]
    at ({(#5+#6)/2},{#1+\gateInset+\gateH/2}) {#9};

  \fill[gaterst] (\xJrstonL,{#1+\gateInset}) rectangle (\xJrstonR,{#1+\gateInset+\gateH});
  \draw[line width=0.40pt] (\xJrstonL,{#1+\gateInset}) rectangle (\xJrstonR,{#1+\gateInset+\gateH});
  \node[font=\scriptsize,align=center]
    at ({(\xJrstonL+\xJrstonR)/2},{#1+\gateInset+\gateH/2})
    {$g^{\mathrm{rst}}$};}

\newcommand{\basebar}[2]{%
  \node[anchor=east,font=\normalsize,align=right] at (-0.035,{#1+\barH/2}) {#2};
  \fill[barbg] (\xT,#1) rectangle (\xTp,{#1+\barH});
  \draw[line width=0.45pt] (\xT,#1) rectangle (\xTp,{#1+\barH});}

\newcommand{\fullinterval}[4]{%
  \fill[#4] (#1,#3) rectangle (#2,{#3+\barH});}

\newcommand{\gatebox}[5]{%
  \fill[#4] (#1,{#3+\gateInset}) rectangle (#2,{#3+\gateInset+\gateH});
  \draw[line width=0.40pt] (#1,{#3+\gateInset}) rectangle (#2,{#3+\gateInset+\gateH});
  \node[font=\scriptsize,align=center]
    at ({(#1+#2)/2},{#3+\gateInset+\gateH/2}) {#5};}

\newcommand{\redrawbar}[1]{%
  \draw[line width=0.45pt] (\xT,#1) rectangle (\xTp,{#1+\barH});}

\usepackage{titletoc}
\titlecontents{section}
  [1.5em]
  {}
  {\contentslabel{2em}}
  {}
  {\hfill\contentspage}

\titlecontents{subsection}
  [3.5em]
  {}
  {\contentslabel{2.5em}}
  {}
  {\hfill\contentspage}

\titlecontents{subsubsection}
  [5.5em]
  {}
  {\contentslabel{3em}}
  {}
  {\hfill\contentspage}

\usepackage{bibunits}
\defaultbibliographystyle{apsrev4-2_Truncate}
\defaultbibliography{refs}

\usepackage{algorithm,algorithmic}

\usepackage{setspace}
\usepackage{dcolumn}

\newtheorem{theorem}{Theorem}[section]
\newtheorem{proposition}[theorem]{Proposition}
\newtheorem{lemma}[theorem]{Lemma}
\newtheorem{corollary}[theorem]{Corollary}
\theoremstyle{definition}
\newtheorem{definition}[theorem]{Definition}

\newtheorem{notation}[theorem]{Notation}

\DeclareMathOperator{\Int}{Int}

\makeatletter
\newcommand{\bigboxplus}{\mathop{\vphantom{\sum}\mathchoice
  {\vcenter{\hbox{\Large$\m@th\boxplus$}}}
  {\vcenter{\hbox{\large$\m@th\boxplus$}}}
  {\vcenter{\hbox{\normalsize$\m@th\boxplus$}}}
  {\vcenter{\hbox{\scriptsize$\m@th\boxplus$}}}
}\displaylimits}
\makeatother

\begin{document}
\addtocontents{toc}{\protect\setcounter{tocdepth}{-1}} 

\title{Turing's Equations are Turing Universal}

\author{Jordan Cotler}
\email{jcotler@fas.harvard.edu}
\affiliation{Harvard Quantum Initiative, 60 Oxford St, Cambridge, MA 02138}
\affiliation{Department of Physics, Harvard University, Cambridge, MA 02138 USA}

\author{Julian Rubinfien}
\email{jrubinfien@g.harvard.edu}
\affiliation{Department of Physics, Harvard University, Cambridge, MA 02138 USA}

\begin{abstract}
Turing introduced both the abstract machine that defines universal computation and the reaction-diffusion equations that bear his name. We show that the latter can realize the former. We construct a single reaction-diffusion system with finitely many concentration fields and a fixed autonomous polynomial reaction law which can simulate any Turing machine, with the program and input encoded in spatially homogeneous initial concentrations. The simulation is robust to perturbations of the initial concentration profiles, including spatially inhomogeneous perturbations, and to persistent incompressible stirring. All concentrations remain positive and uniformly bounded for all time. For this system, reachability of a fixed region specified by affine inequalities on the spatial averages is undecidable. The construction involves a polynomial dynamical system which both corrects errors in its computational registers and regenerates the auxiliary degrees of freedom used to perform the computation. To encode an unbounded tape in bounded concentrations, we compactify this dynamical system. Diffusion suppresses spatial errors faster than the sensitivity to these errors grows under compactification and the associated change of time. Thus arbitrarily long computations can be realized in a transversely attracting sector of dissipative continuum dynamics.

\end{abstract}

\maketitle

\begin{bibunit}
\setcounter{tocdepth}{-1}

\section{Introduction}

A Turing machine evolves a discrete configuration according to a finite set of transition rules, whereas a reaction-diffusion system evolves continuous concentration fields according to local differential equations. Turing introduced both kinds of dynamics in his work on computation and on morphogenesis, respectively \cite{turing_computable_1937,turing_chemical_1952}. Can a single reaction-diffusion system simulate any Turing machine? We show that it can, and that the simulation can be robust for arbitrarily long computations.

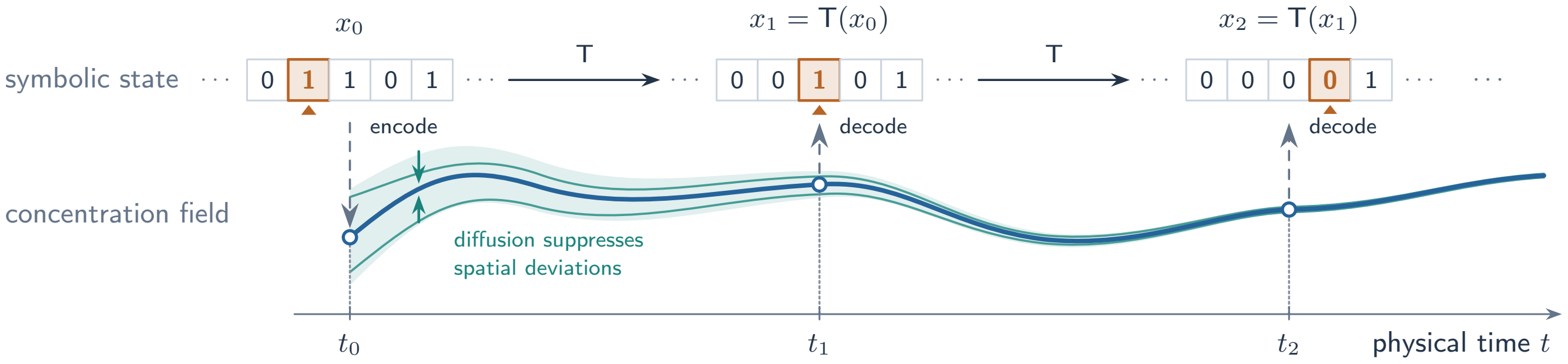
\begin{figure*}[t!]
\centering
\resizebox{\textwidth}{!}{%
\begingroup%
\definecolor{TFink}{HTML}{233449}%
\definecolor{TFmuted}{HTML}{647489}%
\definecolor{TFline}{HTML}{CAD4DE}%
\definecolor{TFblue}{HTML}{25639A}%
\definecolor{TFteal}{HTML}{19837C}%
\definecolor{TFamber}{HTML}{B76425}%
\definecolor{TFpurple}{HTML}{7656A5}%
\begin{tikzpicture}[x=1cm,y=1cm,
  font=\sffamily\fontsize{8.3}{10}\selectfont,
  text=TFink, line cap=round,line join=round,
  head/.style={font=\sffamily\bfseries\fontsize{9.5}{11}\selectfont,anchor=west},
  sm/.style={font=\sffamily\fontsize{7.5}{9}\selectfont},
  tiny/.style={font=\sffamily\fontsize{6.8}{8}\selectfont},
  arr/.style={-{Stealth[length=2.1mm,width=1.5mm]},line width=.68pt},
  maparr/.style={-{Stealth[length=2.8mm,width=1.95mm]},draw=TFmuted,dashed,line width=.68pt},
  timelabel/.style={font=\sffamily\fontsize{9.2}{11}\selectfont},
  axis/.style={-{Stealth[length=1.8mm,width=1.3mm]},draw=TFmuted,line width=.55pt},
  statebox/.style={draw=TFline, fill=white, rounded corners=2.2pt, line width=.6pt},
  physbox/.style={draw=TFline, fill=TFblue!4, rounded corners=2.2pt, line width=.6pt}]
\path[use as bounding box] (-.55,.65) rectangle (17.25,4.65);

\def\DrawTape#1#2#3#4{
  \begin{scope}[shift={(#1,#2)}]
  \foreach \digit [count=\i from 1] in {#4}{%
    \pgfmathsetmacro{\xx}{-1.15 + (.46)*(\i-1)}
    \ifnum\i=#3\relax
      \fill[TFamber!15] (\xx,-.23) rectangle ++(.46,.46);
      \draw[TFamber,line width=.85pt] (\xx,-.23) rectangle ++(.46,.46);
      \node[text=TFamber,font=\bfseries\sffamily\fontsize{8}{9}\selectfont] at (\xx+.23,0) {\digit};
      \fill[TFamber] (\xx+.23,-.28)--++(-.085,-.11)--++(.17,0)--cycle;
    \else
      \fill[white] (\xx,-.23) rectangle ++(.46,.46);
      \draw[TFline,line width=.55pt] (\xx,-.23) rectangle ++(.46,.46);
      \node at (\xx+.23,0) {\digit};
    \fi}
    \node[sm,text=TFmuted] at (-1.48,0) {$\cdots$};
    \node[sm,text=TFmuted] at (1.48,0) {$\cdots$};
  \end{scope}}
\node[font=\sffamily\fontsize{9.2}{11}\selectfont,text=TFmuted,anchor=west,inner sep=0pt] at (-.36,3.78) {symbolic state};
\node[font=\sffamily\fontsize{9.2}{11}\selectfont,text=TFmuted,anchor=west,inner sep=0pt] at (-.36,2.30) {concentration field};

\DrawTape{3.50}{3.78}{2}{0,1,1,0,1}
\DrawTape{8.75}{3.78}{3}{0,0,1,0,1}
\DrawTape{14.00}{3.78}{4}{0,0,0,0,1}
\node[timelabel,anchor=south] at (3.50,4.17) {$x_0$};
\node[timelabel,anchor=south] at (8.75,4.17) {$x_1 = \mathsf T(x_0)$};
\node[timelabel,anchor=south] at (14.00,4.17) {$x_2 = \mathsf T(x_1)$};
\draw[arr,TFink] (5.28,3.78)--(6.97,3.78) node[midway,above=2pt] {$\mathsf T$};
\draw[arr,TFink] (10.53,3.78)--(12.22,3.78) node[midway,above=2pt] {$\mathsf T$};
\node[text=TFmuted] at (16.25,3.78) {$\cdots$};

\fill[TFteal!13] (3.50,2.56)
  .. controls (4.35,3.07) and (4.75,3.17) .. (5.60,2.88)
  .. controls (6.65,2.51) and (7.58,2.76) .. (8.75,2.76)
  .. controls (9.68,2.79) and (10.21,2.22) .. (11.28,2.07)
  .. controls (12.35,1.96) and (13.18,2.35) .. (14.00,2.37)
  .. controls (15.15,2.38) and (15.78,2.68) .. (16.85,2.74)
  -- (16.85,2.68)
  .. controls (15.78,2.62) and (15.15,2.31) .. (14.00,2.29)
  .. controls (13.18,2.25) and (12.35,1.83) .. (11.28,1.92)
  .. controls (10.21,2.02) and (9.68,2.57) .. (8.75,2.46)
  .. controls (7.58,2.36) and (6.65,2.04) .. (5.60,2.31)
  .. controls (4.75,2.56) and (4.35,2.34) .. (3.50,1.48) -- cycle;
\draw[TFteal!80,line width=.7pt] (3.50,2.47)
  .. controls (4.20,2.70) and (4.75,3.02) .. (5.60,2.73)
  .. controls (6.60,2.37) and (7.50,2.67) .. (8.75,2.70)
  .. controls (9.69,2.74) and (10.19,2.16) .. (11.28,2.04)
  .. controls (12.34,1.95) and (13.19,2.32) .. (14.00,2.36)
  .. controls (15.17,2.38) and (15.79,2.66) .. (16.85,2.73);
\draw[TFteal!80,line width=.7pt] (3.50,1.63)
  .. controls (4.35,2.32) and (4.75,2.59) .. (5.60,2.36)
  .. controls (6.62,2.10) and (7.60,2.46) .. (8.75,2.50)
  .. controls (9.65,2.58) and (10.20,2.06) .. (11.28,1.95)
  .. controls (12.34,1.86) and (13.18,2.27) .. (14.00,2.30)
  .. controls (15.16,2.33) and (15.79,2.62) .. (16.85,2.69);
\draw[TFblue,line width=1.45pt] (3.50,2.02)
  .. controls (4.35,2.73) and (4.75,2.85) .. (5.60,2.59)
  .. controls (6.65,2.28) and (7.58,2.55) .. (8.75,2.61)
  .. controls (9.68,2.68) and (10.21,2.12) .. (11.28,1.995)
  .. controls (12.35,1.89) and (13.18,2.30) .. (14.00,2.33)
  .. controls (15.15,2.35) and (15.78,2.65) .. (16.85,2.71);

\foreach \x/\y/\j in {3.50/2.02/0,8.75/2.61/1,14.00/2.33/2}{
  \draw[TFmuted!80,densely dotted,line width=.65pt] (\x,1.16)--(\x,\y);
  \fill[white] (\x,\y) circle (2.1pt);
  \draw[TFblue,line width=1pt] (\x,\y) circle (2.1pt);
  \draw[TFmuted,line width=.55pt] (\x,1.10)--(\x,1.24);
  \node[timelabel,anchor=north] (sampletime\j) at (\x,1.06) {$t_{\j}$};
}
\draw[maparr] (3.50,3.30)--(3.50,2.12);
\node[sm,anchor=west,fill=white,inner sep=1.1pt] at (3.68,3.27) {encode};
\foreach \x/\y in {8.75/2.61,14.00/2.33}{
  \draw[maparr] (\x,\y+.13)--(\x,3.30);
  \node[sm,anchor=west,fill=white,inner sep=1.1pt] at (\x+.18,3.27) {decode};
}
\draw[arr,TFteal,line width=.85pt] (4.27,2.98)--(4.27,2.62);
\draw[arr,TFteal,line width=.85pt] (4.27,2.19)--(4.27,2.49);
\node[sm,text=TFteal,anchor=west,align=left] at (4.54,1.82) {diffusion suppresses\\spatial deviations};
\draw[axis] (2.88,1.16)--(17.05,1.16);
\coordinate (timeaxisend) at (17.05,1.16);
\node[timelabel,anchor=base east] at (timeaxisend |- sampletime2.base) {physical time $t$};
\end{tikzpicture}%
\endgroup%
}
\caption{\textbf{Robust simulation of a Turing machine by a reaction-diffusion system.}
The upper row depicts successive configurations $x_j$ of a Turing machine under its transition rule $\mathsf T$, with the current head position highlighted on the tape (the internal state is omitted). The initial configuration $x_0$ is encoded in the concentration field, which is decoded at the clock-defined sampling times $t_j$. The blue curve is a schematic projection of the evolving spatial mean of the concentration field, and the shaded green region represents spatial deviations from this mean. Diffusion suppresses these deviations while the reaction dynamics carries the computation.}
\label{fig:continuum-computation}
\end{figure*}

In what sense can a continuous dynamical system simulate a Turing machine? One must specify how to encode and decode the configurations of the Turing machine, and constrain the computational complexity of these operations \cite{cotler_computational_2024,moore1998finite}. One must also specify how to determine when a step of the Turing machine has been simulated, lest some of the computation attributed to the dynamics be performed in determining when to decode. Furthermore, for the simulation to be robust, a single trajectory of the dynamical system does not suffice: the simulation should proceed correctly from an open neighborhood of the encoded initial condition \cite{cotler_computational_2024}. In our construction, the initial condition associated with a configuration of a Turing machine is spatially homogeneous. We require the simulation to be robust to perturbations of this initial condition, including spatially inhomogeneous perturbations, with the same neighborhood of initial conditions sufficing for an arbitrarily long computation.

Continuous dynamical systems, including polynomial ODEs, have long been known to simulate Turing machines \cite{omohundro_modelling_1984,moore_unpredictability_1990,branicky,graca_robust_2005,graca}. The computation of functions by polynomial ODEs has also been studied at the level of complexity theory \cite{ctrev_bournez2017}, and Turing completeness has been established for continuous chemical reaction networks \cite{ctrev_fages2017}. Computational universality has also been realized in reaction-diffusion media using propagating waves, collisions, and spatially organized logical elements \cite{goles_reaction-diffusion_1997,adamatzky_universal_1998,adamatzky_collision-based_2004,scalise_emulating_2016}. In our construction, spatial structure is not used to carry or process computational information. Rather, diffusion suppresses spatial structure so as to protect the computation. In fluid dynamics, universal computation has been realized in the material-particle dynamics of steady Euler flows \cite{ctrev_cardona2021}. Recent constructions realize computation in forced Navier--Stokes flows, with halting detected through a material particle or an observation of the velocity field \cite{openai_stationary_2026,openai_velocity_2026}. In the latter constructions the machine and input determine a prescribed external force. Here the reaction law and spatial domain are fixed, the program and input are specified entirely by the initial concentrations, and we require the full sequence of configurations of the Turing machine to be recoverable from the dynamics, including in the presence of perturbations.\footnote{For stationary incompressible flows on compact domains, the material-particle dynamics preserves finite volume. The obstruction to robust Turing universality in Ref.~\cite{cotler_computational_2024} therefore applies to computations encoded in particle positions under the simulation assumptions of that reference.}

One might suppose that our result follows from taking a universal ODE as the reaction law of a reaction-diffusion system and encoding the computation in spatially homogeneous fields. However, arbitrarily small perturbations of a homogeneous concentration profile can take the system out of the homogeneous sector. In the presence of spatial fluctuations, the nonlinear reaction law couples the homogeneous and inhomogeneous modes, so that the spatial average of the fields no longer necessarily evolves according to the ODE. Even if diffusion makes the homogeneous sector attracting, it does not follow that the perturbed dynamics can be decoded as the same computation.

We treat the effect of the nonconstant modes on the spatial mean as a time-dependent forcing of the ODE. This motivates the construction of a polynomial ODE whose simulation is robust to perturbations of its initial conditions as well as to forcing. Ref.~\cite{graca} established robust simulation using an analytic ODE and described how to realize the analytic dynamics using polynomial differential equations. The latter procedure introduces auxiliary dynamical variables with prescribed initial conditions, and the robustness estimate for the analytic system does not itself control perturbations of these variables. We construct an autonomous polynomial ODE for which the simulation is robust to persistent bounded forcing in every dynamical variable, including the variables introduced in realizing the analytic dynamics.

There is a general issue here concerning the realization of computations in dynamical systems. A Turing machine specifies how to update its configuration, but does not have to specify how the machinery responsible for the update is maintained. When this machinery is itself part of the dynamics, both the data of the computation and the machinery which manipulates the data can accumulate errors. In this respect it is useful to recall von Neumann's construction of a self-reproducing system: in addition to producing an offspring, the system must furnish the offspring with the means to reproduce itself \cite{von1951general}. Similarly, in our construction each computational cycle must not only produce the next configuration of the Turing machine, but also restore the dynamical conditions necessary to compute from that configuration. This leads to mechanisms for synchronization, regeneration of auxiliary variables, and state-dependent control of errors, which we will articulate.

A further consideration is that the concentrations in our reaction-diffusion system are to remain bounded. The numerical registers of the ODE computer can become arbitrarily large as it makes use of more tape. We compactify its state space, so that large registers are represented by concentrations close to a projective boundary. The decoding map then becomes increasingly sensitive to perturbations. By slowing the reaction dynamics relative to diffusion, we can ensure that spatial fluctuations decay fast enough to compensate for this increasing sensitivity, including after the change of time needed to realize the compactified computer.

\section{Main result}

Consider a cube $\Omega_L = [0,L]^3$ with $L > 0$, and a vector $r$ of concentration fields with a common diffusion coefficient (which we set to one). We take the reaction law $F$ to be an autonomous polynomial in the concentrations, so that the equations of motion are
\begin{equation}
\partial_t r = \Delta r + F(r)\,,\quad \partial_\nu r = 0\,,
\label{eq:rd}
\end{equation}
where $\partial_\nu$ denotes the normal derivative at the boundary. We also allow for incompressible stirring, in which case $\partial_t r$ is replaced by $\partial_t r + u(y,t) \cdot \nabla r$, for a continuously differentiable velocity field $u$ with $\nabla \cdot u = 0$ and $u \cdot \nu = 0$ at the boundary. We impose no uniform bound on the magnitude or time dependence of $u$.

Let $r_0(x_0)$ be the spatially homogeneous concentration profile encoding an initial configuration $x_0$ of a Turing machine. Our construction includes a clock, itself part of the reaction dynamics, which determines a sequence of sampling times $t_0 < t_1 < \cdots$ tending to infinity. The first sampling time marks the completion of initialization, and each subsequent sampling time marks the completion of one step of the Turing machine. At $t_j$, the computational registers obtained by projectively decoding the concentrations at any spatial point must be within a prescribed tolerance $\eta$ of the numerical representation of the $j$th configuration of the Turing machine. We allow the sampling times to vary with the initial perturbation and the stirring field. The simulation is depicted schematically in Fig.~\ref{fig:continuum-computation}.

\begin{theorem}[Informal]
Fix a Turing machine $M$, a side length $L > 0$, and $0 < \eta < 1/4$. There exist finitely many concentration fields and a polynomial reaction law $F$, independent of the input to $M$, with the following property. For each initial configuration $x_0$ of $M$, there is a nonzero $L^\infty$ neighborhood of the spatially homogeneous encoding $r_0(x_0)$ from which the system in Eq.~\eqref{eq:rd} simulates every step of $M$ to accuracy $\eta$. All concentrations remain positive and uniformly bounded for all time. The same neighborhood of initial conditions suffices in the presence of any of the incompressible stirring fields described above.
\end{theorem}

\noindent The precise statement is given in Theorem~\ref{thm:rd-robust-simulation} of the Supplemental Material. Taking $M$ to be a universal Turing machine gives a single reaction law on a fixed spatial domain which can perform any computation, with the program and input specified by the initial concentrations.

In the Supplemental Material we also formulate a notion of computational dynamical systems for PDEs, building on Ref.~\cite{cotler_computational_2024}. The encoder specifies the initial concentration profiles by arithmetic circuits representing polynomials in the spatial coordinates, while the decoder can query the concentrations at spatial points of its choosing or measure their spatial averages. Our construction realizes a robust PDE computational dynamical system in this sense: spatially homogeneous encodings suffice, and the decoder need only measure the spatial averages of the concentrations. Both the encoder and decoder have linear time complexity in the real-arithmetic model of Ref.~\cite{cotler_computational_2024}, with complexity measured in terms of the length of the encoded or decoded configuration, respectively. We regard the preparation of concentration profiles from their circuit descriptions and the measurements of the concentrations as given operations. Each measurement is counted as one operation, and we do not account for the physical resources required for preparation or measurement.

There is a corresponding undecidability result for reachability. To see this, consider a universal Turing machine with a designated halting state. There is a fixed open region of the space of concentration fields specified by three conditions on the spatial averages: the projective chart coordinate is positive, the decoded mean clock has phase in $(0,1/4)$ modulo one, and the machine-state coordinate of the decoded mean register $x_2$ is within $1/4$ of the halting state. We choose the clock to initialize outside this phase interval. During the first quarter of each computational cycle, $x_2$ represents the current configuration to accuracy less than $1/4$, so the trajectory enters this region if and only if the Turing machine halts. The conditions on the clock and register can equivalently be expressed as strict affine inequalities on the spatial averages by clearing the positive projective denominator. Thus even for spatially homogeneous initial conditions, reachability of a fixed region specified by such inequalities is undecidable.

The robustness radius can depend on the initial configuration, but not on the number of steps of $M$ to be simulated. The stirring acts on the spatial fluctuations but does not directly force the spatial mean. Our result does not assert robustness to persistent additive forcing of the concentration fields, nor do we give a bound on the physical time required to simulate a given number of steps. We establish the result by first constructing a polynomial ODE computer robust to persistent additive forcing, and then realizing a compactification of this computer in the reaction-diffusion system.

\section{A polynomial computer \\ robust to forcing}

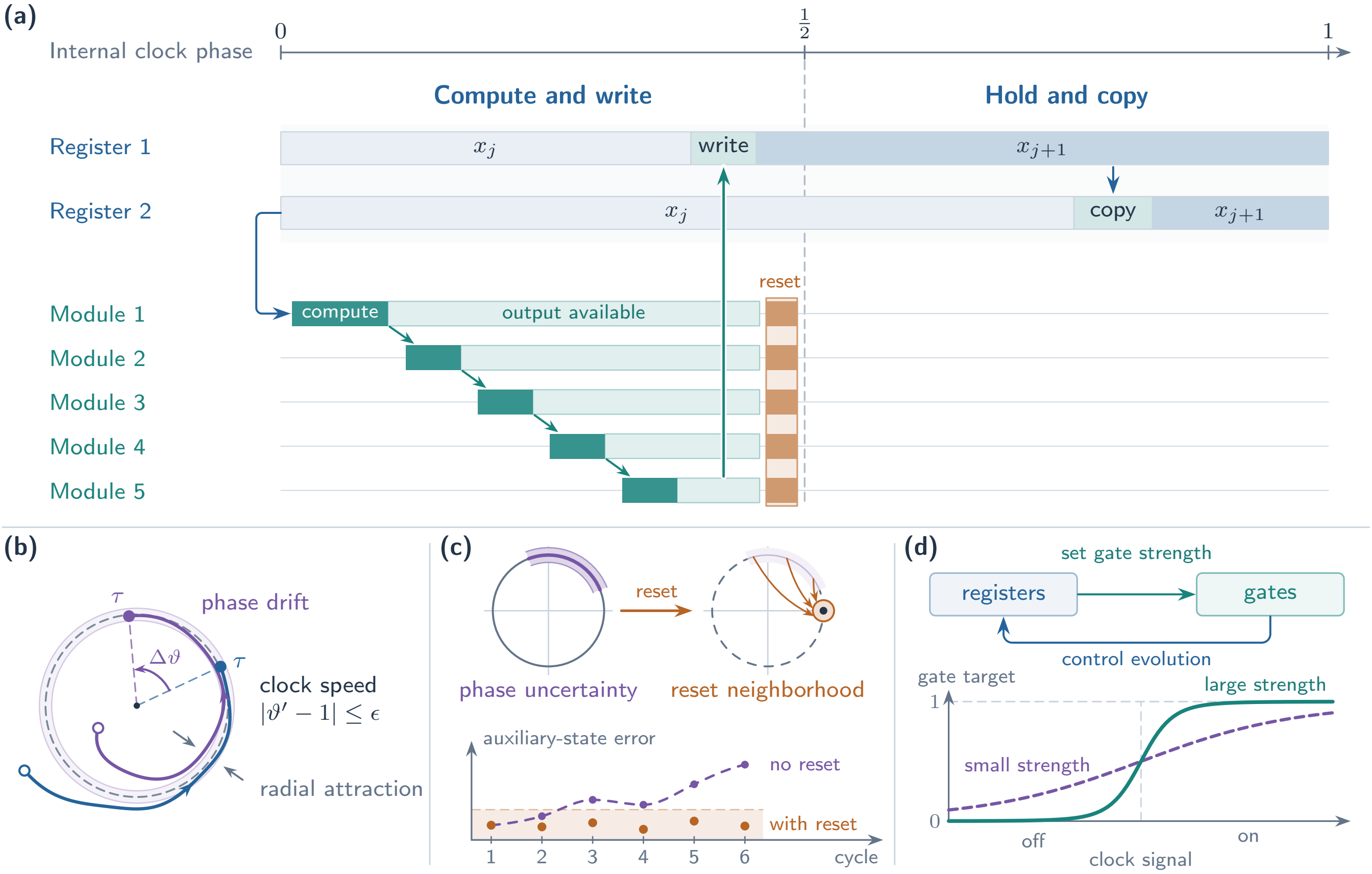
\begin{figure*}[t]
\centering
\resizebox{\textwidth}{!}{%
\begingroup%
\definecolor{TFink}{HTML}{233449}%
\definecolor{TFmuted}{HTML}{647489}%
\definecolor{TFline}{HTML}{CAD4DE}%
\definecolor{TFblue}{HTML}{25639A}%
\definecolor{TFteal}{HTML}{19837C}%
\definecolor{TFamber}{HTML}{B76425}%
\definecolor{TFpurple}{HTML}{7656A5}%
\begin{tikzpicture}[x=1cm,y=1cm,
  font=\sffamily\fontsize{8.3}{10}\selectfont,
  text=TFink,line cap=round,line join=round,
  lab/.style={font=\sffamily\fontsize{8.0}{9.6}\selectfont,inner sep=1pt},
  sm/.style={font=\sffamily\fontsize{7.5}{9}\selectfont,inner sep=1pt},
  phase/.style={font=\sffamily\bfseries\fontsize{9.0}{10.8}\selectfont,inner sep=1pt},
  letter/.style={font=\sffamily\bfseries\fontsize{9.5}{11}\selectfont,anchor=west,inner sep=0pt},
  groupname/.style={font=\sffamily\bfseries\fontsize{8.0}{9.6}\selectfont,anchor=west,inner sep=0pt},
  arr/.style={-{Stealth[length=2.2mm,width=1.55mm]},line width=.7pt},
  dep/.style={-{Stealth[length=1.65mm,width=1.25mm]},draw=TFteal,line width=.72pt},
  axis/.style={-{Stealth[length=1.9mm,width=1.35mm]},draw=TFmuted,line width=.58pt},
  reg/.style={draw=TFblue!45,fill=TFblue!7,rounded corners=2pt,line width=.55pt},
  gate/.style={draw=TFpurple!50,fill=TFpurple!7,rounded corners=2pt,line width=.55pt}]
\path[use as bounding box] (0,0) rectangle (16.90,10.72);

\node[letter] at (.10,10.47) {(a)};
\begin{scope}[xshift=-.85cm]
\def\xs{4.35}\def\xm{10.75}\def\xe{17.15}
\node[lab,text=TFmuted,anchor=east] (clocklabel) at (4.05,10.04) {Internal clock phase};
\draw[axis] (\xs,10.04)--(17.43,10.04);
\foreach \x/\lab in {\xs/0,\xm/{\frac12},\xe/1}{
  \draw[TFmuted,line width=.6pt] (\x,9.96)--(\x,10.12);
  \node[lab,anchor=south] at (\x,10.17) {$\lab$};}
\node[phase,text=TFblue] at (7.55,9.50) {Compute and write};
\node[phase,text=TFblue] at (13.95,9.50) {Hold and copy};

\fill[TFblue!3] (\xs,7.72) rectangle (\xm,9.16);
\fill[TFmuted!3] (\xm,7.72) rectangle (\xe,9.16);
\draw[TFline!75!TFmuted,densely dashed,line width=.6pt] (\xm,4.56)--(\xm,9.96);

\node[lab,text=TFblue,anchor=west] at (clocklabel.west |- 0,8.87) {Register 1};
\node[lab,text=TFblue,anchor=west] at (clocklabel.west |- 0,8.08) {Register 2};

\def\TFregbar#1#2#3#4#5{%
  \fill[#4] (#2,#1-.20) rectangle (#3,#1+.20);
  \draw[TFline,line width=.4pt] (#2,#1-.20) rectangle (#3,#1+.20);
  \node[lab,anchor=base,text height=1.5ex,text depth=.55ex] at ({(#2+#3)/2},{#1-.045}) {#5};}
\TFregbar{8.87}{\xs}{9.36}{TFblue!10}{$x_j$}
\TFregbar{8.87}{9.36}{10.16}{TFteal!19}{write}
\TFregbar{8.87}{10.16}{\xe}{TFblue!27}{$x_{j+1}$}
\TFregbar{8.08}{\xs}{14.04}{TFblue!10}{$x_j$}
\TFregbar{8.08}{14.04}{15.00}{TFteal!19}{copy}
\TFregbar{8.08}{15.00}{\xe}{TFblue!27}{$x_{j+1}$}
\draw[arr,TFblue] (14.52,8.64)--(14.52,8.31);


\def\TFstage#1#2#3#4#5{%
  \node[lab,text=TFteal,anchor=west] at (clocklabel.west |- 0,#1) {#2};
  \draw[TFline!90,line width=.35pt] (\xs,#1)--(\xe,#1);
  \fill[TFteal!13] (#4,#1-.15) rectangle (#5,#1+.15);
  \draw[TFteal!40,line width=.4pt] (#4,#1-.15) rectangle (#5,#1+.15);
  \fill[TFteal!87] (#3,#1-.15) rectangle (#4,#1+.15);}
\TFstage{6.85}{Module 1}{4.49}{5.66}{10.20}
\TFstage{6.31}{Module 2}{5.88}{6.55}{10.20}
\TFstage{5.77}{Module 3}{6.76}{7.43}{10.20}
\TFstage{5.23}{Module 4}{7.64}{8.31}{10.20}
\TFstage{4.69}{Module 5}{8.52}{9.19}{10.20}
\node[sm,text=white] at (5.075,6.85) {compute};
\node[sm,text=TFteal!90!black] at (7.93,6.85) {output available};
\fill[TFamber!13] (10.28,4.50) rectangle (10.66,7.04);
\draw[TFamber!65,line width=.55pt] (10.28,4.50) rectangle (10.66,7.04);
\foreach \y in {6.85,6.31,5.77,5.23,4.69}{
  \fill[TFamber!65] (10.28,\y-.15) rectangle (10.66,\y+.15);}
\node[sm,text=TFamber] at (10.45,7.24) {reset};
\foreach \ya/\xa/\yb/\xb in {6.85/5.68/6.31/5.98,6.31/6.57/5.77/6.86,5.77/7.45/5.23/7.74,5.23/8.33/4.69/8.62}{
  \draw[dep] (\xa,\ya-.16)--(\xb,\yb+.17);}
\draw[arr,TFblue,rounded corners=2pt] (\xs,8.08)--(4.05,8.08)--(4.05,6.85)--(4.47,6.85);
\draw[white,line width=2.05pt] (9.76,4.86)--(9.76,8.64);
\draw[arr,TFteal,line width=.86pt] (9.76,4.86)--(9.76,8.64);

\end{scope}

\draw[TFline,line width=.5pt] (.10,4.24)--(16.80,4.24);
\draw[TFline,line width=.5pt] (5.32,.12)--(5.32,4.04);
\draw[TFline,line width=.5pt] (11.00,.12)--(11.00,4.04);

\node[letter] at (.10,3.98) {(b)};
\begin{scope}[xshift=-.28cm]
\begin{scope}[shift={(2.02,2.06)}]
  \fill[TFpurple!7,even odd rule] (0,0) circle (1.19) (0,0) circle (1.04);
  \draw[TFpurple!32,line width=.45pt] (0,0) circle (1.19);
  \draw[TFpurple!32,line width=.45pt] (0,0) circle (1.04);
  \draw[TFmuted!85,densely dashed,line width=.65pt] (0,0) circle (1.115);
  \draw[-{Stealth[length=1.65mm,width=1.15mm]},TFmuted,line width=.65pt]
    (325:1.58)--(325:1.29);
  \draw[-{Stealth[length=1.65mm,width=1.15mm]},TFmuted,line width=.65pt]
    (325:.55)--(325:.88);
  \def\TFouterr{1.115 + .47*exp(-3.5*\u) + .034*sin(1080*\u)*exp(-.8*\u)}
  \def\TFinnerr{1.115 - .57*exp(-3.5*\u) + .025*sin(1260*\u)*exp(-.8*\u)}
  \draw[TFblue,line width=1.12pt]
    plot[domain=0:1,samples=100,variable=\u]
      ({(\TFouterr)*cos(210+175*\u)},{(\TFouterr)*sin(210+175*\u)});
  \draw[TFpurple,line width=1.12pt]
    plot[domain=0:1,samples=100,variable=\u]
      ({(\TFinnerr)*cos(210+245*\u)},{(\TFinnerr)*sin(210+245*\u)});
  \draw[-{Stealth[length=1.8mm,width=1.35mm]},TFblue,line width=1.12pt]
    plot[domain=.47:.55,samples=12,variable=\u]
      ({(\TFouterr)*cos(210+175*\u)},{(\TFouterr)*sin(210+175*\u)});
  \draw[-{Stealth[length=1.8mm,width=1.35mm]},TFpurple,line width=1.12pt]
    plot[domain=.60:.66,samples=12,variable=\u]
      ({(\TFinnerr)*cos(210+245*\u)},{(\TFinnerr)*sin(210+245*\u)});
  \foreach \r/\col in {1.585/TFblue,.545/TFpurple}{
    \fill[white] (210:\r) circle (1.75pt);
    \draw[\col,line width=.75pt] (210:\r) circle (1.75pt);}
  \pgfmathsetmacro{\TFouterend}{1.115+.47*exp(-3.5)}
  \pgfmathsetmacro{\TFinnerend}{1.115-.57*exp(-3.5)}
  \draw[TFblue!70,densely dashed,line width=.55pt] (0,0)--(25:\TFouterend);
  \draw[TFpurple!75,densely dashed,line width=.55pt] (0,0)--(95:\TFinnerend);
  \fill[TFblue] (25:\TFouterend) circle (2.05pt);
  \fill[TFpurple] (95:\TFinnerend) circle (2.05pt);
  \fill[TFink] (0,0) circle (1.1pt);
  \draw[-{Stealth[length=1.45mm,width=1.0mm]},TFpurple,line width=.75pt]
    (25:.44) arc[start angle=25,end angle=95,radius=.44];
  \node[sm,text=TFpurple,fill=white,inner sep=.7pt] at (60:.69) {$\Delta\vartheta$};
  \node[lab,text=TFblue,anchor=west] at (25:1.25) {$\tau$};
  \node[lab,text=TFpurple,anchor=east,yshift=2.5pt] at (95:1.24) {$\tau$};
\end{scope}
\node[lab,text=TFmuted,anchor=west] at (3.48,1.06) {radial attraction};
\node[lab,text=TFpurple,anchor=center] at (3.47,3.31)
  {phase drift};
\node[lab,text=TFink,anchor=west,align=left] at (3.48,2.12)
  {clock speed\\$|\vartheta'-1|\leq\epsilon$};

\end{scope}
\begin{scope}[xshift=-.65cm]
\node[letter] at (6.08,3.98) {(c)};
\begin{scope}[shift={(7.42,3.22)}]
  \draw[TFline,line width=.48pt] (-.78,0)--(.78,0) (0,-.78)--(0,.78);
  \draw[TFmuted,line width=.70pt] (0,0) circle (.68);
  \fill[TFpurple!24] (22:.77) arc[start angle=22,end angle=111,radius=.77]
    -- (111:.59) arc[start angle=111,end angle=22,radius=.59] -- cycle;
  \draw[TFpurple,line width=1.2pt] (22:.68) arc[start angle=22,end angle=111,radius=.68];
  \draw[TFpurple!65,line width=.45pt] (22:.77) arc[start angle=22,end angle=111,radius=.77];
  \draw[TFpurple!65,line width=.45pt] (22:.59) arc[start angle=22,end angle=111,radius=.59];
\end{scope}
\draw[arr,TFamber,line width=.90pt] (8.31,3.22)--(9.18,3.22);
\node[sm,text=TFamber,anchor=south] at (8.745,3.34) {reset};
\begin{scope}[shift={(10.10,3.22)}]
  \draw[TFline,line width=.48pt] (-.78,0)--(.78,0) (0,-.78)--(0,.78);
  \draw[TFmuted,dashed,line width=.65pt] (0,0) circle (.68);
  \fill[TFpurple!9] (22:.77) arc[start angle=22,end angle=111,radius=.77]
    -- (111:.59) arc[start angle=111,end angle=22,radius=.59] -- cycle;
  \draw[TFpurple!42,line width=.5pt] (22:.68) arc[start angle=22,end angle=111,radius=.68];
  \fill[TFamber!20] (.68,0) circle (.13);
  \draw[TFamber,line width=.65pt] (.68,0) circle (.13);
  \draw[-{Stealth[length=1.4mm,width=1.0mm]},TFamber,line width=.57pt]
      (35:.68) to[bend right=7] (0.59678,0.09987);
  \draw[-{Stealth[length=1.4mm,width=1.0mm]},TFamber,line width=.57pt]
      (70:.68) to[bend right=11] (.552,.024);
  \draw[-{Stealth[length=1.4mm,width=1.0mm]},TFamber,line width=.57pt]
      (105:.68) to[bend right=16] (0.56928,-0.06813);
  \fill[TFink] (.68,0) circle (1.35pt);
\end{scope}
\node[lab,text=TFpurple] at (7.42,2.24) {phase uncertainty};
\node[lab,text=TFamber] at (10.10,2.24) {reset neighborhood};
\fill[TFamber!12] (6.48,.43) rectangle (10.04,.79);
\draw[TFamber!45,densely dashed,line width=.45pt] (6.48,.79)--(10.04,.79);
\draw[axis] (6.48,.42)--(11.51,.42);
\draw[axis] (6.48,.42)--(6.48,1.63);
\foreach \xx/\jj in {6.72/1,7.34/2,7.96/3,8.58/4,9.20/5,9.82/6}{
  \draw[TFmuted,line width=.48pt] (\xx,.38)--(\xx,.46);
  \node[sm,text=TFmuted,anchor=north] at (\xx,.34) {\jj};}
\node[sm,text=TFmuted,anchor=south west] at (6.58,1.50) {auxiliary-state error};
\node[sm,text=TFmuted,anchor=north east] at (11.49,.35) {cycle};
\draw[TFpurple,dashed,line width=.85pt]
  (6.72,.60) .. controls (6.93,.62) and (7.13,.65) .. (7.34,.71)
  .. controls (7.55,.77) and (7.75,.91) .. (7.96,.91)
  .. controls (8.17,.91) and (8.37,.85) .. (8.58,.85)
  .. controls (8.79,.85) and (8.99,1.00) .. (9.20,1.10)
  .. controls (9.41,1.20) and (9.61,1.29) .. (9.82,1.34);
\foreach \x/\y in {6.72/.60,7.34/.71,7.96/.91,8.58/.85,9.20/1.10,9.82/1.34}{
  \fill[TFpurple] (\x,\y) circle (1.35pt);}
\node[sm,text=TFpurple,anchor=west] at (10.08,1.34) {no reset};
\foreach \x/\y in {6.72/.60,7.34/.58,7.96/.63,8.58/.55,9.20/.65,9.82/.59}{
  \fill[TFamber] (\x,\y) circle (1.55pt);}
\node[sm,text=TFamber,anchor=west] at (10.08,.63) {with reset};

\end{scope}
\begin{scope}[xshift=-.90cm]
\node[letter] at (12.00,3.98) {(d)};
\node[reg,lab,text=TFblue,minimum width=1.80cm,minimum height=.52cm] (reg) at (13.23,3.42) {registers};
\node[draw=TFteal!55,fill=TFteal!7,rounded corners=2pt,line width=.55pt,lab,text=TFteal,minimum width=1.80cm,minimum height=.52cm] (gate) at (16.49,3.42) {gates};
\draw[arr,TFteal] (reg.east)--(gate.west);
\node[sm,text=TFteal!90!TFink,anchor=south] at (14.86,3.76) {set gate strength};
\draw[arr,TFblue,rounded corners=3pt] (gate.south)--(16.49,2.83)--(13.23,2.83)--(reg.south);
\node[sm,text=TFblue,anchor=north] at (14.86,2.77) {control evolution};

\node[sm,text=TFmuted,anchor=west] at (12.14,2.39) {gate target};
\begin{scope}[shift={(12.56,.65)},x=4.70cm,y=1.46cm]
  \draw[TFline,densely dashed,line width=.55pt] (0,1)--(1,1);
  \draw[TFline,densely dashed,line width=.50pt] (.5,0)--(.5,1);
  \draw[axis] (0,0)--(1.045,0);
  \draw[axis] (0,0)--(0,1.10);
  \node[sm,text=TFmuted,anchor=east] at (-.012,0) {$0$};
  \node[sm,text=TFmuted,anchor=east] at (-.012,1) {$1$};
  \draw[TFpurple,line width=1.12pt,densely dashed]
    plot[domain=0:1,samples=90,variable=\u]
      ({\u},{.5+(1.2*(\u-.5))/sqrt(1+(1.2*(\u-.5))^2)/(1+(1.2*(\u-.5))^2/(1+(1.2*(\u-.5))^2))});
  \draw[TFteal,line width=1.30pt]
    plot[domain=0:1,samples=100,variable=\u]
      ({\u},{.5+(6*(\u-.5))/sqrt(1+(6*(\u-.5))^2)/(1+(6*(\u-.5))^2/(1+(6*(\u-.5))^2))});
  \node[sm,text=TFpurple,anchor=west,inner sep=.7pt] at (.035,.46) {small strength};
  \node[sm,text=TFteal!90!TFink,anchor=south east,inner sep=.7pt] at (.99,1.035) {large strength};
  \node[sm,text=TFmuted,anchor=north] at (.22,-.07) {off};
  \node[sm,text=TFmuted,anchor=north] at (.78,-.07) {on};
\end{scope}
\node[sm,text=TFmuted] at (14.91,.17) {clock signal};
\end{scope}
\end{tikzpicture}%
\endgroup%
}
\caption{\textbf{A self-maintaining polynomial computer.}
(a) During the first half-cycle, Register 2 ($x_2$) holds the current configuration $x_j$ while the auxiliary modules compute $x_{j+1} = \mathsf T(x_j)$ and write the result into Register 1 ($x_1$). Each module's output becomes accurate before it is used by later modules, and the auxiliary variables are reset once their outputs are no longer needed. During the second half-cycle, Register 1 holds the new configuration while Register 2 is brought into agreement with it.
(b) Two possible trajectories of the internal clock under perturbations. Radial restoring terms keep the clock near the unit circle, and its phase $\vartheta$ advances at approximately unit speed, with $|\vartheta'-1|\leq\epsilon<1$ for sufficiently small forcing, where the prime denotes a derivative with respect to $\tau$. The two trajectories can nevertheless have different phases at the same time $\tau$.
(c) Resetting an auxiliary oscillator drives a region of possible states toward a prescribed reset neighborhood. The lower plot illustrates the distance of the auxiliary state from its reset state at the start of successive cycles. Resetting keeps this error uniformly small, since otherwise the error can accumulate.
(d) The principal registers determine the gate strength $Y$, while the gates control the evolution of the registers. The lower plot depicts the idealized instantaneous target of the internal gate variable as a function of the signed clock signal, which is negative in the off region and positive in the on region. Increasing the gate strength sharpens this response and suppresses the off-state target. The curves depict the target rather than the time-dependent gate readout. All intervals, trajectories, and auxiliary errors are schematic.}
\label{fig:self-maintaining-computer}
\end{figure*}

We would like to construct a polynomial ODE which can simulate a Turing machine even when small errors are continually made in the evolution of all its dynamical variables. We denote the time of the ODE by $\tau$, reserving $t$ for the time of the reaction-diffusion system. Following Ref.~\cite{graca}, we represent the tape by two nonnegative base-$10$ integers, one for the symbols to the left of the head and another for the symbol under the head and the symbols to its right. A third integer specifies the internal state. Shifting the head and writing a symbol then amount to arithmetic operations on the two tape coordinates. The number of dynamical variables need not increase with the length of the tape; instead, the values of the variables can become arbitrarily large. Figure~\ref{fig:self-maintaining-computer} depicts the dynamical realization of a step of the Turing machine.

\subsection{Error correction}

The arithmetic representation of a Turing machine configuration affords a simple means of correcting errors: a variable which is supposed to be integer-valued can be driven towards the nearest integer. Following Ref.~\cite{graca}, we consider the function
\begin{equation}
\sigma(x) = x - 0.2\sin(2\pi x)\,,\quad
|\sigma(x) - n| \leq (0.4\pi - 1)|x - n|\,,
\label{eq:sigma}
\end{equation}
where the inequality holds for integers $n$ and $|x - n| \leq 1/4$. Since $0.4\pi - 1 < 1$, iterating $\sigma$ contracts errors in the numerical registers.

In Ref.~\cite{graca} the transition rule of a Turing machine is realized by composing analytic functions, with error correction interspersed throughout the composition. The intermediate outputs of the computation must be accurate enough for the operations which make use of them. For instance, if one makes a small error in determining the direction in which to move the head, the error can be multiplied by an arbitrarily large tape coordinate in the course of computing the new tape coordinates. The accuracy of the head-movement decision must therefore improve with the size of the registers. The resulting analytic transition map of Ref.~\cite{graca} maps a neighborhood of each encoded configuration into a neighborhood of the encoded successor, with a fixed error tolerance in the unbounded numerical registers.

\subsection{Synchronization and resetting}

In passing from the analytic transition map to a polynomial ODE, one has to make dynamical the operations which comprise the map. As discussed in Ref.~\cite{graca}, nonpolynomial functions such as sine and cosine can be realized using additional dynamical variables governed by polynomial differential equations. There are two issues with this procedure if we require the simulation to be robust to persistent forcing.

First, the order of operations in a composition of functions is implicit, whereas in an autonomous ODE all of the variables evolve simultaneously. For instance, to dynamically realize $\sigma \circ \sigma$, the output of the first application of $\sigma$ must be accurate before it is used as the input of the second. We specify intervals in which each component of the system computes, intervals in which its output is available to other components, and intervals in which it resets. These intervals are specified with respect to the phase of an internal clock, and the components are controlled by dynamical gates which depend on the clock (Fig.~\ref{fig:self-maintaining-computer}(a)). The clock itself is subject to persistent forcing. We stabilize its radial coordinate and ensure that its phase $\vartheta$ increases at a rate bounded away from zero. In particular, we do not need to prevent errors from accumulating in the phase of the clock relative to $\tau$. Since all of the gates are controlled by the same clock, a drift in the phase changes the times at which the operations are performed, but not their order (Fig.~\ref{fig:self-maintaining-computer}(b)).

Second, the auxiliary variables used to realize the analytic functions may retain errors from previous computations. For instance, in a polynomial ODE realization of $\sin(2\pi x)$ and $\cos(2\pi x)$, one can correct errors in the amplitude of the oscillations without correcting errors in their phase. If the same variables are used for successive computations, these phase errors can accumulate. We instead drive the auxiliary variables towards a fixed reset state at the end of each computational cycle (Fig.~\ref{fig:self-maintaining-computer}(c)). Correcting the stored configuration preserves the current result, whereas regenerating the auxiliary variables preserves the ability to compute the next one.

To reset the auxiliary variables without erasing the configuration of the Turing machine, we use two principal registers, following Ref.~\cite{branicky}. During the first half of a computational cycle, $x_2$ stores the current configuration, and the auxiliary variables compute the next configuration and write it into $x_1$. Once their output is no longer needed, the auxiliary variables are reset. During the second half of the cycle, $x_1$ stores the new configuration, which is copied into $x_2$. At the end of the cycle both principal registers are close to the new configuration, and the auxiliary variables are close to their reset state. We can then apply the same estimates for the next cycle, without having to keep track of errors in the auxiliary variables from all previous cycles.

\subsection{Adaptive control and persistent forcing}

When a gate multiplies a large term in a differential equation, it is not sufficient to ensure that the gate is close to zero when it is supposed to be off. Rather, the contribution of the gated term to the evolution must be small. In particular, a fixed bound on the off-value of a gate need not suffice for arbitrarily long computations on an unbounded tape.

To address this issue we introduce a positive polynomial $Y_M(x_1,x_2)$ which grows with the magnitudes of the principal registers, and write $Y(\tau) = Y_M(x_1(\tau),x_2(\tau))$. We construct gates whose off-values are suppressed by inverse powers of $Y(\tau)$ (Fig.~\ref{fig:self-maintaining-computer}(d)). Accordingly, the gates are more accurate when the variables they control are large. Importantly, the parameters of the ODE are fixed: it is the dynamics of the gates which adjusts their accuracy to the computational state.

For instance, let $h$ denote a signed signal obtained from the clock, negative when the gate is to be off and positive when it is to be on. Writing $m = Y h/\sqrt{1 + Y^2 h^2}$, the instantaneous target of the gate in Fig.~\ref{fig:self-maintaining-computer}(d) is
\begin{equation*}
\phi_* = \frac{(1 + m)^2}{(1 + m)^2 + (1 - m)^2}\,.
\end{equation*}
Where $|h|$ is bounded away from zero, the deviation of $\phi_*$ from its intended value (zero or one) is of order $Y^{-4}$ for large $Y$. Although $\phi_*$ is nonpolynomial in $Y$ and $h$, we construct polynomial dynamics for auxiliary variables which drive the gate towards $\phi_*$. We must control the errors of the dynamical gates relative to their targets even in the presence of forcing.

There is a subtlety in establishing that the gates have the requisite accuracy. The estimates for the gates require control over the rate at which $Y(\tau)$ changes, but the evolution of the registers which determine $Y(\tau)$ itself depends on the accuracy of the gates. In the Supplemental Material we use a bootstrap argument in which bounds on the growth of the dynamical variables, on the derivative of $Y$, and on the accuracy of the computational registers are improved together over the course of a cycle. Resetting the auxiliary variables and controlling the leakage of the gates then allow the estimates to be iterated over arbitrarily many cycles. We obtain the following result.

\begin{theorem}[Forced polynomial simulation, informal]
For every Turing machine $M$ and every accuracy $0 < \eta < 1/4$, there exist an integer $N$, an autonomous polynomial vector field $\mathcal P_M : \mathbb R^N \to \mathbb R^N$, and a constant $\delta > 0$ such that the system
\begin{equation}
Z' = \mathcal P_M(Z) + E(\tau)\,,\quad \|E\|_{L^\infty} \leq \delta\,,
\label{eq:forcedpoly}
\end{equation}
simulates the successive configurations of $M$ to accuracy $\eta$ for arbitrarily many computational cycles, from a nonzero neighborhood of each encoded initial condition. The forcing $E$ may persist for all time and act on every dynamical variable.
\end{theorem}

\noindent The precise result is Proposition~\ref{prop:poly-growth-closure} of the Supplemental Material. In contrast to a simulation in which the controls are assumed to be ideal, here the clock, gates, and auxiliary variables are subject to the same perturbations as the computational registers. For the PDE application the forcing will decay, whereas the ODE theorem allows bounded forcing which need not decay in time.

\section{Embedding the computer in a dissipative continuum}

The polynomial computer has unbounded numerical registers, whereas we would like to realize a computation in a system with bounded concentrations. Consider the compactification of the state $Z \in \mathbb R^N$ given by
\begin{equation}
(q,s) = \frac{(Z,1)}{\sqrt{1 + |Z|^2}}\,,\quad |q|^2 + s^2 = 1\,,\quad s > 0\,.
\label{eq:projective_compactification}
\end{equation}
The state space of the computer is mapped to an open hemisphere of a unit sphere, with the original variables recovered by $Z = q/s$ \cite{cardona2022turing}. The unboundedness of the original state space manifests itself as an increasing sensitivity of the decoding map near the equator $s = 0$. Indeed, a variation of $(q,s)$ gives
\begin{equation}
\delta Z = \frac{\delta q}{s} - \frac{q}{s^2}\delta s\,.
\label{eq:projective_sensitivity}
\end{equation}

We can nevertheless realize the compactified dynamics by a polynomial ODE if we also change the time coordinate. Let $\tau$ denote the time of the original polynomial computer, let $D \geq \max\{1,\deg\mathcal P_M\}$, and define the polynomial $\mathcal P^{\rm h}(q,s) = s^D \mathcal P_M(q/s)$. Introducing a time $t$ with $d\tau/dt = s^{D-1}$, the compactified equations on the sphere are
\begin{equation}
\begin{aligned}
\dot q &= \mathcal P^{\rm h}(q,s) - (q \cdot \mathcal P^{\rm h}(q,s))q\,,\\
\dot s &= -s\,q \cdot \mathcal P^{\rm h}(q,s)\,.
\end{aligned}
\label{eq:projective_flow}
\end{equation}
For $D > 1$, the computer runs more slowly near the equator. In the Supplemental Material we extend the polynomial vector field off the sphere and add a radial restoring term. An affine transformation then places a bounded forward-invariant region of the dynamics in the positive orthant, so that the variables can be interpreted as concentrations.

Let us consider what happens when we embed the resulting polynomial vector field in a reaction-diffusion system. To exhibit the separation of time scales, we write the reaction law as $\varepsilon F$, absorbing the overall factor $\varepsilon > 0$ into the reaction law at the end. In particular,
\begin{equation}
\partial_t r + u \cdot \nabla r = \Delta r + \varepsilon F(r)\,.
\label{eq:slowrd}
\end{equation}
We decompose the concentration field as $r(y,t) = \bar r(t) + w(y,t)$, with $\bar r(t) = |\Omega_L|^{-1}\int_{\Omega_L}r(y,t)\,dy$ and $\int_{\Omega_L}w(y,t)\,dy = 0$. Let $\lambda_1 > 0$ be the first nonzero eigenvalue of the Neumann Laplacian $-\Delta$, and let $L_F$ be a bound on the derivative of $F$ on a compact convex region containing the concentrations. Incompressibility and the boundary condition $u \cdot \nu = 0$ imply that advection does not contribute to the evolution of $\|w(t)\|_{L^2}^2$. By the Poincar\'e inequality,
\begin{equation}
\frac{1}{2}\frac{d}{dt}\|w(t)\|_{L^2}^2 \leq - (\lambda_1 - \varepsilon L_F)\|w(t)\|_{L^2}^2\,.
\label{eq:transverse_decay}
\end{equation}
Thus, for sufficiently slow reaction dynamics, diffusion exponentially suppresses spatial fluctuations, irrespective of the magnitude of the incompressible stirring. In the Supplemental Material we also obtain the requisite decay in the supremum norm, uniformly over the admissible stirring fields.

The dynamics of the spatially homogeneous mode depends on the fluctuations through the nonlinear reaction law. Indeed, averaging Eq.~\eqref{eq:slowrd} gives
\begin{equation}
\begin{aligned}
\dot{\bar r} &= \varepsilon F(\bar r) + \varepsilon E(t)\,,\\
E(t) &= \frac{1}{|\Omega_L|}\int_{\Omega_L}[F(\bar r+w) - F(\bar r)]\,dy\,.
\end{aligned}
\label{eq:mean_forced}
\end{equation}
Since $w$ has mean zero, the term linear in $w$ in the Taylor expansion of $F(\bar r+w)$ does not contribute to $E(t)$. In particular, if $H_F$ bounds the second derivative of $F$ on the same compact region, then
\begin{equation}
|E(t)| \leq \frac{H_F}{2|\Omega_L|}\|w(t)\|_{L^2}^2\,.
\end{equation}
For our purposes even the weaker estimate $|E(t)| \leq L_F |\Omega_L|^{-1/2}\|w(t)\|_{L^2}$ suffices. The spatially homogeneous mode thus evolves according to the compactified ODE, with a time-dependent error that decays exponentially in physical time.

There are two effects which can amplify the errors in the concentrations: the projective decoding of Eq.~\eqref{eq:projective_sensitivity}, and the change from physical time to the time $\tau$ of the original computer. Let $\bar s$ be the projective chart coordinate of the spatial mean in the compactified variables. Up to constants and bounded radial factors, the forcing of the decoded computer in time $\tau$ scales at worst as $|E(t)|/\bar s(t)^{D+1}$, for a fixed reaction rate. It is important, then, to bound both the decay of the spatial fluctuations and the rate at which $\bar s$ can decrease. In the Supplemental Material we establish a bound $\bar s(t) \geq c(x_0)e^{-Bt}$, with $B$ controlled by the rates of the compactified reaction dynamics, and a bound $\|w(t)\|_{L^\infty} \leq C_0 e^{-\gamma t}$, with $C_0$ proportional to the magnitude of the initial spatial perturbation. We can choose the reaction parameters so that $\gamma > (D+1)B$. Schematically, the error induced in the original ODE is bounded by
\begin{equation}
\mathrm{error}_{\rm ODE}(t) \lesssim C(x_0) \,C_0\, e^{- (\gamma - (D+1)B)t}\,.
\label{eq:competition}
\end{equation}
It is this comparison of rates, rather than the decay of spatial fluctuations alone, which permits the use of the forced polynomial simulation theorem. The input-dependent prefactor can be compensated for by restricting the size of the initial perturbation. Since the decoded spatial deviations are amplified by at most two inverse powers of $\bar s$ for sufficiently small initial perturbations, they too remain small for all time. The spatial mean therefore follows the computation, and the computation can also be decoded from the concentrations at every spatial point.

One must also establish that the computational time $\tau$ tends to infinity as the physical time $t$ tends to infinity. It is not enough that $d\tau/dt$ be positive, since the computer might slow down indefinitely as $\bar s \to 0$. In our case, if $\tau$ had a finite upper bound, the decoded mean trajectory would remain bounded by global existence of the forced ODE in that finite interval of computational time. Since the radius of the mean stays bounded away from zero, the projective relation would then imply that $\bar s$ is bounded away from zero, and hence so is $d\tau/dt$, a contradiction. Thus every finite step of the Turing machine is simulated in finite physical time. The separation of the reaction and diffusion time scales enables arbitrarily long computations from an open set of initial concentration profiles.

\section{Discussion}

In a conventional description of computation, one distinguishes between data and the operations acting on them. In a dynamical system, both may be encoded in dynamical degrees of freedom. In our polynomial ODE computer, we must both correct errors in the data and maintain the degrees of freedom responsible for processing them. The clock may drift relative to physical time, the auxiliary variables need only return to neighborhoods of their reset states, and the accuracy of the gates depends on the values of the computational registers. The quantities which must be preserved from one computational cycle to the next are the encoded configuration and the ability of the system to perform a logical transition on that configuration with a prescribed accuracy.

The role played by diffusion in our construction is rather different from that in Turing's theory of morphogenesis. In the latter, diffusion can give rise to an instability of the homogeneous state and lead to the formation of spatial structure. Here, diffusion stabilizes the computation by suppressing spatial structure. In particular, it protects computational information even as the representation of this information becomes increasingly sensitive to perturbations. More generally, a continuum system can exhibit exponential contraction in infinitely many directions transverse to a sector of phase space which supports universal computation.

Our system accommodates a Turing machine with an arbitrarily long tape by encoding information in the precision of finitely many bounded concentrations. By Eq.~\eqref{eq:projective_sensitivity}, resolving the decoded registers to fixed accuracy near the equator can require a concentration resolution of order $s^2$. For a tape register with $n$ significant decimal digits, $s \lesssim 10^{-n}$. Moreover, since the computational clock rate $d\tau/dt$ is proportional to $s^{D-1}$ on the sphere, for $D > 1$ the clock rate can become exponentially small in the number of encoded tape symbols. Thus bounding the concentrations comes at a cost in both the precision with which they must be measured and the rate at which the computation proceeds.

In fact, a uniform preparation tolerance for all configurations is impossible for any bounded, spatially homogeneous encoding with finitely many fields: infinitely many distinct configurations would require infinitely many disjoint balls of a fixed positive radius in a bounded finite-dimensional set. Our notion of robustness does not require a uniform tolerance for all encoded configurations (see also the discussion in Ref.~\cite{ctrev_cardona2021}). If the decoder must recover the initial configuration from the spatial averages of the concentrations alone, a similar obstruction applies even to spatially inhomogeneous encodings. By contrast, in the Supplemental Material we show that arbitrarily long strings can be encoded in bounded polynomial concentration profiles and decoded by spatially resolved measurements, with a preparation tolerance independent of the length of the string and with linear time complexity for both encoding and decoding. Here one trades precision in the values of the concentrations for spatial resolution. It would be interesting to realize computations in which the fields retain and manipulate information encoded in this manner. Such a construction would have to contend with the tendency of diffusion to remove precisely the spatial structure in which the information is stored.

We have not tried to minimize the number of components, the degree of the reaction polynomial, or the physical time required to perform a computation. Furthermore, although our concentrations remain positive and bounded, we have not required the reaction law to arise from elementary mass-action kinetics, or considered the effect of perturbing the reaction coefficients. More generally, it would be interesting to understand which of the mechanisms for reliable computation exhibited here are necessary for continuous dynamical systems to simulate Turing machines robustly, and which can be replaced by simpler dynamics.

\section*{Acknowledgements}

JC is supported by an Alfred P.~Sloan Fellowship.  JR is supported by the Nobile Research Initiative.  We thank Cl\'ement Hongler, Barbora Hudcov\'a, Ethan Lake, Jensen Suther, and Jacob Zavatone-Veth for valuable conversations.  We acknowledge the use of ChatGPT as a research aid to help identify errors, work through intermediate steps of calculations and proofs, and suggest edits to the text. All AI-assisted calculations and derivations were independently checked by the authors, and the results and arguments were written up and verified by the authors.

\putbib[refs,turing_review_additions,navier_stokes_redline_refs]
\end{bibunit}
\clearpage
\onecolumngrid
\appendix

\counterwithout*{equation}{section}
\counterwithout*{equation}{subsection}
\counterwithout*{equation}{subsubsection}

\renewcommand{\thesection}{S\arabic{section}}
\renewcommand{\theequation}{S\arabic{equation}}
\renewcommand{\thefigure}{S\arabic{figure}}
\renewcommand{\thetable}{S\arabic{table}}

\renewcommand{\theHequation}{supp.\arabic{equation}}

\setcounter{equation}{0}
\setcounter{figure}{0}
\setcounter{table}{0}
\setcounter{tocdepth}{2}

\begin{bibunit}

\onecolumngrid

\usetikzlibrary{decorations.pathreplacing,arrows.meta}

\definecolor{nearcol}{RGB}{158,202,225}       
\definecolor{ucol}{RGB}{254,224,144}          
\definecolor{corecol}{RGB}{244,165,130}        
\definecolor{oncol}{RGB}{216,191,216}         
\definecolor{rdcol}{RGB}{120,198,121}         
\definecolor{offcol}{RGB}{253,208,162}        
\definecolor{koffcol}{RGB}{251,180,174}       
\definecolor{gatehi}{RGB}{120,198,121}        
\definecolor{gatelo}{RGB}{239,138,98}         
\definecolor{barbg}{RGB}{242,242,242}
\definecolor{notecol}{RGB}{70,70,70}

\definecolor{wrkcol}{RGB}{222,235,247}      
\definecolor{cmpcol}{RGB}{186,228,179}      
\definecolor{holdcol}{RGB}{216,191,216}     
\definecolor{rstcol}{RGB}{253,208,162}      
\definecolor{rstoncol}{RGB}{251,180,174}    
\definecolor{qcol}{RGB}{255,255,179}        
\definecolor{postcol}{RGB}{200,200,255}     
\definecolor{tailcol}{RGB}{230,230,230}     
\definecolor{gatecmp}{RGB}{120,198,121}     
\definecolor{gaterst}{RGB}{239,138,98}      
\definecolor{gateq}{RGB}{245,215,95}        
\definecolor{gatepost}{RGB}{170,170,220}    

\definecolor{selcol}{RGB}{255,255,179}      
\definecolor{mixcol}{RGB}{200,200,255}      

\definecolor{halfcol}{RGB}{242,242,242}
\definecolor{outpcol}{RGB}{222,235,247}     
\definecolor{outcol}{RGB}{186,228,179}      
\definecolor{targetcol}{RGB}{254,224,144}   
\definecolor{gatecol}{RGB}{120,198,121}     
\definecolor{accoldcol}{RGB}{216,191,216}   
\definecolor{accnewcol}{RGB}{200,200,255}   
\definecolor{auxcol}{RGB}{253,208,162}      

\providecommand{\Joutp}{}
\renewcommand{\Joutp}{I_{\mathrm{out}}^{+}}

\providecommand{\bracebelow}{}
\renewcommand{\bracebelow}[4]{%
  \draw[decorate,decoration={brace,mirror,amplitude=4pt},line width=0.4pt]
    (#1,#3) -- (#2,#3)
    node[midway,below=5pt,font=\scriptsize,align=center] {#4};}

\providecommand{\braceabove}{}
\renewcommand{\braceabove}[4]{%
  \draw[decorate,decoration={brace,amplitude=4pt},line width=0.4pt]
    (#1,#3) -- (#2,#3)
    node[midway,above=5pt,font=\scriptsize,align=center] {#4};}

\providecommand{\axisbreak}{}
\renewcommand{\axisbreak}[1]{%
  \draw[line width=0.75pt] ({#1-0.010},{\yAxis-0.14}) -- ({#1-0.002},{\yAxis+0.14});
  \draw[line width=0.75pt] ({#1+0.002},{\yAxis-0.14}) -- ({#1+0.010},{\yAxis+0.14});}

\providecommand{\phaseaxis}{}
\renewcommand{\phaseaxis}{%
  \draw[very thick] (\xT,\yAxis) -- (\xTp,\yAxis);
  \foreach \x/\lab in {\xT/{$0$},\xTp/{$1$}}{
    \draw[very thick] (\x,0.11) -- (\x,-0.11);
    \node[above=2pt,font=\normalsize] at (\x,0.11) {\lab};
  }
  \node[anchor=east,font=\normalsize] at (-0.035,\yAxis) {Internal time};
  \node[above=3pt,font=\small] at (0.50,0.16) {$\vartheta(t)\bmod 1\in\mathbb R/\mathbb Z$};}

\providecommand{\phaseaxisaux}{}
\renewcommand{\phaseaxisaux}{%
  \draw[very thick] (\xT,\yAxis) -- ({\xBreak-0.018},\yAxis);
  \draw[very thick] ({\xBreak+0.018},\yAxis) -- (\xTp,\yAxis);
  \axisbreak{\xBreak}
  \draw[very thick] (\xT,0.11) -- (\xT,-0.11);
  \node[above=2pt,font=\normalsize] at (\xT,0.11) {$0$};
  \draw[very thick] (\xS,0.11) -- (\xS,-0.11);
  \node[above=2pt,font=\normalsize] at (\xS,0.11) {$\frac12$};
  \draw[very thick] (\xTp,0.11) -- (\xTp,-0.11);
  \node[above=2pt,font=\normalsize] at (\xTp,0.11) {$1$};
  \node[anchor=east,font=\normalsize] at (-0.035,\yAxis)
    {Internal time};
  \node[above=3pt,font=\small] at ({(\xT+\xS)/2},0.16) {First half-cycle};}

\providecommand{\track}{}
\renewcommand{\track}[1]{%
  \fill[barbg] (\xT,#1) rectangle (\xTp,{#1+\barH});
  \draw[line width=0.45pt] (\xT,#1) rectangle (\xTp,{#1+\barH});}

\providecommand{\trackaux}{}
\renewcommand{\trackaux}[1]{%
  \fill[barbg] (\xT,#1) rectangle (\xS,{#1+\barH});
  \fill[rstcol] (\xJrstL,#1) rectangle (\xJrstR,{#1+\barH});
  \fill[rstoncol] (\xJrstonL,#1) rectangle (\xJrstonR,{#1+\barH});
  \fill[gaterst] (\xJrstonL,{#1+\gateInset}) rectangle
    (\xJrstonR,{#1+\gateInset+\gateH});
  \draw[line width=0.40pt] (\xJrstonL,{#1+\gateInset}) rectangle
    (\xJrstonR,{#1+\gateInset+\gateH});
  \node[font=\tiny] at ({(\xJrstonL+\xJrstonR)/2},{#1+\gateInset+\gateH/2})
    {$g^{\mathrm{rst}}$};
  \draw[line width=0.45pt] (\xT,#1) rectangle (\xS,{#1+\barH});}

\providecommand{\fullsegment}{}
\renewcommand{\fullsegment}[4]{%
  \fill[#3] (#1,#4) rectangle (#2,{#4+\barH});}

\providecommand{\insetbox}{}
\renewcommand{\insetbox}[5]{%
  \fill[#3] (#1,{#4+\gateInset}) rectangle (#2,{#4+\gateInset+\gateH});
  \draw[line width=0.40pt] (#1,{#4+\gateInset}) rectangle (#2,{#4+\gateInset+\gateH});
  \node[font=\scriptsize,align=center] at ({(#1+#2)/2},{#4+\gateInset+\gateH/2}) {#5};}

\providecommand{\stagebar}{}
\renewcommand{\stagebar}[9]{%
  \node[anchor=east,font=\normalsize,align=right,text width=4.7cm]
    at (-0.035,{#1+\barH/2}) {#2};
  \trackaux{#1}
  \fullsegment{#3}{#4}{wrkcol}{#1}
  \fullsegment{#5}{#6}{cmpcol}{#1}
  \fullsegment{#7}{#8}{holdcol}{#1}
  \draw[line width=0.45pt] (\xT,#1) rectangle (\xS,{#1+\barH});
  \insetbox{#5}{#6}{gatecmp}{#1}{$g_{#9}^{\mathrm{cmp}}$}
  \bracebelow{#5}{#6}{#1-0.06}{$J_{#9}^{\mathrm{cmp}}$}
  \bracebelow{#7}{#8}{#1-0.06}{$I_{#9}^{\mathrm{hold}}$}
  \bracebelow{#3}{#4}{#1-1.00}{$I_{#9}^{\mathrm{work}}$}}

\providecommand{\dotsrow}{}
\renewcommand{\dotsrow}[1]{%
  \node[font=\Huge,scale=1.8,yshift=4pt] at (-0.035,#1) {$\vdots$};}

\providecommand{\cycleaxis}{}
\renewcommand{\cycleaxis}[1][0]{%
  \draw[very thick] (\xT,\yAxis) -- (\xTp,\yAxis);
  \foreach \x/\lab in {
    \xT/{\ifnum#1=1\relax $T_j^\vartheta$\else $0$\fi},
    \xS/{\ifnum#1=1\relax $S_j^\vartheta$\else $\frac12$\fi},
    \xTp/{\ifnum#1=1\relax $T_{j+1}^\vartheta$\else $1$\fi}
  }{
    \draw[very thick] (\x,0.11) -- (\x,-0.11);
    \node[above=2pt,font=\normalsize] at (\x,0.11) {\lab};
  }
  \node[above=3pt,font=\small] at (0.25,0.16) {First half-cycle};
  \node[above=3pt,font=\small] at (0.75,0.16) {Second half-cycle};
  \node[anchor=east,font=\normalsize] at (-0.035,\yAxis) {\ifnum#1=1\relax Physical time\else Internal time\fi};}

\providecommand{\chainbar}{}
\renewcommand{\chainbar}[9]{%
  \node[anchor=east,font=\normalsize] at (-0.035,{#1+\barH/2}) {#2};

  \fill[barbg] (\xT,#1) rectangle (\xTp,{#1+\barH});
  \draw[line width=0.45pt] (\xT,#1) rectangle (\xTp,{#1+\barH});

  \fill[wrkcol]   (#3,#1) rectangle (#4,{#1+\barH});
  \fill[cmpcol]   (#5,#1) rectangle (#6,{#1+\barH});
  \fill[holdcol]  (#7,#1) rectangle (#8,{#1+\barH});
  \fill[rstcol]   (\xJrstL,#1) rectangle (\xJrstR,{#1+\barH});
  \fill[rstoncol] (\xJrstonL,#1) rectangle (\xJrstonR,{#1+\barH});

  \draw[line width=0.45pt] (\xT,#1) rectangle (\xTp,{#1+\barH});

  \fill[gatecmp] (#5,{#1+\gateInset}) rectangle (#6,{#1+\gateInset+\gateH});
  \draw[line width=0.40pt] (#5,{#1+\gateInset}) rectangle (#6,{#1+\gateInset+\gateH});
  \node[font=\scriptsize,align=center]
    at ({(#5+#6)/2},{#1+\gateInset+\gateH/2}) {#9};

  \fill[gaterst] (\xJrstonL,{#1+\gateInset}) rectangle (\xJrstonR,{#1+\gateInset+\gateH});
  \draw[line width=0.40pt] (\xJrstonL,{#1+\gateInset}) rectangle (\xJrstonR,{#1+\gateInset+\gateH});
  \node[font=\scriptsize,align=center]
    at ({(\xJrstonL+\xJrstonR)/2},{#1+\gateInset+\gateH/2})
    {$g^{\mathrm{rst}}$};}

\providecommand{\basebar}{}
\renewcommand{\basebar}[2]{%
  \node[anchor=east,font=\normalsize,align=right] at (-0.035,{#1+\barH/2}) {#2};
  \fill[barbg] (\xT,#1) rectangle (\xTp,{#1+\barH});
  \draw[line width=0.45pt] (\xT,#1) rectangle (\xTp,{#1+\barH});}

\providecommand{\fullinterval}{}
\renewcommand{\fullinterval}[4]{%
  \fill[#4] (#1,#3) rectangle (#2,{#3+\barH});}

\providecommand{\gatebox}{}
\renewcommand{\gatebox}[5]{%
  \fill[#4] (#1,{#3+\gateInset}) rectangle (#2,{#3+\gateInset+\gateH});
  \draw[line width=0.40pt] (#1,{#3+\gateInset}) rectangle (#2,{#3+\gateInset+\gateH});
  \node[font=\scriptsize,align=center]
    at ({(#1+#2)/2},{#3+\gateInset+\gateH/2}) {#5};}

\providecommand{\redrawbar}{}
\renewcommand{\redrawbar}[1]{%
  \draw[line width=0.45pt] (\xT,#1) rectangle (\xTp,{#1+\barH});}

\startcontents[appendix]

\counterwithout*{equation}{section}
\renewcommand{\theequation}{S\arabic{equation}}

\renewcommand{\thesection}{S\arabic{section}}
\renewcommand{\thefigure}{S\arabic{figure}}
\renewcommand{\thetable}{S\arabic{table}}
\newcommand{\R}{\mathbb{R}}
\newcommand{\N}{\mathbb{N}}
\newcommand{\Z}{\mathbb{Z}}
\newcommand{\eps}{\varepsilon}
\newcommand{\dist}{\operatorname{dist}}
\newcommand{\half}{\tfrac12}
\newcommand{\Ktube}[1]{K_{#1}}
\newcommand{\Annpol}{\mathcal{A}_{\mathrm{pol}}}
\newcommand{\Yclass}{\mathcal{Y}}
\newcommand{\Jwrk}{I_{\mathrm{wrk}}}
\newcommand{\Jout}{I_{\mathrm{out}}}
\newcommand{\Jrst}{I_{\mathrm{rst}}}
\newcommand{\Cub}{\operatorname{Cub}}
\newcommand{\psh}{p_{\mathrm{sh}}}
\newcommand{\qwr}{q_{\mathrm{wr}}}
\newcommand{\Qp}{\operatorname{Q}_{\psh}}
\newcommand{\Qfour}{\operatorname{Q}_4}
\newcommand{\Cconf}{\mathcal{C}_M}

\allowdisplaybreaks

\vspace*{1em}
\begin{center}
 {\large\bfseries Supplemental Material for ``Turing's Equations are Turing Universal''\par}
\end{center}
\vspace{1em}

\begingroup
 \hypersetup{hidelinks}
\let\appendix\relax
 \begin{center}
  \textbf{Contents}
 \end{center}
 \vspace{0.5em}

 \printcontents[appendix]{}{1}{}
\endgroup

\section{Related Work}\label{sec:related}
We begin by recalling the construction of \cite{graca}, by which our Turing machine simulation is inspired: we use the same embedding of Turing machine configurations into real-space, and the same sorts of real-space components for the steps of the simulation.

In \cite{graca}, the authors use the following embedding of Turing machines into real-space. For a Turing machine $M$ with  $m$ states (represented by numbers $1$ through $m$) and 10 symbols (the blank symbol $B=0$, and symbols $1, \dots, 9$)\footnote{Since there exist universal Turing machines with $m$ states and 10 symbols, it suffices to consider such machines.}, one may write the tape of the Turing machine in the form \[
\dots BBBa_{-p}a_{-p+1}\dots a_{-1}a_0 a_1 \dots a_n BBB\dots
\]
where it is understood that symbols $a_{-p}$ and $a_n$ are non-zero, and the head of the Turing machine is reading symbol $a_0$. In each transition, the head moves either to the left, the right, or stays in place (if the machine halts, then the configuration remains the same for all time). One may then use the following coordinates in real space to represent the Turing tape: \begin{equation}
\begin{aligned}\label{encoding}
y_1 &= a_0 + a_1 10 + \dots + a_n 10^n \\
y_2 &= a_{-1}+a_{-2}10+\dots + a_{-p} 10^{p-1}
\end{aligned}  
\end{equation}
Denoting the state of the Turing machine in its current configuration as $q$, one may write the configuration of the Turing machine at any given time as the tuple $(y_1,y_2,q) \in \N^3 \subset \R^3$. We write \(\psi\) for the exact Turing machine transition map on these encoded configurations. 

The authors of \cite{graca} first construct a real-space map $f_M: \R^3 \to \R^3$ which robustly approximates the transition function of a Turing machine in the following sense: 
\begin{theorem}[Theorem 1 from \cite{graca}]\label{thm1}
  Let $\psi:\N^3 \to \N^3$ be the transition function of a Turing machine $M$, under the encoding described above, and let $0 < \delta < \epsilon < 1/2$. Then $\psi$ admits a globally analytic closed-form extension $f_M: \R^3 \to \R^3$, robust to perturbations in the following sense: for all $f$ such that $\|f-f_M\|_\infty \leq \delta$, for all $j \in \N$, and for all $\Bar{x}_0 \in \R^3$ satisfying $\|\Bar{x}_0-x_0\|_\infty \leq \epsilon$, where $x_0 \in \N^3$ represents an initial configuration, \[
  \|f^{[j]}(\Bar{x}_0)-\psi^{[j]}(x_0)\|_\infty \leq \epsilon
  \]
\end{theorem}

We recall the real-space functions (``components,'' or ``gadgets'') out of which $f_M$ is constructed. The error-correcting function \(\sigma\) is defined by \[
\sigma(x) = x-0.2\sin(2\pi x).
\]
Near an integer, \(\sigma\) moves its input closer to that integer. Iterating \(\sigma\) therefore contracts errors in quantities meant to be integer-valued. The notation $\sigma^{[r]}$ means that $\sigma$ is applied $r$ times.

The symbol currently under the head is read by a period-ten analytic function \begin{align}\label{omegaM}
&\Omega_M(x) = a_0+a_5 \cos(\pi x) + \left(\sum\limits_{j=1}^4 \left( a_j \cos\left(\frac{j\pi x}{5}\right) + b_j \sin\left(\frac{j\pi x}{5}\right) 
\right)\right).
\end{align}
The coefficients are chosen so that \(\Omega_M(k)=k\) for \(k=0,\ldots,9\). After first applying enough iterations of $\sigma$ to the tape coordinate, one sets
\[
\bar y=\Omega_M(\sigma^{[l_M]}(y_1)),
\qquad
\bar y_{-1}=\Omega_M(\sigma^{[l_M]}(y_2)),
\]
where $\bar y$ approximates the current tape symbol $a_0$ under the head, and $\bar y_{-1}$ approximates the symbol immediately to the left of the head.

The next Turing machine state, next symbol, and next head move are determined from the current symbol and current state by polynomial interpolation. Write
\[
\bar y^{(v)}=\sigma^{[v_M]}(\bar y),
\qquad
\bar q^{(v)}=\sigma^{[v_M]}(q).
\]
Then \begin{equation}
\begin{aligned}\label{S.next}
&q_{\mathrm{next}}^{\sharp}(x) := \sum_{i=0}^{9}\sum_{j=1}^{m_M} \left(\prod_{\substack{0\le r\le9\\ r\ne i}} \frac{\bar y^{(v)}(x)-r}{i-r}\right) \left(\prod_{\substack{1\le s\le m_M\\ s\ne j}} \frac{\bar q^{(v)}(x)-s}{j-s}\right)q_{i,j},\\
&s_{\mathrm{next}}^{\sharp}(x):= \sum_{i=0}^{9}\sum_{j=1}^{m_M} \left(\prod_{\substack{0\le r\le9\\ r\ne i}} \frac{\bar y^{(v)}(x)-r}{i-r}\right) \left(\prod_{\substack{1\le s\le m_M\\ s\ne j}} \frac{\bar q^{(v)}(x)-s}{j-s}\right)s_{i,j},\\
&h_{\mathrm{next}}^{\sharp}(x):= \sum_{i=0}^{9}\sum_{j=1}^{m_M} \left(\prod_{\substack{0\le r\le9\\ r\ne i}} \frac{\bar y^{(v)}(x)-r}{i-r}\right) \left(\prod_{\substack{1\le s\le m_M\\ s\ne j}} \frac{\bar q^{(v)}(x)-s}{j-s}\right)h_{i,j}.
\end{aligned}  
\end{equation}
Here $q_{i,j}\in\{1,\dots,m_M\}$, $s_{i,j}\in\{0,\dots,9\}$, and $h_{i,j}\in\{0,1,2\}$ are the entries of the transition table of $M$: when the current symbol is $i$ and the current state is $j$, these are respectively the next state, the symbol written, and the head move.

Computing the next values of \(y_1,y_2\) (\(\bar y_1^{\rm next}\) and \(\bar y_2^{\rm next}\)) is delicate because the tape coordinates are unbounded. In \cite{graca}, three candidate values are formed for the first tape coordinate: \begin{equation}
\begin{aligned} \label{Pnext}
\bar P_1 &=10\bigl(\sigma^{[d_M+4]}(y_1)
+\sigma^{[d_M+4]}(s_{\mathrm{next}}^{\sharp})
-\sigma^{[d_M+4]}(\bar y)\bigr)
+\sigma^{[d_M+2]}(\bar y_{-1}), \\
\bar P_2 &=\sigma^{[d_M+2]}(y_1)
+\sigma^{[d_M+2]}(s_{\mathrm{next}}^{\sharp})
-\sigma^{[d_M+2]}(\bar y),\\
\bar P_3 &=\frac1{10}\bigl(\sigma^{[d_M+1]}(y_1)-\sigma^{[d_M+1]}(\bar y)\bigr),
\end{aligned}  
\end{equation}
and three candidate values for the second tape coordinate: \begin{equation}
\begin{aligned}\label{Qnext}
\bar Q_1 &=\frac1{10}\bigl(\sigma^{[d_M+1]}(y_2)-\sigma^{[d_M+1]}(\bar y_{-1})\bigr),\\
\bar Q_2 &=\sigma^{[d_M+2]}(y_2),\\
\bar Q_3 &=10\sigma^{[d_M+4]}(y_2)+\sigma^{[d_M+2]}(s_{\mathrm{next}}^{\sharp}).
\end{aligned}  
\end{equation}
Which of each of these three values is chosen is determined by the head move. In \cite{graca}, a function composed of two \(0/1\)-switches is used to force the candidate head move $h_{\mathrm{next}}^{\sharp}$ closer to its intended value in $\{0,1,2\}$:

\begin{equation}
\begin{aligned} \label{H1}
H_1 = &\left(\frac{1}{\pi}\arctan((144000(y_1+1/2)+24)((\sigma^{[d_M+1]}(h_{\mathrm{next}}^{\sharp})-1)^2-1/2))+\frac12\right)\\&\times\left(\frac{2}{\pi}\arctan((144000(y_1+1/2)+24)(\sigma^{[d_M]}(h_{\mathrm{next}}^{\sharp})/2-1/2))\right) +1
\end{aligned}  
\end{equation}

\begin{equation}
\begin{aligned}\label{H2}
H_2 &= \left(\frac{1}{\pi}\arctan((144000(y_2+1/4)+24)((\sigma^{[d_M+1]}(h_{\mathrm{next}}^{\sharp})-1)^2-1/2))+\frac12\right)\\&\times\left(\frac{2}{\pi}\arctan((144000(y_2+1/4)+24)(\sigma^{[d_M]}(h_{\mathrm{next}}^{\sharp})/2-1/2))\right) +1
\end{aligned}
\end{equation}
The reason one must go to this trouble is because any error in the head-move may be amplified to an arbitrarily large extent by the unbounded quantities \(y_1,y_2\) in \(\bar P_a,\bar Q_a\); therefore the error in \(h_{\mathrm{next}}^{\sharp}\) must be shrunk (in \(H_1,H_2\)) by an amount proportional to the magnitude of \(y_1,y_2\). The two new approximate tape coordinates \(\bar y_1^{\mathrm{next}},\bar y_2^{\mathrm{next}}\) are then formed from the three \(\bar P_a,\bar Q_a\) via \begin{align}\label{S.ynext}
  \bar y_1^{\mathrm{next}} = \bar P_1 \frac12(1-H_1)(2-H_1)+\bar P_2 H_1(2-H_1) + \bar P_3 \left(-\frac12\right)H_1(1-H_1)
\end{align}
and similarly with \(y_2^{\mathrm{next}}\) and \(Q_a, H_2\). One then writes the intermediate one-step map as \[
h_M(\bar y_1,\bar y_2,\bar q)=
(\bar y_1^{\mathrm{next}},\bar y_2^{\mathrm{next}},q_{\mathrm{next}}^{\sharp}).
\]
The final one-step map \(f_M\) from Theorem~\ref{thm1} is obtained by applying a fixed number $i_0$ of further error-correcting $\sigma$ iterates to the three coordinates: \[
f_M=\Sigma_{i_0}\circ h_M,
\quad
\Sigma_{i_0}(z_1,z_2,z_3)=
(\sigma^{[i_0]}(z_1),\sigma^{[i_0]}(z_2),\sigma^{[i_0]}(z_3)).
\]

The construction above uses several finite numbers of \(\sigma\)-iterations. We denote them by $l_M$, $v_M$, $d_M$, $i_0$. Here \(l_M\) is used before the symbol-reading map \(\Omega_M\), \(v_M\) is used before the transition table interpolation, \(d_M\) is used in the tape coordinate update formulae, and \(i_0\) is used as the final error-correction of \(h_M\). In the dynamical construction below, these integers are chosen after the relevant error tolerances have been fixed, so that each chain contracts its input error to the accuracy required by the next stage. The auxiliary readout is then guaranteed to be within a desired radius around \(\psi(x_*)\).

The following Theorem from \cite{graca} turns the one-step map \(f_M\) provided by Theorem~\ref{thm1} into a continuous-time simulation. The idea is to use two alternating registers: during one half of a cycle, one register is held nearly fixed while the other is driven toward the next configuration (the output of \(f_M\)); during the next half-cycle the roles are reversed. In the notation of \cite{graca}, the analytic system has two principal variables \(z_1,z_2\in\mathbb R^3\), and is written in the form of two differential equations,
\[
z_1'
=
-\lambda_1\bigl(z_1- f_M\circ\sigma^{[n_1]}(z_2)\bigr)^3\phi_1(t,z_1,z_2),
\qquad
z_2'
=
-\lambda_2\bigl(z_2-\sigma^{[n_2]}(z_1)\bigr)^3\phi_2(t,z_1,z_2),
\]
where the functions \(\phi_1,\phi_2\) are so-called gates: one would like \(\phi_1\) to be close to 1 on the first half-cycle, and close to 0 on the second half-cycle, and vice-versa for \(\phi_2\). In \cite{graca}, these gates are written as
\[
\phi_1(t,z_1,z_2)
=
\frac{1}{\pi}\arctan(4\left(\frac{\lambda_1}{\gamma}
\bigl(z_1-f_M\circ\sigma^{[n_1]}(z_2)\bigr)^4
+
\frac{\lambda_1}{\gamma}
+
10\right)(s(t)-1/2))+\frac12
\]

\[
\phi_2(t,z_1,z_2)
=
\frac{1}{\pi}\arctan(4\left(\frac{\lambda_2}{\gamma}
\bigl(z_2-\sigma^{[n_2]}(z_1)\bigr)^4
+
\frac{\lambda_2}{\gamma}
+
10\right)(s(-t)-1/2))+\frac12
\]
for some small $\gamma>0$, large constants $\lambda_1,\lambda_2$, and large integers $n_1,n_2$, and where \(s(t) = \frac12\left(\sin^2(2\pi t) + \sin(2\pi t)\right)\) plays the role of a clock (and the powers and products, as well as the application of \(\arctan\), are understood componentwise). On the first half of a cycle, one sees that \(\phi_1\) is large on a subinterval and \(\phi_2\) is small; on the second half, the roles are reversed. Whichever gate is large drives the active register toward its target, while the other gate keeps the inactive register from moving too much. For an equation of the form
\(
z'=-c(z-\bar b(t))^3\phi(t)+E(t),
\)
if \(\bar b(t)\) stays within \(\rho\) of a fixed target \(b\), and if \(|E(t)|\le\delta\), then choosing \(c\) large enough forces \(z\) close to \(b\) by the end of the given half-cycle. Thus, after one half-cycle, the active register must be close to the next configuration, while the inactive register will have changed only slightly. Repeating the argument on consecutive half-cycles produces a complete simulation of the Turing machine.

The final step in \cite{graca} is to turn the analytic system described above into a polynomial one: in other words, to remove functions like $\sin$, $\arctan$, etc., until all terms involved in the simulation are polynomials. In particular, the simulation described above may be written as a (high-dimensional) equation $x'=f(t,x)$, where the components of \(f\) are compositions of polynomials and functions which can be generated by polynomial initial value problems (e.g., trigonometric functions, which are solutions to systems of polynomial differential equations). If one component (e.g., an iteration of \(\sigma\)) contains a term of the form $g(p(t,x))$, where \(p\) is polynomial and \(g\) is the first component of a polynomial initial value problem $y'=q(t,y)$, then \cite{graca} introduces a new variable $\bar y(t)=y(p(t,x(t)))$. By the chain rule,
\[
\bar y' = q(p(t,x),\bar y) \left( \sum_i \frac{\partial p}{\partial x_i} f_i(t,x) + \frac{\partial p}{\partial t} \right).
\]
Thus, at the price of introducing additional dynamical variables to the system, the non-polynomial term \(g(p(t,x))\) can be replaced by the new variable \(\bar y_1\), while adding only polynomial differential equations. For example, consider the error-correcting \(\sigma\) function. One may replace the non-polynomial equation \begin{align}
  \sigma(x) = x-0.2\sin(2\pi x)
\end{align} 
with the system of polynomial differential equations \begin{equation}
\begin{aligned}\label{origODEs}
  \Sigma(x) &= x(t)-0.2 u(t)\\
  u'(t) &= 2\pi x'(t)v(t)\\
  v'(t) &= -2\pi x'(t)u(t).
\end{aligned}   
\end{equation}

Iterating this procedure for all components of the map \(f_M\) of Theorem~\ref{thm1} eliminates all non-polynomial terms and yields a polynomial initial value problem, the first components of whose solution reproduce the original output of \(f_M\) (see Theorem 4 of \cite{graca} for more details).

While the ``polynomialized'' construction described above exactly reproduces the original simulation of $M$ at all times, it is unfortunately not robust to perturbations; if the auxiliary variables are independently perturbed or initialized slightly incorrectly, errors may accumulate and spoil the simulation. Consider first the issue of perturbations to initial conditions. One sees that the replacement system of polynomial differential equations \ref{origODEs} will only yield the correct solution \(u(t) = \sin(2\pi x)\) (and therefore \(\Sigma = \sigma\)) when it has the fine-tuned initial conditions \begin{align}
  u(0) = \sin(2\pi x_0), \quad v(0) = \cos(2\pi x_0),
\end{align} 
where \(x_0 = x(0)\). If we allow even small perturbations of the initial conditions,
\begin{equation}
\begin{aligned}
  &x(0) = x_0 + \Delta x_0\\
  &u(0) = \sin(2\pi x_{0}) + \Delta u_0\\
  &v(0) = \cos(2\pi x_{0}) + \Delta v_0
\end{aligned}  
\end{equation}
then in general the solution to the system Eq. \ref{origODEs} will be (writing the perturbed trajectory as $\tilde{x}(t)$, i.e. the trajectory with $\tilde{x}(0) = x_0 + \Delta x_0$) \begin{align}
  u(t) = A\sin\left(2\pi\tilde{x}(t) + \arg\left(\cos(2\pi x_0)+\Delta v_0 + i\sin (2\pi x_0)+i\Delta u_0\right)-2\pi (x_0+\Delta x_0)\right)
\end{align}
where the amplitude is $A = \sqrt{(\cos(2\pi x_0)+\Delta v_0)^2 +(\sin(2\pi x_0)+\Delta u_0)^2}$. The amplitude can be dealt with by adding ring-attractor terms to the ODEs in \ref{origODEs}: with
\begin{equation}
\begin{aligned}
  u'(t) &= 2\pi x'(t)v(t) + \alpha u(1-(u^2+v^2)),\\
  v'(t) &= -2\pi x'(t)u(t) + \alpha v(1-(u^2+v^2)),
\end{aligned}
\end{equation}
one sees that over sufficiently long times, $A \to 1$. However, the added phase cannot be removed by adding additional polynomial terms to \ref{origODEs}. The situation is only made worse when one allows arbitrary (and independent) forcing terms in the differential equations \ref{origODEs}. Even if one tunes these polynomial differential equations so that they converge to their target extremely fast on a given computational cycle, over the course of several cycles these errors will accumulate, and the simulation may quickly be rendered inaccurate. Our construction avoids these issues, and achieves robustness, by demanding that almost every component of the system be reset after each computational cycle, and by carefully scheduling each piece of the computation so that the output of one gadget is passed as input to the next gadget only when that output is guaranteed to be accurate.

\section{Robust computation with polynomial differential equations}

\subsection{Overview}

We construct a system of autonomous polynomial differential equations which computes one step of a Turing machine \(M\). Rather than running on global, physical time \(t\), the components of this system follow the time provided by an internal clock (a set of oscillating dynamical variables). The order of computations performed by the various components is enforced by a set of gates designed to turn on and off on a fixed schedule (the gates themselves are also provided as solutions to a set of autonomous polynomial differential equations).

The constructed system is robust to arbitrary (small) forcing in all dynamical variables. This is made possible by driving each component of the system (other than the clock and principal registers) to a fixed reset state at the end of every computational cycle, which erases any accumulated error.

Below, we write the solution of the autonomous polynomial system as
\[
Z=(\omega,g,x_1,x_2,a).
\]
Here $\omega\in\R^2$ is the clock (constructed in Proposition~\ref{prop:poly-clock-windows}), $g$ is the set of dynamical variables used by all gates (constructed in Proposition~\ref{prop:poly-bg-gate-channel}), $x_1,x_2\in\R^3$ are the two principal registers (constructed in Proposition~\ref{prop:poly-cycle-bootstrap}), and $a$ contains all auxiliary variables used to compute one step of $M$ (e.g., symbol-reading computations, all \(\sigma\) error-correcting computations, head-move computations, etc.; these are described in Propositions~\ref{prop:app-sigma-block}, \ref{prop:app-omega-readouts}, \ref{prop:app-selector-block}, and assembled in Proposition~\ref{prop:poly-aux-fM-cycle}). The two principal registers have the same design and function as in \cite{graca}: during one half-cycle one register holds the current configuration while the other is driven toward the next one (now the output of the auxiliary computation, denoted \(R_{\rm aux}\)), and during the next half-cycle the roles are reversed.

The internal clock is autonomous and itself subject to arbitrary (small) forcing. Its angular coordinate provides an internal time, denoted \(\vartheta(t)\), according to which all gates turn on and off at scheduled times. Thus, if a perturbation makes the clock run a little faster or slower, the gates and associated computations turn on/off accordingly, and the computation as a whole simply proceeds faster or slower itself.

Every gate in the system is produced by the same construction. A single gate has an internal state \(z_H=(w_H,\rho_H,\phi_H)\) and a readout \(G_{H,q}\). It is large on a prescribed on-interval and small on a prescribed off-interval. Gates are intended to turn terms in other differential equations on and off on these intervals. Sometimes, these gated terms contain unbounded quantities (e.g., tape coordinates). For this reason, all gates possess a `strength' parameter \(Y(t)\), meant to control how close the gate remains to \(0\) when it's supposed to be off. The reason for this is to prevent a situation where a gate meant to be off is in reality of, e.g., \(\mathcal{O}(10^{-4})\), while the term it's meant to turn off is actually of \(\mathcal{O}(10^6)\), in which case the gate is easily overridden and the computation is thrown off. 

This results in the proofs below having a bootstrap structure, of the following kind. In the final construction (of Proposition~\ref{prop:poly-growth-closure}), one sets \(Y(t)\) to track the magnitude of the system's unbounded variables. For the purposes of proving earlier Propositions, one requires a bound on the derivative \(|Y'(t)|\); this, in turn, requires a bound on \(x_1',x_2'\), which in turn (because \(x_1',x_2'\) depend on the output of the computation which provides the next configuration) requires bounds on the entire simulation as a whole. As a result, all Propositions starting with Proposition~\ref{prop:poly-bg-gate-channel} below first provide rough bounds on the magnitudes of their associated dynamical variables over the course of a computational cycle, without making any assumptions about \(|Y'(t)|\), and only subsequently assume a bound on \(|Y'(t)|\) in order to prove much tighter bounds on the accuracy of their dynamical variables. The final construction of the complete Turing machine simulation, in Proposition~\ref{prop:poly-growth-closure}, uses the rough bounds and the accuracy bounds together to control \(|Y'(t)|\) and keep \(x_1,x_2\) close to the appropriate Turing machine configurations on successive half-cycles.

The dynamical (polynomial ODE) version of the static function \(f_M\) used in \cite{graca} –– i.e., the system of polynomial ODEs which actually computes the next step of the Turing machine –– is referred to as the auxiliary computation. Its input is a register value $x=(y_1,y_2,q)$. This input must be held nearly constant on the appropriate intervals in order for the auxiliary computation to use it reliably. The output of the auxiliary computation is referred to as \(R_{\mathrm{aux}}\), which is intended to approximate the next exact configuration of the Turing machine. The auxiliary computation is divided into the same components used in \cite{graca} and described above, but now consisting of systems of polynomial ODEs rather than static functions. For example, all stages of error-correction previously performed by iterations of the function \(\sigma(x)\) are now performed by blocks of polynomial ODEs of the form \ref{origODEs}, gated in such a way that each block's output is used as the subsequent block's input. We use similar polynomial ODE replacements for the other components of \(f_M\).

First, chains of \(\sigma\)-blocks compute \(\sigma^{[l_M]}(y_1)\) and \(\sigma^{[l_M]}(y_2)\). A polynomial ODE replacement for \(\Omega^M\) is then used to evaluate the two tape symbols \(\bar y\) and \(\bar y_{-1}\). Further \(\sigma\)-chains produce \(\bar y^{(v)}\) and \(\bar q^{(v)}\), after which the same interpolation formulae as above produce $q_{\mathrm{next}}^{\sharp}$, $s_{\mathrm{next}}^{\sharp}$, $h_{\mathrm{next}}^{\sharp}$. The same formulae for \(\bar P_1,\bar P_2,\bar P_3\) and \(\bar Q_1,\bar Q_2,\bar Q_3\) as above are used. The static functions \(H_1,H_2\) above are replaced with a block of polynomial ODEs which compute \(H_{\mathrm{sel}}\) from \(h_{\mathrm{next}}^{\sharp}\). The selected tape coordinates are formed as
\begin{align*}
\hat p
&=
\bar P_1 \frac12(1-H_{\mathrm{sel}})(2-H_{\mathrm{sel}})
+\bar P_2 H_{\mathrm{sel}}(2-H_{\mathrm{sel}})
-\bar P_3 \frac12H_{\mathrm{sel}}(1-H_{\mathrm{sel}}),\\
\hat q
&=
\bar Q_1\frac12(1-H_{\mathrm{sel}})(2-H_{\mathrm{sel}})
+\bar Q_2H_{\mathrm{sel}}(2-H_{\mathrm{sel}})
-\bar Q_3\frac12H_{\mathrm{sel}}(1-H_{\mathrm{sel}}).
\end{align*}
A final error-correcting \(\sigma\)-chain applies \(i_0\) further iterates of \(\sigma\)-blocks to \(\hat p\), \(\hat q\), and \(q_{\mathrm{next}}^{\sharp}\). This produces \(R_{\mathrm{aux}}\), the target used by a single cycle of the principal registers.

The precise scheduling of these computations is essential for the accuracy of the output. Each system has a work interval on which its input must already be accurate, a compute interval on which it is driven, a hold interval on which its output is used by later systems, and a reset interval on which its variables are returned near their reset values. All intervals are written in terms of the system's internal time, rather than the global time \(t\). These internal time intervals are chosen in an order which ensures that the output of each computation is available before it is used by the next one. The nested hold intervals in the \(\sigma\)-chains are an example (see Fig.~\ref{fig:sigma-chain}): the output of the first \(\sigma\)-block must be ready before the second starts, and so on.

The same principal register design as in \cite{graca} is used in the below construction. On the first half-cycle, the gate \(\Phi_1\) is large on \(\Jout\), and \(x_1\) is driven toward \(R_{\mathrm{aux}}\). On the second half-cycle, \(\Phi_2\) is large on the corresponding second-half window, and \(x_2\) is driven toward \(x_1\). The cubic terms in the principal-register equations force the active register into the desired neighborhood once the forcing terms (and terms gated by off-gates) are small enough.

\subsection{Notation}
Fix a Turing machine~$M$ and let $Q_M \subset\N$ denote its finite set of states. Let \(m_M:=|Q_M|\) be the number of states and let \[
\psi:\N\times\N\times Q_M\to\N\times\N\times Q_M\subset\R^3
\]
denote the corresponding transition map under the encoding Eq. \ref{encoding}. Let \(\Cconf \subset \N\times\N\times Q_M\) denote the set of exact configurations of the machine \(M\) swept out by its transition map \(\psi\). We write \(c_j = \psi^{[j]}(c_0) \in \Cconf\) for the \(j\)th step of the machine. Let
\[
f_M:\R^3\to\R^3
\]
denote the robust approximation of $M$'s transition function supplied by Theorem~\ref{thm1}, due to \cite{graca}. 

We write
\[
Z(t)=(\omega(t),g(t),x_1(t),x_2(t),a(t))
\]
for the flow (constructed in Proposition~\ref{prop:poly-growth-closure}) that simulates $M$, and which is itself the solution to the system of autonomous polynomial ODEs described in Proposition~\ref{prop:poly-growth-closure}. Here, \begin{itemize}[leftmargin=2.2em]
\item $\omega$ is the internal clock state,
\item $x_1,x_2\in\R^3$ are the two principal registers,
\item $g$ collects all of the gates of the system,
\item $a$ collects all of the auxiliary dynamical variables used by the system.
\end{itemize}

Unless otherwise noted, \(\|\cdot\| = \|\cdot\|_\infty\) throughout the construction of the system of polynomial ODEs below (throughout the reaction-diffusion section, as well as in expressions involving the clock radius \(\|\omega\|\), we will sometimes use \(\|\cdot\|_2\)). Finally, powers of vectors should be understood componentwise.

\begin{notation}[Internal time intervals]
Let \[
\vartheta(t) \equiv \frac{1}{2\pi} \arg(\omega_1(t) + i\omega_2(t)) \pmod{\mathbb{Z}}
\]
(where $\omega(t)=(\omega_1(t),\omega_2(t))\in \mathbb{R}^2 \setminus\{0\}$) denote the (absolutely continuous, strictly increasing) internal time of the system's clock, normalized by \(\vartheta(0)\in[0,1)\). The system's gates depend on the clock phase via the internal time $\vartheta(t)$: the computational cycles below are indexed by instances of $\vartheta(t)$ crossing $\frac{1}{2}$ or $1$ on \(\mathbb{R}/\mathbb{Z}\) (after a transient pre-start period, during which nothing happens). Whenever the inverse times exist, define the cycle start and midpoint times as (respectively) \begin{align*}
  T_j^\vartheta \equiv \vartheta^{-1}(1+j), \quad S^\vartheta_j \equiv \vartheta^{-1}(1+j+\frac{1}{2})
\end{align*} 
Define the system's first half-cycles and second half-cycles (respectively) as \begin{align*}
  J_1^\vartheta(j)\equiv [T_j^\vartheta,S_j^\vartheta], \quad J_2^\vartheta(j)\equiv [S_j^\vartheta,T_{j+1}^\vartheta].
\end{align*}
For a compact interval $I \subset(0,1/2)$, define \begin{align*}
  I^{(1),\vartheta}(j) \equiv \{t: \vartheta(t)\in 1+j+I\}
\end{align*}
and \begin{align*}
  I^{(2),\vartheta}(j) \equiv \{t: \vartheta(t)\in 1+j+\frac{1}{2}+I\}
\end{align*}
We will often abbreviate \(I^{(1),\vartheta}(j)\) as \(I^\vartheta(j)\).
\end{notation}

\begin{notation}
  When we write, for two compact intervals $I$ and $J$, that $I \subset \Int J$, we mean that $I$ is compactly contained in $J$. In particular, we will often require that there is a sub-interval of finite-length contained in $J$ but preceding $I$.
\end{notation}

\subsection{Clock and gates}
This section constructs the system's internal clock, and describes the internal time $\vartheta(t)$ furnished by that clock. This section also constructs the gates that each component of the polynomial system needs to schedule its computation and its reset.

\subsubsection{Noisy clock}
To begin, we describe the clock. All later dynamics of the simulation run using the time furnished by an internal clock denoted \(\omega(t)\), rather than the global time \(t\). The clock consists of two oscillating dynamical variables, each subject to arbitrary (small) forcing \(e_\omega\). In Proposition~\ref{prop:poly-clock-windows} below, we give the differential equations for these clock variables, which consist of a constant rotation term and a radial correction term. The former keeps the phase of the clock advancing at approximately unit speed, \(\vartheta'(t) \approx 1\), while the latter keeps the clock variables' magnitude inside a fixed annulus \(\Annpol\), \(\|\omega(t)\|_2\approx 1\), even under arbitrary forcing. Proposition~\ref{prop:poly-clock-windows} also establishes the ideal initial clock state \(\omega_{\rm pre}\), chosen just before the reset interval; when the entire simulation is initialized as a whole, the clock must start first, and run for a short initial interval \(Q_{\rm pre}^{+}\) (during which all auxiliary variables are reset) before the first computational cycle.

\begin{proposition}[Dynamical clock]\label{prop:poly-clock-windows}

There exist a compact interval \(\mathcal Q_{\rm pre}^{+}\subset\R/\Z\), containing \(0\), a polynomial vector field \(C_{\mathrm{pol}}:\R^2\to\R^2\), a compact annulus \(\Annpol\subset \R^2\setminus\{0\}\), a point \(\omega_{\rm pre} \in \Annpol\), and constants \(0<\delta_{\mathrm{clk}}\le1\), \(V_{\mathrm{clk}}>0\), and \(T_{\mathrm{pre}}>0\), with the following property.

Let \(e_\omega:[0,\infty)\to\R^2\) be measurable with \(\|e_\omega\|_\infty\le\delta_{\mathrm{clk}}\), and let \(\omega:[0,T_{\max})\to\R^2\) be a maximal absolutely continuous solution of
\[
\omega'(t)=C_{\mathrm{pol}}(\omega(t))+e_\omega(t)
\]
with initial condition
\[
\|\omega(0)-\omega_{\rm pre}\|\le\delta_{\mathrm{clk}}.
\]
Then \(T_{\max}=\infty\), and \(\omega\) satisfies \begin{align}\label{W0.1}
\omega(t)\in\Annpol
\qquad(t\ge0).
\end{align}

Moreover, the clock \(\omega\) admits an absolutely continuous internal time \(\vartheta:[0,\infty)\to\R\), meaning
\[
\frac{\omega(t)}{\|\omega(t)\|_2}
=
(\cos(2\pi\vartheta(t)),\sin(2\pi\vartheta(t))),
\]
such that for a.e. \(t\ge0\), \begin{align}
\frac12\le \vartheta'(t)\le\frac32,
\qquad
\|\omega'(t)\|\le V_{\mathrm{clk}}.
\label{W0.2}
\end{align}

Furthermore, the time
\(
T_0^\vartheta:=\inf\{t\ge0:\vartheta(t)=1\}
\)
is well-defined and uniformly bounded: \(0 \le T_0^\vartheta \le T_{\rm pre}\), and before this time, \begin{align}
\vartheta(t)\bmod1\in\mathcal Q_{\rm pre}^{+}
\qquad(0\le t<T_0^\vartheta).
\label{W0.3}
\end{align}

\end{proposition}

\begin{proof}
Let \(\omega=(\omega_1,\omega_2)\in\R^2\) and \(r^2:=\omega_1^2+\omega_2^2\). Choose a constant \(\mu_{\rm clk}>0\), and define
\[
C_{\mathrm{pol}}(\omega)
:=
2\pi(-\omega_2,\omega_1)+\mu_{\rm clk}(1-r^2)\omega .
\]
The first term rotates the clock, while the second term pushes its radius toward \(1\). We will consider the equation
\[
\omega'=C_{\mathrm{pol}}(\omega)+e_\omega,
\qquad
\|e_\omega\|_\infty\le\delta_{\mathrm{clk}},
\]
where \(e_\omega\) is some arbitrary measurable forcing.

First consider the radial variable \(r^2=\|\omega\|_2^2\). Along any solution, \begin{align*}
\frac{d}{dt}r^2
=
2\omega\cdot \omega'
=
2\omega\cdot C_{\mathrm{pol}}(\omega)+2\omega\cdot e_\omega = 2\mu_{\rm clk}(1-r^2)r^2+2\omega\cdot e_\omega.
\label{C.1}
\end{align*}
Choose a small annulus \(\Annpol
=
\{\omega\in\R^2:1-\varepsilon_{\rm clk}\le \|\omega\|_2\le 1+\varepsilon_{\rm clk}\}\), with \(0<\varepsilon_{\rm clk}\ll1\). Set \(\mathcal Q_{\rm pre}^{+} := \left\{ \theta\bmod1: \frac25\le\theta\le1 \right\}\), \(\omega_{\rm pre} := \left( \cos\left(\frac{5\pi}{6}\right), \sin\left(\frac{5\pi}{6}\right) \right)\), and \(T_{\rm pre} := \frac65\).

Now, on the outer boundary of \(\Annpol\), \(r=1+\varepsilon_{\rm clk}\), the unperturbed term \(2\mu_{\rm clk}(1-r^2)r^2\) is strictly negative. On the inner boundary \(r=1-\varepsilon_{\rm clk}\), it is strictly positive. Therefore, after shrinking \(0<\delta_{\mathrm{clk}}\le\varepsilon_{\mathrm{clk}}\) if necessary, the perturbation term \(2\omega\cdot e_\omega\) cannot reverse the sign of \(\frac{d}{dt}r^2\) on either boundary: so, at \(r=1+\varepsilon_{\rm clk}\), we can arrange \(\frac{d}{dt}r^2 < 0\), and at \(r=1-\varepsilon_{\rm clk}\), we can arrange \(\frac{d}{dt}r^2 > 0\). Furthermore, shrink \(\delta_{\mathrm{clk}}\) further, if necessary, so that \(\sqrt2\,\delta_{\mathrm{clk}} \le \varepsilon_{\mathrm{clk}}\).) Since \(\|\omega(0)-\omega_{\mathrm{pre}}\|_2 \le \sqrt2\,\|\omega(0) - \omega_{\mathrm{pre}}\| \le \sqrt2\,\delta_{\mathrm{clk}} \le \varepsilon_{\mathrm{clk}}\), the initial condition gives
\(\omega(0)\in\Annpol\), and thus we will have \(\omega(t)\in\Annpol\) for as long as the solution exists. Since the solution remains in the compact set \(\Annpol\), it can't blow up in finite time, so \(T_{\max}=\infty\) and we have \ref{W0.1}. 

Now compute the angular speed. As long as \(\omega(t)\neq0\) (which it never will be, per the above analysis), write
\[
\frac{\omega(t)}{\|\omega(t)\|_2}
=
(\cos(2\pi\vartheta(t)),\sin(2\pi\vartheta(t))).
\]
where \(\vartheta\) is the internal time. Then\begin{align}
\vartheta'(t)
=
\frac{\omega_1(t)\omega_2'(t)-\omega_2(t)\omega_1'(t)}
{2\pi\|\omega(t)\|_2^2}=
1+
\frac{\omega_1(t)e_{\omega,2}(t)-\omega_2(t)e_{\omega,1}(t)}
{2\pi\|\omega(t)\|_2^2}.
\label{C.2}  
\end{align}
for a.e. \(t\). 
Since \(\omega(t)\in\Annpol\), the denominator is bounded below by \(2\pi(1-\varepsilon_{\rm clk})^2\). Also, \(|\omega_1(t)e_{\omega,2}(t)-\omega_2(t)e_{\omega,1}(t)| \le C\|\omega(t)\|\|e_{\omega}(t)\| \le C(1+\varepsilon_{\rm clk})\delta_{\mathrm{clk}}\), so after shrinking \(\delta_{\mathrm{clk}}\) once more, the second term in \ref{C.2} can be made to have absolute value at most \(1/2\). Thus \begin{align}
  \frac12\le \vartheta'(t)\le \frac32
\qquad\text{for a.e. }t.
\label{C.3}
\end{align} 
In particular the internal time is strictly increasing.

Finally, the speed of the clock itself is uniformly bounded on \(\Annpol\):
\[
\|\omega'(t)\|
\le
2\pi\|\omega(t)\| + \mu_{\rm clk}|1-\|\omega(t)\|_2^2|\|\omega(t)\|
+
\|e_\omega(t)\|.
\]
Since \(\omega(t)\in\Annpol\) and \(\|e_\omega\|_\infty\le\delta_{\mathrm{clk}}\), there is a constant \(V_{\mathrm{clk}}>0\) depending only on the parameters above such that \(\|\omega'(t)\|\le V_{\mathrm{clk}}\) for a.e. \(t\). Together with \ref{C.3}, this proves \ref{W0.2}.

It remains to prove \ref{W0.3}. Since \(\omega_{\rm pre}\) corresponds to the phase \(5/12\), after shrinking \(\delta_{\mathrm{clk}}\), the initial condition \(\|\omega(0)-\omega_{\rm pre}\|\le\delta_{\mathrm{clk}}\) implies that the initial internal time satisfies \(\frac25\le \vartheta(0)\le\frac{13}{30}<1\). Since \(\vartheta'(t)\ge\frac12\), the internal time \(\vartheta(t)\) will reach \(1\) in finite physical time. Therefore \(T_0^\vartheta:=\inf\{t\ge0:\vartheta(t)=1\}\) is well-defined. Moreover, \(T_0^\vartheta
\le 2(1-\vartheta(0)) \le \frac65 = T_{\rm pre}\). Finally, if \(0\le t<T_0^\vartheta\), then $\frac25 \le \vartheta(t) < 1$. By the definition of \(\mathcal Q_{\rm pre}^{+}\), this means \(\vartheta(t)\bmod1\in\mathcal Q_{\rm pre}^{+}\) for \(0\le t<T_0^\vartheta\).This proves \ref{W0.3}, and completes the proof.

\end{proof}

\subsubsection{Dynamical gate}
We next construct a dynamical gate: all subsequent computations require functions which are close to 1 on a specified internal time interval and close to 0 at other times. As with all other components of the system, these gates should consist of several dynamical variables (denoted \(z_H=(w_H,\rho_H,\phi_H)\) below) which are functions of the clock's internal time, and which are subject to arbitrary (small) forcing. The gate constructed in Proposition~\ref{prop:poly-bg-gate-channel} below depends on a strength parameter \(Y(t)\), which controls how close to 0 the gate must be when it's off (in subsequent computations, quantities being gated –– such as Turing machine tape coordinates –– may be arbitrarily large, and therefore \(Y(t)\) will have to be made proportional to the quantity being gated, lest a gate which is meant to be off accidentally let a large quantity override it).

\begin{figure}
  \centering
  \def\xT{0.000}
\def\xTp{1.000}
\def\xc{0.350}

\def\xca{0.240}   
\def\xcb{0.460}   
\def\xda{0.225}   
\def\xdb{0.475}   
\def\xUL{0.210}
\def\xUR{0.490}

\def\xJonL{0.255}
\def\xJonR{0.445}
\def\xJrdL{0.265}
\def\xJrdR{0.435}

\def\xKoffL{0.700}
\def\xKoffR{0.930}
\def\xJoffL{0.735}
\def\xJoffR{0.895}

\def\yAxis{0.00}
\def\barH{0.72}
\def\gateInset{0.15}
\def\gateH{0.42}

\def\ySep{-1.55}
\def\yOn{-3.85}

\resizebox{\textwidth}{!}{%
  \begin{tikzpicture}[x=20cm,y=1.0cm,>=Latex]
    \phaseaxis

\node[anchor=east,font=\normalsize,align=right,text width=3.3cm]
 at (-0.035,{\ySep+\barH/2}) {Separating intervals};
\track{\ySep}
\fullsegment{\xUL}{\xUR}{ucol}{\ySep}
\fullsegment{\xda}{\xdb}{nearcol}{\ySep}
\fullsegment{\xca}{\xcb}{corecol}{\ySep}
\draw[line width=0.45pt] (\xT,\ySep) rectangle (\xTp,{\ySep+\barH});
\draw[line width=0.45pt] (\xc,{\ySep+\barH}) -- (\xc,{\ySep+\barH-0.18});
\node[below=1pt,font=\scriptsize] at (\xc,{\ySep+\barH-0.18}) {$c$};
\braceabove{\xda}{\xdb}{\ySep+\barH+0.06}{$(c-d,c+d)$}
\bracebelow{\xca}{\xcb}{\ySep-0.06}{$[c-a,c+a]$}
\bracebelow{\xUL}{\xUR}{\ySep-0.68}{$U$}

\node[anchor=east,font=\normalsize,align=right,text width=3.3cm]
 at (-0.035,{\yOn+\barH/2}) {Gate readout\\ intervals};
\track{\yOn}
\fullsegment{\xJonL}{\xJonR}{oncol}{\yOn}
\fullsegment{\xJrdL}{\xJrdR}{rdcol}{\yOn}
\fullsegment{\xKoffL}{\xKoffR}{koffcol}{\yOn}
\fullsegment{\xJoffL}{\xJoffR}{offcol}{\yOn}
\insetbox{\xJrdL}{\xJrdR}{gatehi}{\yOn}{$G_{H,q}\ge 9/10$}
\insetbox{\xJoffL}{\xJoffR}{gatelo}{\yOn}{$G_{H,q}\le\Lambda/Y^q$}
\draw[line width=0.45pt] (\xT,\yOn) rectangle (\xTp,{\yOn+\barH});
\bracebelow{\xJrdL}{\xJrdR}{\yOn-0.06}{$J^{\mathrm{on}}$}
\bracebelow{\xJoffL}{\xJoffR}{\yOn-0.06}{$J^{\mathrm{off}}$}
\bracebelow{\xJonL}{\xJonR}{\yOn-0.68}{$K^{\mathrm{on}}$}
\bracebelow{\xKoffL}{\xKoffR}{\yOn-0.68}{$K^{\mathrm{off}}$}


  \end{tikzpicture}%
  }
  \caption{Intervals used in the constructions and proof of Proposition~\ref{prop:poly-bg-gate-channel}. The top line, `Internal time,' refers to \(\vartheta(t)\) provided in Proposition~\ref{prop:poly-clock-windows}, and stretches across the length of \(\mathbb{R}/\mathbb{Z}\). The middle bar, `Separating intervals,' depicts the nested intervals used to construct the separating polynomial \(H(\omega(t))\). The lower bar, `Gate readout intervals,' depicts the intervals \(K^{\rm on}\) and \(K^{\rm off}\) on which the gate readout \(G_{H,q}\) rises close to 1 or falls close to 0, respectively (as well as the nested subintervals \(J^{\rm on}\) and \(J^{\rm off}\), on which \(G_{H,q}\) is guaranteed to satisfy \(G_{H,q}\ge9/10\) or \(G_{H,q}\le\Lambda/Y^q\), respectively). The separating intervals and gate readout intervals depicted are schematic, and not to scale.}
  \label{fig:gate}
\end{figure}
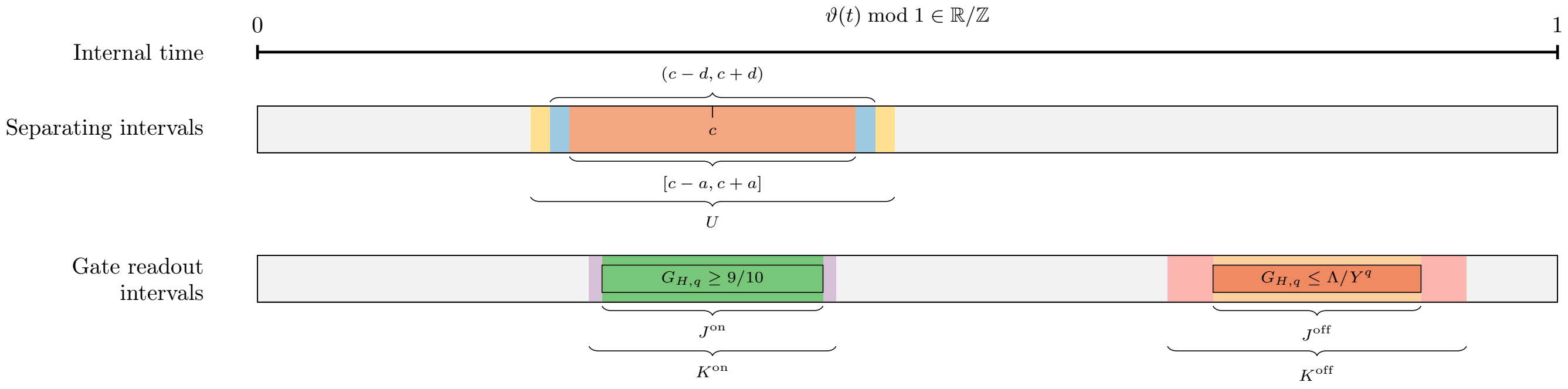

The proof of Proposition~\ref{prop:poly-bg-gate-channel} begins by constructing a polynomial \(H(\omega(t))\) which separates the internal time interval \(K^{\rm on}\) (during which the gate is supposed to turn on) from the internal time interval \(K^{\rm off}\) (during which the gate is supposed to turn off; in later applications, \(K^{\rm off}\) will often be the majority of each computational cycle). This separating polynomial \(H\) is designed using a series of larger intervals in which \(K^{\rm on}\) is nested (see Fig.~\ref{fig:gate}).

The gate itself consists of three dynamical variables. The first one, \(w_H\), is driven toward \(4Y(t)(H(\omega(t))-1/2)\), which is large and positive if the gate is meant to be on, and large and negative if it is meant to be off. The second dynamical gate variable is \(\rho_H\), which is designed to normalize \(w_H\) so that their product, \( w_H \rho_H\), is close to either \(+1\) or \(-1\). Finally, the third gate variable, \(\phi_H\), is driven close to \(1\) (if the gate is meant to be on) or close to \(0\) (if the gate is meant to be off). The final gate function itself, denoted \(G_{H,q}\) (and sometimes referred to below as the gate readout) is a constant multiple of \(\phi_H^{2q}\), for an exponent \(q\), and is chosen to satisfy \(G_{H,q}\ge9/10\) when on and \(G_{H,q}\le\Lambda/Y^q\) when off. 

Of course, all of the above must happen dynamically, and therefore takes a certain amount of time. The proof below shows that one can obtain \(G_{H,q} \ge 9/10\) on \(J^{\rm on}\), a compact subset of \(K^{\rm on}\), and that \(G_{H,q} \le \Lambda/Y^q\) (for \(\Lambda>0, q\ge 1\) chosen below; i.e., a very small number) on \(J^{\rm off}\), a compact subset of \(K^{\rm off}\). On the small margins \(K^{\rm on}\setminus J^{\rm on}\) and \(K^{\rm off}\setminus J^{\rm off}\), \(G_{H,q}\) rises toward 1 or falls toward 0 (see Fig.~\ref{fig:gate}).

Proving the above requires a bound on the derivative \(|Y'(t)|\). However, as discussed above, subsequent constructions will require \(Y(t)\) to be a function of the Turing machine tape coordinates \(x_1,x_2\); therefore, a bound on the derivative \(|Y'(t)|\) requires a bound on \(x_1',x_2'\), which in turn require bounds on the entire Turing machine simulation. As a result, in the proof of Proposition~\ref{prop:poly-bg-gate-channel} below, we first provide rough bounds on the magnitudes of the gate variables, without making any assumptions about \(|Y'(t)|\); next, assuming a bound on \(|Y'(t)|\), we prove much tighter bounds on the accuracy of the gate variables (i.e., that \(G_{H,q}\ge9/10\) on \(J^{\rm on}\) and \(G_{H,q}\le\Lambda/Y^q\) on \(J^{\rm off}\)). The final construction of the entire Turing machine simulation (in Proposition~\ref{prop:poly-growth-closure}) will use these rough bounds and the accuracy conclusions together to control \(|Y'(t)|\) and keep \(x_1,x_2\) close to the appropriate Turing machine configurations on successive half-cycles.

Finally, Proposition~\ref{prop:poly-bg-gate-channel} below provides an upper bound on the integral of the gate readout \(G_{H,q}\) at the very beginning of the simulation, before the first computational cycle starts. This is used later, in Proposition~\ref{prop:poly-growth-closure}, to show that the entire simulation can start accurately.

\begin{proposition}[Dynamical gates]\label{prop:poly-bg-gate-channel}

Fix a natural number \( q\ge1\), and fix constants \(\Lambda,V_{\mathrm{clk}}>0\). Let \(J^{\rm on}\subset \Int K^{\rm on}\subset\R/\Z\) be compact intervals, and let \(J^{\rm off}\subset \Int K^{\rm off}\subset\R/\Z \) be compact sets. Assume that there is a connected open interval \(U\subset\R/\Z\), of length \(<\half\), such that \begin{align}
K^{\rm on}\subset U,
\qquad
K^{\rm off}\cap\overline U=\varnothing .
\label{G.cond}  
\end{align}

Then there exist constants \(\varepsilon_H>0, Y_H\ge1, \delta_H>0, C_H>0, \tau_H>0\), a polynomial vector field \(P_{H,q}:\R^2\times\R\times\R^3\to\R^3\), and a polynomial readout \(G_{H,q}:\R^3\to\R\), with the following properties. Define \( \Annpol := \{(u,v)\in\R^2: 1-\varepsilon_{H}\le \sqrt{u^2+v^2} \le 1+\varepsilon_{H}\}\). Let \(\omega:[0,\infty)\to\Annpol\) be absolutely continuous with \( \|\omega'(t)\|\le V_{\mathrm{clk}}, \) and let \(\vartheta(t)\) denote the internal time furnished by the clock \(\omega\). Let \(Y:[0,\infty)\to[1,\infty)\) be measurable, let \(e_H:[0,\infty)\to\R^3\) be measurable, and suppose \(0\le\delta\le\delta_H\) and \(\|e_H\|_\infty\le\delta\). Let \(z_H:[0,\infty)\to\R^3\) be an absolutely continuous solution of
\[
z_H'(t)=P_{H,q}(\omega(t),Y(t),z_H(t))+e_H(t)
\qquad\text{for a.e. }t\ge0,
\]
with
\(
\|z_H(0)-(0,1,0)\|\le\delta .
\)

Then\begin{align}
0\le G_{H,q}(z_H(t))\le C_H
\qquad(t\ge0).
\label{G.0}  
\end{align}
Furthermore, for every \(T>0\), writing $\overline Y_T := \sup_{0\le t\le T}Y(t)$,
we have \begin{align}
\sup_{0\le t\le T}\|z_H(t)\|
\le
C_H(1+\overline Y_T).
\label{G.0'}  
\end{align}

If we assume in addition that, for \(t\ge 0\), \(
Y(t)\ge Y_H\), that \(Y\) is absolutely continuous, and that \(|Y'(t)|\le 1+Y(t)^{3/2}\) for a.e. \(t\ge 0\), then the same solution \(z_H\) satisfies the following: for all \(t\ge\tau_H\), if \(\vartheta(t)\bmod1\in J^{\rm on}\), then \begin{align}
G_{H,q}(z_H(t))\ge\frac9{10},
\label{G.1}  
\end{align}
and if \(\vartheta(t)\bmod1\in J^{\rm off}\), then \begin{align}
0\le G_{H,q}(z_H(t))
\le
\frac{\Lambda}{Y(t)^q}.
\label{G.2}  
\end{align}

Finally, for every \(T>0\) there is a constant \(C_{H,T}>0\) such that, if \(\vartheta(t)\bmod1\in J^{\rm off}\) for \(0\le t\le T\), then, writing \(\underline Y_T:= \inf_{0\le t\le T}Y(t)\), one has \begin{align}
\int_0^T G_{H,q}(z_H(t))\,dt
\le
C_{H,T}\underline Y_T^{-1}.
\label{G.3}  
\end{align}

\end{proposition}

\begin{proof}
The gates are built out of two main pieces: first, a non-dynamical polynomial designed to separate the on and off intervals, $K^{\rm on}$ and $K^{\rm off}$; second, a set of polynomial ODEs whose solution is designed to track the gate function $l_2(x,y)$ given \cite{graca}. After describing these pieces, the proof proceeds in two parts: first, showing that under weak assumptions (without bounding $|Y'(t)|$), the gate's dynamics are bounded; second, under stronger assumptions on \(Y\) (i.e., a bound on $|Y'(t)|$), the gate has the desired dynamics (i.e., the readout is large on \(J^{\rm on}\) and small on \(J^{\rm off}\)).

Now, by the hypothesis that $K^{\rm on}$ and $K^{\rm off}$ are separated by an open interval, choose a point \(c\in\R/\Z\) and numbers \(0\le a<d<\tfrac14\) such that, in \(\R/\Z\),
\[
K^{\rm on}\subset[c-a,c+a],
\qquad
K^{\rm off}\subset(\R/\Z)\setminus(c-d,c+d).
\]
Here \([c-a,c+a]\) and \((c-d,c+d)\) denote the corresponding intervals in
\(\R/\Z\). Since \(a<d<\tfrac14\), choose \(\varepsilon_H>0\) small enough that
\[
(1-\varepsilon)\cos(2\pi a)-(1+\varepsilon)\cos(2\pi d)>0
\qquad(0<\varepsilon\le\varepsilon_H).
\]
Write the given clock coordinate as
\[
\omega(t)=(u(t),v(t))
=
r(t)(\cos(2\pi\vartheta(t)),\sin(2\pi\vartheta(t)))
\in\Annpol .
\] 
We would like to design a polynomial which determines whether the clock coordinate $\omega$ lies in either $K^{\rm on}$ or $K^{\rm off}$. Consider the unit vector pointing at $c$: $e_c = (\cos(2\pi c),\sin(2\pi c))$. The projection of the clock hand onto $e_c$ is \(P_c(\omega) = r\cos(2\pi(\theta-c))\). Now, supposing $\theta$ is within a distance $a$ of $c$ on the unit circle, and using that \(1-\varepsilon_{H}\le r\le 1+\varepsilon_{H}\), one has, for all \(\theta\in K^{\rm on}\), \( P_c(\omega)\ge (1-\varepsilon_{H})\cos(2\pi a)\), and, for all \(\theta\in K^{\rm off}\), \( P_c(\omega)\le (1+\varepsilon_{H})\cos(2\pi d)\). The gap between these quantities, 
\[
\Delta
:=
(1-\varepsilon_{H})\cos(2\pi a)
-
(1+\varepsilon_{H})\cos(2\pi d),
\]
is positive. Meanwhile, denote the midpoint between these two projection values
\[
\kappa
:=
\frac12\Bigl(
(1-\varepsilon_{H})\cos(2\pi a)
+
(1+\varepsilon_{H})\cos(2\pi d)
\Bigr).
\]
Therefore for all $\theta \in K^{\rm on}$, $P_c(\omega) -\kappa \geq \Delta/2$, and for all $\theta \in K^{\rm off}$, $P_c(\omega) -\kappa \leq -\Delta/2$. Defining
\[
\lambda
:=
\min\left\{
\frac1{4(1+\varepsilon_{H})},
\frac1{\Delta}
\right\},
\]
one has $0\leq \frac{1}{2}+\lambda(P_c-\kappa) \leq 1$. Finally define
\[
H(u,v) := \half+\lambda\bigl(u\cos(2\pi c)+v\sin(2\pi c)-\kappa\bigr).
\]
One sees that \(0\le H\le 1\) on \(\Annpol\), and that, with
\[
\sigma_0 := \frac14\lambda\Delta \in \left(0,\frac14\right),
\]
for every \(\omega\in\Annpol\) of phase \(\theta\in\R/\Z\), \begin{align}
\theta\in K^{\rm on}\Longrightarrow H(\omega)\ge\half+2\sigma_0,
\qquad
\theta\in K^{\rm off}\Longrightarrow H(\omega)\le\half-2\sigma_0.
\label{A.0'}
\end{align}
We will use $H(\omega)$ to determine whether the internal time of the system lies in any given on- or off-interval.

The gate requires three dynamical variables, written as the tuple $z_H=(w_H,\rho_H,\phi_H)$. Its reset state is defined to be the point \((0,1,0)\). Choose \(A_{H,q}>0\) so that, for our fixed $q$,
\[
A_{H,q}\left(\frac{19}{20}\right)^{2q}\ge\frac9{10},
\]
and define the readout
\[
G_{H,q}(w_H,\rho_H,\phi_H):=A_{H,q}\phi_H^{2q}.
\]

The gate variables flow according to the following polynomial ODEs:
\[
w_H'=F_H+\xi_w,
\]
\[
\rho_H' = -w_HF_H\rho_H^3 -
K_{H,\rho}Y^3(1+w_H^2)\rho_H\bigl(\rho_H^2(1+w_H^2)-1\bigr)
+\xi_\rho,
\]
\[
\phi_H' = K_{H,\phi}YG_H^+(1-\phi_H) -
K_{H,\phi}YG_H^-\phi_H
+\xi_\phi.
\]
where
\[
G_H^+ : = \left[\frac12(1+w_H\rho_H)\right]^2,
\qquad
G_H^- : = \left[\frac12(1-w_H\rho_H)\right]^2,
\]
\[
U_H(\omega,Y) := 4Y\Bigl(H(\omega)-\frac12\Bigr),
\qquad
F_H := K_{H,w}(U_H-w_H)^3,
\]

Here \(e_H = (\xi_w,\xi_\rho,\xi_\phi)\), so each perturbation coordinate is bounded in absolute value by \(\delta\) for a.e. \(t\). Note that $H(\omega)$ enters via $U_H$, which is large and positive on $K^{\rm on}$ and large and negative on $K^{\rm off}$. The variable $w_H$ is driven toward $U_H$ via $F_H$, and designed to record for the computation (in a variable of size $\mathcal{O}(Y)$) whether the system is in $K^{\rm on}$ or $K^{\rm off}$. The variable \(\rho_H\) is a normalizing variable: it is driven so that
\[
\rho_H^2(1+w_H^2)\approx 1.
\]
When this holds,
\[
w_H\rho_H\approx \frac{w_H}{\sqrt{1+w_H^2}},
\]
which is close to \(+1\) when \(w_H\) is large and positive and close to \(-1\) when
\(w_H\) is large and negative. Thus the second term in the ODE for $\rho_H$ is precisely the restoring term which drives
\(\rho_H^2(1+w_H^2)\) toward \(1\). The first term in the ODE for $\rho_H$
compensates for the motion of \(w_H\). Indeed, if
\(\rho_H^2(1+w_H^2)=1\) and \(w_H\) changes, this term is the polynomial correction
which keeps \(\rho_H\) moving with the changing value of \(w_H\).

Finally, \(\phi_H\) determines the gate readout \(G_{H,q}=A_{H,q}\phi_H^{2q}\). When \(w_H\rho_H\approx+1\), we have \(G_H^+\approx1\) and \(G_H^-\approx0\), so
\(\phi_H\) is driven toward \(1\). When \(w_H\rho_H\approx-1\), we have
\(G_H^+\approx0\) and \(G_H^-\approx1\), so \(\phi_H\) is driven toward \(0\). Increasing the gate strength $Y$ makes the on/off transition faster.

Choose \(K_{H,w}>1/8\). We choose \(K_{H,\rho},K_{H,\phi}\) in the proof below. Along the way we shrink \(\delta_H\), enlarge \(Y_H\), and finally enlarge \(C_H\), as needed.

\medskip
\noindent\textbf{Step 1: Rough bounds.}
We start by proving \ref{G.0}. Since \(0\le H\le1\) on \(\Annpol\), one has \(|U_H(t)|\le 4Y(t)\) for all $t\ge 0$. Set \(D := 1+w_H^2\) and \(q_H := \rho_H\sqrt D\). A direct computation gives
\[
q_H'=-q_H(q_H^2-1)A_H+\zeta_H,
\]
where\begin{align}
A_H
:=
K_{H,\rho}Y^3(1+w_H^2)+\frac{w_HF_H}{1+w_H^2},
\qquad
\zeta_H
:=
\sqrt{1+w_H^2}\,\xi_\rho
+
\frac{q_Hw_H}{1+w_H^2}\,\xi_w.
\label{A.3}  
\end{align}
We would like to show that this equation drives \(q_H\) toward the value 1.

To begin, write \[
\left|\frac{w_HF_H}{1+w_H^2}\right| = K_{H,w}\frac{|w_H| |U_H-w_H|^3}{1+w_H^2}
\le K_{H,w}\frac{|w_H| (4Y + |w_H|)^3}{1+w_H^2} \le K_{H,w}\frac{|w_H| 4((4Y)^3 + |w_H|^3)}{1+w_H^2}
\]
where we've used \(|U_H|\le4Y\) and \((a+b)^3\le4(a^3+b^3)\). Now using that \(Y^3 \frac{|w_H|}{1+w_H^2} \le Y^3 \le Y^3(1+w_H^2)\), and that \(\frac{|w_H|^4}{1+w_H^2} \le w_H^2 \le 1+w_H^2\), we obtain \begin{align*}
\left|\frac{w_HF_H}{1+w_H^2}\right| \le
C_*Y^3(1+w_H^2) 
\end{align*}
for a constant \(C_*>0\) depending only on \(K_{H,w}\). Choose
\(
K_{H,\rho}>C_*.
\)
Then for some \(c_A>0\),
\[
A_H(t)\ge c_A Y(t)^3(1+w_H(t)^2)
\qquad(t\ge0).
\]
Now assume for the moment that \(q_H\in\left[\frac12,\frac32\right]\). One then has, for all \(t \ge 0\),
\[
|\zeta_H(t)|
\le
\delta\sqrt{1+w_H^2}+\frac{3}{2}\delta\frac{|w_H|}{1+w_H^2}
\le
\delta (1+w_H(t)^2) + \frac{3}{2}\delta
\le
C_\zeta\,\delta\,Y(t)^3(1+w_H(t)^2)
\]
for a constant \(C_\zeta>0\). Shrink \(\delta_H\) so that \(C_\zeta\delta_H<\frac38c_A\). Then at \(q_H=\frac32\) one has \(q_H'=-\frac{15}{8}A_H+\zeta_H<0\), while at \(q_H=\frac12\) one has \(q_H'=\frac38A_H+\zeta_H>0\). Hence the bounds \begin{align}
\frac12\le q_H(t)\le\frac32
\qquad(t\ge0)
\label{A.8}  
\end{align}
remain true for all time when the system is initialized close enough to its reset state \((0,1,0)\), when \(q_H = 1\). In particular, \[
|w_H(t)\rho_H(t)|
=
\left|q_H(t)\frac{w_H(t)}{\sqrt{1+w_H(t)^2}}\right|
\le\frac32.
\]
Therefore
\[
0\le G_H^\pm(t)
\le
\left[\frac12(1+ |w_H(t)\rho_H(t)|)\right]^2
\le
\left(\frac54\right)^2
=
\frac{25}{16},
\]
and
\[
G_H^+(t)+G_H^-(t)
=
\frac12(1+|w_H(t)\rho_H(t)|^2)
\ge
\frac12.
\]

Finally we bound \(\phi_H\). At \(\phi_H=2\), one has
\[
\phi_H'
=
-K_{H,\phi}YG_H^+
-2K_{H,\phi}YG_H^-
+\xi_\phi
\le
-\frac12K_{H,\phi}+\delta,
\]
which is negative after shrinking \(\delta_H\) if necessary. At
\(\phi_H=-1\), one has
\[
\phi_H'
=
2K_{H,\phi}YG_H^+
+
K_{H,\phi}YG_H^-
+\xi_\phi
\ge
\frac12K_{H,\phi}-\delta
>
0.
\]
Hence, when the system is initialized close enough to its reset state \((0,1,0)\), \begin{align}
-1\le\phi_H(t)\le2
\qquad(t\ge0),
\label{A.12}  
\end{align}
and therefore
\[
0\le
G_{H,q}(z_H(t))
=
A_{H,q}\phi_H(t)^{2q}
\le
A_{H,q}2^{2q}
=:
C_H^{(0)}
\qquad(t\ge0),
\]
which is \ref{G.0}.

It remains to prove \ref{G.0'}. Fix \(T>0\), and write \(\overline Y_T:= \sup_{0\le t\le T}Y(t)\). By shrinking \(\delta_H\), assume \(\delta_H\le1\). Set \(\overline W_T:=4\overline Y_T+2\). Because \(|U_H(t)|\le4\overline Y_T\) for a.e. \(t\in[0,T]\), whenever \(w_H(t)=\overline W_T\) one has \(U_H(t)-w_H(t)\le -2\), and therefore
\[
w_H'(t)
=
K_{H,w}(U_H(t)-w_H(t))^3+\xi_w(t)
\le
-8K_{H,w}+\delta
<0
\]
Similarly, whenever \(w_H(t)=-\overline W_T\), one has \(U_H(t)-w_H(t)\ge2\) and \(w_H'(t)\ge8K_{H,w}-\delta>0\). Hence, when the system is initialized close enough to its reset state \((0,1,0)\), and since \(\overline W_T\ge2\), \begin{align}
|w_H(t)|\le\overline W_T=4\overline Y_T+2
\qquad(0\le t\le T).
\label{A.13a}  
\end{align}

Combining \ref{A.8}, \ref{A.12}, and \ref{A.13a} gives
\[
|\rho_H(t)|\le\frac32,
\qquad
|\phi_H(t)|\le2,
\qquad
\|z_H(t)\|\le C_{H,\mathrm{grow}}(1+\overline Y_T)
\qquad(0\le t\le T)
\]
for some constant \(C_{H,\mathrm{grow}}>0\). Enlarging \(C_H\) so that \( C_H\ge C_H^{(0)}\) and \( C_H\ge C_{H,\mathrm{grow}}\), this proves \ref{G.0'}.

\medskip
\noindent\textbf{Step 2: Accuracy bounds.}
Assume now, in addition, that \(Y(t)\ge Y_H\), that \(Y\) is absolutely continuous, and that \(|Y'(t)|\le 1+Y(t)^{3/2}\) for a.e. \(t\ge0\). Recall that \(U_H(t) = 4Y(t) \left(H(\omega(t)) -\frac12\right)\) and that $w_H$ is designed to track $U_H$. Define \(E_H:=w_H-U_H\).

We would like to show two facts on the intervals $J^{\rm on}$ and $J^{\rm off}$ (as well as for short times preceding these intervals): first, that the error $E_H$ is small at these times; and second (using the sign of $H-\frac12$), for each time whose phase lies in \(J^{\rm on}\), \(w_H\) is large and positive during a short interval ending at that time; and that for each time whose phase lies in \(J^{\rm off}\), $w_H$ is large and negative during a short interval ending at that time. Accuracy on the short preceding intervals will allow us to prove that $\phi_H$ (and therefore the gate readouts) have enough time to approach their intended values, and are therefore close to 1 and 0, respectively, on $J^{\rm on}$ and $J^{\rm off}$.

Since \(\omega(t)\in\Annpol\) and \(\|\omega'(t)\|\le V_{\mathrm{clk}}\), the internal time \(\vartheta(t)\) has speed \(\vartheta'(t)\) bounded by a constant depending only on \(V_{\mathrm{clk}}\) and \(\varepsilon_H\). Since \(J^{\rm on}\subset \Int K^{\rm on}\) and \(J^{\rm off}\subset \Int K^{\rm off}\), there is a number \(\tau_H>0\) such that the following holds. Fix \(t\ge\tau_H\) with \(\vartheta(t)\bmod1\in J^{\rm on}\cup J^{\rm off}\). If \(\vartheta(t)\bmod1\in J^{\rm on}\), then \(\vartheta(s)\bmod1\in K^{\rm on}\) for \(t-\tau_H\le s\le t\), and if \(\vartheta(t)\bmod1\in J^{\rm off}\), then \(\vartheta(s)\bmod1\in K^{\rm off}\) for \(t-\tau_H\le s\le t\). We would like to show that \begin{align}
|E_H(s)|\le M_0Y(s)^{1/2}
\qquad
(t-\tfrac12\tau_H\le s\le t).
\label{A.16}  
\end{align}
i.e. that \(w_H\) is already sufficiently close to \(U_H\) on a short interval before the gates are needed.

To start, write \(\left|\frac{d}{dt}H(\omega(t))\right|\le \|\nabla H(\omega(t))\| \| \omega'(t)\|\) and note that because \(H\) is polynomial and \(\omega\) stays in the compact annulus \(\Annpol\), there is a finite constant \(C_{\nabla H}:=\max_{\omega\in\Annpol}\|\nabla H(\omega)\|_\infty\). Furthermore, since \(\|\omega'(t)\|\le V_{\mathrm{clk}}\), we obtain \(\left|\frac{d}{dt}H(\omega(t))\right|\le C_{\nabla H}V_{\mathrm{clk}}\) for a.e. \(t\). Hence (using the fact that \(0 \le H \le 1\) on \(\Annpol\), and that \(Y \ge 1\) and \(Y^{3/2}\ge Y\)), \begin{align}
|U_H'(t)|
\le
4|Y'(t)|+4C_{\nabla H}V_{\mathrm{clk}}Y(t)
\le
B_UY(t)^{3/2}
\label{A.14}  
\end{align}
for some constant \(B_U>0\). Then \(E_H'=-K_{H,w}E_H^3-U_H'+\xi_w\).

By \ref{A.14}, \(|U_H'(t)|\le B_UY(t)^{3/2}\), and by assumption, \(|\xi_w(t)|\le\delta\). After enlarging \(Y_H\), we may assume \(\delta\le Y(t)^{3/2}\). Hence \begin{align}
|U_H'(t)|+|\xi_w(t)|
\le (B_U+1)Y(t)^{3/2}.
\label{A.15a}  
\end{align}
Choose \(M_0\ge1\) so large that \(K_{H,w}M_0^3\ge 4(B_U+1)\). Then whenever \(E_H(t)\ge M_0Y(t)^{1/2}\), we have \(-K_{H,w}E_H(t)^3 \le -K_{H,w}M_0^3Y(t)^{3/2}\), and therefore by \ref{A.15a}, \begin{align}
E_H'(t)
\le
-\frac12 K_{H,w} M_0^3 Y(t)^{3/2}.
\label{A.15c}  
\end{align}
Similarly, whenever \(E_H(t)\le -M_0Y(t)^{1/2}\), one has \begin{align}
E_H'(t)
\ge
\frac12 K_{H,w} M_0^3 Y(t)^{3/2}.
\label{A.15d}  
\end{align}
Thus, relative to the fixed value of \(Y(t)\), \(E_H\) is pushed back toward the region \(|E_H|\le M_0Y(t)^{1/2}\) with speed at least a constant multiple of \(Y^{3/2}\). We should check that this speed is larger than the speed with which the boundary \(M_0Y^{1/2}\) moves: \begin{align}
\left|\frac{d}{dt}Y(t)^{1/2}\right|
=
\frac{|Y'(t)|}{2Y(t)^{1/2}}
\le
B_Y Y(t)
\label{A.15e}  
\end{align}
where we've used \(|Y'|\le 1+Y^{3/2}\) and enlarged \(Y_H\) if necessary. Clearly the speed \(cM_0^3Y^{3/2}\) with which \(E_H\) is pushed back toward \(|E_H|\le M_0Y(t)^{1/2}\) dominates this speed. Therefore, once \(|E_H|\le M_0Y^{1/2} \), \(|E_H|\) cannot leave this region, and if \(E_H\) is outside this region, the equation pushes it back in. 

We now apply this on the interval \([t-\tau_H,t]\). From \ref{A.13a}, \(w_H\) is finite on \([t-\tau_H,t]\). Since \(U_H=4Y(H(\omega)-1/2)\) and \(H(\omega)\) is bounded on \(\Annpol\), \(E_H=w_H-U_H\) is also finite on \([t-\tau_H,t]\): \(|E_H(s)|\le B\) for \([t-\tau_H\le s \le t]\) and some finite \(B\). Now whenever \(|E_H|\ge M_0Y^{1/2}\), \ref{A.15a} and the choice of \(M_0\) large enough that \(K_{H,w}M_0^3\ge 4(B_U+1)\) give \(E_H'\le-\frac34K_{H,w}E_H^3\) when \(E_H >0\) and \( E_H'\ge\frac34K_{H,w}(-E_H)^3\) when \(E_H < 0\). So, until \(|E_H|< M_0Y^{1/2}\), we have that \( \frac{d}{ds}|E_H(s)|^{-2} \ge \frac32K_{H,w}\), and enlarging \(Y_H\) so that \(2/\sqrt{3K_{H,w}\tau_H}\le M_0Y_H^{1/2}\), we can force \(|E_H|\) to be less than \(M_0Y^{1/2}\) before time \(t-\frac12\tau_H\). Once \(|E_H|\) enters this range, it must stay there. Hence we may enforce \ref{A.16}, \begin{align*}
|E_H(s)|\le M_0Y(s)^{1/2}
\qquad
(t-\tfrac12\tau_H\le s\le t).
\end{align*}
Now since \(H(\omega)\) is bounded on \(\Annpol\), \(|U_H(s)|\le C Y(s)\). Hence, for
\(t-\frac12\tau_H\le s\le t\), using \ref{A.16},
\[
|w_H(s)|\le C Y(s),
\qquad
|F_H(s)|\le C Y(s)^{3/2}.
\]
This will allow us to show, below, that \(q_H\) is held tightly around the value 1. 

Choose some constant \(B_q\ge 2\), and define \(r_H := q_H-1\). By definition, we have \(r_H' = -r_H (1+r_H)(2+r_H)A_H + \zeta_H\). From \ref{A.8} we have \(\frac12 \le q_H(t) \le \frac32\), and therefore \(-\frac12 \le r_H \le \frac12\), so \( (1+r_H)(2+r_H) \ge \frac34\). Meanwhile, from \ref{A.3} and \ref{A.8},
\[
|\zeta_H|
\le
\delta\sqrt{1+w_H^2}
+
\frac32\delta\frac{|w_H|}{1+w_H^2}
\le
C_1\delta(1+w_H^2)
\qquad(t\ge0).
\]
Also, \(A_H \ge c_A Y^3 (1+w_H^2)\ge c_A Y^3\). Now define \[
b_q(t):=\frac{B_q\delta}{Y(t)^2}.
\]
When \(r_H=b_q\), we get \begin{align*}
r_H'
&\le
-\frac34c_A b_qY^3(1+w_H^2)
+
C_1\delta(1+w_H^2) \\
&\le
-\left(\frac34c_AB_qY-C_1\right)\delta(1+w_H^2),
\end{align*}
so if we choose \(B_q\) large enough that \(\gamma_q := \frac34 c_A B_q - C_1 >0\), we have (since \(Y\ge1\)) that \(r_H'\le-\gamma_q\delta Y\) (again, when \(r_H = b_q\)). A similar argument gives that \(r_H'\ge\gamma_q\delta Y\) when \(r_H=-b_q\). (In fact, one sees that these hold when \(r_H \ge b_q\) and \(r_H \le -b_q\), respectively.) 

We should check, as usual, that \(b_q(t)\) itself doesn't move faster than \(r_H\): using \( |Y'|\le 1+Y^{3/2}, \) one obtains \(|b_q'(t)|\le C B_q\delta\) for an absolute constant \(C\). Therefore, whenever \(r_H \ge b_q\), \[
r_H' - b_q' \le -\gamma_q\delta Y + |b_q'| \le -\gamma_q\delta Y + C B_q \delta.
\]
Enlarge \(Y_H\) so that \(\gamma_q Y_H \ge 2C B_q\), in which case \(\gamma_q \delta Y(t) \ge |b_q'(t)|\), and therefore \(r_H' - b_q' < -\frac12 \gamma_q \delta Y_H <0\). The argument when \(r_H < -b_q\) similarly gives \(- r_H' - b_q' <0\). Thus \(|r_H|\) will indeed fall below \(b_q\), even as both values vary in time. How quickly \(|r_H|\) falls below \(b_q\) after initialization depends on its starting value. Having chosen \(B_q\ge2\), and shrinking \(\delta_H\) so that \(B_q\delta_H\le\frac12\), the initialization gives \(|r_H(0)|\le2\delta\le B_q\delta\). Now at \(r_H=B_q\delta\), we have (similarly to the above) \[
r_H'
\le
-\left(\frac34c_AB_qY^3-C_1\right)\delta(1+w_H^2)<0,
\]
and similarly \(r_H'>0\) at \(r_H=-B_q\delta\), so we know that \(|r_H(s)|\le B_q\delta\) for \(s \ge 0\). Therefore the time required for \(|r_H|\) to fall below \(b_q\) is (unless \(\delta = 0\), in which case it's immediate) always at most \[
\frac{B_q \delta}{\frac{1}{2}\gamma_q \delta Y_H} = \frac{2 B_q}{\gamma_q Y_H}.
\]
Hence if we enlarge \(Y_H\) so that \(\frac{2B_q}{\gamma_qY_H}\le\frac{\tau_H}{2}\), then, starting the clock at at \(t-\tau_H\), \(|r_H|\) must fall below \(b_q\) no later than \(t-\tau_H + \tau_H/2 = t-\tau_H/2\), and must remain below \(b_q\) afterwards. Hence \begin{align}
|r_H(s)|\le \frac{B_q\delta}{Y(s)^2}
\qquad
(t-\tfrac12\tau_H\le s\le t).
\label{A.19}  
\end{align}

Now suppose that \(\vartheta(t)\bmod1\in J^{\rm on}\). Then, for all \(s\in[t-\tau_H,t]\), the phase lies in \(K^{\rm on}\). On this set
\(H-\frac12\) is bounded below by a positive constant. Thus, 
\[
U_H(s)\ge 8\sigma_0Y(s)
\qquad(t-\tau_H\le s\le t).
\]
Similarly, if \(\vartheta(t)\bmod1\in J^{\rm off}\), then, for all \(s\in[t-\tau_H,t]\), the phase lies in \(K^{\rm off}\), and
\[
U_H(s)\le -8\sigma_0Y(s)
\qquad(t-\tau_H\le s\le t).
\]

By \ref{A.16}, after enlarging \(Y_H\) so that \(M_0 Y^{1/2} \le 4\sigma_0 Y\),
\[
w_H(s)\ge4\sigma_0Y(s)
\qquad(t-\tfrac12\tau_H\le s\le t)
\]
in the \(J^{\rm on}\) case, and
\[
w_H(s)\le-4\sigma_0Y(s)
\qquad(t-\tfrac12\tau_H\le s\le t)
\]
in the \(J^{\rm off}\) case. Combining this with \ref{A.19} we have, in the \(J^{\rm on}\) case,
\[
G_H^+(s)\ge c_G,
\qquad
G_H^-(s)\le C_GY(s)^{-2}
\qquad(t-\tfrac12\tau_H\le s\le t),
\]
while in the \(J^{\rm off}\) case, \begin{align}
G_H^-(s)\ge c_G,
\qquad
G_H^+(s)\le C_GY(s)^{-2}
\qquad(t-\tfrac12\tau_H\le s\le t).
\label{A.20}    
\end{align}

Now set \(\nu_H:=1-\phi_H\). In the \(J^{\rm on}\) case, using the equations above \ref{A.20}, as well as \ref{A.12}, when \(\nu_H \ge 0\) on the interval \([t-\frac12\tau_H,t]\) (the desired upper bound already holding in the \(\nu_H <0\) case), we get
\[
\nu'_H
\le
-K_{H,\phi}c_GY\nu_H
+
2K_{H,\phi}C_GY^{-1}
+
\delta.
\]
The first term clearly drives \(\nu_H\) toward the value 0. The second and third terms are small if \(Y_H\) is large and \(\delta_H\) is small, respectively. In particular, at the beginning of the interval \([t-\frac12\tau_H,t]\), \ref{A.12} gives \(\nu_H = 1-\phi_H \le 2\), and since the interval has fixed length \(\tau_H/2\), we can enlarge \(Y_H\) so that \(K_{H,\phi}c_GY\) is large enough (and then enlarge \(Y_H\) further and shrink \(\delta_H\) to shrink the second and third terms) to reduce any initial value \(\nu_H \le 2\) below a chosen value over the course of the interval. We choose these parameters so that, by the end of \([t-\frac12\tau_H,t]\), \(\nu_H(t)\le \frac{1}{20}\), and therefore \begin{align}
\phi_H(t)\ge\frac{19}{20}
\qquad
\text{whenever }t\ge\tau_H\text{ and }\vartheta(t)\bmod1\in J^{\rm on}.
\label{A.22}    
\end{align}
In the \(J^{\rm off}\) case, the roles of \(G_H^+\) and \(G_H^-\) are reversed. \ref{A.12} again gives a fixed bound on the value at the start of the interval, \(|\phi_H|\le 2\). Now choose a constant \(C_{\phi,\mathrm{off}}\ge1\) large enough that \(4/(K_{H,\phi}c_GC_{\phi,\mathrm{off}}) \le\tau_H/2\). Then as long as \(\phi_H\ge C_{\phi,\mathrm{off}}/Y\), \ref{A.20} gives \[
\phi_H'
\le
-K_{H,\phi}c_GC_{\phi,\mathrm{off}}
+
K_{H,\phi}C_GY^{-1}
+
\delta,
\]
while for \(\phi_H\le -C_{\phi,\mathrm{off}}/Y\), it similarly gives \(\phi_H'
\ge
K_{H,\phi}c_GC_{\phi,\mathrm{off}}
-
\delta\). Now as usual, we check that \(C_{\phi,\mathrm{off}}/Y\) doesn't move faster than \(\phi_H\). Write
\[
\left|
\frac{d}{ds}\frac{C_{\phi,\mathrm{off}}}{Y}
\right|
\le
C_{\phi,\mathrm{off}}
\left(Y^{-2}+Y^{-1/2}\right).
\] 
Enlarging \(Y_H\) and shrinking \(\delta_H\) so that \[
K_{H,\phi}C_GY_H^{-1}
+
\delta_H
+
C_{\phi,\mathrm{off}}
\left(Y_H^{-2}+Y_H^{-1/2}\right)
\le
\frac12K_{H,\phi}c_GC_{\phi,\mathrm{off}},
\]
we have that whenever \(\phi_H\ge C_{\phi,\mathrm{off}}/Y\), \[
\phi_H'
-
\frac{d}{ds}\frac{C_{\phi,\mathrm{off}}}{Y}
\le
-\frac12K_{H,\phi}c_GC_{\phi,\mathrm{off}}<0,
\]
and similarly whenever \(\phi_H\le-C_{\phi,\mathrm{off}}/Y\), we have that \(-\phi_H'
-
\frac{d}{ds}\frac{C_{\phi,\mathrm{off}}}{Y}
\le
-\frac12K_{H,\phi}c_GC_{\phi,\mathrm{off}}<0\). Now since \(|\phi_H|\le2\) at initialization, we therefore must have \(|\phi_H|\le C_{\phi,\mathrm{off}}/Y\) within time at most \(\frac{2}{\frac12K_{H,\phi}c_GC_{\phi,\mathrm{off}}}
=
\frac{4}{K_{H,\phi}c_GC_{\phi,\mathrm{off}}}
\le
\frac{\tau_H}{2}\). After \(|\phi_H|\) sinks below \(C_{\phi,\mathrm{off}}/Y\), it must remain below. Hence
\[
|\phi_H(t)|
\le
\frac{C_{\phi,\mathrm{off}}}{Y(t)}.
\]

Finally, recall that \(G_{H,q} = A_{H,q}\phi_H^{2q}\). By the choice of \(A_{H,q}\) and after enlarging \(Y_H\) once more if necessary, we have \begin{align}
A_{H,q}\left(\frac{19}{20}\right)^{2q}\ge\frac9{10},
\qquad
A_{H,q}C_{\phi,\mathrm{off}}^{2q}Y_H^{-q}
\le
\Lambda.
\label{A.24}
\end{align}
Then \ref{A.22}-\ref{A.24} imply that
\[
G_{H,q}(z_H(t))\ge\frac9{10}
\qquad
\text{whenever }t\ge\tau_H\text{ and }\vartheta(t)\bmod1\in J^{\rm on},
\]
and
\[
0\le G_{H,q}(z_H(t))\le\frac{\Lambda}{Y(t)^q}
\qquad
\text{whenever }t\ge\tau_H\text{ and }\vartheta(t)\bmod1\in J^{\rm off}.
\]
These are \ref{G.1} and \ref{G.2}.

It remains to prove \ref{G.3}. Fix \(T>0\), and suppose \(\vartheta(t)\bmod1\in J^{\rm off}\) for \(0\le t\le T\). On this interval, by \ref{A.0'},
\[
U_H(t)\le -8\sigma_0Y(t)\le -8\sigma_0\underline Y_T.
\]
where we recall \(\underline Y_T:= \inf_{0\le t\le T}Y(t)\).

We must consider two parts of the interval \([0,T]\). On the first, we don't yet know that the gate \(G_{H,q}\) is off, and can only use the rough bound \(G_{H,q} \le C_H\). After this first interval, however, we reach an interval where the gate is known to be off, after which we can use the \(J^{\rm off}\) version of
\ref{A.20}, i.e.
\(
G_H^-(t)\ge c_G\) and \(G_H^+(t)\le C_GY(t)^{-2}\).

Consider the first subinterval. As long as \(w_H(t)\ge -4\sigma_0\underline Y_T\), we have \(U_H(t)-w_H(t)\le -4\sigma_0\underline Y_T\). Thus, after shrinking \(\delta_H\) if necessary,
\[
w_H'(t)
=
K_{H,w}(U_H(t)-w_H(t))^3+\xi_w(t)
\le
-c_1\underline Y_T^3.
\]
Now, at initialization, \(|w_H(0)| \le \delta \le 1\), so the distance from \(w_H(0)\) to the very large negative number \(-4\sigma_0\underline Y_T\) is at most a constant times \(\underline Y_T\). Since \(w_H\) is moving toward its target with speed proportional to \(\underline Y_T^3\), the time needed for \(w_H\) to reach \(-4\sigma_0\underline Y_T\) is at most \(C_T \underline Y_T^{-2}\). In other words, the time during which \(w_H(t)\ge -4\sigma_0\underline Y_T\) lasts at most \(C_T\underline Y_T^{-2}\). During this first short period, we don't yet know that the magnitude of \(G_{H,q}\) is small, but we always have the rough bound \(G_{H,q}\le C_H\). Therefore the contribution of this short initial period of time to the integral \(\int_0^T G_{H,q} dt\) is at most
\[
C_H \cdot C_T\underline Y_T^{-2}\le C_T\underline Y_T^{-1}.
\]

Now, in the second subinterval, after the time at most \(C_T\underline Y_T^{-2}\) required for \(w_H\) to reach \(-4\sigma_0\underline Y_T\), the argument producing \ref{A.15c}--\ref{A.15e} shows that, after a further time at most \(C_T\underline Y_T^{-1}\), one has
\[
w_H\le -4\sigma_0Y,
\qquad
|q_H-1|\le \frac{B_q\delta}{Y^2}.
\]
Consequently the \(J^{\rm off}\) case of \ref{A.20} holds, namely \begin{align}
G_H^-(t)\ge c_G,
\qquad
G_H^+(t)\le C_GY(t)^{-2}.
\label{A.29}    
\end{align}
Before \ref{A.29} holds, the total elapsed time is at most
\(C_T\underline Y_T^{-1}\), after enlarging \(C_T\). On this whole initial
first subinterval we use only the rough bound \(G_{H,q}\le C_H\), so its contribution to
\(\int_0^T G_{H,q}\,dt\) is again at most
\(
C_T\underline Y_T^{-1}.
\)

On this second subinterval, \ref{A.29} along with the bound \(-1 \le \phi_H \le 2\) gives
\[
\frac{d}{dt}|\phi_H(t)|
\le
-K_0Y(t)|\phi_H(t)|
+
C_0Y(t)^{-1}
+
\delta \le -K_0\underline Y_T |\phi_H(t)|
+
C_0\underline Y_T^{-1}
+
\delta
\]
Solving this differential inequality gives\[
|\phi_H(t)| \le |\phi_H(s)|e^{-K_0 \underline Y_T (t-s)}+ \frac{C_0 \underline Y_T^{-1} +\delta}{K_0 \underline Y_T}
\]
as long as \(s\) occurs after \ref{A.29} becomes valid. Integrating in \(t\) and using \(|\phi_H|\le 2\), we get\[
\int |\phi_H(t)|\,dt
\le
C_T\underline Y_T^{-1}.
\]
Since \(|\phi_H| \le 2\), we also have \(|\phi_H|^{2q} \le C_q|\phi_H|\), so 
\[
\int_0^T |\phi_H(t)|^{2q}\,dt
\le
C_T\underline Y_T^{-1}.
\]
Finally, since
\(
G_{H,q}=A_{H,q}\phi_H^{2q},
\)
\[
\int_0^T G_{H,q}(z_H(t))\,dt
= A_{H,q} \int_0^T |\phi_H|^{2q} \, dt \le A_{H,q} C_T\underline Y_T^{-1}.
\]
Defining \(C_{H,T}:= A_{H,q} C_T\), we have
\[
\int_0^T G_{H,q}(z_H(t))\,dt
\le
C_{H,T}\underline Y_T^{-1}.
\]
This proves \ref{G.3}, and completes the proof.

\end{proof}

\subsubsection{Sets of many dynamical gates}
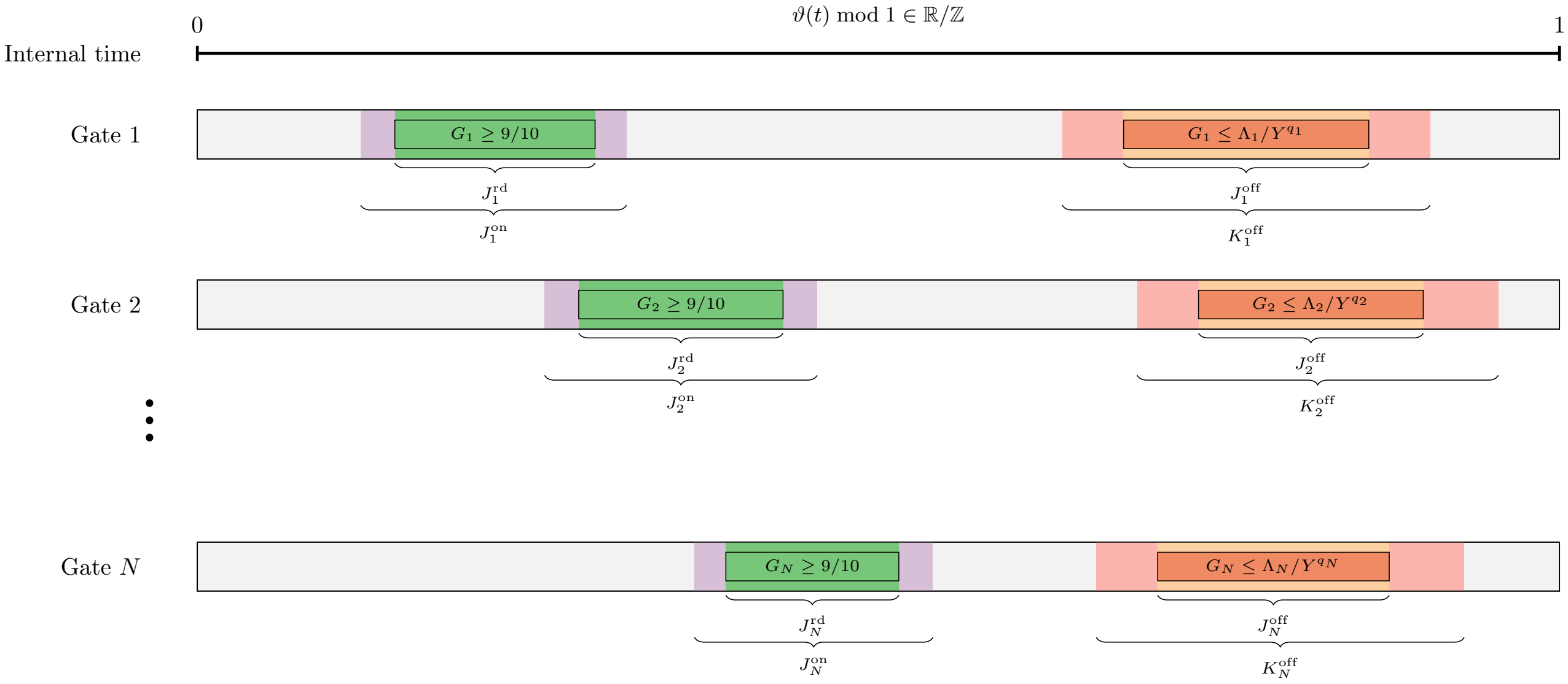
\begin{figure}
  \centering
\def\xT{0.000}
\def\xTp{1.000}
\def\yAxis{0.00}

\def\barH{0.72}
\def\gateInset{0.15}
\def\gateH{0.42}

\def\yOne{-1.55}
\def\yTwo{-4.05}
\def\yDots{-5.52}
\def\yN{-7.90}

\resizebox{\textwidth}{!}{%
  \begin{tikzpicture}[x=20cm,y=1.0cm,>=Latex]
\phaseaxis

\node[anchor=east,font=\normalsize,align=right,text width=3.3cm]
 at (-0.035,{\yOne+\barH/2}) {Gate $1$};
\track{\yOne}

\fullsegment{0.120}{0.315}{oncol}{\yOne}
\fullsegment{0.145}{0.292}{rdcol}{\yOne}
\fullsegment{0.635}{0.905}{koffcol}{\yOne}
\fullsegment{0.680}{0.860}{offcol}{\yOne}
\insetbox{0.145}{0.292}{gatehi}{\yOne}{$G_1\ge 9/10$}
\insetbox{0.680}{0.860}{gatelo}{\yOne}{$G_1\le\Lambda_1/Y^{q_1}$}
\draw[line width=0.45pt] (\xT,\yOne) rectangle (\xTp,{\yOne+\barH});

\bracebelow{0.145}{0.292}{\yOne-0.06}{$J_1^{\mathrm{rd}}$}
\bracebelow{0.680}{0.860}{\yOne-0.06}{$J_1^{\mathrm{off}}$}
\bracebelow{0.120}{0.315}{\yOne-0.68}{$J_1^{\mathrm{on}}$}
\bracebelow{0.635}{0.905}{\yOne-0.68}{$K_1^{\mathrm{off}}$}

\node[anchor=east,font=\normalsize,align=right,text width=3.3cm]
 at (-0.035,{\yTwo+\barH/2}) {Gate $2$};
\track{\yTwo}

\fullsegment{0.255}{0.455}{oncol}{\yTwo}
\fullsegment{0.280}{0.430}{rdcol}{\yTwo}
\fullsegment{0.690}{0.955}{koffcol}{\yTwo}
\fullsegment{0.735}{0.900}{offcol}{\yTwo}
\insetbox{0.280}{0.430}{gatehi}{\yTwo}{$G_2\ge 9/10$}
\insetbox{0.735}{0.900}{gatelo}{\yTwo}{$G_2\le\Lambda_2/Y^{q_2}$}
\draw[line width=0.45pt] (\xT,\yTwo) rectangle (\xTp,{\yTwo+\barH});

\bracebelow{0.280}{0.430}{\yTwo-0.06}{$J_2^{\mathrm{rd}}$}
\bracebelow{0.735}{0.900}{\yTwo-0.06}{$J_2^{\mathrm{off}}$}
\bracebelow{0.255}{0.455}{\yTwo-0.68}{$J_2^{\mathrm{on}}$}
\bracebelow{0.690}{0.955}{\yTwo-0.68}{$K_2^{\mathrm{off}}$}

\node[font=\Huge,scale=1.8,yshift=5pt] at (-0.035,\yDots) {$\vdots$};

\node[anchor=east,font=\normalsize,align=right,text width=3.3cm]
 at (-0.035,{\yN+\barH/2}) {Gate $N$};
\track{\yN}

\fullsegment{0.365}{0.540}{oncol}{\yN}
\fullsegment{0.388}{0.515}{rdcol}{\yN}
\fullsegment{0.660}{0.930}{koffcol}{\yN}
\fullsegment{0.705}{0.875}{offcol}{\yN}
\insetbox{0.388}{0.515}{gatehi}{\yN}{$G_N\ge 9/10$}
\insetbox{0.705}{0.875}{gatelo}{\yN}{$G_N\le\Lambda_N/Y^{q_N}$}
\draw[line width=0.45pt] (\xT,\yN) rectangle (\xTp,{\yN+\barH});

\bracebelow{0.388}{0.515}{\yN-0.06}{$J_N^{\mathrm{rd}}$}
\bracebelow{0.705}{0.875}{\yN-0.06}{$J_N^{\mathrm{off}}$}
\bracebelow{0.365}{0.540}{\yN-0.68}{$J_N^{\mathrm{on}}$}
\bracebelow{0.660}{0.930}{\yN-0.68}{$K_N^{\mathrm{off}}$}


\end{tikzpicture}%
  }
\caption{Schematic of intervals and gate readouts used in the statement and proof of Corollary~\ref{cor:poly-gate-product}.}
  \label{fig:gate_sets}
\end{figure}

The preceding Proposition~\ref{prop:poly-bg-gate-channel} constructs a single dynamical gate. However, in the final Turing machine simulation, we will need a large set of gates (each component of the simulation requires multiple gates). Given a list of all of the compact internal time intervals on which one would like a gate, one may apply Proposition~\ref{prop:poly-bg-gate-channel} to each set of intervals (Fig.~\ref{fig:gate_sets}) and obtain one large system of uncoupled polynomial differential equations governing gates on these intervals. This is the content of the following Corollary.

The solution to this large differential equation is denoted \(g=(z_1,\ldots,z_N)\in(\mathbb R^3)^N\), which consists of triplets \(z_\nu = w_{H,\nu},\rho_{H,\nu},\phi_{H,\nu}\), each obeying the conclusions of Proposition~\ref{prop:poly-bg-gate-channel}. This Corollary is the source of all gates used in the final construction, Proposition~\ref{prop:poly-growth-closure}.

\begin{corollary}[Finite sets of gates]\label{cor:poly-gate-product} Fix $V_{\mathrm{clk}}>0$. Let $\mathcal F$ be a finite list indexed by $\nu=1,\ldots,N$. 
  
For each \(\nu\), let \(J_\nu^{\rm rd}\subset \Int J_\nu^{\rm on}\subset\R/\Z\) be compact intervals, and let \(J_\nu^{\rm off}\subset \Int K_\nu^{\rm off}\subset\R/\Z\) be compact sets satisfying the condition \ref{G.cond} of Proposition~\ref{prop:poly-bg-gate-channel}. Suppose we are also given a positive integer $q_\nu$ and a constant $\Lambda_\nu\ge1$.

Then there exist constants \(\varepsilon_{\mathcal F}>0, Y_{\mathcal F}\ge1, \delta_{\mathcal F}>0, C_{\mathcal F}\ge 1, \tau_{\mathcal F}>0\), a polynomial vector field \(P_{\mathcal F}:\R^2\times\R\times\R^{3N}\to\R^{3N}\), and polynomial readouts \(G_\nu:\R^{3N}\to\R\) for \(1\le\nu\le N\), all with the following properties. Write \[
\Annpol
:=
\{(u,v)\in\R^2:
1-\varepsilon_{\mathcal F}\le \sqrt{u^2+v^2}
\le 1+\varepsilon_{\mathcal F}\},
\] and let the clock \(\omega:[0,\infty)\to\Annpol\) be absolutely continuous with \(\|\omega'(t)\|\le V_{\mathrm{clk}}\) for a.e. \(t \ge 0\), and let \(\vartheta(t)\) be its internal time. Let \(Y:[0,\infty)\to[1,\infty)\) be measurable, let \(e_{\mathcal F}\) be measurable, and suppose \(0\le\delta\le\delta_{\mathcal F}\) and \(\|e_{\mathcal F}\|_\infty\le\delta\).

Let \(g:[0,\infty)\to\R^{3N}\) be an absolutely continuous solution of
\[
g'(t)=P_{\mathcal F}(\omega(t),Y(t),g(t))+e_{\mathcal F}(t)
\qquad\text{for a.e. }t\ge0,
\]
with \(\norm{g(0)-g_{\mathcal F}^*}\le\delta\), where \(g_{\mathcal F}^* := ((0,1,0),\ldots,(0,1,0))\in\R^{3N}\). Then 
\[
0\le G_\nu(g(t))\le C_{\mathcal F}
\qquad(t\ge0,\ 1\le\nu\le N),
\]

Moreover, for every \(T>0\), writing \(\overline Y_T:= \sup_{0\le t\le T}Y(t)\), then \begin{align}
\sup_{0\le t\le T}\norm{g(t)}
\le C_{\mathcal F}(1+\overline Y_T).
\label{FG.0}    
\end{align}

Assume in addition that \(Y\) is absolutely continuous, \( Y(t)\ge Y_{\mathcal F}, \) and \(|Y'(t)|\le 1+Y(t)^{3/2}\) for a.e. \(t \ge 0\). Then, for every \(\nu\), the following estimates hold. For all \(t\ge \tau_{\mathcal F}\), if \(\vartheta(t)\bmod1\in J_\nu^{\rm rd}\) then \begin{align}
G_\nu(g(t))\ge\frac9{10},
\label{FG.1}    
\end{align}
and if \(\vartheta(t)\bmod1\in J_\nu^{\rm off}\), then \begin{align}
0\le G_\nu(g(t))\le\frac{\Lambda_\nu}{Y(t)^{q_\nu}}.
\label{FG.2}    
\end{align}

Under the same additional assumptions on \(Y\), for every \(T>0\) there is a constant \(C_{\mathcal F,T}>0\) such that if \(\vartheta(t)\bmod1\in J_\nu^{\rm off}\) for \(0\le t\le T,\ 1\le\nu\le N\), then, writing \(\underline Y_T:= \inf_{0\le t\le T}Y(t)\), one has \begin{align}
\int_0^T\sum_{\nu=1}^N G_\nu(g(t))\,dt
\le
C_{\mathcal F,T}\underline Y_T^{-1}.
\label{FG.3}    
\end{align}

\end{corollary}

\begin{proof}
Apply Proposition~\ref{prop:poly-bg-gate-channel} to each gate on the list. For the \(\nu\)-th gate, let \(\varepsilon_\nu, Y_\nu, \delta_\nu, C_\nu, \tau_\nu\) be the constants supplied by that proposition, and let \(P_\nu:\R^2\times\R\times\R^3\to\R^3\) and \(G_\nu^{\rm one}:\R^3\to\R\) be the corresponding polynomial vector field and readout. Choose \(\varepsilon_{\mathcal F}:=\min_{1\le\nu\le N}\varepsilon_\nu\). The annulus defined with \(\varepsilon_{\mathcal F}\) is contained in each of the annuli defined with \(\varepsilon_\nu\), so the conclusions of each application of Proposition~\ref{prop:poly-bg-gate-channel} on each gate apply to any clock trajectory \(\omega:[0,\infty)\to\Annpol\).

Write \(g=(z_1,\ldots,z_N)\in(\R^3)^N=\R^{3N}\). Define \(P_{\mathcal F}(\omega,Y,g) := \bigl(P_1(\omega,Y,z_1),\ldots,P_N(\omega,Y,z_N)\bigr)\), and define \(G_\nu(g):=G_\nu^{\rm one}(z_\nu)\). Finally set \(Y_{\mathcal F}:=\max_\nu Y_\nu, \delta_{\mathcal F}:=\min_\nu\delta_\nu, \tau_{\mathcal F}:=\max_\nu\tau_\nu\), and choose \(C_{\mathcal F}\) large enough to dominate each of the \(C_\nu\) from each application of Proposition~\ref{prop:poly-bg-gate-channel}. The rough bound \(G_\nu(g(t)) \le C_{\mathcal F}\) and \ref{FG.0} then follow from from the corresponding statements in each application of Proposition~\ref{prop:poly-bg-gate-channel}.

If \(Y(t)\ge Y_{\mathcal F}\), \(Y\) is absolutely continuous, and \(|Y'(t)|\le1+Y(t)^{3/2}\), then \ref{G.1}, \ref{G.2}, and \ref{G.3} of Proposition~\ref{prop:poly-bg-gate-channel} apply to each gate on the list. Since \(t\ge\tau_{\mathcal F}\) implies \(t\ge\tau_\nu\) for each \(\nu\), the conclusions \ref{FG.1} and \ref{FG.2} follow.

It remains to prove \ref{FG.3}. Fix \(T>0\), and assume \(\vartheta(t)\bmod1\in J_\nu^{\rm off}\) for \(0\le t\le T,\ 1\le\nu\le N\). For each \(\nu\), applying \ref{G.3} of
Proposition~\ref{prop:poly-bg-gate-channel} to the \(\nu\)-th gate gives
\[
\int_0^T G_\nu(g(t))\,dt
\le
C_{\nu,T}\underline Y_T^{-1}.
\]
Summing over \(\nu=1,\ldots,N\), and enlarging \(C_{\mathcal F,T}\) once, gives
\[
\int_0^T\sum_{\nu=1}^N G_\nu(g(t))\,dt
\le
C_{\mathcal F,T}\underline Y_T^{-1}.
\]
This proves \ref{FG.3}.
\end{proof}

\subsection{Dynamical components of the computation of one step of \(M\)}
This section describes all of the components necessary to robustly and dynamically simulate a single step of $M$. As discussed in the Overview, this entails replacing every non-polynomial component of the one-step map \(f_M\) from Theorem~\ref{thm1} with a system of polynomial ODEs. These components are the following: the \(\sigma\) error-correcting function (replaced with a system of polynomial ODEs in Proposition~\ref{prop:app-sigma-block}), iterates of the \(\sigma\) error-correcting function (replaced with a system of polynomial ODEs in Proposition~\ref{prop:app-sigma-chain}), the symbol-reading function \(\Omega_M\) (replaced with a system of polynomial ODEs in Proposition~\ref{prop:app-omega-readouts}), and the head-move-direction-selecting functions \(H_1, H_2\) (replaced with a single system of polynomial ODEs in Proposition~\ref{prop:app-selector-block}).

Each of these Propositions must prove several things. First, they must prove that solutions to the given system of polynomial ODEs are bounded in magnitude over the course of a computational cycle. Second, they must prove that solutions to the given system of polynomial ODEs accurately compute the non-polynomial function that the system is designed to replace (for example, that solutions to the system replacing the error-correcting function \(\sigma\) indeed approximate, in one coordinate, the value \(\sigma(x)\) at a specified time in the computational cycle). Third, they must prove that solutions to the given system return to a specified reset value by the midpoint of the computational cycle, and remain close to that reset value for the duration of the second half-cycle.

\subsubsection{Dynamical computation of \(\sigma(x)\)}

\begin{figure}
  \centering
\def\xT{0.000}
\def\xS{0.500}
\def\xTp{1.000}

\def\xIworkL{0.105}
\def\xIworkR{0.335}
\def\xJcmpL{0.160}
\def\xJcmpR{0.250}
\def\xIholdL{0.272}
\def\xIholdR{0.335}
\def\xJrstL{0.365}
\def\xJrstR{0.470}
\def\xJrstonL{0.382}
\def\xJrstonR{0.452}

\def\yAxis{0.00}
\def\yBar{-1.10}
\def\barH{0.82}
\def\gateInset{0.18}
\def\gateH{0.46}

\resizebox{\textwidth}{!}{%
  \begin{tikzpicture}[x=20cm,y=1.0cm,>=Latex]
\draw[very thick] (\xT,\yAxis) -- (\xTp,\yAxis);
\foreach \x/\lab in {
 \xT/{$0$},
 \xS/{$\frac12$},
 \xTp/{$1$}
}{
 \draw[very thick] (\x,0.11) -- (\x,-0.11);
 \node[above=2pt,font=\normalsize] at (\x,0.11) {\lab};
}
\node[above=3pt,font=\small] at (0.25,0.16) {First half-cycle};
\node[above=3pt,font=\small] at (0.75,0.16) {Second half-cycle};
\node[anchor=east,font=\normalsize] at (-0.035,\yAxis) {Internal time};

\node[anchor=east,font=\normalsize,align=right,text width=2.9cm]
 at (-0.035,{\yBar+0.41}) {Intervals and gates};

\fill[barbg] (\xT,\yBar) rectangle (\xTp,{\yBar+\barH});
\draw[line width=0.45pt] (\xT,\yBar) rectangle (\xTp,{\yBar+\barH});

\fill[wrkcol]  (\xIworkL,\yBar) rectangle (\xIworkR,{\yBar+\barH});
\fill[cmpcol]  (\xJcmpL, \yBar) rectangle (\xJcmpR, {\yBar+\barH});
\fill[holdcol] (\xIholdL,\yBar) rectangle (\xIholdR,{\yBar+\barH});
\fill[rstcol]  (\xJrstL, \yBar) rectangle (\xJrstR, {\yBar+\barH});
\fill[rstoncol] (\xJrstonL,\yBar) rectangle (\xJrstonR,{\yBar+\barH});

\draw[line width=0.45pt] (\xT,\yBar) rectangle (\xTp,{\yBar+\barH});

\fill[gatecmp] (\xJcmpL,{\yBar+\gateInset}) rectangle (\xJcmpR,{\yBar+\gateInset+\gateH});
\draw[line width=0.40pt] (\xJcmpL,{\yBar+\gateInset}) rectangle (\xJcmpR,{\yBar+\gateInset+\gateH});
\node[font=\footnotesize,align=center] at ({(\xJcmpL+\xJcmpR)/2},{\yBar+\gateInset+\gateH/2})
 {$g_{\sigma}^{\mathrm{cmp}}$};

\fill[gaterst] (\xJrstonL,{\yBar+\gateInset}) rectangle (\xJrstonR,{\yBar+\gateInset+\gateH});
\draw[line width=0.40pt] (\xJrstonL,{\yBar+\gateInset}) rectangle (\xJrstonR,{\yBar+\gateInset+\gateH});
\node[font=\footnotesize,align=center] at ({(\xJrstonL+\xJrstonR)/2},{\yBar+\gateInset+\gateH/2})
 {$g_{\sigma}^{\mathrm{rst}}$};

\bracebelow{\xJcmpL}{\xJcmpR}{\yBar-0.06}{$J_{\sigma}^{\mathrm{cmp}}$}
\bracebelow{\xJrstonL}{\xJrstonR}{\yBar-0.06}{$J_{\sigma}^{\mathrm{rst,on}}$}
\bracebelow{\xIholdL}{\xIholdR}{\yBar-0.06}{$I_{\sigma}^{\mathrm{hold}}$}
\bracebelow{\xIworkL}{\xIworkR}{\yBar-0.84}{$I_{\sigma}^{\mathrm{work}}$}
\bracebelow{\xJrstL}{\xJrstR}{\yBar-1.23}{$J_{\sigma}^{\mathrm{rst}}$}

\end{tikzpicture}%
  }
\caption{Proposition~\ref{prop:app-sigma-block} describes a system of polynomial ODEs designed to compute \(\sigma(x)\) during the first half of a computational cycle, and then reset themselves. On the interval \(I_\sigma^{\rm work}\), we assume that the input \(s(t)\approx s_*\) is approximately static. On the subinterval \(J_\sigma^{\rm cmp}\), a gate \(g_\sigma^{\rm cmp}\) drives the system to compute an approximation to \(\sigma(s_*)\). On the subsequent subinterval \(I_\sigma^{\rm hold}\), the output of this computation is held approximately static. On a later interval \(J_\sigma^{\rm rst,on}\), the gate \(g_\sigma^{\rm rst}\) drives the system to its reset value \(u_\sigma \approx (0,0,1)\) (with a small buffer provided by the larger interval \(J_\sigma^{\rm rst}\)).}
\label{fig:sigma-block}
\end{figure}
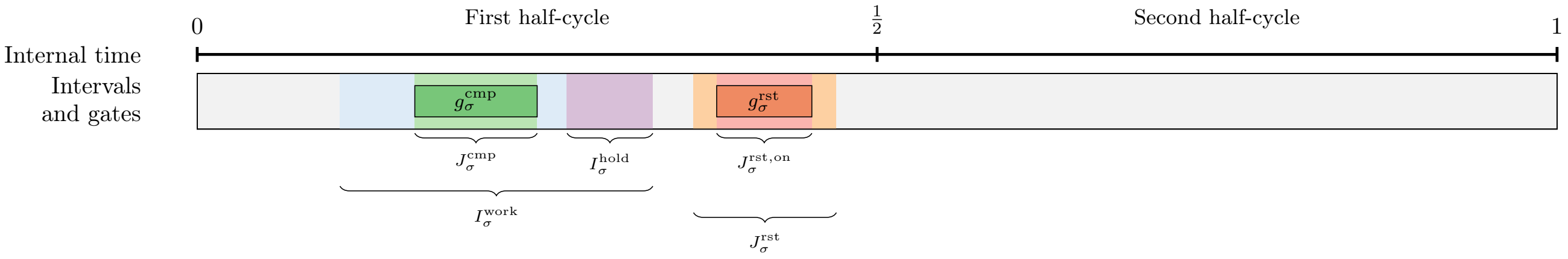

We begin with the system of polynomial ODEs which replaces the error-correcting function \(\sigma(x)=x-0.2\sin(2\pi x)\). The proposition below constructs one \(\sigma\)-block. Its input is a time-dependent scalar \(s(t)\), and its solution is written as \(u_\sigma=(x_h,q_1,q_2)\). These ODEs have terms which dynamically compute an approximation to \(\sigma\), and terms which reset the system, each of which must be driven by gates on specified intervals. On a compute interval \(J_\sigma^{\rm cmp}\) (see Figure~\ref{fig:sigma-block}), \(x_h\) is driven toward \(s(t)\), while \(q_1,q_2\) are driven toward \(\sin(2\pi x_h)\) and \(\cos(2\pi x_h)\) respectively. The output is the scalar \(\Sigma_\sigma=x_h-0.2q_1\), which is close to \(\sigma(s_*)\) as long as \(s(t) \approx s_*\) on a larger interval \(I_\sigma^{\rm work}\) containing \(J_\sigma^{\rm cmp}\). When \(s_*\in\Z\) and the input remains within a distance \(\rho<1/4\) of \(s_*\), the dynamic computation preserves the \(\sigma\) function's error-contraction
\[
|\sigma(s(t))-s_*|\le (0.4\pi-1)\rho,
\]
up to the additional errors contributed by the dynamics themselves. The state {\(u_\sigma\)} is held approximately static over a subsequent interval {\(I_\sigma^{\rm hold}\)}, when its output may be used by other computations, after which the gate driving this computation is turned off. Finally, a gate driving the reset of the system is turned on during an interval \(J_\sigma^{\rm rst}\) and drives the system to its reset value on a smaller subinterval \(J_\sigma^{\rm rst,on}\).

The proof first establishes rough bounds on \(u_\sigma\) assuming only rough bounds on the gates used in the given ODEs. It then proves that \(\Sigma_\sigma(t) \approx \sigma(s_*)\) on \(I_\sigma^{\rm hold}\), and, when \(s_*\in\Z\), multiplies the error in the input by a factor \(0.4\pi-1\). Finally, it proves that \(u_\sigma \approx (0,0,1)\) by the midpoint \(S_j^\vartheta\), and that after \(S_j^\vartheta\), the derivatives \(u_\sigma'\) are small.

\begin{proposition}[Dynamical computation of \(\sigma(x)\)]
\label{prop:app-sigma-block}
Fix compact internal time intervals \(J_{\sigma}^{\mathrm{cmp}}\subset \Int I_{\sigma}^{\mathrm{work}}\), \(I_{\sigma}^{\mathrm{hold}}\subset I_{\sigma}^{\mathrm{work}}\), \(\max J_{\sigma}^{\mathrm{cmp}}<\min I_{\sigma}^{\mathrm{hold}}\), and \(J_{\sigma}^{\mathrm{rst,on}}\subset \Int J_{\sigma}^{\mathrm{rst}}\), where \(\max I_{\sigma}^{\mathrm{work}} < \min J_{\sigma}^{\mathrm{rst}} < \max J_{\sigma}^{\mathrm{rst}} < \frac{1}{2}\). 

Then for every desired output error \(\bar\chi_{\sigma}^{\mathrm{out}}>0\), there exists a radius \(r_\sigma^0(\bar\chi_{\sigma}^{\mathrm{out}})>0\) such that, for every fixed \(C_{\mathcal F}\ge1\) and every desired reset error \(\bar\chi_{\sigma}^{\mathrm{rst}}>0\), there exist constants \(A_{\sigma}\ge 1, C_\sigma>1, 0<\delta_{\sigma}\le 1\) and a polynomial vector field \(P_{\sigma}:\R\times \R^2\times\R^{3}\to\R^{3}\) which can be chosen so that the following properties hold.

Let \(j\in\N\), let \(M_{\sigma}\ge 1\) be a number, and let \(s:[T_j^\vartheta,T_{j+1}^\vartheta]\to\R\) be continuous. Let \(g_{\sigma}^{\mathrm{cmp}},g_{\sigma}^{\mathrm{rst}}:[T_j^\vartheta,T_{j+1}^\vartheta]\to[0,\infty)\) be measurable. Let \(0\le \delta\le\delta_\sigma\), let \(e_{\sigma}\) be measurable with \(\|e_{\sigma}\|_{L^\infty([T_j^\vartheta,T_{j+1}^\vartheta])}\le \delta\), and let \(u_{\sigma}\) solve
\[
u_{\sigma}'(t)=P_{\sigma}\bigl(s(t),g_{\sigma}^{\mathrm{cmp}}(t),g_{\sigma}^{\mathrm{rst}}(t),u_{\sigma}(t)\bigr)+e_{\sigma}(t).
\]
Write \(u_{\sigma}=(x_h,q_1,q_2)\) and \(\Sigma_\sigma(t):=x_h(t)-0.2q_1(t)\).

Assume
\begin{equation}
\|u_{\sigma}(T_j^\vartheta)-(0,0,1)\|
\le r_{\sigma}^0(\bar\chi_{\sigma}^{\mathrm{out}}).
\label{hyp:sigma-initial-state}
\end{equation}
If
\begin{equation}
|s(t)|\le M_{\sigma}
\qquad (t\in[T_j^\vartheta,T_{j+1}^\vartheta])
\label{hyp:sigma-full-input}
\end{equation}
and
\begin{equation}
0\le g_{\sigma}^{\mathrm{cmp}}(t),\ g_{\sigma}^{\mathrm{rst}}(t)\le C_{\mathcal F}
\qquad (t\in[T_j^\vartheta,T_{j+1}^\vartheta]),
\label{hyp:sigma-bounded-gates}
\end{equation}
then one has \begin{align}
\max_{t\in[T_j^\vartheta,T_{j+1}^\vartheta]}\|u_{\sigma}(t)\|
\le C_\sigma M_{\sigma},
\label{SB3}
\end{align}
\begin{align}
\max_{t\in[T_j^\vartheta,T_{j+1}^\vartheta]}
\bigl(|q_1(t)|+|q_2(t)|\bigr)
\le C_\sigma,
\label{SB4}
\end{align}
\begin{align}
\max_{t\in[T_j^\vartheta,T_{j+1}^\vartheta]}
|\Sigma_\sigma(t)|
\le C_\sigma M_{\sigma}.
\label{SB5}
\end{align}

Now assume both \eqref{hyp:sigma-bounded-gates} and that \begin{equation} 
|s(t)|\le M_{\sigma}
\qquad (t\in[T_j^\vartheta,S_j^\vartheta]).
\label{hyp:sigma-first-half-input}
\end{equation}
Suppose also that there exist \(s_*\in\R\) and \(\rho\ge0\) such that
\begin{equation}
\max_{t\in I_{\sigma}^{\mathrm{work},\vartheta}(j)}|s(t)-s_*|\le \rho.
\label{hyp:sigma-input-close}
\end{equation}
Assume further that the gates satisfy
\begin{equation}
\begin{gathered}
g_{\sigma}^{\mathrm{cmp}}(t)\ge \frac{9}{10}
\qquad (t\in J_{\sigma}^{\mathrm{cmp},\vartheta}(j)),\\
g_{\sigma}^{\mathrm{rst}}(t)\le \frac{1}{A_{\sigma}M_{\sigma}^4}
\qquad (t\in I_{\sigma}^{\mathrm{work},\vartheta}(j)),\\
g_{\sigma}^{\mathrm{rst}}(t)\ge \frac{9}{10}
\qquad (t\in J_{\sigma}^{\mathrm{rst,on},\vartheta}(j)),\\
g_{\sigma}^{\mathrm{cmp}}(t)\le \frac{1}{A_{\sigma}M_{\sigma}^4}
\qquad (t\in J_{\sigma}^{\mathrm{rst},\vartheta}(j)),\\
g_{\sigma}^{\mathrm{cmp}}(t)+g_{\sigma}^{\mathrm{rst}}(t)
\le \frac{1}{A_{\sigma}M_{\sigma}^4}
\qquad
\bigl(t\in [T_j^\vartheta,S_j^\vartheta]\setminus
(I_{\sigma}^{\mathrm{work},\vartheta}(j)\cup J_{\sigma}^{\mathrm{rst},\vartheta}(j))\bigr).
\end{gathered}
\label{hyp:sigma-accurate-gates}
\end{equation}
One then additionally has, for every \(t\in I_{\sigma}^{\mathrm{hold},\vartheta}(j)\), \begin{align}
|q_1(t)-\sin(2\pi s_*)|
+
|q_2(t)-\cos(2\pi s_*)|
\le
\bar\chi_{\sigma}^{\mathrm{out}}+C_\sigma(\rho+\delta),
\label{SB1}
\end{align}
and if, in addition, \(s_*\in\Z\) and \(\rho+\bar\chi_{\sigma}^{\mathrm{out}}+C_\sigma\delta\le\frac14\), then \begin{align}
|\Sigma_\sigma(t)-s_*|
\le
(0.4\pi-1)\rho+\bar\chi_{\sigma}^{\mathrm{out}}+C_\sigma\delta.
\label{SB1.5}
\end{align}
Next, at the midpoint, \begin{align}
\|u_{\sigma}(S_j^\vartheta)-(0,0,1)\|
\le \bar\chi_{\sigma}^{\mathrm{rst}}+C_\sigma\delta.
\label{SB2}
\end{align}
Furthermore, on the whole second half-cycle, writing \(M_{\sigma,2}(t):= 1+\max_{\tau\in[S_j^\vartheta,t]} |s(\tau)|\), one has \begin{align}
|x_h(t)|+|q_1(t)|+|q_2(t)|+|\Sigma_\sigma(t)|
\le
C_\sigma M_{\sigma,2}(t) \qquad (t\in J_2^\vartheta(j))
\label{SB6}
\end{align}
If, moreover, \(Y:[\max J_{\sigma}^{\mathrm{rst},\vartheta}(j),T_{j+1}^{\vartheta}]\to[1,\infty)\) is given and \begin{equation}
\label{hyp:sigma-after-reset-gates}
g_{\sigma}^{\mathrm{cmp}}(t)+g_{\sigma}^{\mathrm{rst}}(t)\le Y(t)^{-4}
\qquad
\bigl(t\in[\max J_{\sigma}^{\mathrm{rst},\vartheta}(j),T_{j+1}^\vartheta]\bigr).
\end{equation}
then one additionally has \begin{align}
\|u_{\sigma}'(t)\|
\le C_\sigma\Bigl(M_{\sigma,2}(t)^3Y(t)^{-4}+\delta\Bigr)
\qquad (\text{for a.e. } t\in J_2^\vartheta(j)).
\label{SB7}
\end{align}
\end{proposition}

\begin{proof}
Recall that we write \(u_{\sigma}=(x_h,q_1,q_2)\). The variable \(x_h\) is driven to copy the input \(s\). The variables \(q_1,q_2\) track \(\sin(2\pi x_h), \cos(2\pi x_h)\) respectively. The final readout \(\Sigma_\sigma(t)=x_h(t)-0.2q_1(t)\) therefore approximates \(x_h-0.2\sin(2\pi x_h)\), and, when \(x_h\approx s_*\), this is \(\sigma(s_*)\).

The positive constants \(\Lambda_{\sigma}^{\mathrm{cp}}, \Lambda_{\sigma}^{\mathrm{rst}}, \Lambda_{\sigma}^{q}\) are chosen now, large enough for all the inequalities below. For convenience, define
\[
F_h
:=
\Lambda_{\sigma}^{\mathrm{cp}}g_{\sigma}^{\mathrm{cmp}}(s-x_h)^3
-
\Lambda_{\sigma}^{\mathrm{rst}}g_{\sigma}^{\mathrm{rst}}x_h^3.
\]
The polynomial vector field \(P_{\sigma}\) is
\[
P_\sigma=
\begin{pmatrix}
F_h\\
2\pi q_2F_h-\Lambda_{\sigma}^qg_{\sigma}^{\mathrm{rst}}q_1^3\\
-2\pi q_1F_h-\Lambda_{\sigma}^qg_{\sigma}^{\mathrm{rst}}(q_2-1)^3
\end{pmatrix}.
\]
The differential equations including perturbations are
\[
x_h'=F_h+\xi_h,
\]
\[
q_1'=2\pi q_2F_h-\Lambda_{\sigma}^qg_{\sigma}^{\mathrm{rst}}q_1^3+\xi_1,
\]
\[
q_2'=-2\pi q_1F_h-\Lambda_{\sigma}^qg_{\sigma}^{\mathrm{rst}}(q_2-1)^3+\xi_2,
\]
where \(e_{\sigma}=(\xi_h,\xi_1,\xi_2)\) and \(|\xi_h(t)|,|\xi_1(t)|,|\xi_2(t)| \le \delta\).

\medskip
\noindent\textbf{Rough bounds.}
Assume \eqref{hyp:sigma-full-input}, \eqref{hyp:sigma-bounded-gates},
and \eqref{hyp:sigma-initial-state}.
We choose \(r_{\sigma}^0(\bar\chi_\sigma^{\mathrm{out}})\le1\). Then initially
\[
|x_h(T_j^\vartheta)|\le1,
\qquad
|q_1(T_j^\vartheta)|\le1,
\qquad
|q_2(T_j^\vartheta)-1|\le1.
\]

We first bound \(x_h\). Let \(T_{\max}^{\mathrm{cyc}}\) be a fixed upper bound for the length of one clock cycle. Such a bound exists because the speed of the internal time satisfies \(\frac12\le \vartheta'(t)\le\frac32\), so a internal time interval of length \(1\) has physical length at most \(2\). Thus we may take \(T_{\max}^{\mathrm{cyc}}=2\).

Set \(W_\sigma:=M_\sigma+2+2T_{\max}^{\mathrm{cyc}}\delta_\sigma\). We claim that \begin{align}
|x_h(t)|\le W_\sigma
\qquad(t\in[T_j^\vartheta,T_{j+1}^\vartheta]).
\label{SB.s1}    
\end{align}
At the initial time $t = T_j^\vartheta$, clearly $|x_h(T_j^\vartheta)|\leq 1$ implies that \(x_h(T_j^\vartheta)\in[-W_\sigma,W_\sigma]\). Now suppose that \(x_h(t)\ge M_\sigma+2\). Since \(|s(t)|\le M_\sigma\), we have \(s(t)-x_h(t)\le -2\), and therefore
\[
\Lambda_\sigma^{\mathrm{cp}} g_\sigma^{\mathrm{cmp}}(t)(s(t) - x_h(t))^3 \le 0.
\]
Also, \(-\Lambda_\sigma^{\mathrm{rst}}g_\sigma^{\mathrm{rst}}(t)x_h(t)^3\le0\). Thus, for a.e. such \(t\),
\[
x_h'(t)\le \xi_h(t)\le \delta.
\]
Similarly, if \(x_h(t)\le -M_\sigma-2\), then \(s(t)-x_h(t)\ge 2\), so a similar argument as above implies that for a.e. such \(t\),
\[
x_h'(t)\ge \xi_h(t)\ge -\delta.
\]

The inequalities \(x_h'(t) \le \delta\), \(x_h'(t) \ge - \delta\) imply that once \(x_h\) is outside the strip \([-M_\sigma-2,M_\sigma+2]\), it can move farther outward only at speed at most \(\delta\). Since the whole cycle has length at most \(T_{\max}^{\mathrm{cyc}}\), and \(\delta\le\delta_\sigma\), this gives
\[
x_h(t)\le M_\sigma+2+T_{\max}^{\mathrm{cyc}}\delta_\sigma
\]
on the upper side and
\[
x_h(t)\ge -M_\sigma-2-T_{\max}^{\mathrm{cyc}}\delta_\sigma
\]
on the lower side. Therefore \(|x_h(t)|\le W_\sigma\le C M_\sigma\) holds for \(t\in[T_j^\vartheta,T_{j+1}^\vartheta]\), which is \ref{SB.s1}.

Next consider the variables \(q_1,q_2\). Let
\[
E_q(t):=q_1(t)^2+q_2(t)^2.
\]
For a.e. \(t\), differentiating gives \(\frac{d}{dt}E_q = 2q_1 q_1' + 2q_2 q_2'\). The terms involving \(F_h\) cancel exactly: \(2q_1(2\pi q_2F_h)+2q_2(-2\pi q_1F_h)=0\). Therefore
\[
\frac{d}{dt}E_q
=
-2\Lambda_{\sigma}^{q}g_{\sigma}^{\mathrm{rst}}q_1^4
-2\Lambda_{\sigma}^{q}g_{\sigma}^{\mathrm{rst}}q_2(q_2-1)^3
+2q_1\xi_1+2q_2\xi_2.
\]
The polynomial \(q_2(q_2-1)^3\) is bounded below on \(\R\). Indeed, \(q_2(q_2-1)^3\ge -C\) for some constant \(C\). Also (by the simple inequality $2|x|\leq 1+x^2$),
\[
2|q_1\|\xi_1|+2|q_2\|\xi_2|
\le C\delta(1+E_q)
\le C(1+E_q),
\]
since \(\delta\le1\). Thus
\[
\frac{d}{dt}E_q(t)
\le
C_1(1+E_q(t))
\qquad\text{for a.e. }t.
\]
Since \(E_q(T_j^\vartheta)\le C_2\) for some other $C_2$ (because the $q_1$ and $q_2$ are close to their reset values), Gronwall's inequality on the bounded cycle interval gives
\[
1+E_q(t) \leq (1+E_q(T_j^\vartheta))e^{C_1 T_{\max}^{\mathrm{cyc}}}\leq C_2
\]
after increasing $C_2$, and therefore \begin{align}
|q_1(t)|+|q_2(t)| \le \sqrt{2E_q(t)}\le C_\sigma
\qquad
(t\in[T_j^\vartheta,T_{j+1}^\vartheta]).
\label{SB.s2}    
\end{align}
This proves \ref{SB4}. Combining \ref{SB.s1} and \ref{SB.s2} gives
\[
|\Sigma_\sigma(t)|
=
|x_h(t)-0.2q_1(t)|
\le
C_\sigma M_{\sigma},
\]
which is \ref{SB5}. Finally, \ref{SB.s1} and \ref{SB.s2}
also give
\[
\max_{t\in[T_j^\vartheta,T_{j+1}^\vartheta]}\|u_{\sigma}(t)\|
\le
C_\sigma M_\sigma,
\]
after enlarging \(C_\sigma\). This proves \ref{SB3}. Note that the same argument, stopped at \(S_j^\vartheta\) instead of \(T_{j+1}^\vartheta\), and using \eqref{hyp:sigma-first-half-input} and \eqref{hyp:sigma-bounded-gates},
proves that \begin{equation}
\label{eq:sigma-first-half-bound}
\max_{t\in[T_j^\vartheta,S_j^\vartheta]}\|u_{\sigma}(t)\|
+
\max_{t\in[T_j^\vartheta,S_j^\vartheta]}|\Sigma_{\sigma}(t)|
\le C_\sigma M_{\sigma}.
\end{equation}

\medskip
\noindent\textbf{Accuracy bounds.}
Assume now the additional accuracy hypotheses \ref{hyp:sigma-first-half-input}, \ref{hyp:sigma-input-close}, \ref{hyp:sigma-accurate-gates}: in particular, let \(s_*\in\R\), \(\rho\ge0\) satisfy \(\max_{t\in I_{\sigma}^{\mathrm{work},\vartheta}(j)}|s(t)-s_*| \le\rho\).

We first prove that \(x_h\) is close to \(s_*\) on
\(I_{\sigma}^{\mathrm{hold},\vartheta}(j)\). On \(I_{\sigma}^{\mathrm{work},\vartheta}(j)\), the reset gate is small: \(g_{\sigma}^{\mathrm{rst}}(t) \le \frac{1}{A_{\sigma}M_{\sigma}^4}\).
By \eqref{hyp:sigma-first-half-input} and \eqref{eq:sigma-first-half-bound}, \(|x_h(t)|\le C_0M_\sigma \) on \(t\in[T_j^\vartheta,S_j^\vartheta]\), and we have
\[
\left|
\Lambda_\sigma^{\mathrm{rst}}
g_\sigma^{\mathrm{rst}}(t)x_h(t)^3
\right|
\le
\frac{\Lambda_\sigma^{\mathrm{rst}} C_0^3}{A_\sigma M_\sigma}
\le
\frac{C}{A_\sigma}.
\]
Thus, writing \(y(t):=x_h(t)-s_*\), we have on \(I_{\sigma}^{\mathrm{work},\vartheta}(j)\) that 
\[
y' =
\Lambda_{\sigma}^{\mathrm{cp}}g_{\sigma}^{\mathrm{cmp}}(t)
\bigl(s(t)-s_*-y\bigr)^3 + R_h,
\]
where $R_h(t) = -\Lambda_\sigma^{\mathrm{rst}} g_\sigma^{\mathrm{rst}}(t)x_h(t)^3 + \xi_h(t)$ and  \(|R_h(t)|\le \frac{C}{A_{\sigma}}+\delta\).

On the compute interval \(J_{\sigma}^{\mathrm{cmp},\vartheta}(j)\), \(g_{\sigma}^{\mathrm{cmp}}(t)\ge\frac9{10}\). Also, on the whole work interval, \(|s(t)-s_*|\le \rho\). Therefore, for a.e. \(t\in J_{\sigma}^{\mathrm{cmp},\vartheta}(j)\),
\[
y'(t)
\le
-\frac9{10}\Lambda_\sigma^{\mathrm{cp}}(y(t)-\rho)^3
+
\frac{C}{A_\sigma}+\delta
\qquad
\text{whenever }y(t)\ge\rho,
\]
and
\[
y'(t)
\ge
\frac9{10}\Lambda_\sigma^{\mathrm{cp}}(-y(t)-\rho)^3
-
\frac{C}{A_\sigma}-\delta
\qquad
\text{whenever }y(t)\le-\rho.
\]
If the perturbation is small enough, this has a simple solution. In particular, if we choose \(A_\sigma\) large enough and \(\delta_\sigma\) small enough that
\[
\frac{C}{A_\sigma}+\delta
\le
\frac9{20}\Lambda_\sigma^{\mathrm{cp}}
\left(\frac{\bar\chi_{\sigma}^{\mathrm{out}}}{40}\right)^3
\qquad
(0\le\delta\le\delta_\sigma),
\]
then whenever \(y(t)\ge
\rho+\frac{\bar\chi_{\sigma}^{\mathrm{out}}}{40}\), we have
\[
y'(t)
\le
-\frac9{20}\Lambda_\sigma^{\mathrm{cp}}(y(t)-\rho)^3,
\]
in which case we may write
\[
\frac{d}{dt}\frac{1}{(y(t)-\rho)^2}
=
-\frac{2y'(t)}{(y(t)-\rho)^3}
\ge
\frac9{10}\Lambda_\sigma^{\mathrm{cp}}.
\]
Integrating, we see that one may force \(y(t)-\rho\) towards zero arbitrarily fast simply by increasing \(\Lambda_\sigma^{\mathrm{cp}}\) (the bound doesn't depend on the initial value of \(y\)). The same calculation applied to \(-y\) holds whenever \(y(t)\le
-\rho-\frac{\bar\chi_{\sigma}^{\mathrm{out}}}{40}\). 
Since \(J_{\sigma}^{\mathrm{cmp},\vartheta}(j)\) has a fixed positive lower bound on its length, we may simply choose \(\Lambda_\sigma^{\mathrm{cp}}\) large enough that \(|y(t)|\) sinks below our desired error by the end of the elapsed time of \(J_{\sigma}^{\mathrm{cmp},\vartheta}(j)\): that is, 
\[
|y(t)|
\le
\rho+\frac{\bar\chi_{\sigma}^{\mathrm{out}}}{40}
\]
by the end of \(J_{\sigma}^{\mathrm{cmp},\vartheta}(j)\).

Between the end of \(J_{\sigma}^{\mathrm{cmp},\vartheta}(j)\) and the end of \(I_{\sigma}^{\mathrm{hold},\vartheta}(j)\), \(|y(t)|\) may drift under the influence of the perturbation \(R_h\). Since \(|R_h(t)| \le C/A_\sigma + \delta\), we have, for every \(t\in I_{\sigma}^{\mathrm{hold},\vartheta}(j)\),
\[
|y(t)|
\le
\rho+\frac{\bar\chi_{\sigma}^{\mathrm{out}}}{40}
+
\frac{C}{A_\sigma}
+
C_\sigma\delta.
\]
Enlarging \(A_\sigma\) once more so that \(\frac{C}{A_\sigma}
\le
\frac{\bar\chi_{\sigma}^{\mathrm{out}}}{40}\), we finally obtain \begin{align}
|x_h(t)-s_*|
\le
\rho+\frac{\bar\chi_{\sigma}^{\mathrm{out}}}{20}
+
C_\sigma\delta
\qquad
(t\in I_{\sigma}^{\mathrm{hold},\vartheta}(j)).
\label{SB.a1}    
\end{align}

Having shown that $x_h$ can successfully copy the input $s_*$, define now the ideal sine-cosine pair which takes $x_h$ as its input:
\[
\bar q_1(t):=\sin(2\pi x_h(t)),
\qquad
\bar q_2(t):=\cos(2\pi x_h(t)).
\]
Set
\[
\eta_1:=q_1-\sin(2\pi x_h),
\qquad
\eta_2:=q_2-\cos(2\pi x_h),
\qquad
E_\eta:=\eta_1^2+\eta_2^2.
\]
At the reset state \( x_h=0, q_1=0, q_2=1, \) we have
\(
\eta_1=0, \eta_2=0, E_\eta=0.
\)
Since \(E_\eta\) is continuous in \((x_h,q_1,q_2)\), we may choose the distance of the initial state from its reset value \(r_\sigma^0(\bar\chi_\sigma^{\mathrm{out}})>0\) small enough that the error \(E_\eta(T_j^\vartheta)\) is as small as needed.

We compare the dynamics of \(q_1,q_2\) with those of the ideal system
\((\bar q_1,\bar q_2)\). Since
\[
\bar q_1'=2\pi \bar q_2 x_h',
\qquad
\bar q_2'=-2\pi \bar q_1 x_h',
\]
and \(x_h'=F_h+\xi_h\), we obtain
\[
\eta_1'
=
2\pi F_h\eta_2
-\Lambda_{\sigma}^qg_{\sigma}^{\mathrm{rst}}q_1^3
+
\xi_1
-
2\pi \bar q_2\xi_h,
\]
\[
\eta_2'
=
-2\pi F_h\eta_1
-\Lambda_{\sigma}^qg_{\sigma}^{\mathrm{rst}}(q_2-1)^3
+
\xi_2
+
2\pi \bar q_1\xi_h.
\]
Then for a.e. \(t\), \(\frac12E_\eta' = \eta_1\eta_1'+\eta_2\eta_2'\). The terms containing \(F_h\) cancel exactly: \(\eta_1(2\pi F_h\eta_2)+\eta_2(-2\pi F_h\eta_1)=0\), so that \[
\frac12E_\eta'
= -\Lambda_{\sigma}^qg_{\sigma}^{\mathrm{rst}}\eta_1 q_1^3-\Lambda_{\sigma}^qg_{\sigma}^{\mathrm{rst}}\eta_2 (q_2-1)^3
+
\eta_1\xi_1 +\eta_2\xi_2 -2\pi \eta_1 \bar q_2 \xi_h + 2\pi \eta_2 \bar q_1 \xi_h
\]
On the work interval, the reset gate satisfies \(g_{\sigma}^{\mathrm{rst}}\le \frac{1}{A_{\sigma}M_{\sigma}^4}\). The rough bounds \ref{SB.s2} on \(q_1,q_2\) imply \[
|-\Lambda_{\sigma}^qg_{\sigma}^{\mathrm{rst}}\eta_1 q_1^3-\Lambda_{\sigma}^qg_{\sigma}^{\mathrm{rst}}\eta_2 (q_2-1)^3| \le \frac{C}{A_\sigma} (|\eta_1| + |\eta_2|)
\]
Now using the perturbation bound $|\xi_i|\le \delta$, along with the fact that $|\eta_1| + |\eta_2| \le \sqrt{2E_\eta}$, as well as \(|\bar q_1|+|\bar q_2|\le 2\), we have overall that \(\frac12E_\eta'
\le
C A_{\sigma}^{-1}\sqrt{E_\eta}
+
C\delta\sqrt{E_\eta}\). Equivalently, for a.e. \(t\) with \(E_\eta(t)>0\),
\[
\frac{d}{dt}\sqrt{E_\eta(t)}
\le
C\left(\delta+\frac1{A_{\sigma}}\right).
\]
Now, integrating from the beginning of the work interval (denoted time $t_0$; note that the work interval has bounded length), we have \[
\sqrt{E_\eta(t)}
\le \sqrt{E_\eta(t_0)} + CT_{\max}^{\mathrm{cyc}}\left(\delta+\frac1{A_{\sigma}}\right)
\]
Note that before $I_\sigma^{\mathrm{work}}$, the gates are off, and so $\sqrt{E_\eta(t_0)} \le \sqrt{E_\eta(T_j^\vartheta)}+C(A_\sigma^{-1}+\delta)$. 
Now choose \(r_{\sigma}^0(\bar\chi_{\sigma}^{\mathrm{out}})\) small enough that
\(
\sqrt{E_\eta(T_j^\vartheta)}
\le
\bar\chi_\sigma^{\mathrm{out}}/100,
\)
and choose \(A_\sigma\) large enough that the total contribution of \(CA_\sigma^{-1}\) and \(CT_{\max}^{\mathrm{cyc}} A_\sigma^{-1}\) is at most \(\bar\chi_\sigma^{\mathrm{out}}/100\).
Then
\[
\sqrt{E_\eta(t)}
\le
\frac{\bar\chi_\sigma^{\mathrm{out}}}{50}+C\delta
\]
Finally, again using $|\eta_1| + |\eta_2| \le \sqrt{2E_\eta}$, and also using that \(\sqrt2/50<1/20\), we have \begin{align}
|\eta_1(t)|+|\eta_2(t)|
\le
\frac{\bar\chi_{\sigma}^{\mathrm{out}}}{20}+C_\sigma\delta
\qquad(t\in I_{\sigma}^{\mathrm{hold},\vartheta}(j)).
\label{SB.a2}    
\end{align}

Now using the Lipschitz constants of sine and cosine, we have
\begin{align*}
  |q_1(t)-\sin(2\pi s_*)|+
|q_2(t)-\cos(2\pi s_*)|
&\le |\eta_1| + |\eta_2| + |\sin(2\pi x_h)-\sin(2\pi s_*)|+ |\cos(2\pi x_h)-\cos(2\pi s_*)|\\
&\le |\eta_1| + |\eta_2| + 4\pi |x_h-s_*|\\
&\le
\frac{\bar\chi_{\sigma}^{\mathrm{out}}}{20}
+
C_\sigma\delta
+
4\pi\left(
\rho+\frac{\bar\chi_{\sigma}^{\mathrm{out}}}{20} + C_\sigma \delta
\right)\\
&\le
\bar\chi_{\sigma}^{\mathrm{out}}+C_\sigma(\rho+\delta),
\end{align*}
for \(t\in I_{\sigma}^{\mathrm{hold},\vartheta}(j)\), where in the last two lines we used \ref{SB.a1} and \ref{SB.a2}, as well as the fact that \(1+4\pi<20\), and also enlarged \(C_\sigma\) to absorb a constant factor \(1+4\pi\). 

Suppose, in addition, that \(s_*\in\Z\) and \(\rho+\bar\chi_{\sigma}^{\mathrm{out}}+C_\sigma\delta\le\frac14\). We then have \(|x_h(t)-s_*|\le\frac14\). By Proposition~5 and Remark~6 of \cite{graca},
\[
|\sigma(x_h(t))-s_*|
\le
(0.4\pi-1)|x_h(t)-s_*|.
\]
Moreover, \(\Sigma_\sigma(t)-s_* = \sigma(x_h(t))-s_*-0.2\eta_1(t)\). Therefore, by \ref{SB.a1} and \ref{SB.a2},
\begin{align*}
|\Sigma_\sigma(t)-s_*|
&\le
(0.4\pi-1)
\left(
\rho+\frac{\bar\chi_{\sigma}^{\mathrm{out}}}{20}+C_\sigma\delta
\right)
+
0.2\left(
\frac{\bar\chi_{\sigma}^{\mathrm{out}}}{20}+C_\sigma\delta
\right)\\
&\le
(0.4\pi-1)\rho
+
\bar\chi_{\sigma}^{\mathrm{out}}
+
C_\sigma\delta.
\end{align*}
This proves \ref{SB1.5}.

\medskip
\noindent\textbf{Reset bounds.}
On \(J_{\sigma}^{\mathrm{rst,on},\vartheta}(j)\), the reset gate is large: \(g_{\sigma}^{\mathrm{rst}}\ge\frac9{10}\). On the larger reset interval \(J_{\sigma}^{\mathrm{rst},\vartheta}(j)\), the compute gate is small: \(g_{\sigma}^{\mathrm{cmp}}
\le
\frac{1}{A_{\sigma}M_{\sigma}^4}\). Thus, during the reset interval, the \(x_h\)-equation has the form
\[
x_h'
=
-\Lambda_{\sigma}^{\mathrm{rst}}g_{\sigma}^{\mathrm{rst}}x_h^3
+
E_{h,\mathrm{rst}},
\]
where \(|E_{h,\mathrm{rst}}|
\le
\frac{C}{A_{\sigma}}+\delta\). Much of the previous analysis of the dynamics of $x_h$ on the hold interval (leading to \ref{SB.a1}) now applies to the dynamics on the reset interval. The term \(-\Lambda_\sigma^{\mathrm{rst}}g_\sigma^{\mathrm{rst}}x_h^3\) drives \(x_h\) toward \(0\): when $x_h>0$, this term pushes $x_h$ down, and when $x_h < 0$, it pushes $x_h$ up. On the subinterval $J_{\sigma}^{\mathrm{rst,on}}$, the reset gate turns on: \(g_\sigma^{\mathrm{rst}}\ge9/10\). We then have \[
\frac{d}{dt}|x_h| \le -\frac{9}{10}\Lambda_{\sigma}^{\mathrm{rst}}|x_h|^3+\frac{C}{A_{\sigma}}+\delta
\]
Fix \(\varepsilon_q>0\), to be chosen sufficiently small below, and choose a small radius, $\alpha_x$, around zero, within which one wants $x_h$ to fall by the end of the subinterval \(J_{\sigma}^{\mathrm{rst,on},\vartheta}(j)\). Then choose $\Lambda_{\sigma}^{\mathrm{rst}}$ large enough that the equation \[
\frac{d}{dt}|x_h| = -\frac{9}{20}\Lambda_{\sigma}^{\mathrm{rst}}|x_h|^3
\]
yields $|x_h| <\alpha_x$ by the midpoint of \(J_{\sigma}^{\mathrm{rst,on},\vartheta}(j)\) (this is possible because \(J_{\sigma}^{\mathrm{rst,on},\vartheta}(j)\) has a fixed, bounded length, and because the equation $r' = -\kappa r^3$ has the solution $r(t) = r(0) / \sqrt{1+2\kappa r(0)^2 t}$, so that $r(t) \le 1/\sqrt{2\kappa t}$: therefore to ensure that $r(t) \le \alpha_x$ by time $T$, one need only choose $\kappa \ge 1/(2\alpha_x^2 T)$). By first choosing \(\alpha_x\) sufficiently small, we can make this choice of $\Lambda_{\sigma}^{\mathrm{rst}}$ while also requiring
\[
C_{\mathcal F}\Lambda_\sigma^{\mathrm{rst}}\alpha_x^3
\le
\frac{\varepsilon_q}{2}.
\]
In particular, this is possible because the lower bound on \(\Lambda_\sigma^{\mathrm{rst}}\) required above is proportional to \(\alpha_x^{-2}\), whereas the upper bound just written is proportional to \(\alpha_x^{-3}\). Now enlarge $A_\sigma$ and shrink $\delta_\sigma$ so that \[
\frac{C}{A_{\sigma}}+\delta \le \frac{9}{20}\Lambda_\sigma^{\mathrm{rst}}\alpha_x^3 \qquad (0<\delta<\delta_\sigma)
\]
With this choice, whenever $|x_h| \ge \alpha_x$, we have \[
\frac{d}{dt}|x_h| \le -\frac{9}{20}\Lambda_\sigma^{\mathrm{rst}} |x_h|^3
\] 
as desired, so that $|x_h|\le \alpha_x$ by the midpoint of \(J_{\sigma}^{\mathrm{rst,on},\vartheta}(j)\). At \(|x_h|=\alpha_x\), the same inequality points \(\frac{d}{dt}|x_h|\) toward the interval \([-\alpha_x,\alpha_x]\), so this bound remains valid throughout the second half of \(J_{\sigma}^{\mathrm{rst,on},\vartheta}(j)\). After the end of \(J_{\sigma}^{\mathrm{rst,on},\vartheta}(j)\), over the rest of the larger reset interval \(J_{\sigma}^{\mathrm{rst},\vartheta}(j)\), \(|x_h|\) can grow only by the accumulated error, which is bounded by \(
C\left(\frac{1}{A_\sigma} +\delta\right)\), so that over the rest of the interval \[
|x_h|
\le
\alpha_x+C\left(A_\sigma^{-1}+\delta\right).
\]
Then, finally, by the earlier choice of \(\alpha_x\), and by shrinking \(A_\sigma^{-1}\) small enough to be absorbed into \(\bar\chi_\sigma^{\mathrm{rst}}/3\), we can write that
\[
|x_h(t)|
\le
\frac{\bar\chi_{\sigma}^{\mathrm{rst}}}{3}+C_\sigma\delta
\]
by the end of the reset interval.

For \(q_1,q_2\), define \(E_{\rm rst} = q_1^2 + (q_2-1)^2\). Differentiating, we have \[
\frac{1}{2}E_{\rm rst}' = -\Lambda_\sigma^q g_{\sigma}^{\mathrm{rst}}(q_1^4 +(q_2-1)^4) + 2\pi q_1 F_h + q_1 \xi_1 + (q_2-1)\xi_2
\]
On the second half of \(J_\sigma^{\mathrm{rst,on},\vartheta}(j)\), we have \(|x_h|\le\alpha_x\). Hence the preceding choice gives
\[
\left|
\Lambda_{\sigma}^{\mathrm{rst}}g_{\sigma}^{\mathrm{rst}}x_h^3
\right|
\le
C_{\mathcal F}\Lambda_\sigma^{\mathrm{rst}}\alpha_x^3
\le
\frac{\varepsilon_q}{2}.
\]
The compute term of $F_h$, \(\Lambda_{\sigma}^{\mathrm{cp}}g_{\sigma}^{\mathrm{cmp}}(s-x_h)^3\), is bounded by \(C/A_\sigma\) because \(g_{\sigma}^{\mathrm{cmp}} \le \frac{1}{A_\sigma M_\sigma^4}\). Enlarging \(A_\sigma\) so that \(\frac{C}{A_\sigma}\le\frac{\varepsilon_q}{2}\), we obtain \(|F_h|\le\varepsilon_q\) throughout the second half of the reset-on interval. Note as well that the last two terms of $\frac{1}{2}E_{\rm rst}'$ are bounded by $C\delta \sqrt{E_{\rm rst}}$.

Now let $r_q = \sqrt{E_{\rm rst}}$. Using the fact that \(q_1^4 + (q_2-1)^4 \ge \frac{1}{2}r_q^4\), we have, on the second half of \(J_\sigma^{\mathrm{rst,on},\vartheta}(j)\), \[
r_q' \le -c \Lambda_\sigma^q r_q^3 + C(\varepsilon_q+\delta)
\]
for some fixed $c>0$. Fix some target $\alpha_q>0$ sufficiently small to be used below, choose \(\Lambda_\sigma^q\) large enough that \(C\varepsilon_q \le \frac{c}{4}\Lambda_\sigma^q\alpha_q^3\), and shrink \(\delta_\sigma\) so that \(C\delta
\le
\frac{c}{4}\Lambda_\sigma^q\alpha_q^3\) (recalling that \(0\le\delta\le\delta_\sigma\)). Then, whenever \(r_q\ge\alpha_q\), \(C(\varepsilon_q+\delta)
\le
\frac{c}{2}\Lambda_\sigma^q r_q^3\), so
\[
r_q'
\le
-\frac{c}{2}\Lambda_\sigma^q r_q^3.
\]
Enlarge \(\Lambda_\sigma^q\) further, if necessary, so that this inequality yields \(r_q\le\alpha_q\) by the end of the second half of \(J_\sigma^{\mathrm{rst,on},\vartheta}(j)\). Then, as above, over the rest of the larger reset interval, $r_q$ can grow only by the accumulated error, which is bounded by $C(\varepsilon_q + A_\sigma^{-1} + \delta)$, so that, by our earlier choices of \(\alpha_q\) and \(\varepsilon_q\), and after enlarging \(A_\sigma\) if necessary,
\[
|q_1|+|q_2-1|
\le
\frac{\bar\chi_\sigma^{\mathrm{rst}}}{3}+C_\sigma\delta
\]
by the end of the reset interval.

Since the reset interval ends before the midpoint $S_j^\vartheta$, we still need to show that the coordinates $u_\sigma$ don't drift too far during the time between the end of the reset interval and the midpoint. Since \[
g_{\sigma}^{\mathrm{cmp}}(t)+g_{\sigma}^{\mathrm{rst}}(t)
\le \frac{1}{A_{\sigma}M_{\sigma}^4}
\]
during this intervening period (which has fixed, bounded length), the coordinates are bounded by \(\|u_\sigma'\| \le C(A_\sigma^{-1} + \delta)\) so the value of \(u_\sigma\) changes at most by \(C(A_\sigma^{-1}+\delta)\) for some \(C\). Enlarging \(A_\sigma\) so that the contribution proportional to \(A_\sigma^{-1}\) is at most \(\bar\chi_\sigma^{\mathrm{rst}}/3\), and increasing \(C_\sigma\) to collect the terms proportional to \(\delta\), we have:
\[
\|u_{\sigma}(S_j^\vartheta)-(0,0,1)\|
\le
\frac{\bar\chi_{\sigma}^{\mathrm{rst}}}{3} + \frac{2\bar\chi_{\sigma}^{\mathrm{rst}}}{3}+C_\sigma\delta
=
\bar\chi_{\sigma}^{\mathrm{rst}}+C_\sigma\delta
\]
This is \ref{SB2}.

We now prove \ref{SB6}. First recall \(M_2 \equiv 1 + \max_{\tau \in [S_j^\vartheta, t]} |s(\tau)|\). Then, by definition, we have \(|s(\tau)| \le M_2\) for all \(\tau \in [S_j^\vartheta, t]\). From \ref{SB2}, we already know that at the midpoint,
\[
|x_h(S_j^\vartheta)| + |q_1(S_j^\vartheta)| + |q_2(S_j^\vartheta)| \le C.
\]

Now we repeat the same argument used earlier to obtain \ref{SB.s1}, but restricted to the interval \([S_j^\vartheta, t]\), and using $M_2$ instead of $M_\sigma$. If at some time $\tau$ we have \(x_h(\tau)\ge M_2 +2\), then since $s(\tau)\le M_2$ it follows that $s(\tau)-x_h(\tau)\le -2$, upon which both of the noiseless terms in the equation for $x_h'$ are nonpositive, so we have \(x_h'(\tau)\le \delta\). Similarly, if $x_h(\tau)\le -M_2 -2$, then both noiseless terms push $x_h$ upward, and we obtain \(x_h'(\tau)\ge -\delta\), so that overall (since the second half-cycle has fixed bounded length, and since $\delta \le \delta_\sigma \le 1$), \[
|x_h(\tau)| \le CM_2
\quad \text{for all } \tau \in [S_j^\vartheta, t].
\]

Next, from the earlier estimate \ref{SB.s2}, we know that throughout the entire cycle, \(|q_1(\tau)| + |q_2(\tau)| \le C_\sigma\). Putting these together, at time $t$ we obtain \(|x_h(t)| + |q_1(t)| + |q_2(t)| \le C M_{\sigma,2}(t)\). Therefore \(x_h(t)\), \(q_1(t)\), \(q_2(t)\), and \(\Sigma_\sigma(t)\) are all bounded by \(CM_{\sigma,2}(t)\). After enlarging \(C_\sigma\), this gives \[
|x_h(t)|+|q_1(t)|+|q_2(t)|+|\Sigma_\sigma(t)|
\le
C_\sigma M_{\sigma,2}(t).
\]
This is \ref{SB6}.

It remains to prove \ref{SB7}. Assume \eqref{hyp:sigma-after-reset-gates}. From \ref{SB6}, we know that (for \(t\in J_2^\vartheta(j)\)) $x_h(t)$ grows at most linearly in $M_{\sigma,2}(t)$, and that $q_1(t),q_2(t)$ remain uniformly bounded. From the definition of $F_h$, this implies that \[
|F_h(t)|\le C M_{\sigma,2}(t)^3 Y(t)^{-4}.
\]
Therefore \(|x_h'(t)| \le C\bigl(M_{\sigma,2}(t)^3 Y(t)^{-4} + \delta\bigr)\). Similarly, for $q_1$ we have \[
|q_1'(t)| \le C |F_h(t)| + C Y(t)^{-4} + \delta
\le C\bigl(M_{\sigma,2}(t)^3 Y(t)^{-4} + \delta\bigr).
\]
and for $q_2,$ \[
|q_2'(t)| \le C\bigl(M_{\sigma,2}(t)^3 Y(t)^{-4} + \delta\bigr)
\]

Combining these three estimates and enlarging the constant if necessary, we conclude that
\[
\|u_\sigma'(t)\| \le C_\sigma \Bigl(M_{\sigma,2}(t)^3 Y(t)^{-4} + \delta\Bigr)
\quad \text{for } t \in J_2^\vartheta(j),
\]
which is exactly \ref{SB7}. Increasing \(C_\sigma\) once at the end, we may assume that the same constant
dominates all constants appearing in \ref{SB3}--\ref{SB7}. This concludes the proof.
\end{proof}

\subsubsection{Dynamical computation of iterates of \(\sigma(x)\)}
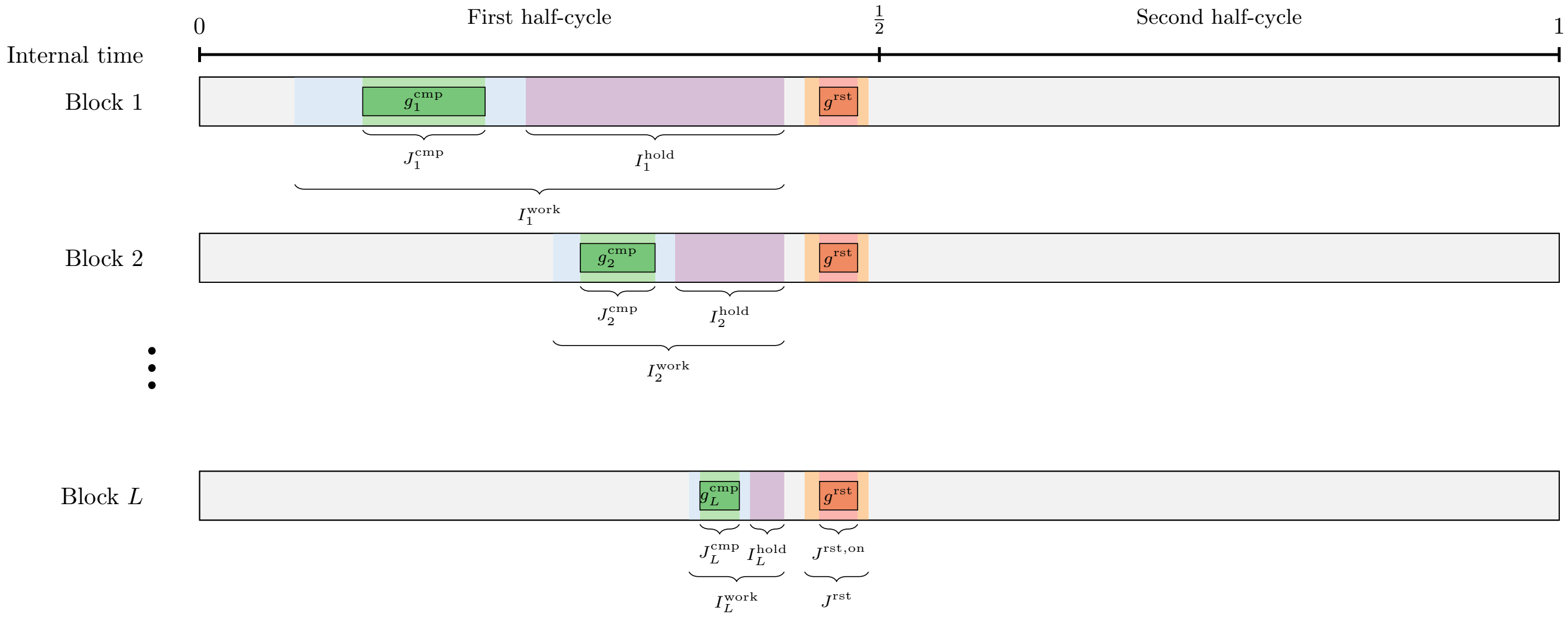
\begin{figure}
  \centering
\def\xT{0.000}
\def\xS{0.500}
\def\xTp{1.000}
\def\yAxis{0.00}

\def\xJrstL{0.445}
\def\xJrstR{0.492}
\def\xJrstonL{0.456}
\def\xJrstonR{0.484}

\def\barH{0.72}
\def\gateInset{0.15}
\def\gateH{0.42}

\def\yOne{-1.05}
\def\yTwo{-3.35}
\def\yDots{-4.74}
\def\yL{-6.85}

\resizebox{\textwidth}{!}{%
  \begin{tikzpicture}[x=20cm,y=1.0cm,>=Latex]
\cycleaxis

\chainbar{\yOne}
 {Block \(1\)}
 {0.070}{0.430}
 {0.120}{0.210}
 {0.240}{0.430}
 {$g_1^{\mathrm{cmp}}$}

\bracebelow{0.120}{0.210}{\yOne-0.06}{$J_1^{\mathrm{cmp}}$}
\bracebelow{0.240}{0.430}{\yOne-0.06}{$I_1^{\mathrm{hold}}$}
\bracebelow{0.070}{0.430}{\yOne-0.86}{$I_1^{\mathrm{work}}$}

\chainbar{\yTwo}
 {Block \(2\)}
 {0.260}{0.430}
 {0.280}{0.335}
 {0.350}{0.430}
 {$g_2^{\mathrm{cmp}}$}

\bracebelow{0.280}{0.335}{\yTwo-0.06}{$J_2^{\mathrm{cmp}}$}
\bracebelow{0.350}{0.430}{\yTwo-0.06}{$I_2^{\mathrm{hold}}$}
\bracebelow{0.260}{0.430}{\yTwo-0.86}{$I_2^{\mathrm{work}}$}

\node[font=\Huge,scale=1.8,yshift=5pt] at (-0.035,\yDots) {$\vdots$};

\chainbar{\yL}
 {Block \(L\)}
 {0.360}{0.430}
 {0.368}{0.397}
 {0.405}{0.430}
 {$g_L^{\mathrm{cmp}}$}

\bracebelow{0.368}{0.397}{\yL-0.06}{$J_L^{\mathrm{cmp}}$}
\bracebelow{0.405}{0.430}{\yL-0.06}{$I_L^{\mathrm{hold}}$}
\bracebelow{0.360}{0.430}{\yL-0.76}{$I_L^{\mathrm{work}}$}
\bracebelow{\xJrstonL}{\xJrstonR}{\yL-0.06}{$J^{\mathrm{rst,on}}$}
\bracebelow{\xJrstL}{\xJrstR}{\yL-0.76}{$J^{\mathrm{rst}}$}


\end{tikzpicture}%
  }
\caption{When chaining multiple \(\sigma\)-blocks from Proposition~\ref{prop:app-sigma-block} together, back-to-back, the output of the \(k\)-th block (valid on its hold interval \(I_k^{\rm hold}\)) is used as input for the \(k+1\)-th block (on its work interval \(I_{k+1}^{\rm work}\)). Therefore these intervals must be nested: \(I_{k+1}^{\rm work} \subset \Int I_k^{\rm hold}\). On the other hand, all \(\sigma\)-blocks in the chain may share the same reset and reset-on intervals \(J^{\rm rst}\) and \(J^{\rm rst,on}\).}
  \label{fig:sigma-chain}
\end{figure}

Computing a single step of the Turing machine via \(f_M\) often requires several repeated applications of the error-correcting function \(\sigma\), not just one. The following Proposition chains \(L\) copies of the previous \(\sigma\)-block together, back-to-back: the output of one \(\sigma\)-block is taken as the input of the next. Since the output of the \(k\)-th \(\sigma\)-block in the chain is only guaranteed to be accurate on its own hold interval \(I_k^{\rm hold}\), the work interval of the subsequent \(\sigma\)-block (and therefore the compute and hold intervals of the subsequent block) must be entirely contained within this previous hold interval: \(I_{k+1}^{\rm work} \subset \Int I_k^{\rm hold}\) (see Figure~\ref{fig:sigma-chain}). The same two reset and reset-on intervals (\(J^{\rm rst}\) and \(J^{\rm rst,on}\)) may be shared for all \(\sigma\)-blocks in the chain.

The proof chooses the error tolerances for each \(\sigma\)-block so that their sum is at most the desired output error for the chain. The same rough bounds, accuracy bounds, and reset bounds obtained for a single \(\sigma\)-block are derived for a \(\sigma\)-chain simply by applying the relevant bounds for each block in the chain. For the accuracy bound, the part of the error coming from the original input is multiplied by \(0.4\pi-1\) at each stage.

\begin{proposition}[Finite chain of iterates of \(\sigma\)]
\label{prop:app-sigma-chain}
Fix an integer \(L\ge 1\) and compact intervals \(J_k^{\mathrm{cmp}}\subset \Int I_k^{\mathrm{work}}, I_k^{\mathrm{hold}}\subset I_k^{\mathrm{work}}, \max J_k^{\mathrm{cmp}}<\min I_k^{\mathrm{hold}}\) for \(1\le k\le L\), satisfying the nested containments \(I_L^{\mathrm{hold}}\subset \Int I_L^{\mathrm{work}} \subset \Int I_{L-1}^{\mathrm{hold}}\subset \Int I_{L-1}^{\mathrm{work}} \subset \Int\cdots\subset \Int I_1^{\mathrm{hold}}\subset \Int I_1^{\mathrm{work}}\). Fix also reset intervals \(J^{\mathrm{rst,on}}\subset \Int J^{\mathrm{rst}}\), which strictly succeed the work intervals: \( \max I_1^{\mathrm{work}} < \min J^{\mathrm{rst}} < \max J^{\mathrm{rst}} < \frac12\).

Then for every desired output error \(\bar\chi_{L,\mathrm{chain}}^{\mathrm{out}}>0\) there exists a radius \(r_{L,\mathrm{chain}}^0(\bar\chi_{L,\mathrm{chain}}^{\mathrm{out}})>0\) such that, for every fixed \(C_{\mathcal F}\ge1\) and every desired reset error \(\bar\chi_{L,\mathrm{chain}}^{\mathrm{rst}}>0\), there exist constants \(A_{L,\mathrm{chain}}\ge1, 0<\delta_{L,\mathrm{chain}}\le1, C_{L,\mathrm{chain}}>0\), and a polynomial vector field
\[
P_{L,\mathrm{chain}}:\R\times\R^{L+1}\times\R^{3L}
\to\R^{3L}
\]
with the following property.

Let \(s:[T_j^\vartheta,T_{j+1}^\vartheta]\to\R\) be an absolutely continuous time-varying input, and let \(g_1^{\mathrm{cmp}},\ldots,g_L^{\mathrm{cmp}},g^{\mathrm{rst}}: [T_j^\vartheta,T_{j+1}^\vartheta]\to\R\) be measurable. Let \(\gamma_{\mathrm{chain}} := (g_1^{\mathrm{cmp}},\ldots,g_L^{\mathrm{cmp}},g^{\mathrm{rst}})\). Let \(e_{\mathrm{chain}}\) be measurable and let \(z\) solve
\[
z'(t)
=
P_{L,\mathrm{chain}}\bigl(s(t),\gamma_{\mathrm{chain}}(t),z(t)\bigr)
+
e_{\mathrm{chain}}(t).
\]
Write \(z=(u_1,\ldots,u_L)\) and \(u_k=(x_k,q_{1,k},q_{2,k})\in\R^3\), and define \(\Sigma_k^\#(s,z):=x_k-0.2q_{1,k}\) for \(1\le k\le L\). Assume \(\|e_{\mathrm{chain}}\|_{L^\infty([T_j^\vartheta,T_{j+1}^\vartheta])} \le\delta\le\delta_{L,\mathrm{chain}}\) and \(\|z(T_j^\vartheta)-z_{L,*}\| \le r_{L,\mathrm{chain}}^0(\bar\chi_{L,\mathrm{chain}}^{\mathrm{out}})\).
where \(z_{L,*}:=((0,0,1),\ldots,(0,0,1))\).
Then the following hold.

\textbf{Rough bound.} Suppose that, for each \(1\le k\le L\), the pair \((g_k^{\mathrm{cmp}},g^{\mathrm{rst}})\) satisfies the bound \eqref{hyp:sigma-bounded-gates} of Proposition~\ref{prop:app-sigma-block} on the intervals \((J_k^{\mathrm{cmp}},I_k^{\mathrm{work}},I_k^{\mathrm{hold}}, J^{\mathrm{rst,on}},J^{\mathrm{rst}})\). With \(M:=1+\max_{t\in[T_j^\vartheta,T_{j+1}^\vartheta]} |s(t)|\), we have \begin{equation}
\begin{aligned}
&\max_{t\in[T_j^\vartheta,T_{j+1}^\vartheta]}\|z(t)\|
\le C_{L,\mathrm{chain}}M\\
&\max_{t\in[T_j^\vartheta,T_{j+1}^\vartheta]}
\max_{1\le k\le L}|\Sigma_k^\#(s(t),z(t))|
\le C_{L,\mathrm{chain}}M.
\label{SC1}
\end{aligned}
\end{equation}

\textbf{Accuracy bound.} Assume the hypothesis of \ref{SC1}. Suppose, in addition, that for some \(M\ge1\), \(s_*\in\mathbb{Z}\), and \(\rho\ge0\), we have \(|s(t)|\le M\) for \(t\in[T_j^\vartheta,S_j^\vartheta]\) and \(|s(t)-s_*|\le \rho\) for \(t\in I_1^{\mathrm{work},\vartheta}(j)\). Assume also that, for every \(1\le k\le L\), the inequalities \eqref{hyp:sigma-accurate-gates} hold for the \(k\)-th set of gates \((g_k^{\mathrm{cmp}},g^{\mathrm{rst}})\), with \(g_\sigma^{\mathrm{cmp}}=g_k^{\mathrm{cmp}}, g_\sigma^{\mathrm{rst}}=g^{\mathrm{rst}}, M_\sigma=C_{L,\mathrm{chain}}M, A_\sigma=A_{L,\mathrm{chain}}\), and that \(\rho+\bar\chi_{L,\mathrm{chain}}^{\mathrm{out}} + C_{L,\mathrm{chain}}\delta \le \frac14\). Then \begin{align}
\bigl|\Sigma_k^\#(s(t),z(t))-s_*\bigr|
\le
(0.4\pi-1)^k\rho
+
\bar\chi_{L,\mathrm{chain}}^{\mathrm{out}}
+
C_{L,\mathrm{chain}}\delta
\label{SC2}
\end{align}
for every \(1\le k\le L\) and every \( t\in I_k^{\mathrm{hold},\vartheta}(j)\).

\textbf{Reset bounds.} Under the hypotheses of \ref{SC2}, at the midpoint one has \begin{align}
\|z(S_j^\vartheta)-z_{L,*}\| \le \bar\chi_{L,\mathrm{chain}}^{\mathrm{rst}} + C_{L,\mathrm{chain}}\delta.
\label{SC3mid}
\end{align}
Moreover, writing \( M_{L,2}(t):= 1+\max_{\tau\in[S_j^\vartheta,t]} |s(\tau)|\) for \(t\in J_2^\vartheta(j)\), one has \begin{align}
\max_{1\le k\le L}
|\Sigma_k^\#(s(t),z(t))|
\le
C_{L,\mathrm{chain}}M_{L,2}(t)
\qquad(t\in J_2^\vartheta(j)).
\label{SC.post}    
\end{align}
If, in addition, \(Y:[\max J^{\mathrm{rst},\vartheta}(j),T_{j+1}^\vartheta]\to[1,\infty)\) is measurable and, for every \(1\le k\le L\), the pair \((g_k^{\mathrm{cmp}},g^{\mathrm{rst}})\) satisfies \eqref{hyp:sigma-after-reset-gates} in Proposition~\ref{prop:app-sigma-block} with this \(Y\), then \begin{align}
\|z'(t)\|
\le
C_{L,\mathrm{chain}}
\Bigl(M_{L,2}(t)^3Y(t)^{-4}+\delta\Bigr)
\qquad\text{for a.e. }t\in J_2^\vartheta(j).
\label{SC.der}
\end{align}
\end{proposition}

\begin{proof}
The proof is done by wiring together a chain of \(L\) copies of Proposition~\ref{prop:app-sigma-block} (`blocks') in sequence. The first copy receives the external input \(s(t)\), which is at most a distance \(\rho\) from some integer \(s_*\). For \(k\ge2\), the \(k\)-th copy receives as input the \(\Sigma_\sigma\)-readout of the \((k-1)\)-st copy. The \(k\)-th final readout is a number at most a distance \((0.4\pi-1)^k\rho\) from \(s_*\), modulo some error contributed by the dynamical computation itself.

\medskip
\noindent\textbf{Wiring together \(L\) error-correcting blocks.}
First we will choose the output error tolerances of each block \(\bar\chi_1^{\mathrm{out}},\ldots,\bar\chi_L^{\mathrm{out}}>0\) such that \(\sum_{k=1}^L\bar\chi_k^{\mathrm{out}} \le \frac12\bar\chi_{L,\mathrm{chain}}^{\mathrm{out}}\). The error made by an earlier block is passed to later blocks, each of which contracts that error by a factor \(0.4\pi-1\) and also adds its own error. In particular, note that if the $k$th block obtained from Proposition~\ref{prop:app-sigma-block} contributes its own small error \(\bar\chi_k^{\mathrm{out}}\), we can write an upper bound on the overall error accumulated by the chain by the $k$th block as \[
b_0:=0,
\qquad
b_k:=(0.4\pi-1)b_{k-1}+\bar\chi_k^{\mathrm{out}}
\qquad(1\le k\le L).
\]
In other words, \(b_k\) is the part of the error after the \(k\)-th block which comes from the output errors of the first \(k\) blocks. Since \(0<0.4\pi-1<1\), for every \(1\le k\le L\), \begin{align}
b_k
\le
\sum_{r=1}^k\bar\chi_r^{\mathrm{out}}
\le
\frac12\bar\chi_{L,\mathrm{chain}}^{\mathrm{out}}.
\label{SC.b'}    
\end{align}

For each \(1\le k\le L\), Proposition~\ref{prop:app-sigma-block}, applied with desired output error \(\bar\chi_k^{\mathrm{out}}\), has a radius \(r_k^0(\bar\chi_k^{\mathrm{out}})>0\) around the reset state within which each block's variables must lie at the start of the computational cycle. After these radii have been determined, we choose
\[
r_{L,\mathrm{chain}}^0(\bar\chi_{L,\mathrm{chain}}^{\mathrm{out}})
\le
\min_{1\le k\le L}r_k^0(\bar\chi_k^{\mathrm{out}}),
\]
We then choose \(\bar\chi_1^{\mathrm{rst}},\ldots,\bar\chi_L^{\mathrm{rst}}>0\) so that \begin{align}
\sum_{k=1}^L\bar\chi_k^{\mathrm{rst}}
\le
\frac12\bar\chi_{L,\mathrm{chain}}^{\mathrm{rst}}.
\label{SC.rst}    
\end{align}

For each \(1\le k\le L\), apply Proposition~\ref{prop:app-sigma-block} with fixed \(C_{\mathcal F}\), desired output error \(\bar\chi_k^{\mathrm{out}}\), and desired reset error \(\bar\chi_k^{\mathrm{rst}}\). This gives \(u_k=(x_k,q_{1,k},q_{2,k}), P_{\sigma,k}, A_k, 0<\delta_k\le1\), and \(C_k>1\). Finally, choose \(\delta_{L,\mathrm{chain}} \le \min_{1\le k\le L}\delta_k\), and \(A_{L,\mathrm{chain}}\ge \max_{1\le k\le L}A_k\). Choose \(C_{L,\mathrm{chain}}\) large enough to dominate the finitely many constants which appear in the proofs below (we will indicate when \(C_{L,\mathrm{chain}}\) must be enlarged), and also large enough that \(C_{L,\mathrm{chain}} \ge \sum_{k=1}^L C_k\).

The product norm dominates each component norm, so \(\|z(T_j^\vartheta)-z_{L,*}\| \le r_{L,\mathrm{chain}}^0(\bar\chi_{L,\mathrm{chain}}^{\mathrm{out}})\) implies, for every \(k\), \(\|u_k(T_j^\vartheta)-(0,0,1)\| \le r_k^0(\bar\chi_k^{\mathrm{out}})\).

The inputs to each block in the chain are defined recursively: set \(s_1(t):=s(t)\), and, for \(2\le k\le L\), \(s_k(t):=\Sigma_{k-1}^\#(s(t),z(t)) = x_{k-1}(t)-0.2q_{1,k-1}(t)\). The full vector field \( P_{L,\mathrm{chain}} \) is the direct product of all component vector fields
\[
u_k'(t)
=
P_{\sigma,k}\bigl(
s_k(t),g_k^{\mathrm{cmp}}(t),g^{\mathrm{rst}}(t),u_k(t)
\bigr)
+
e_k(t),
\qquad
1\le k\le L.
\]
where \(e_{\mathrm{chain}}=(e_1,\ldots,e_L)\). Since each component of \(e_{\mathrm{chain}}\) has norm bounded by \(\delta\), every component proposition may be applied with the same \(\delta\).

\medskip
\noindent\textbf{Proof of \ref{SC1}.}
First we write a coarse bound on the magnitude of the output of the chain. Define \(M:=1+\max_{[T_j^\vartheta,T_{j+1}^\vartheta]}|s(t)|\). We prove by induction on \(k\) that
\[
\max_{[T_j^\vartheta,T_{j+1}^\vartheta]}\|u_k(t)\|
+
\max_{[T_j^\vartheta,T_{j+1}^\vartheta]}|\Sigma_k^\#(s(t),z(t))|
\le D_k M
\]
for suitable constants \(D_k\).

For \(k=1\), the input is \(s\), and \(|s(t)|\le M\) on the whole cycle. Applying
\ref{SB3} and \ref{SB5} to the first block gives
\[
\max\|u_1(t)\|+\max|\Sigma_1^\#(s(t),z(t))|
\le D_1M .
\]
Now suppose the estimate has been proved through stage \(k-1\). Since \(s_k(t)=\Sigma_{k-1}^\#(s(t),z(t))\), we have \(|s_k(t)|\le D_{k-1}M\) on the whole cycle. Applying \ref{SB3} and \ref{SB5} to the \(k\)-th block, with \(M_\sigma=D_{k-1}M\), gives \(\max\|u_k(t)\|+\max|\Sigma_k^\#(s(t),z(t))| \le D_kM\), after increasing \(D_k\). This completes the induction. The choice of \(C_{L,\mathrm{chain}}\) gives the two bounds in \ref{SC1}.

\medskip
\noindent\textbf{Bounds on inputs to each block.}
Assume now the hypotheses of \ref{SC2}. In order to prove the subsequent bounds, we first prove that the input \(s_k\) to each block in the chain is bounded during the computation. For \(k=1\), this is just \(|s(t)|\le M\) for \(t\in[T_j^\vartheta,S_j^\vartheta]\). Now suppose that \(|s_k(t)|\le D_kM\) for \(t\in[T_j^\vartheta,S_j^\vartheta]\). Applying \eqref{eq:sigma-first-half-bound} to the \(k\)-th block, with \(M_\sigma=D_kM\), gives \(|\Sigma_k^\#(s(t),z(t))|\le D_{k+1}M\) for \(t\in[T_j^\vartheta,S_j^\vartheta]\) after increasing \(D_{k+1}\). Since \(s_{k+1}=\Sigma_k^\#\), this gives the same kind of bound for \(s_{k+1}\). Thus, by the choice of \(C_{L,\mathrm{chain}}\),
\[
|s_k(t)|\le C_{L,\mathrm{chain}}M
\qquad
(t\in[T_j^\vartheta,S_j^\vartheta],\ 1\le k\le L).
\]
Because \(A_{L,\mathrm{chain}}\ge A_k\), the gate inequalities assumed in \ref{SC2} imply the corresponding gate inequalities for the \(k\)-th block. Thus, together with \(|s_k(t)|\le C_{L,\mathrm{chain}}M\), the hypotheses \eqref{hyp:sigma-first-half-input}, \eqref{hyp:sigma-bounded-gates}, and \eqref{hyp:sigma-accurate-gates} are valid for every block in the chain, with \(M_\sigma=C_{L,\mathrm{chain}}M\).

\medskip
\noindent\textbf{Proof of \ref{SC2}.}

We prove by induction that, for every \(1\le k\le L\), \begin{align}
\bigl|\Sigma_k^\#(s(t),z(t))-s_*\bigr|
\le
(0.4\pi-1)^k\rho
+
b_k
+
\delta\sum_{r=1}^k(0.4\pi-1)^{k-r}C_r
\qquad(t\in I_k^{\mathrm{hold},\vartheta}(j)).
\label{SC.a1}    
\end{align}

For \(k=1\), the condition \(|s(t)-s_*|\le\rho\) for \(t\in I_1^{\mathrm{work},\vartheta}(j)\) is \eqref{hyp:sigma-input-close} for the first block. By the assumptions of \ref{SC2},
\[
\rho+\bar\chi_1^{\mathrm{out}}+C_1\delta
\le
\rho+\bar\chi_{L,\mathrm{chain}}^{\mathrm{out}}
+
C_{L,\mathrm{chain}}\delta
\le
\frac14.
\] 
Applying \ref{SB1.5} of Proposition~\ref{prop:app-sigma-block} gives
\[
|\Sigma_1^\#(s(t),z(t))-s_*|
\le
(0.4\pi-1)\rho+\bar\chi_1^{\mathrm{out}}+C_1\delta
\qquad(t\in I_1^{\mathrm{hold},\vartheta}(j)),
\]
which is \ref{SC.a1} for \(k=1\).

Now assume \ref{SC.a1} holds for stage \(k-1\). Since the intervals are nested,
\(
I_k^{\mathrm{work}}\subset \Int I_{k-1}^{\mathrm{hold}},
\)
throughout \(I_k^{\mathrm{work},\vartheta}(j)\) the input to the \(k\)-th
component satisfies
\[
|s_k(t)-s_*|
\le
(0.4\pi-1)^{k-1}\rho
+
b_{k-1}
+
\delta\sum_{r=1}^{k-1}(0.4\pi-1)^{k-1-r}C_r.
\]
Set
\[
\rho_k
:=
(0.4\pi-1)^{k-1}\rho
+
b_{k-1}
+
\delta\sum_{r=1}^{k-1}(0.4\pi-1)^{k-1-r}C_r.
\]
Now, for the inductive step we need to show that \(\rho_k+\bar\chi_k^{\mathrm{out}}+C_k\delta \le 1/4\). Note that \[
\rho_k+\bar\chi_k^{\mathrm{out}}+C_k\delta = (0.4\pi-1)^{k-1}\rho
+
b_{k-1} + \bar\chi_k^{\mathrm{out}}
+
\delta\left(\sum_{r=1}^{k-1}(0.4\pi-1)^{k-1-r}C_r + C_k\right).
\]
Since \((0.4\pi-1)^{k-1}<1\), obviously \((0.4\pi-1)^{k-1}\rho \le \rho\). Since \(b_{k-1} \le \sum_{r=1}^{k-1}\bar\chi_r^{\mathrm{out}}\), we have
\[
b_{k-1}+\bar\chi_k^{\mathrm{out}}
\le
\sum_{r=1}^k\bar\chi_r^{\mathrm{out}}
\le
\frac{1}{2}\bar\chi_{L,\rm chain}^{\rm out} \le \bar\chi_{L,\rm chain}^{\rm out}.
\]
And again using \((0.4\pi-1)^{k-1}<1\), we have \[
\left(\sum_{r=1}^{k-1}(0.4\pi-1)^{k-1-r}C_r + C_k\right)
\le \left(\sum_{r=1}^{k-1}C_r + C_k\right) = \sum_{r=1}^{k}C_r \le C_{L,\rm chain}.
\]
Therefore we have \[
\rho_k+\bar\chi_k^{\mathrm{out}}+C_k\delta
\le
\rho+\bar\chi_{L,\mathrm{chain}}^{\mathrm{out}}
+
C_{L,\mathrm{chain}}\delta
\le
\frac14.
\]
Applying \ref{SB1.5} to the \(k\)-th component gives
\[
|\Sigma_k^\#(s(t),z(t))-s_*|
\le
(0.4\pi-1)\rho_k+\bar\chi_k^{\mathrm{out}}+C_k\delta
\]
for \(t\in I_k^{\mathrm{hold},\vartheta}(j)\). By the definition of \(b_k\), the right-hand side is
\[
(0.4\pi-1)^k\rho
+
b_k
+
\delta\sum_{r=1}^k(0.4\pi-1)^{k-r}C_r.
\]
This is \ref{SC.a1}, and the induction is complete.

By \ref{SC.b'} and our previous choice of \(C_{L,\mathrm{chain}}\), \[
b_k\le\bar\chi_{L,\mathrm{chain}}^{\mathrm{out}},
\qquad
\sum_{r=1}^k(0.4\pi-1)^{k-r}C_r
\le
C_{L,\mathrm{chain}}.
\]
Thus
\[
\bigl|\Sigma_k^\#(s(t),z(t))-s_*\bigr|
\le
(0.4\pi-1)^k\rho
+
\bar\chi_{L,\mathrm{chain}}^{\mathrm{out}}
+
C_{L,\mathrm{chain}}\delta
\]
for every \(1\le k\le L\) and \(t\in I_k^{\mathrm{hold},\vartheta}(j)\). This is \ref{SC2}.

\medskip
\noindent\textbf{Reset at the midpoint.}
By \ref{SB2}, for each \(k\), \(\|u_k(S_j^\vartheta)-(0,0,1)\| \le \bar\chi_k^{\mathrm{rst}}+C_k\delta\). Summing over \(k=1,\ldots,L\), using \ref{SC.rst}, and increasing
\(C_{L,\mathrm{chain}}\), gives
\[
\|z(S_j^\vartheta)-z_{L,*}\|
\le
\bar\chi_{L,\mathrm{chain}}^{\mathrm{rst}}
+
C_{L,\mathrm{chain}}\delta.
\]
This proves \ref{SC3mid}.

\medskip
\noindent\textbf{Bounds after the midpoint.}
For \(t\in J_2^\vartheta(j)\), set \(M_{L,2}(t) := 1+\max_{\tau\in[S_j^\vartheta,t]} |s(\tau)|\). We prove by induction on \(k\) that
\[
|\Sigma_k^\#(s(t),z(t))|
\le D_k M_{L,2}(t)
\qquad(t\in J_2^\vartheta(j)).
\]

For \(k=1\), the input to the first component is \(s\), so \ref{SB6} gives \(|\Sigma_1^\#(s(t),z(t))| \le D_1M_{L,2}(t)\). Now suppose the estimate has been proved through stage \(k-1\). The input to stage \(k\) is \(s_k(t)=\Sigma_{k-1}^\#(s(t),z(t))\). For \(\tau\in[S_j^\vartheta,t]\), the induction hypothesis gives \(|s_k(\tau)|\le D_{k-1}M_{L,2}(t)\), because \(M_{L,2}(\tau)\le M_{L,2}(t)\). Applying \ref{SB6} to the \(k\)-th block gives \(|\Sigma_k^\#(s(t),z(t))| \le D_kM_{L,2}(t)\), by the choice of \(D_k\). This completes the induction.

The choice of \(C_{L,\mathrm{chain}}\) gives
\[
\max_{1\le k\le L}|\Sigma_k^\#(s(t),z(t))|
\le
C_{L,\mathrm{chain}}M_{L,2}(t)
\qquad(t\in J_2^\vartheta(j)).
\]
This proves \ref{SC.post}.

\medskip
\noindent\textbf{Derivative bound after the midpoint.}
Assume now that the \(Y\)-dependent gate estimate above \ref{SC.der} holds. Fix a point \(t\in J_2^\vartheta(j)\) at which the equations and the gate estimates hold. The preceding paragraph shows that, for every \(k\), the input to the \(k\)-th block on \([S_j^\vartheta,t]\) is bounded by a constant times \(M_{L,2}(t)\). Applying \ref{SB7} to each block gives
\[
\|u_k'(t)\|
\le
C_k\Bigl(M_{L,2}(t)^3Y(t)^{-4}+\delta\Bigr).
\]
Summing the finitely many component estimates and using the choice of \(C_{L,\mathrm{chain}}\) gives
\[
\|z'(t)\|
\le
C_{L,\mathrm{chain}}
\Bigl(M_{L,2}(t)^3Y(t)^{-4}+\delta\Bigr)
\]
for a.e. \(t\in J_2^\vartheta(j)\). This proves \ref{SC.der} and completes the proof.
\end{proof}

\subsubsection{Dynamical computation of the symbol-reading function \(\Omega_M\)}
The symbol-reading function \(\Omega_M\) used in the construction of Theorem~\ref{thm1}'s \(f_M\) is given by Equation \ref{omegaM}. Since the \(\sigma\)-block described in Proposition~\ref{prop:app-sigma-block} dynamically computes both sine and cosine, we will eventually (in Proposition~\ref{prop:poly-aux-fM-cycle}) use a single \(\sigma\)-block to provide the sine and cosine values needed for \(\Omega_M\). The Proposition below proves that one can obtain an approximation \(\Omega^\sharp(Q^{\sin},Q^{\cos})\) of \(\Omega_M\) from a single pair of sine and cosine computations, \[
Q^{\sin}\approx \sin(2\pi s^*),
\qquad
Q^{\cos}\approx \cos(2\pi s^*).
\]
The proof uses the standard recurrence relations for \(\cos(m\theta)\) and \(\sin(m\theta)\) in terms of \(\cos\theta\) and \(\sin\theta\). The Proposition also records a polynomial bound on \(\Omega^\sharp\).

\begin{proposition}[Dynamical computation of \(\Omega_M\)]
\label{prop:app-omega-readouts}
Let \(Q^{\sin},Q^{\cos}:I\to\R\) be functions on an interval \(I\). Suppose that for some \(s^*\in\R\) and \(0 \le \varepsilon\le 1\),
\[
|Q^{\sin}(t)-\sin(2\pi s^*)|
+
|Q^{\cos}(t)-\cos(2\pi s^*)|
\le \varepsilon
\qquad(t\in I).
\]
Then there are a constant \(C_\Omega>0\) and a polynomial \(\Omega^\sharp:\mathbb R^2\to\mathbb R\) depending only on $M$ such that
\[
|\Omega^\sharp(Q^{\sin}(t),Q^{\cos}(t))-\Omega_M(10s^*)|
\le C_\Omega\varepsilon
\qquad(t\in I),
\]
where \[
\Omega_M(x) = a_0+a_5\cos(\pi x)+\sum\limits_{m=1}^{4}\left(a_m \cos\left(\frac{2\pi mx}{10}\right) + b_m \sin\left(\frac{2\pi mx}{10}\right)\right).
\]
Moreover, there is a polynomial \(P_\Omega\in\R[s]\) with nonnegative coefficients such that, whenever \(|Q^{\sin}(t)|+|Q^{\cos}(t)|\le M_Q\) for some constant \(M_Q\ge 0\) and all \(t \in I\), one has \(|\Omega^\sharp(Q^{\sin}(t),Q^{\cos}(t))| \le P_\Omega(1+M_Q)\).
\end{proposition}

\begin{proof}
Let \(u\) denote the sine variable and \(v\) the cosine variable. Define polynomials \(C_m(u,v), S_m(u,v)\) by the recurrence relations
\[
C_0=1,\qquad C_1=v,\qquad C_{m+1}=2vC_m-C_{m-1},
\]
and
\[
S_0=0,\qquad S_1=u,\qquad S_{m+1}=2vS_m-S_{m-1}.
\]
For an exact sine-cosine pair \(u=\sin(2\pi\theta)\) and \(v=\cos(2\pi\theta)\), the angle-addition identities give \begin{align}
C_m(u,v)=\cos(2\pi m\theta),
\qquad
S_m(u,v)=\sin(2\pi m\theta).
\label{Omega.2}    
\end{align}

Define
\[
\Omega^\sharp(u,v)
:=
a_0+a_5C_5(u,v)+
\sum_{m=1}^{4}
\left[
a_mC_m(u,v)+b_mS_m(u,v)
\right].
\]
Then, by \ref{Omega.2}, \begin{align}
\Omega^\sharp(\sin(2\pi s^*),\cos(2\pi s^*))
=
\Omega_M(10s^*).
\label{Omega.4}    
\end{align}

We now prove the error estimate. By assumption, \begin{align}
|Q^{\sin}(t)-\sin(2\pi s^*)|
+
|Q^{\cos}(t)-\cos(2\pi s^*)|
\le
\varepsilon.
\label{Omega.5}    
\end{align}
Since \(0\le\varepsilon\le1\), both pairs \((Q^{\sin}(t),Q^{\cos}(t))\) and \((\sin(2\pi s^*),\cos(2\pi s^*))\) satisfy \(|u|+|v|\le3\). The polynomial \(\Omega^\sharp\) is Lipschitz on this set. Thus there is a constant
\(C_\Omega>0\), depending only on \(\Omega_M\), such that
\[
\begin{aligned}
&
\left|
\Omega^\sharp(Q^{\sin}(t),Q^{\cos}(t))
-
\Omega^\sharp(\sin(2\pi s^*),\cos(2\pi s^*))
\right| \\
&\qquad\le
C_\Omega
\left(
|Q^{\sin}(t)-\sin(2\pi s^*)|
+
|Q^{\cos}(t)-\cos(2\pi s^*)|
\right).
\end{aligned}
\]
Using \ref{Omega.5}, we get \(\left|
\Omega^\sharp(Q^{\sin}(t),Q^{\cos}(t))
-
\Omega^\sharp(\sin(2\pi s^*),\cos(2\pi s^*))
\right|
\le
C_\Omega\varepsilon\). Together with \ref{Omega.4}, this gives \(\left|
\Omega^\sharp(Q^{\sin}(t),Q^{\cos}(t))
-
\Omega_M(10s^*)
\right|
\le
C_\Omega\varepsilon\).

It remains to prove the size bound. Since \(\Omega^\sharp\) is a fixed polynomial in two variables, there is a polynomial \(P_\Omega\in\mathbb R[s]\), with nonnegative coefficients, such that \begin{align}
|\Omega^\sharp(u,v)|
\le
P_\Omega(1+|u|+|v|)
\qquad(u,v\in\mathbb R).
\label{Omega.6}    
\end{align}
Therefore, if \(M_Q\ge0\) and \(|Q^{\sin}(t)|+|Q^{\cos}(t)|\le M_Q\), then \ref{Omega.6} gives \(|\Omega^\sharp(Q^{\sin}(t),Q^{\cos}(t))| \le P_\Omega(1+M_Q)\). This proves the proposition.
\end{proof}

\subsubsection{Dynamical computation of the head-movement-direction \(H_{\mathrm{sel}}\)}
The next Turing machine configuration depends on the direction the head moves (left, right, or not at all). Since the head-move-direction enters into the formulas for the next tape coordinates via terms involving \(y_1\) and \(y_2\), which are unbounded (e.g., \(\bar P_a \) in Eq. \ref{S.ynext}), any error in the head-move-direction may be amplified in \(f_M\) by a factor roughly the magnitude of \(y_1\) and \(y_2\). Therefore any error in the head-move-direction must be reduced, in advance, by a factor roughly the magnitude of \(y_1\) and \(y_2\). This is the purpose of \(H_{\mathrm{sel}}\), which replaces \(H_1\) and \(H_2\) in Eqs.~\ref{H1} and \ref{H2}.

The Proposition below constructs a system of polynomial ODEs with several pieces. The first is a \(\sigma\)-block applied to the input \(h(t)\), yielding the error-corrected value \(\Sigma_h\). From \(\Sigma_h\), the proof forms two polynomial quantities \(U_1\) and \(U_0\). The first distinguishes the middle case \(h=1\) (no move) from the two outer cases \(h=0,2\); after that, the second distinguishes \(h=0\) (move left) from \(h=2\) (move right). These quantities are used by two switch systems, written as \[
z_\iota=(\zeta_\iota,\rho_\iota,\phi_\iota),\qquad \iota=0,1,
\]
which work in the same spirit as the gate variables in Proposition~\ref{prop:poly-bg-gate-channel}: \(\zeta_\iota\) tracks a large positive or negative quantity, \(\rho_\iota\) normalizes it, and \(\phi_\iota\) moves toward \(0\) or \(1\). The final readout
\[
H_{\mathrm{sel}}=1+\phi_1(2\phi_0-1)
\]
therefore gives values close to \(0,1,2\) in the three respective cases.

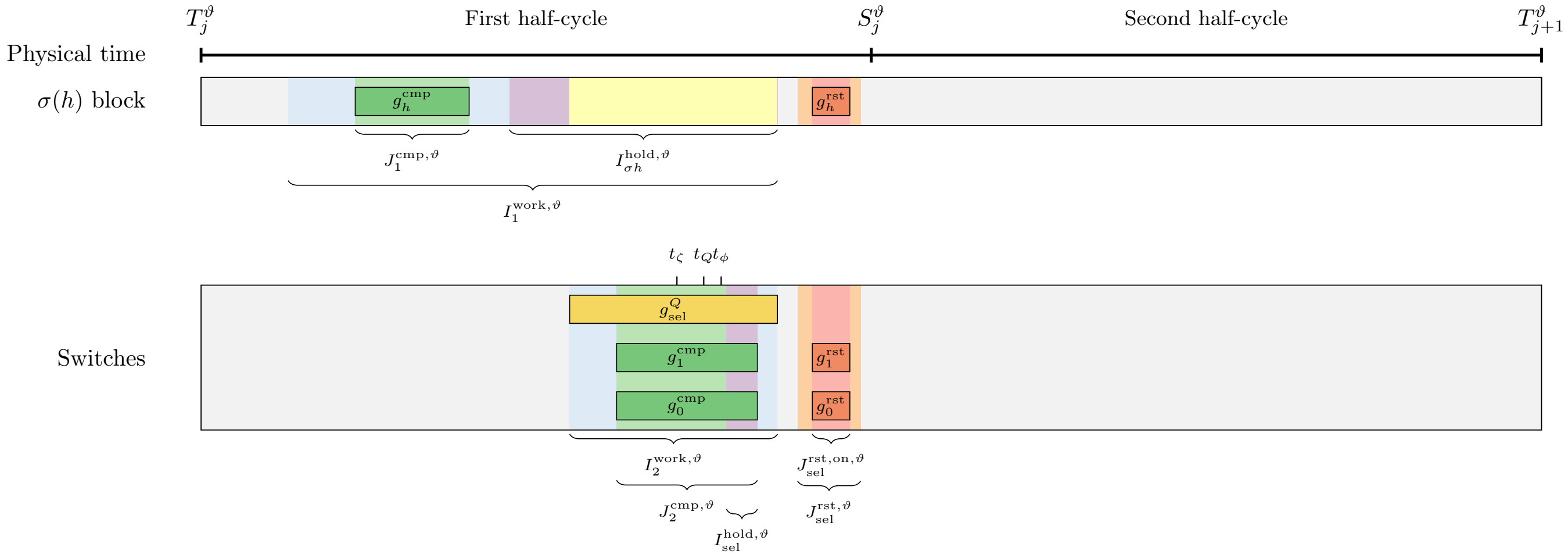
\begin{figure}
  \centering
\def\xT{0.000}
\def\xS{0.500}
\def\xTp{1.000}
\def\yAxis{0.00}

\def\xIoneWorkL{0.065}
\def\xIoneWorkR{0.430}
\def\xJoneCmpL{0.115}
\def\xJoneCmpR{0.200}
\def\xSigmaHoldL{0.230}
\def\xSigmaHoldR{0.430}

\def\xItwoWorkL{0.275}
\def\xItwoWorkR{0.430}
\def\xJtwoCmpL{0.310}
\def\xJtwoCmpR{0.415}
\def\xIselHoldL{0.392}
\def\xIselHoldR{0.415}

\def\xJrstL{0.445}
\def\xJrstR{0.492}
\def\xJrstonL{0.456}
\def\xJrstonR{0.484}

\def\xTzeta{0.355}
\def\xTQ{0.375}
\def\xTPhi{0.388}

\def\barH{0.72}
\def\selectorBarH{2.16}
\def\gateInset{0.15}
\def\gateH{0.42}

\def\yHead{-1.05}
\def\yQ{-5.59}
\def\yPost{-10.55}

\resizebox{\textwidth}{!}{%
  \begin{tikzpicture}[x=20cm,y=1.0cm,>=Latex]
\cycleaxis[1]

\basebar{\yHead}{\(\sigma(h)\) block}
\fullinterval{\xIoneWorkL}{\xIoneWorkR}{\yHead}{wrkcol}
\fullinterval{\xJoneCmpL}{\xJoneCmpR}{\yHead}{cmpcol}
\fullinterval{\xSigmaHoldL}{\xSigmaHoldR}{\yHead}{holdcol}
\fullinterval{\xItwoWorkL}{\xItwoWorkR}{\yHead}{qcol}
\fullinterval{\xJrstL}{\xJrstR}{\yHead}{rstcol}
\fullinterval{\xJrstonL}{\xJrstonR}{\yHead}{rstoncol}
\redrawbar{\yHead}
\gatebox{\xJoneCmpL}{\xJoneCmpR}{\yHead}{gatecmp}{$g_h^{\mathrm{cmp}}$}
\gatebox{\xJrstonL}{\xJrstonR}{\yHead}{gaterst}{$g_h^{\mathrm{rst}}$}

\bracebelow{\xJoneCmpL}{\xJoneCmpR}{\yHead-0.06}{$J_1^{\mathrm{cmp},\vartheta}$}
\bracebelow{\xSigmaHoldL}{\xSigmaHoldR}{\yHead-0.06}{$I_{\sigma h}^{\mathrm{hold},\vartheta}$}
\bracebelow{\xIoneWorkL}{\xIoneWorkR}{\yHead-0.82}{$I_1^{\mathrm{work},\vartheta}$}

\node[anchor=east,font=\normalsize,align=right]
 at (-0.035,{\yQ+\selectorBarH/2}) {Switches};
\fill[barbg] (\xT,\yQ) rectangle (\xTp,{\yQ+\selectorBarH});
\fill[wrkcol] (\xItwoWorkL,\yQ) rectangle (\xItwoWorkR,{\yQ+\selectorBarH});
\fill[cmpcol] (\xJtwoCmpL,\yQ) rectangle (\xJtwoCmpR,{\yQ+\selectorBarH});
\fill[holdcol] (\xIselHoldL,\yQ) rectangle (\xIselHoldR,{\yQ+\selectorBarH});
\fill[rstcol] (\xJrstL,\yQ) rectangle (\xJrstR,{\yQ+\selectorBarH});
\fill[rstoncol] (\xJrstonL,\yQ) rectangle (\xJrstonR,{\yQ+\selectorBarH});
\draw[line width=0.45pt] (\xT,\yQ) rectangle (\xTp,{\yQ+\selectorBarH});

\foreach \x/\lab in {
 \xTzeta/{$t_\zeta$},
 \xTQ/{$t_Q$},
 \xTPhi/{$t_\phi$}
}{
 \draw[line width=0.55pt]
  (\x,{\yQ+\selectorBarH}) -- (\x,{\yQ+\selectorBarH+0.13});
 \node[above=2pt,font=\scriptsize]
  at (\x,{\yQ+\selectorBarH+0.13}) {\lab};
}

\gatebox{\xItwoWorkL}{\xItwoWorkR}{\yQ+2*\barH}{gateq}{$g_{\mathrm{sel}}^Q$}
\gatebox{\xJtwoCmpL}{\xJtwoCmpR}{\yQ+\barH}{gatecmp}{$g_1^{\mathrm{cmp}}$}
\gatebox{\xJtwoCmpL}{\xJtwoCmpR}{\yQ}{gatecmp}{$g_0^{\mathrm{cmp}}$}
\gatebox{\xJrstonL}{\xJrstonR}{\yQ+\barH}{gaterst}{$g_1^{\mathrm{rst}}$}
\gatebox{\xJrstonL}{\xJrstonR}{\yQ}{gaterst}{$g_0^{\mathrm{rst}}$}

\bracebelow{\xItwoWorkL}{\xItwoWorkR}{\yQ-0.06}{$I_2^{\mathrm{work},\vartheta}$}
\bracebelow{\xJtwoCmpL}{\xJtwoCmpR}{\yQ-0.75}{$J_2^{\mathrm{cmp},\vartheta}$}
\bracebelow{\xIselHoldL}{\xIselHoldR}{\yQ-1.18}{$I_{\mathrm{sel}}^{\mathrm{hold},\vartheta}$}
\bracebelow{\xJrstonL}{\xJrstonR}{\yQ-0.06}{$J_{\mathrm{sel}}^{\mathrm{rst,on},\vartheta}$}
\bracebelow{\xJrstL}{\xJrstR}{\yQ-0.76}{$J_{\mathrm{sel}}^{\mathrm{rst},\vartheta}$}



\end{tikzpicture}%
  }
  \caption{The \(H_{\mathrm{sel}}\) system makes use of one \(\sigma\)-block and two switches. The gates and intervals required for the \(\sigma\)-block are identical to those described in Proposition~\ref{prop:app-sigma-block}. The two switches additionally require their own compute and reset gates (\(g_\iota^{\rm cmp}, g_\iota^{\rm rst}\)), which must be on throughout \(J_2^{\rm cmp}\) and \(J_{\rm sel}^{\rm rst,on}\), respectively. As usual, \(J_{\rm sel}^{\rm rst,on}\) is contained within a slightly larger buffer interval \(J_{\rm sel}^{\rm rst}\). The two switches additionally require a gate \(g_{\rm sel}^Q\), which must be on throughout \(I_2^{\rm work}\). The switches work in three stages: first, \(\zeta_\iota\) is driven toward a large positive or negative quantity, which occurs by a time \(t_\zeta\); second, \(\rho_\iota\) normalizes this quantity, which occurs by a time \(t_Q\); finally, \(\phi_\iota\) moves toward \(0\) or \(1\), which occurs by a time \(t_\phi\). The resulting readout \(H_{\mathrm{sel}}\) is then guaranteed to be accurate throughout \(I_{\rm sel}^{\rm hold}\). Note that \(I_2^{\rm work} \subset \Int I_{\sigma h}^{\rm hold}\), so that the two switches can make use of the output of the \(\sigma\)-block for their own computation.}
  \label{fig:selector-block}
\end{figure}

The \(\sigma\)-block uses the usual compute and reset gates and intervals, familiar from Proposition~\ref{prop:app-sigma-block} (see Figure~\ref{fig:selector-block}). The two switch systems also require compute and reset gates, \(g_\iota^{\rm cmp}, g_\iota^{\rm rst}\). These are active on intervals \(J_2^{\rm cmp}\) (contained within a work interval \(I_2^{\rm work}\), and containing a hold interval \(I_{\rm sel}^{\rm hold}\)), and \(J_{\rm sel}^{\rm rst,on}\). Because the two switches must remain normalized throughout the computation, the normalization must be driven by a separate gate \(g_{\rm sel}^Q\) which remains on throughout the interval \(I_2^{\rm work}\) (i.e., before the computation begins and after it ends).

The Proposition below first proves rough bounds on the magnitude of the \(H_{\mathrm{sel}}\) system assuming only rough bounds on the magnitude of the gates used in them. The Proposition then proves that \(H_{\mathrm{sel}}\) yields a value close to one of \(\{0,1,2\}\) with error at most \(\mathcal{O}(Y_*^{-1})\), where \(Y_* := \min\limits_{t\in I_2^{\rm work,\vartheta}(j)}Y(t)\), and \(Y(t)\) will later (in Proposition~\ref{prop:poly-growth-closure}) be made to scale with \(y_1,y_2\). Finally, it is shown that the state \(w\) underlying \(H_{\mathrm{sel}}\) is driven close to its reset value by the midpoint \(S_j^\vartheta\), and its derivative is bounded during the second half-cycle; this keeps \(w\) close to its reset value once \(Y\) is chosen sufficiently large relative to the input.

\begin{proposition}[Dynamical computation of \(H_{\mathrm{sel}}\)]
\label{prop:app-selector-block}
Fix compact internal time intervals \(J_1^{\mathrm{cmp}}\subset \Int I_1^{\mathrm{work}}, I_{\sigma h}^{\mathrm{hold}}\subset I_1^{\mathrm{work}}, \max J_1^{\mathrm{cmp}}<\min I_{\sigma h}^{\mathrm{hold}}\), and \(J_2^{\mathrm{cmp}}\subset \Int I_2^{\mathrm{work}}, I_{\mathrm{sel}}^{\mathrm{hold}}\subset \Int J_2^{\mathrm{cmp}}\), with \(I_2^{\mathrm{work}}\subset \Int I_{\sigma h}^{\mathrm{hold}}\). Fix reset intervals \(J_{\mathrm{sel}}^{\mathrm{rst,on}}\subset \Int J_{\mathrm{sel}}^{\mathrm{rst}}\), satisfying \(\max I_1^{\mathrm{work}} < \min J_{\mathrm{sel}}^{\mathrm{rst}} <\max J_{\mathrm{sel}}^{\mathrm{rst}} < 1/2\).

Then for every desired output error \(\bar\chi_{\mathrm{sel}}^{\mathrm{out}}>0\) there exist \(r_{\mathrm{sel}}^0(\bar\chi_{\mathrm{sel}}^{\mathrm{out}})>0\), \(0<\rho_{\mathrm{sel}}\le\frac14\), such that, for every fixed \(C_{\mathrm{sel},g}\ge1\) and every desired reset error \(\bar\chi_{\mathrm{sel}}^{\mathrm{rst}}>0\), there exist constants \(A_{\mathrm{sel}}\ge1, 0<\delta_{\mathrm{sel}}\le1, C_{\mathrm{sel}}>1\), a polynomial \(\Pi_{\mathrm{sel}}\in\mathbb R[s]\) with nonnegative coefficients, and a polynomial vector field \(P_{\mathrm{sel}}:\mathbb R\times\mathbb R\times\mathbb R^7\times\mathbb R^9 \to\mathbb R^9\) with the following properties.

Let \(j\in\N\). Let \(Y:[T_j^\vartheta,T_{j+1}^\vartheta]\to[1,\infty)\) be absolutely continuous. Let \(h:[T_j^\vartheta,T_{j+1}^\vartheta]\to\R\) be continuous, and set \(M_h:=1+\max_{t\in[T_j^\vartheta,T_{j+1}^\vartheta]}|h(t)|\), and \(Y^*:=\max_{t\in[T_j^\vartheta,T_{j+1}^\vartheta]}Y(t)\). Let \(g_h^{\mathrm{cmp}},g_h^{\mathrm{rst}}, g_{\mathrm{sel}}^Q, g_1^{\mathrm{cmp}},g_1^{\mathrm{rst}}, g_0^{\mathrm{cmp}},g_0^{\mathrm{rst}} \) be measurable. Let \(0 \le \delta \le \delta_{\mathrm{sel}}\), and let \(e_{\mathrm{sel}}\) be measurable with \(\|e_{\mathrm{sel}}\|_{L^\infty([T_j^\vartheta,T_{j+1}^\vartheta])} \le \delta\).

Let \(w\) solve
\[
w'(t)
=
P_{\mathrm{sel}}\bigl(
h(t),Y(t),
(g_h^{\mathrm{cmp}}(t),g_h^{\mathrm{rst}}(t),
g_{\mathrm{sel}}^Q(t),
g_1^{\mathrm{cmp}}(t),g_1^{\mathrm{rst}}(t),
g_0^{\mathrm{cmp}}(t),g_0^{\mathrm{rst}}(t)),
w(t)
\bigr)
+
e_{\mathrm{sel}}(t),
\]
write \(w=(u_h,z_1,z_0), u_h=(x_h,q_{1,h},q_{2,h}), z_\iota=(\zeta_\iota,\rho_\iota,\phi_\iota)\), and define \(H_{\mathrm{sel}}(w):=1+\phi_1(2\phi_0-1)\). Define as well the reset state \(w_*:=((0,0,1),(0,1,0),(0,1,0))\in\R^9\), and assume \(\|w(T_j^\vartheta)-w_*\| \le r_{\mathrm{sel}}^0(\bar\chi_{\mathrm{sel}}^{\mathrm{out}})\).

\textbf{Rough bounds.}
Assume only that
\begin{equation}
0\le
g_h^{\mathrm{cmp}}(t),g_h^{\mathrm{rst}}(t),
g_{\mathrm{sel}}^Q(t),
g_1^{\mathrm{cmp}}(t),g_1^{\mathrm{rst}}(t),
g_0^{\mathrm{cmp}}(t),g_0^{\mathrm{rst}}(t)
\le C_{\mathrm{sel},g}
\qquad(t\in[T_j^\vartheta,T_{j+1}^\vartheta]).
\label{hyp:selector-bounded-gates}
\end{equation}

Then \begin{align}
|H_{\mathrm{sel}}(w(t))|+\|w(t)\|
\le
\Pi_{\mathrm{sel}}(M_h+Y^*)
\qquad(t\in[T_j^\vartheta,T_{j+1}^\vartheta]).
\label{SEL.S}    
\end{align}

\textbf{Accuracy bounds.}
Assume, in addition to \eqref{hyp:selector-bounded-gates}, that for some \(a\in\{0,1,2\}\), \begin{align}
|Y'(t)|\le 1+Y(t)^{3/2}
\qquad\text{for a.e. }t\in[T_j^\vartheta,T_{j+1}^\vartheta].
\label{hyp:selector-Y-derivative}    
\end{align}
Assume also that \begin{align}
\max_{t\in I_{1}^{\mathrm{work},\vartheta}(j)}|h(t)-a|
\le\rho\le\rho_{\mathrm{sel}},
\label{SEL.in}    
\end{align}
and \begin{align}
Y(t)\ge A_{\mathrm{sel}}
\qquad(t\in[T_j^\vartheta,S_j^\vartheta]).
\label{hyp:selector-Y-lower}    
\end{align}
Set \(Y_*:=\min_{t\in I_{2}^{\mathrm{work},\vartheta}(j)}Y(t)\).

Assume that the pair \((g_h^{\mathrm{cmp}},g_h^{\mathrm{rst}})\) satisfies \eqref{hyp:sigma-bounded-gates}, \eqref{hyp:sigma-accurate-gates}, and \eqref{hyp:sigma-after-reset-gates} of Proposition~\ref{prop:app-sigma-block}, with \begin{equation}
    \begin{aligned}
&(J_{\sigma}^{\mathrm{cmp}},I_{\sigma}^{\mathrm{work}},I_{\sigma}^{\mathrm{hold}},
J_{\sigma}^{\mathrm{rst,on}},J_{\sigma}^{\mathrm{rst}})
=
(J_{1}^{\mathrm{cmp}},I_{1}^{\mathrm{work}},I_{\sigma h}^{\mathrm{hold}},
J_{\mathrm{sel}}^{\mathrm{rst,on}},J_{\mathrm{sel}}^{\mathrm{rst}}),\\
& g_\sigma^{\mathrm{cmp}}=g_h^{\mathrm{cmp}},
\qquad
g_\sigma^{\mathrm{rst}}=g_h^{\mathrm{rst}},
\qquad
M_\sigma=M_h,
\qquad
C_{\mathcal F}=C_{\mathrm{sel},g},
\qquad
A_\sigma\le A_{\mathrm{sel}},
\label{hyp:selector-head-gates}        
    \end{aligned}
\end{equation}
and with the same \(Y\) in \eqref{hyp:sigma-after-reset-gates}.

Assume also that, for each \(\iota\in\{0,1\}\),
\begin{equation}
\begin{aligned}
&g_\iota^{\mathrm{cmp}}(t)+g_\iota^{\mathrm{rst}}(t)
\le
\frac{1}{A_{\mathrm{sel}}\Pi_{\mathrm{sel}}(M_h+Y^*)^4}
\qquad
\bigl(t\in [T_j^\vartheta,S_j^\vartheta]\setminus
(I_2^{\mathrm{work},\vartheta}(j)\cup J_{\mathrm{sel}}^{\mathrm{rst},\vartheta}(j))\bigr),\\
&g_{\mathrm{sel}}^Q(t)\ge\frac9{10}
\qquad(t\in I_{2}^{\mathrm{work},\vartheta}(j)),\\
&g_\iota^{\mathrm{cmp}}(t)\ge\frac9{10}
\qquad(t\in J_{2}^{\mathrm{cmp},\vartheta}(j)),\\
&g_\iota^{\mathrm{rst}}(t)\le Y(t)^{-4}
\qquad(t\in I_{2}^{\mathrm{work},\vartheta}(j)),\\
&g_\iota^{\mathrm{rst}}(t)\ge\frac9{10}
\qquad(t\in J_{\mathrm{sel}}^{\mathrm{rst,on},\vartheta}(j)),\\
&g_\iota^{\mathrm{cmp}}(t)+g_{\mathrm{sel}}^Q(t)
\le
\frac{1}{A_{\mathrm{sel}}\Pi_{\mathrm{sel}}(M_h+Y^*)^4}
\qquad(t\in J_{\mathrm{sel}}^{\mathrm{rst},\vartheta}(j)),\\
&g_{\mathrm{sel}}^Q(t)
\le
\frac{1}{A_{\mathrm{sel}}\Pi_{\mathrm{sel}}(M_h+Y^*)^4}
\qquad
\bigl(t\in[\max J_{\mathrm{sel}}^{\mathrm{rst},\vartheta}(j),S_j^\vartheta]\bigr),\\
&g_\iota^{\mathrm{cmp}}(t)+g_{\mathrm{sel}}^Q(t)+g_\iota^{\mathrm{rst}}(t)\le Y(t)^{-4}
\qquad
\bigl(t\in[\max J_{\mathrm{sel}}^{\mathrm{rst},\vartheta}(j),T_{j+1}^\vartheta]\bigr).
\end{aligned}
\label{hyp:selector-switch-gates}
\end{equation}

Then \begin{align}
|H_{\mathrm{sel}}(w(t))-a|
\le
\frac{
\bar\chi_{\mathrm{sel}}^{\mathrm{out}}
+
C_{\mathrm{sel}}\delta
}{Y_*}
\qquad(t\in I_{\mathrm{sel}}^{\mathrm{hold},\vartheta}(j)),
\label{SEL.1}    
\end{align}
\begin{align}
\|w(S_j^\vartheta)-w_*\|
\le
\bar\chi_{\mathrm{sel}}^{\mathrm{rst}}
+
C_{\mathrm{sel}}\delta,
\label{SEL.2}    
\end{align}
and, writing \(M_{\mathrm{sel},2}(t):= 1+\max_{\tau\in[S_j^\vartheta,t]}|h(\tau)|\) for \(t\in J_2^\vartheta(j)\), one has \begin{align}
\|w'(t)\|
\le
C_{\mathrm{sel}}
\Bigl(\Pi_{\mathrm{sel}}(M_{\mathrm{sel},2}(t))Y(t)^{-1}+\delta\Bigr)
\qquad\text{for a.e. }t\in J_2^\vartheta(j).
\label{SEL.3}    
\end{align}
\end{proposition}

\begin{proof}
The construction combines one error-correcting \(\sigma\)-computation applied to \(h\) with two internal \(0/1\)-switch computations. The \(\sigma\)-computation produces a value close to \(\sigma(h)\). From that value we form two polynomial quantities whose signs distinguish the three cases \(h=0,1,2\). The two switch computations turn those signs into approximate \(0/1\) values, and the final output is
\[
H_{\mathrm{sel}}=1+\phi_1(2\phi_0-1),
\]
which takes the approximate values \(\{0,1,2\}\).

\medskip
\noindent\textbf{The \(\sigma(h)\)-computation.}
Choose a constant \(C_\phi\ge1\), and set \(\eta_{\mathrm{sel}} := \min\left\{ \frac{\bar\chi_{\mathrm{sel}}^{\mathrm{out}}} {2C_\phi \bigl(2(1+T_{\mathrm{cyc}})+3\bigr)}, \frac{1}{1000} \right\}\). Set \(\rho_{\mathrm{sel}} := \frac18\). Apply Proposition~\ref{prop:app-sigma-block} to the input \(h(t)\), with \(C_{\mathcal F}=C_{\mathrm{sel},g}\), and intervals \((J_1^{\mathrm{cmp}},I_1^{\mathrm{work}},I_{\sigma h}^{\mathrm{hold}}, J_{\mathrm{sel}}^{\mathrm{rst,on}},J_{\mathrm{sel}}^{\mathrm{rst}})\), desired output error \(\eta_{\mathrm{sel}}\), and desired reset error \(\bar\chi_{\mathrm{sel}}^{\mathrm{rst}}/10\). Let \(A_h, C_h, \delta_h, r_h^0\) denote the corresponding constants supplied by that proposition. Choose \(0<r_{\mathrm{sel}}^0(\bar\chi_{\mathrm{sel}}^{\mathrm{out}}) \le \min\left\{r_h^0,\frac{\eta_{\rm sel}}{12}\right\}\). We choose \(A_{\mathrm{sel}}\ge A_h, 0<\delta_{\mathrm{sel}}\le\delta_h, C_h\delta_{\mathrm{sel}} \le \frac1{100}, \eta_{\mathrm{sel}}+\delta_{\mathrm{sel}} \le 1\). Let \(u_h=(x_h,q_{1,h},q_{2,h})\) be its state. Write \(\Sigma_h(t) := x_h(t)- 0.2 q_{1,h}(t)\).

\medskip
\noindent\textbf{The two \(0/1\)-switch computations.}
Define
\[
U_1 := 4\left((\Sigma_h-1)^2-\frac12\right),
\qquad
U_0 := 4\left(\frac{\Sigma_h}{2}-\frac12\right).
\]
The variable \(h\) is intended to be one of \(0,1,2\). The quantity \(U_1\) distinguishes \(h=1\) from \(h=0,2\): it is positive near \(0\) and \(2\), and negative near \(1\). Once \(h=1\) has been excluded, \(U_0\) distinguishes \(h=0\) from \(h=2\): it is negative near \(0\) and positive near \(2\).

For each \(\iota\in\{0,1\}\), write \(z_\iota = (\zeta_\iota,\rho_\iota,\phi_\iota)\). Choose a positive constant \(K_\zeta\) large enough to dominate in all of the estimates in which it appears below. Let \(K_\rho>0\) and \(K_\phi \ge 1\) be additional constants, to be chosen as specified below. Set
\[
G_\iota^+
:=
\left[\frac12(1+\zeta_\iota\rho_\iota)\right]^2,
\qquad
G_\iota^-
:=
\left[\frac12(1-\zeta_\iota\rho_\iota)\right]^2.
\]
The switch equations are \begin{equation}
\begin{aligned}
&\zeta_\iota' =
K_\zeta g_\iota^{\mathrm{cmp}}(Y U_\iota-\zeta_\iota)^3
-
K_\zeta g_\iota^{\mathrm{rst}}\zeta_\iota^3,\\
&\rho_\iota' =
-g_\iota^{\mathrm{cmp}}K_\zeta
\zeta_\iota(YU_\iota-\zeta_\iota)^3\rho_\iota^3
-
K_\rho (g_\iota^{\mathrm{cmp}}+g_{\mathrm{sel}}^Q)
Y^3(1+U_\iota^2)^2(1+\zeta_\iota^2)\rho_\iota
\bigl(\rho_\iota^2(1+\zeta_\iota^2)-1\bigr)
-
K_\rho g_\iota^{\mathrm{rst}}(\rho_\iota-1)^3,\\
&\phi_\iota'
=
K_\phi g_\iota^{\mathrm{cmp}}Y G_\iota^+(1-\phi_\iota)
-
K_\phi g_\iota^{\mathrm{cmp}}Y G_\iota^-\phi_\iota
-
K_\phi g_\iota^{\mathrm{rst}}\phi_\iota.
\end{aligned}
\label{SEL.swODE}
\end{equation}
These equations have the following purpose. The term \(K_\zeta g_\iota^{\mathrm{cmp}}(YU_\iota-\zeta_\iota)^3\) drives \(\zeta_\iota\) toward \(YU_\iota\) on \(J_2^{\mathrm{cmp},\vartheta}(j)\), where \(g_\iota^{\mathrm{cmp}}\ge9/10\), while \(-K_\zeta g_\iota^{\mathrm{rst}}\zeta_\iota^3\) resets \(\zeta_\iota\). The equation for \(\rho_\iota\) is chosen so that \( \rho_\iota^2(1+\zeta_\iota^2)\) is driven toward \(1\). The factor \(g_{\mathrm{sel}}^Q\) keeps this normalization active throughout \(I_2^{\mathrm{work},\vartheta}(j)\), including the part before \(J_2^{\mathrm{cmp},\vartheta}(j)\). The additional factor \(g_\iota^{\mathrm{cmp}}\) in the same normalizing term ensures that the normalizing force is also present whenever the chain-rule compensation term \(-g_\iota^{\mathrm{cmp}}K_\zeta \zeta_\iota(YU_\iota-\zeta_\iota)^3\rho_\iota^3\) is present. Thus \(\zeta_\iota\rho_\iota\) approximates \(\frac{\zeta_\iota}{\sqrt{1+\zeta_\iota^2}}\), which is close to \(+1\) when \(U_\iota\) is positive (since in that case \(YU_\iota\) will be very large and positive) and close to \(-1\) when \(U_\iota\) is negative (since in that case \(YU_\iota\) will be very large and negative). The equation for \(\phi_\iota\) then drives \(\phi_\iota\) toward \(1\) or \(0\), respectively. The output of the switches is then given by \(H_{\mathrm{sel}}(w)\).

The polynomial vector field \(P_{\mathrm{sel}}\) is defined by the \(\sigma(h)\) equations together with \ref{SEL.swODE} for \(\iota=0,1\). Thus the full set of equations, including perturbations, is
\[
w'
=
P_{\mathrm{sel}}(h,Y,(g_h^{\mathrm{cmp}},g_h^{\mathrm{rst}},
g_{\mathrm{sel}}^Q,
g_1^{\mathrm{cmp}},g_1^{\mathrm{rst}},
g_0^{\mathrm{cmp}},g_0^{\mathrm{rst}}),w)+e_{\mathrm{sel}}.
\]
Write \(e_{\mathrm{sel}}=(e_h,e_1,e_0), e_\iota=(\xi_{\zeta,\iota},\xi_{\rho,\iota},\xi_{\phi,\iota})\) for \(\iota=0,1\). Since \(\|e_{\mathrm{sel}}\|_{L^\infty}\le\delta\), each component perturbation is also bounded by \(\delta\): \(|\xi_{\zeta,\iota}|,\ |\xi_{\rho,\iota}|,\ |\xi_{\phi,\iota}| \le \delta\).

\medskip 
\noindent
\textbf{Rough bounds.}
By the choice of \(r_{\mathrm{sel}}^0(\bar\chi_{\mathrm{sel}}^{\mathrm{out}})\), the hypothesis \(\|w(T_j^\vartheta)-w_*\| \le r_{\mathrm{sel}}^0(\bar\chi_{\mathrm{sel}}^{\mathrm{out}})\)
implies \(\|u_h(T_j^\vartheta)-(0,0,1)\| \le r_h^0\), which is \eqref{hyp:sigma-initial-state} for the \(\sigma(h)\)-component. By definition, \eqref{hyp:sigma-full-input} is satisfied for \(s(t) := h(t)\) and \(M_\sigma=M_h\).

Then assume \eqref{hyp:selector-bounded-gates}. By \ref{SB3} and
\ref{SB5} of Proposition~\ref{prop:app-sigma-block},
\[
\max_{t\in[T_j^\vartheta,T_{j+1}^\vartheta]}\|u_h(t)\|
+
\max_{t\in[T_j^\vartheta,T_{j+1}^\vartheta]}|\Sigma_h(t)|
\le C_h M_h.
\]
Therefore the two polynomial inputs \(U_1,U_0\) satisfy
\[
|U_1(t)|+|U_0(t)| \le P_U(M_h)
\qquad(t\in[T_j^\vartheta,T_{j+1}^\vartheta])
\]
for a polynomial \(P_U\) with nonnegative coefficients.

We now prove that the two switch systems remain bounded by polynomials in \(M_h+Y^*\). Note first that, from \(|U_1(t)|+|U_0(t)| \le P_U(M_h)\) alone, the targets \(Y(t)U_\iota(t)\) satisfy \(|Y(t)U_\iota(t)|\le P_U^{\#}(M_h+Y^*)\) for \(\iota = 0,1\) and a polynomial \(P_U^{\#}\) with nonnegative coefficients.

Fix \(\iota\in\{0,1\}\). We first bound \(\zeta_\iota\). Let \(T_{\mathrm{cyc}}\) be an upper bound for the physical length of one clock cycle. By the choice of \(r_{\mathrm{sel}}^0(\bar\chi_{\mathrm{sel}}^{\mathrm{out}})\), \(|\zeta_\iota(T_j^\vartheta)| \le \frac{\eta_{\mathrm{sel}}}{4} \le1\). Choose a polynomial \(P_\zeta\) with nonnegative coefficients such that, for \(s\ge1\), \(P_\zeta(s)\ge 2P_U^{\#}(s)+T_{\mathrm{cyc}}+2\), and set \(B := 2P_U^{\#}(M_h+Y^*)+1\). Whenever \(\zeta_\iota(t)>B\), we have \(YU_\iota-\zeta_\iota \le P_U^{\#}(M_h+Y^*)-B < 0\). Hence the compute term \(K_\zeta g_\iota^{\mathrm{cmp}}(YU_\iota-\zeta_\iota)^3\) is nonpositive, and the reset term \(-K_\zeta g_\iota^{\mathrm{rst}}\zeta_\iota^3\) is also nonpositive. Therefore, at every time for which \(\zeta_\iota(t) > B\), the unperturbed part of \(\zeta_\iota'\) is nonpositive. Hence the actual perturbed equation gives \(\zeta_\iota'(t)\le \xi_{\zeta,\iota}(t)\le |\xi_{\zeta,\iota}(t)| \le \delta \le 1\) for a.e. \(t\). Since \(\zeta_\iota(T_j^\vartheta)\le1<B\), the function \(\zeta_\iota\) cannot exceed \(B+T_{\mathrm{cyc}}\) during the cycle. Thus \(\zeta_\iota(t)\le B+T_{\mathrm{cyc}}\le P_\zeta(M_h+Y^*)\). Applying the same argument to \(-\zeta_\iota\) gives the lower bound. Hence
\[
|\zeta_\iota(t)| \le P_\zeta(M_h+Y^*) \qquad(t\in[T_j^\vartheta,T_{j+1}^\vartheta]).
\]

We next bound \(\rho_\iota\). Recall that \begin{equation}
\begin{aligned} \rho_\iota' ={}& -g_\iota^{\mathrm{cmp}}K_\zeta \zeta_\iota(YU_\iota-\zeta_\iota)^3\rho_\iota^3 \\ &- K_\rho (g_\iota^{\mathrm{cmp}}+g_{\mathrm{sel}}^Q) Y^3(1+U_\iota^2)^2(1+\zeta_\iota^2)\rho_\iota \bigl(\rho_\iota^2(1+\zeta_\iota^2)-1\bigr) \\ &- K_\rho g_\iota^{\mathrm{rst}}(\rho_\iota-1)^3 +\xi_{\rho,\iota}. 
\end{aligned}   
\label{SEL.rho-eq}
\end{equation}
with \(|\xi_{\rho,\iota}|\le\delta \le 1\). As usual, we would like to show that when \(\rho_\iota\) rises above (falls below) a certain threshold, the terms in \ref{SEL.rho-eq} conspire to drive its value back down (up). However, even for large positive (negative) \(\rho_\iota\) the first term in \ref{SEL.rho-eq} doesn't necessarily take negative (positive) values (whether it does or not depends on the sign of \(YU_\iota -\zeta_\iota\)). Therefore we must show that even when the first term in \ref{SEL.rho-eq} has the wrong sign, the second term in \ref{SEL.rho-eq} absorbs it, and their sum produces a \(\rho_\iota'\) of the desired sign. 

To do so, we use the elementary inequality \begin{align}
|\zeta_\iota|\,|YU-\zeta_\iota|^3 \le C_0\,Y^3(1+U^2)^2(1+\zeta_\iota^2)^2 \qquad(Y\ge1). 
\label{SEL.rho-ineq}    
\end{align}
To see that this is true, first note that, using the triangle inequality and \((a+b)^3 \le 4(a^3 +b^3)\) for nonnegative \(a,b\), one has \(|\zeta_\iota|(Y|U|+|\zeta_\iota|)^3 \le 4|\zeta_\iota|Y^3|U|^3 +4|\zeta_\iota|^4\). Now clearly the first term satisfies \(4|\zeta_\iota|Y^3|U|^3 \le 4Y^3(1+\zeta_\iota^2)^2(1+U^2)^2\), and the second term also satisfies \(4|\zeta_\iota|^4 \le 4Y^3(1+U^2)^2(1+\zeta_\iota^2)^2\), so that \ref{SEL.rho-ineq} holds for, e.g. \(C_0 = 8\). Choose \(K_\rho\ge 8C_0K_\zeta\). Then \begin{align}
K_\rho Y^3(1+U^2)^2(1+\zeta_\iota^2)^2 \ge 8K_\zeta|\zeta_\iota|\,|YU-\zeta_\iota|^3
\label{SEL.rho-dom}
\end{align} for all \(Y\ge1\) and all real \(U,\zeta_\iota\). 

After decreasing \(r_{\mathrm{sel}}^0(\bar\chi_{\mathrm{sel}}^{\mathrm{out}})\), we may assume \(|\rho_\iota(T_j^\vartheta)| \le 2 \). Suppose first that, at some time, \(\rho_\iota\ge2\). Then \begin{align*}
\rho_\iota^2(1+\zeta_\iota^2)-1 \ge \frac34\,\rho_\iota^2(1+\zeta_\iota^2). 
\end{align*}
Consequently the second term in \ref{SEL.rho-eq} is at most \begin{align}
-\frac34K_\rho (g_\iota^{\mathrm{cmp}}+g_{\mathrm{sel}}^Q) Y^3(1+U_\iota^2)^2 (1+\zeta_\iota^2)^2\rho_\iota^3. 
\label{SEL.rho-upper2}     
\end{align}
Now, as mentioned above, even with \(\rho_\iota\ge2\), the first term in \ref{SEL.rho-eq} may be positive. However, the absolute value of its possible positive part is at most \(g_\iota^{\mathrm{cmp}}K_\zeta |\zeta_\iota|\,|YU_\iota-\zeta_\iota|^3\rho_\iota^3\). By \ref{SEL.rho-dom}, and since \( g_\iota^{\mathrm{cmp}}+g_{\mathrm{sel}}^Q\ge g_\iota^{\mathrm{cmp}}\), the negative quantity in \ref{SEL.rho-upper2} absorbs \(g_\iota^{\mathrm{cmp}}K_\zeta |\zeta_\iota|\,|YU_\iota-\zeta_\iota|^3\rho_\iota^3\); their sum is still nonpositive. The third term in \ref{SEL.rho-eq} is also nonpositive when \(\rho_\iota\ge2\). Hence \begin{align}
\rho_\iota'(t)\le |\xi_{\rho,\iota}(t)|\le1 \qquad\text{whenever }\rho_\iota(t)\ge2. 
\label{SEL.rho-upper}     
\end{align}
Similarly, if \(\rho_\iota\le-2\), then the second term in \ref{SEL.rho-eq} is nonnegative and absorbs the possible negative part of the first term. The third term in \ref{SEL.rho-eq} is also nonnegative, since \((\rho_\iota-1)^3<0\). Thus \begin{align}
\rho_\iota'(t)\ge -|\xi_{\rho,\iota}(t)|\ge-1 \qquad\text{whenever }\rho_\iota(t)\le-2. 
\label{SEL.rho-lower}    
\end{align}
From \(|\rho_\iota(T_j^\vartheta)| \le 2\), \ref{SEL.rho-upper}, and \ref{SEL.rho-lower}, \(|\rho_\iota(t)|\le2+T_{\mathrm{cyc}}\) for \(t\in[T_j^\vartheta,T_{j+1}^\vartheta]\). After enlarging \(\Pi_{\mathrm{sel}}\), this gives the desired rough bound for \(\rho_\iota\).

It remains to bound \(\phi_\iota\). Its differential equation (including the perturbation term) is
\[
\phi_\iota'
=
K_\phi g_\iota^{\mathrm{cmp}}Y G_\iota^+(1-\phi_\iota)
-
K_\phi g_\iota^{\mathrm{cmp}}Y G_\iota^-\phi_\iota
-
K_\phi g_\iota^{\mathrm{rst}}\phi_\iota
+
\xi_{\phi,\iota},
\]
where we recall \(G_\iota^\pm \ge 0\). If \(\phi_\iota > 1\), then the three first terms are all nonpositive. Hence \(\frac{d}{dt}(\phi_\iota-1)\le |\xi_{\phi,\iota}| \le 1\). If \(\phi_\iota<0\), then the three first terms are all nonnegative, and therefore \(\frac{d}{dt}(-\phi_\iota)_+\le |\xi_{\phi,\iota}| \le 1\). After decreasing \(r_{\mathrm{sel}}^0(\bar\chi_{\mathrm{sel}}^{\mathrm{out}})\), we may assume \(|\phi_\iota(T_j^\vartheta)|\le1\). From this fact and the two inequalities directly above, we have that \(|\phi_\iota| \le 1+T_{\rm cyc}\) for \(t\in [T_j^\vartheta,T_{j+1}^\vartheta]\). After enlarging $\Pi_{\rm sel}$, this gives the desired rough bound for $\phi_\iota$, \begin{align}
|\phi_\iota(t)|\le C_{\phi,0}
\qquad(t\in[T_j^\vartheta,T_{j+1}^\vartheta]),
\label{SEL.phiS}    
\end{align}
for some constant \(C_{\phi,0}\).

Applying these estimates for \(\iota=0,1\), and using \(H_{\mathrm{sel}}=1+\phi_1(2\phi_0-1)\), we obtain, after enlarging \(\Pi_{\mathrm{sel}}\), that \(|H_{\mathrm{sel}}(w(t))|+\|w(t)\| \le \Pi_{\mathrm{sel}}(M_h+Y^*)\) for \(t\in[T_j^\vartheta,T_{j+1}^\vartheta]\). This proves \ref{SEL.S}. After enlarging \(\Pi_{\mathrm{sel}}\), we may also assume \(\Pi_{\mathrm{sel}}(s)\ge1\) for \(s\ge1\).

\medskip
\noindent\textbf{Accuracy bounds.}
Assume \ref{SEL.in}, \ref{hyp:selector-Y-derivative}, \ref{hyp:selector-Y-lower}, \ref{hyp:selector-head-gates}, and \ref{hyp:selector-switch-gates}. The proof is organized by the three main intervals over which different information is available. First, over the interval \([T_j^\vartheta,\min I_2^{\mathrm{work},\vartheta}]\), we do not yet use the signs of \(U_\iota\); we only show that the switch variables have not moved far from their reset values. Next, on the interval \(I_2^{\mathrm{work},\vartheta}\), we show that the \(\sigma(h)\)-computation has already produced its outputs \(\Sigma_h(t)\) (so that the signs of \(U_\iota\) are usable), and that the gate \(g_{\mathrm{sel}}^Q\) keeps \(Q_\iota = \rho_\iota^2(1+\zeta_\iota^2)\) in a fixed interval, and \(\rho_\iota>0\) (these are required for the subsequent computation to proceed). Finally, on \(J_2^{\mathrm{cmp},\vartheta}\), the switch compute gate turns on; there, \(\zeta_\iota/Y\) is forced to have the correct sign, \(Q_\iota\) is forced very close to \(1\), and \(\phi_\iota \) is forced close to 0 or \(1\), all before \(I_{\mathrm{sel}}^{\mathrm{hold},\vartheta}\) starts. In particular, define \(\varepsilon := (\eta_{\mathrm{sel}}+\delta)/Y_*\). Since \(Y_*\ge1\), and since \(\delta_{\mathrm{sel}}\) was chosen so that \(\eta_{\mathrm{sel}}+\delta_{\mathrm{sel}}\le1\), we have \(0<\varepsilon\le1\). We would like to show that, if \(U_\iota\ge1\) on \(I_2^{\mathrm{work},\vartheta}(j)\), then \begin{align}
|\phi_\iota(t)-1|
\le
C_\phi\varepsilon
\qquad(t\in I_{\mathrm{sel}}^{\mathrm{hold},\vartheta}(j)),
\label{SEL.sw+}    
\end{align}
and if \(U_\iota\le -1\) on \(I_2^{\mathrm{work},\vartheta}(j)\), then \begin{align}
|\phi_\iota(t)|
\le
C_\phi\varepsilon
\qquad(t\in I_{\mathrm{sel}}^{\mathrm{hold},\vartheta}(j)).
\label{SEL.sw-}    
\end{align}
We will prove \ref{SEL.sw+}; the proof of \ref{SEL.sw-} is the same with all signs reversed.

The first of the three parts of the proof is easy. On \([T_j^\vartheta,\min I_2^{\mathrm{work},\vartheta}(j)]\), the first line of \eqref{hyp:selector-switch-gates} gives \(g_\iota^{\mathrm{cmp}}+g_\iota^{\mathrm{rst}} \le \frac{1}{A_{\mathrm{sel}}\Pi_{\mathrm{sel}}(M_h+Y^*)^4}\). By \ref{SEL.S}, and after enlarging \(\Pi_{\mathrm{sel}}\), the factors \(K_\zeta(YU_\iota -\zeta_\iota)^3\) and \(K_\zeta \zeta_\iota^3\) in the differential equation for \(\zeta_\iota\), and the factors \(K_\phi YG_\iota^+(1-\phi_\iota)\), \( K_\phi Y G_\iota^- \phi_\iota, \) and \(K_\phi \phi_\iota\) in the differential equation for \(\phi_\iota\) are all bounded by \(C\Pi_{\mathrm{sel}}(M_h+Y^*)^4\). Therefore, for \(T_j^\vartheta \le t \le \min I_2^{\mathrm{work},\vartheta}(j)\), we have \[
|\zeta_\iota'(t)|+ |\phi_\iota'(t)|\le \frac{C}{A_{\mathrm{sel}} }+\delta. 
\] 
By the choice of \(r_{\mathrm{sel}}^0(\bar\chi_{\mathrm{sel}}^{\mathrm{out}})\),
\[
|\zeta_\iota(T_j^\vartheta)|+
|\rho_\iota(T_j^\vartheta)-1|+
|\phi_\iota(T_j^\vartheta)|
\le
\frac{\eta_{\mathrm{sel}}}{4}.
\]
Thus, after increasing \(A_{\mathrm{sel}}\) and decreasing \(\delta_{\mathrm{sel}}\), this gives  \begin{align}
|\zeta_\iota(t)|+|\phi_\iota(t)| \le \eta_{\mathrm{sel}} \qquad(T_j^\vartheta\le t\le \min I_2^{\mathrm{work},\vartheta}(j)). 
\label{SEL.switch-entry}     
\end{align}
Rather than also directly controlling \(\rho_\iota\), it is more useful to control \(Q_\iota:=\rho_\iota^2(1+\zeta_\iota^2)\). We want to record that \(Q_\iota\) stays near \(1\), and that \(\rho_\iota\) stays positive. We shall use the following identity several times. Differentiating \(Q_\iota\) and using the two differential equations for \(\zeta_\iota\) and \(\rho_\iota\) gives \begin{equation}
\begin{aligned} 
Q_\iota' &= -2K_\rho (g_\iota^{\mathrm{cmp}}+g_{\mathrm{sel}}^Q) Y^3(1+U_\iota^2)^2 Q_\iota(1+\zeta_\iota^2)(Q_\iota-1)\\ 
&- 2K_\zeta g_\iota^{\mathrm{cmp}} \zeta_\iota(YU_\iota-\zeta_\iota)^3\rho_\iota^2(Q_\iota-1) + E_{Q,\iota}, 
\label{SEL.Qdot}
\end{aligned}    
\end{equation}
where \begin{equation}
\begin{aligned}
E_{Q,\iota} = -2K_\rho g_\iota^{\mathrm{rst}} \rho_\iota(1+\zeta_\iota^2)(\rho_\iota-1)^3 - 2K_\zeta g_\iota^{\mathrm{rst}}\rho_\iota^2\zeta_\iota^4 + 2\rho_\iota(1+\zeta_\iota^2)\xi_{\rho,\iota} + 2\zeta_\iota\rho_\iota^2\xi_{\zeta,\iota}. 
\end{aligned}    
\label{SEL.EQ} 
\end{equation}

Since \(|\zeta_\iota(T_j^\vartheta)| + |\rho_\iota(T_j^\vartheta)-1| \le \frac{\eta_{\mathrm{sel}}}{4} \le \frac{1}{4000}\) from the definition of \(Q_\iota\) we can write \(\frac78\le Q_\iota(T_j^\vartheta)\le \frac98, \qquad \rho_\iota(T_j^\vartheta)>0\). We claim that \begin{align}
\frac34\le Q_\iota(t)\le \frac54, \qquad \rho_\iota(t)>0 \qquad(T_j^\vartheta\le t\le \min I_2^{\mathrm{work},\vartheta}(j)).
\label{SEL.Q-entry}
\end{align} 
Indeed, suppose first that \(Q_\iota\in[3/4,5/4]\) on an interval ending before or at \(\min I_2^{\mathrm{work},\vartheta}(j)\). By \ref{SEL.switch-entry}, \(\zeta_\iota\) is bounded by a constant on that interval. Note that the sign of the first term in \ref{SEL.Qdot} depends entirely on the value \(Q_\iota -1\), so that if \(Q_\iota(t) = 3/4\), the first term in \ref{SEL.Qdot} is nonnegative, and vice versa if \(Q_\iota(t) = 5/4\). As for the second term in \ref{SEL.Qdot}, by \ref{SEL.S} (as above) the factor \(2K_\zeta \zeta_\iota (YU_\iota-\zeta_\iota)^3 \rho_\iota^2 (Q_\iota-1)\) is bounded by \(C\Pi_{\mathrm{sel}}(M_h+Y^*)^4\), after enlarging \(\Pi_{\mathrm{sel}}\). Meanwhile, on \([T_j^\vartheta,\min I_2^{\mathrm{work},\vartheta}(j)]\) we have that \(g_\iota^{\mathrm{cmp}}\) is bounded by the first line of \eqref{hyp:selector-switch-gates}; the result is that the absolute value of the second term in \ref{SEL.Qdot} is bounded above by \(C/A_{\mathrm{sel}}\). The reset terms in \ref{SEL.EQ} are bounded in the same way, and the perturbation terms are bounded by \(C\delta\). Hence the terms in \ref{SEL.Qdot} other than the first term are all bounded by \(C(A_{\mathrm{sel}}^{-1}+\delta)\). Since \(Q_\iota(T_j^\vartheta)\in[7/8,9/8]\), by increasing \(A_{\mathrm{sel}}\) and shrinking \(\delta_{\mathrm{sel}}\) we can prevent \(Q_\iota\) from reaching either \(3/4\) or \(5/4\) before \(\min I_2^{\mathrm{work},\vartheta}(j)\). This proves the bounds for \(Q_\iota\). Since \(Q_\iota=\rho_\iota^2(1+\zeta_\iota^2)\), the lower bound on \(Q_\iota\) prevents \(\rho_\iota\) from vanishing. Together with \(\rho_\iota(T_j^\vartheta)>0\), this gives \(\rho_\iota(t)>0\) on \([T_j^\vartheta, \min I_2^{\mathrm{work},\vartheta}(j)]\). This takes care of the first part of the proof: the selector gadget variables are controlled on \([T_j^\vartheta, \min I_2^{\mathrm{work},\vartheta}(j)]\).

We proceed to the second part of the proof: we want to further control the selector gadget variables on the entirety of \(I_2^{\mathrm{work},\vartheta}(j)\). By \ref{SEL.in} and the choices of \(\rho_{\mathrm{sel}}\), \(\eta_{\mathrm{sel}}\), and \(\delta_{\mathrm{sel}}\), \(\rho+\eta_{\mathrm{sel}}+C_h\delta \le \frac18+\frac1{1000}+\frac1{100} < \frac14\). Thus \ref{SB1.5} of Proposition~{\ref{prop:app-sigma-block}}, applied to the \(\sigma(h)\)-component with \(s_*=a\), gives \begin{align}
|\Sigma_h(t)-a|
\le
(0.4\pi-1)\rho+\eta_{\mathrm{sel}}+C_h\delta
\le
\frac{0.4\pi-1}{8}
+
\frac1{1000}
+
\frac1{100}
<
\frac18
\qquad(t\in I_{\sigma h}^{\mathrm{hold},\vartheta}(j)).
\label{SEL.a1}    
\end{align}
Because \(I_2^{\mathrm{work}}\subset \Int I_{\sigma h}^{\mathrm{hold}}\), the estimate \ref{SEL.a1} holds throughout \(I_2^{\mathrm{work},\vartheta}(j)\).

We now bound the signs of \(U_1\) and \(U_0\). By \ref{SEL.a1}, \(|\Sigma_h(t)-a|\le \frac18\) for \(t\in I_2^{\mathrm{work},\vartheta}(j)\), the required bounds on the signs of \(U_1\) and \(U_0\) are immediate: if \(a=0\), then \((\Sigma_h-1)^2\ge \left(\frac78\right)^2\) and \(\Sigma_h/2-\frac12\le -\frac{7}{16}\), so \(U_1\ge1\) and \(U_0\le -1\). If \(a=1\), then \((\Sigma_h-1)^2\le \left(\frac18\right)^2\), so \(U_1\le -1\). If \(a=2\), then \((\Sigma_h-1)^2\ge \left(\frac78\right)^2\) and \(\Sigma_h/2-\frac12\ge \frac{7}{16}\), so \(U_1\ge1\) and \(U_0\ge1\). Thus \begin{equation}
\begin{aligned}
&a=0:\quad U_1\ge1,\qquad U_0\le -1,\\
&a=1:\quad U_1\le -1,\\
&a=2:\quad U_1\ge1,\qquad U_0\ge1
\label{SEL.a3}    
\end{aligned}  
\end{equation}
on \(I_2^{\mathrm{work},\vartheta}(j)\). Note as well, for later use, the crude bound \(|U_\iota| \le 4\) throughout \(I_2^{\mathrm{work},\vartheta}(j)\).

Having shown that the signs of \(U_\iota\) are usable throughout \(I_2^{\mathrm{work},\vartheta}(j)\), we now must show that \(Q_\iota = \rho_\iota^2(1+\zeta_\iota^2)\) and \(\rho_\iota\) continue to be kept in control on \(I_2^{\mathrm{work},\vartheta}(j)\), after the gate \(g_{\mathrm{sel}}^Q\) turns on. \ref{SEL.Q-entry} already gives us control over \(Q_\iota = \rho_\iota^2(1+\zeta_\iota^2)\) and \(\rho_\iota\) at \(\min I_2^{\mathrm{work},\vartheta}(j)\). We claim that, after increasing \(A_{\mathrm{sel}}\) and decreasing \(\delta_{\mathrm{sel}}\), \begin{align}
\frac12 \le Q_\iota(t) \le 2
\qquad(t\in I_2^{\mathrm{work},\vartheta}(j)).
\label{SEL.Qrange}    
\end{align}

On \(I_2^{\mathrm{work},\vartheta}(j)\), \( g_{\mathrm{sel}}^Q\ge \frac9{10}, \) and hence \(g_\iota^{\mathrm{cmp}}+g_{\mathrm{sel}}^Q\ge \frac9{10}\). For the same reasons as in the first part of the proof, when \(Q_\iota=1/2\), the first term in \ref{SEL.Qdot} is nonnegative, and when \(Q_\iota=2\), it is nonpositive. However, we cannot use the same argument as in the first part of the proof for the second term in \ref{SEL.Qdot}, because the first line of \eqref{hyp:selector-switch-gates} no longer applies on \(I_2^{\mathrm{work},\vartheta}(j)\).

Instead, we note that the second term in \ref{SEL.Qdot} is absorbed by the first term using \ref{SEL.rho-dom} and \(g_\iota^{\mathrm{cmp}}+g_{\mathrm{sel}}^Q\ge g_\iota^{\mathrm{cmp}}\). In particular, note that the absolute value of the second term in \ref{SEL.Qdot} is \[ 
2K_\zeta g_\iota^{\mathrm{cmp}}|\zeta_\iota\|YU_\iota -\zeta_\iota|^3\rho_\iota^2 |Q_\iota-1| = 2K_\zeta g_\iota^{\mathrm{cmp}}|\zeta_\iota\|YU_\iota -\zeta_\iota|^3\frac{Q_\iota}{1+\zeta_\iota^2} |Q_\iota-1|.
\]
By \ref{SEL.rho-dom}, this is less than or equal to \(\frac{1}{4} K_\rho g_\iota^{\mathrm{cmp}}Y^3(1+U_\iota^2)^2Q_\iota (1+\zeta_\iota^2)|Q_\iota-1|\), which in turn is less than or equal to one eighth of the first term in
\ref{SEL.Qdot} (after using \(g_\iota^{\mathrm{cmp}}+g_{\mathrm{sel}}^Q\ge g_\iota^{\mathrm{cmp}}\)). Therefore, at \(Q_\iota = 1/2\), the sum of the first and second terms of \ref{SEL.Qdot} is still positive –– and at \(Q_\iota = 2\), it's still negative.

To complete the proof of \ref{SEL.Qrange}, we need to bound \(E_{Q,\iota}\). By definition, when \(Q_\iota =\rho_\iota^2(1+\zeta_\iota^2)=1/2\) or \(2\),
\[
|\rho_\iota|\le \frac{C}{\sqrt{1+\zeta_\iota^2}},
\qquad
|\rho_\iota|\le C,
\qquad
|\rho_\iota-1|\le C.
\]
Using also \(g_\iota^{\mathrm{rst}}\le Y^{-4}\) on
\(I_2^{\mathrm{work},\vartheta}(j)\), the reset terms in \(E_{Q,\iota}\) satisfy
\[
\left|
2K_\rho g_\iota^{\mathrm{rst}}
\rho_\iota(1+\zeta_\iota^2)(\rho_\iota-1)^3
\right|
\le
C Y^{-4}(1+\zeta_\iota^2)
\]
and (using that \(\rho_\iota^2\zeta_\iota^4\le C\frac{\zeta_\iota^4}{1+\zeta_\iota^2} \le C\zeta_\iota^2 \le C(1+\zeta_\iota^2)\))
\[
\left|
2K_\zeta g_\iota^{\mathrm{rst}}\rho_\iota^2\zeta_\iota^4
\right|
\le
C Y^{-4}(1+\zeta_\iota^2).
\]
Thus the reset terms in \(E_{Q,\iota}\) are bounded by \(C Y^{-4}(1+\zeta_\iota^2)\). The perturbation terms in \(E_{Q,\iota}\) are bounded by \(C\delta\sqrt{1+\zeta_\iota^2}+C\delta\) (using that \(|\rho_\iota|(1+\zeta_\iota^2)\le C\sqrt{1+\zeta_\iota^2}\) for the first perturbation term, and using that \(|x|/(1+x^2)\le 1\) for the second).

Now, at \(Q_\iota = 1/2\) and \(2\), the absolute value of the sum of the first and second terms in \ref{SEL.Qdot} is at least \(cK_\rho Y^3(1+U_\iota^2)^2(1+\zeta_\iota^2)\). Therefore, after increasing \(A_{\mathrm{sel}}\) (which increases \(Y\)), and decreasing \(\delta_{\mathrm{sel}}\), the reset and perturbation terms cannot change the sign of \(Q_\iota'\) at either \(Q_\iota = 1/2\) or \(2\). Hence \(Q_\iota\) cannot cross \(1/2\) or \(2\), and
\ref{SEL.Qrange} follows.

Since \(Q_\iota=\rho_\iota^2(1+\zeta_\iota^2)\), the lower bound in
\ref{SEL.Qrange} prevents \(\rho_\iota\) from vanishing. Together with
\(\rho_\iota(\min I_2^{\mathrm{work},\vartheta}(j))>0\) from \ref{SEL.Q-entry}, this gives \begin{align}
\rho_\iota(t)>0
\qquad(t\in I_2^{\mathrm{work},\vartheta}(j))
\label{SEL.rho-pos}    
\end{align}
and concludes the second part of the proof.

We continue to the third part of the proof. Assume \(U_\iota\ge1\) on \(I_2^{\mathrm{work},\vartheta}(j)\) (the \(U_\iota\le -1\) case is the same with all signs reversed). We will divide this part of the proof into three sub-parts, each corresponding to a certain sub-interval of \(J_2^{\mathrm{cmp}}\). Choose two times \(t_\zeta, t_Q\), ordered so that
\[
\min J_2^{\mathrm{cmp},\vartheta}(j)<t_\zeta<t_Q<\min I_{\mathrm{sel}}^{\mathrm{hold},\vartheta}(j).
\]
The interval \([\min J_2^{\mathrm{cmp},\vartheta}(j),t_\zeta]\) will be used to force \(\zeta_\iota\) to the correct sign and a fixed positive size proportional to \(Y\). The interval \([t_\zeta,t_Q]\) will be used to improve the coarse bounds on \(Q_\iota\) from the previous step of the proof to the \(Y\)-dependent bound \(|Q_\iota -1|\le C_Q \varepsilon\). Finally, the interval \([t_Q,\min I_{\mathrm{sel}}^{\mathrm{hold},\vartheta}(j)]\) will be used to drive \(\phi_\iota\) close to 1 or 0.

We begin with the first sub-part. Define \(r_\iota := \frac{\zeta_\iota}{Y}\). (Since \(Y\ge A_{\mathrm{sel}}\ge1\), this is well-defined.) From the differential equation for \(\zeta_\iota\), \begin{align*}
r_\iota' =
K_\zeta g_\iota^{\mathrm{cmp}}Y^2(U_\iota-r_\iota)^3 -
K_\zeta g_\iota^{\mathrm{rst}}Y^2r_\iota^3 +
\frac{\xi_{\zeta,\iota}}{Y} - r_\iota\frac{Y'}{Y}.
\label{SEL.ratio}    
\end{align*}
We would like to bound \(r_\iota\). Note that while \(r_\iota\) is bounded by the rough bound \ref{SEL.S}, this bound depends polynomially on \(M_h+Y^*\). The next two estimates remove this dependence.

If \(r_\iota\le 1/4\), then (since \(U_\iota \ge 1\)), \(U_\iota-r_\iota\ge 1-r_\iota\). Using that \(g_\iota^{\mathrm{cmp}}\ge9/10\) on \(J_2^{\mathrm{cmp},\vartheta}(j)\), \(g_\iota^{\mathrm{rst}}\le Y^{-4}\), and \eqref{hyp:selector-Y-derivative}, we have \begin{equation}
    \begin{aligned}
r_\iota' &\ge cK_\zeta Y^2(1-r_\iota)^3 - K_\zeta g_\iota^{\mathrm{rst}}Y^2r_\iota^3 - Y^{-1} - |r_\iota|\left(Y^{-1}+Y^{1/2}\right)\\
&\ge cK_\zeta Y^2(1-r_\iota)^3 -\frac{1}{27}K_\zeta Y^2 (1-r_\iota)^3 - Y^{-1} - |r_\iota|\left(Y^{-1}+Y^{1/2}\right)\\
&\ge C K_\zeta Y^2(1-r_\iota)^3 - Y^{-1} - |r_\iota|\left(Y^{-1}+Y^{1/2}\right)
    \end{aligned}
\label{SEL.ratio-low0} 
\end{equation} 
for some constants \(c,C\), where in the second line we used that if \(r_\iota \le 0, - K_\zeta g_\iota^{\mathrm{rst}}Y^2r_\iota^3 \ge 0 \), and if \(0 \le r_\iota \le 1/4\), then \(r_\iota/(1-r_\iota) \le 1/3\) and so \(r_\iota^3 \le (1/27)(1-r_\iota)^3\) –– in the third line we simply combined the first two terms. 

Now using \(Y\ge 1\) and \(1-r_\iota\ge3/4\), we have \(Y^{-1}\le \frac{64}{27} Y^2 (1-r_\iota)^3\), and so \( |r_\iota|\left(Y^{-1}+Y^{1/2}\right) \le C'Y^2(1-r_\iota)^3. \) Therefore, by the choice of \(K_\zeta\), this gives
\[
r_\iota' \ge c_1 K_\zeta Y^2(1-r_\iota)^3 \ge c_1 K_\zeta A_{\mathrm{sel}}^2(1-r_\iota)^3
\]
Now, while \(r_\iota \le 1/4\), we have that \(\frac{d}{dt}(1-r_\iota)^{-2} = 2(1-r_\iota)^{-3}r_\iota'\). Then using the above inequality, \[
\frac{d}{dt}(1-r_\iota)^{-2} \ge 2 c_1 K_\zeta A_{\mathrm{sel}}^2.
\]
At \(r_\iota =1/4\), we have \((1-r_\iota)^{-2} = 16/9\), and so for all \(r_\iota \le 1/4\), the quantity \((1-r_\iota)^{-2}\) lies between \(0\) and \(16/9\). As a result, by the choice of \(K_\zeta\), we can force \(r_\iota\) to reach \(1/4\) in any non-zero prescribed time. In particular, we choose \(K_\zeta\) large enough to force \(r_\iota\) to reach \(1/4\) by time \(t_\zeta\). Then \(r_\iota(t)\ge 1/4 \) for \(t\in[t_\zeta,\max J_2^{\mathrm{cmp},\vartheta}(j)]\).

Similarly, if \(r_\iota\ge 6\), then \(U_\iota-r_\iota\le 4-r_\iota = -(r_\iota -4) \) (since \(|U_\iota| \le 4\)). Now \(-K_\zeta g_\iota^{\mathrm{rst}}Y^2r_\iota^3\) is nonpositive, so \[ 
r_\iota' \le -c_0 K_\zeta Y^2(r_\iota-4)^3 + Y^{-1} + r_\iota\left(Y^{-1}+Y^{1/2}\right).
\] 
Since \(r_\iota \le (r_\iota-4)^3\) for \(r_\iota \ge 6\), the last two terms are bounded above by \(CY^2 (r_\iota-4)^3\), so that by the choice of \(K_\zeta\), \[
r_\iota' \le -c_1 K_\zeta A_{\mathrm{sel}}^2 (r_\iota -5)^3 \qquad (r_\iota \ge 6). 
\]
Consequently, \[
\frac{d}{dt}(r_\iota-5)^{-2} = -2(r_\iota-5)^{-3}r_\iota' \ge c_2 K_\zeta A_{\mathrm{sel}}^2.
\]
Then by the same argument as above, by the choice of \(K_\zeta\), we may force \(r_\iota\) below \(6\) in a fixed time. Hence \(1/4\le r_\iota(t)\le 6\) for \(t\in[t_\zeta,\max J_2^{\mathrm{cmp},\vartheta}(j)]\). Therefore \begin{align}
\zeta_\iota(t)\ge \frac{1}{4} Y(t) \qquad(t\in[t_\zeta,\max J_2^{\mathrm{cmp},\vartheta}(j)]). 
\label{SEL.zeta+}     
\end{align} 
The corresponding upper bound gives \begin{align}
|\zeta_\iota(t)|\le 6 Y(t) \qquad(t\in[t_\zeta,\max J_2^{\mathrm{cmp},\vartheta}(j)]). 
\label{SEL.zeta-}     
\end{align}

We proceed now to the second sub-part of this section of the proof. We want to show that \(Q_\iota\) enters an \(O(\varepsilon)\)-neighborhood of \(1\) in a subsequent fixed interval, so define \(D_\iota:=|Q_\iota-1|\). After absorbing the second term in \ref{SEL.Qdot} by \ref{SEL.rho-dom}, as shown previously, we can write \[
D_\iota' \le -c K_\rho(g_\iota^{\mathrm{cmp}} + g_{\mathrm{sel}}^Q)Y^3(1+U_\iota^2)^2 Q_\iota (1+\zeta_\iota^2)D_\iota +|E_{Q,\iota}|
\]
\ref{SEL.zeta+} and \ref{SEL.zeta-} together with \ref{SEL.Qrange} yield \(|\rho_\iota|\le \frac{C}{Y}\). Using this estimate in \ref{SEL.EQ}, and using \(g_\iota^{\mathrm{rst}}\le Y^{-4}\) and \(|\xi_{\zeta,\iota}|,|\xi_{\rho,\iota}|\le\delta\), gives \(|E_{Q,\iota}|\le C(Y^{-2}+Y\delta)\). Now since \(g_\iota^{\mathrm{cmp}} \ge 9/10\) on \(J_2^{\mathrm{cmp},\vartheta}(j)\), we have \(g_\iota^{\mathrm{cmp}} + g_{\mathrm{sel}}^Q \ge 9/10\). Furthermore, \(Q_{\iota}\ge 1/2\) and \((1+U_{\iota}^2)^2 \ge 1\). Lastly, since \(|\zeta_{\iota}|\ge Y/4\), \(1+\zeta_\iota^2 \ge cY^2\), so that for a.e. \(t\in[t_\zeta,\max J_2^{\mathrm{cmp},\vartheta}(j)]\), \(D_\iota' \le -cK_\rho Y^5D_\iota+C(Y^{-2}+Y\delta)\) whenever \(D_\iota>0\). Choose some constant \(C_Q\) large, then increase \(A_{\mathrm{sel}}\) and decrease \(\delta_{\mathrm{sel}}\) so that \(C(Y^{-2}+Y\delta) \le \frac12 cK_\rho Y^5 C_Q\varepsilon\). Then, whenever \(D_\iota\ge C_Q\varepsilon\), \begin{align}
D_\iota'\le -c_1K_\rho Y^5D_\iota. 
\label{SEL.Qdecay}     
\end{align}
Since \ref{SEL.Qrange} gives \(D_\iota\le1\), and since \(Y(t)\ge Y_*\) on \(I_2^{\mathrm{work},\vartheta}(j)\), a Gronwall estimate using \ref{SEL.Qdecay} gives \(D_\iota(t) \le \exp\bigl(-c_1K_\rho Y_*^5(t-t_\zeta)\bigr)\) as long as \(D_\iota\ge C_Q\varepsilon\). Thus by increasing \(K_\rho\) and, if necessary, \(A_{\mathrm{sel}}\), we can enforce \(D_\iota(t_Q)\le C_Q\varepsilon\). \ref{SEL.Qdecay} then prevents \(D_\iota\) from crossing above \(C_Q\varepsilon\) on the rest of \([t_Q,\max J_2^{\mathrm{cmp},\vartheta}(j)]\). Hence \begin{align}
|Q_\iota(t)-1|\le C_Q\varepsilon \qquad(t\in[t_Q,\max J_2^{\mathrm{cmp},\vartheta}(j)]). 
\label{SEL.Q}     
\end{align}

Having shown that \(Q_\iota\) is \(\varepsilon\)-close to 1 after \(t_Q\), we proceed to the third sub-part of this stage of the proof. We would now like to show that \(\phi_\iota\) is driven to \(0\) or \(1\) in the remainder of \(J_2^{\mathrm{cmp},\vartheta}(j)\). By \ref{SEL.rho-pos}, \(\rho_\iota\) is positive on the hold interval. Hence \(\rho_\iota = \sqrt{\frac{Q_\iota}{1+\zeta_\iota^2}}\). Using \ref{SEL.zeta+} and \ref{SEL.Q}, we get\begin{align}
\left|
\zeta_\iota\rho_\iota-1
\right|
\le C\varepsilon
\qquad(t\in [t_Q,\max J_2^{\mathrm{cmp},\vartheta}(j)]).
\label{SEL.sign+}    
\end{align}
To see this, note that \(\zeta_\iota\rho_\iota = \frac{\zeta_\iota}{\sqrt{1+\zeta_\iota^2}}\sqrt{Q_\iota}\). The first factor differs from \(1\) by at most \(CY^{-2}\): note that \(1-\frac{\zeta_\iota}{\sqrt{1+\zeta_\iota^2}} = \frac{\sqrt{1+\zeta_\iota^2}-\zeta_\iota}{\sqrt{1+\zeta_\iota^2}} = \frac{1}{\sqrt{1+\zeta_\iota^2}(\sqrt{1+\zeta_\iota^2}+\zeta_\iota)} \le C/\zeta_\iota^2\), and using \(\zeta_\iota\ge \frac{1}{4}Y\) gives the result. The second factor differs from \(1\) by at most
\(C\varepsilon\): if \(A_{\mathrm{sel}}\) is large and the small parameters are chosen small enough that \(C_Q\varepsilon\le 1/2\), then \(Q_\iota \in [1/2,3/2]\) –– on this interval the function \(q \mapsto \sqrt{q}\) is Lipschitz, so \( |\sqrt{Q_\iota}-1|\le C|Q_\iota-1|\le C\varepsilon\). Finally, by choosing \(A_{\mathrm{sel}}\ge \eta_{\mathrm{sel}}^{-1}\), we have \(Y^{-2} \le \eta_{\mathrm{sel}}/Y_* \le \varepsilon\), yielding \ref{SEL.sign+}. It follows from \ref{SEL.sign+} that, on \([t_Q,\max J_2^{\mathrm{cmp},\vartheta}(j)]\), \begin{align}
G_\iota^+\ge c>0, \qquad G_\iota^-\le C\varepsilon^2. 
\label{SEL.G+}     
\end{align}

Let \(v_\iota:=\phi_\iota-1\). Using the equation for \(\phi_\iota\), we have 
\[ 
v_\iota' = -K_\phi g_\iota^{\mathrm{cmp}}Y G_\iota^+v_\iota 
- K_\phi g_\iota^{\mathrm{cmp}}Y G_\iota^-\phi_\iota 
- K_\phi g_\iota^{\mathrm{rst}}\phi_\iota + \xi_{\phi,\iota}. 
\] 
Focus first on the latter three terms. Using \ref{SEL.G+} and \ref{SEL.phiS} we have that \(|K_\phi g_\iota^{\mathrm{cmp}}Y G_\iota^-\phi_\iota | = K_\phi g_\iota^{\mathrm{cmp}}Y G_\iota^-|\phi_\iota | \le C K_\phi g_\iota^{\mathrm{cmp}} Y \varepsilon^2 |\phi_\iota | \le C K_\phi g_\iota^{\mathrm{cmp}} Y \varepsilon^2\). Similarly, using \(g_\iota^{\mathrm{rst}}\le Y^{-4}\) we have \(|- K_\phi g_\iota^{\mathrm{rst}}\phi_\iota| = K_\phi g_\iota^{\mathrm{rst}}|\phi_\iota| \le C K_\phi Y^{-4}\). Finally, using \(|\xi_{\phi,\iota}|\le\delta\), we have \(| \xi_{\phi,\iota}| \le C\delta\). Therefore \[
|- K_\phi g_\iota^{\mathrm{cmp}}Y G_\iota^-\phi_\iota 
- K_\phi g_\iota^{\mathrm{rst}}\phi_\iota + \xi_{\phi,\iota}| \le CK_\phi g_\iota^{\mathrm{cmp}} Y\varepsilon^2+ CK_\phi Y^{-4}+\delta
\]
Choose \(A_{\mathrm{sel}}\) large enough that \(Y^{-3} \le \frac{\eta_{\mathrm{sel}}}{Y_*} \le Y\varepsilon\). Since \( 0<\varepsilon <1\), \(\delta \le Y\varepsilon\), \(K_\phi\ge1\), and
\(g_\iota^{\mathrm{cmp}}\ge9/10\) on
\(J_2^{\mathrm{cmp},\vartheta}(j)\), we have \[
|- K_\phi g_\iota^{\mathrm{cmp}}Y G_\iota^-\phi_\iota 
- K_\phi g_\iota^{\mathrm{rst}}\phi_\iota + \xi_{\phi,\iota}| \le C K_\phi g_\iota^{\mathrm{cmp}}Y\varepsilon.
\]

Now suppose \(v_\iota \ge C_\phi \varepsilon\). Then, using \( G_\iota^+ \ge c >0\), we have \[
v_\iota'
\le
-\bigl(cC_\phi-C\bigr)
K_\phi g_\iota^{\mathrm{cmp}}Y\varepsilon
<0
\]
by the choice of \(C_\phi\). Similarly, if \(v_\iota\le-C_\phi\varepsilon\), then \(v_\iota' \ge \bigl(cC_\phi-C\bigr) K_\phi g_\iota^{\mathrm{cmp}}Y\varepsilon >0\).

Now, since \ref{SEL.phiS} gives a fixed bound \(|\phi_\iota(t)|\le 1+T_{\mathrm{cyc}}\), we also know that \(|v_\iota|\) is bounded along the entire cycle by \(|v_\iota|\le 2+ T_{\mathrm{cyc}}\). Therefore, by increasing \(K_\phi\) and using the above bounds on \(v_\iota'\), we may enforce that \(|v_\iota|\le C_\phi \varepsilon\) after any fixed positive time. In particular, we demand that this be true by time \(\min I_{\mathrm{sel}}^{\mathrm{hold},\vartheta}(j)\). Hence \(|\phi_\iota(t)-1|\le C_\phi\varepsilon\) for \(t\in I_{\mathrm{sel}}^{\mathrm{hold},\vartheta}(j)\). This completes the third part of the proof, and proves \ref{SEL.sw+}.

If \(U_\iota\le-1\), the same argument applied to \(-\zeta_\iota/Y\) gives \(\zeta_\iota(t)\le- \frac{1}{4} Y(t)\) and \(|\zeta_\iota(t)|\le 6 Y(t)\) from \(t_\zeta\) onward. The estimates \ref{SEL.Qrange}, \ref{SEL.rho-pos}, and \ref{SEL.Q} are unchanged, and now \(|\zeta_\iota\rho_\iota+1|\le C\varepsilon\). Consequently \(G_\iota^-\ge c>0\) and \(G_\iota^+\le C\varepsilon^2\) from \(t_Q\) onward. The same estimate for \(\phi_\iota\), now centered at \(0\), gives \(|\phi_\iota(t)|\le C_\phi\varepsilon\) for \(t\in I_{\mathrm{sel}}^{\mathrm{hold},\vartheta}(j)\). This proves \ref{SEL.sw-}.

Now substitute into \(H_{\mathrm{sel}}=1+\phi_1(2\phi_0-1)\). If \(a=0\), then \ref{SEL.a3}, \ref{SEL.sw+}, and
\ref{SEL.sw-} give \(\phi_1 = 1 + O \!\left(\frac{\bar\chi_{\mathrm{sel}}^{\mathrm{out}} + C_{\mathrm{sel}}\delta} {Y_*}\right)\) and \(\phi_0 = O\!\left(\frac{\bar\chi_{\mathrm{sel}}^{\mathrm{out}} + C_{\mathrm{sel}}\delta} {Y_*}\right)\), and hence
\[
H_{\mathrm{sel}} = 0 + O\!\left(\frac{\bar\chi_{\mathrm{sel}}^{\mathrm{out}}+C_{\mathrm{sel}}\delta} {Y_*}\right).
\]
If \(a=1\), then \(\phi_1\) is \(O(Y_*^{-1}(\bar\chi_{\mathrm{sel}}^{\mathrm{out}}+ C_{\mathrm{sel}}\delta))\), while \(\phi_0\) is bounded by \ref{SEL.phiS}. Therefore
\[
H_{\mathrm{sel}} = 1 +  O\!\left(\frac{\bar\chi_{\mathrm{sel}}^{\mathrm{out}}+C_{\mathrm{sel}}\delta}
{Y_*}\right).
\]
If \(a=2\), both \(\phi_1\) and \(\phi_0\) are \(1+O(Y_*^{-1}
(\bar\chi_{\mathrm{sel}}^{\mathrm{out}}+C_{\mathrm{sel}}\delta))\), and hence
\[
H_{\mathrm{sel}} = 2 +
O\!\left(\frac{\bar\chi_{\mathrm{sel}}^{\mathrm{out}}+C_{\mathrm{sel}}\delta} {Y_*}\right).
\]
In each case, \ref{SEL.sw+}, \ref{SEL.sw-}, \ref{SEL.phiS}, and \(H_{\mathrm{sel}}=1+\phi_1(2\phi_0-1)\) give
\[
|H_{\mathrm{sel}}(w(t))-a|
\le
\bigl(2(1+T_{\mathrm{cyc}})+3\bigr)C_\phi\varepsilon
\le
\frac{
\bar\chi_{\mathrm{sel}}^{\mathrm{out}}/2+C\delta
}{Y_*}.
\]
After increasing \(C_{\mathrm{sel}}\) to absorb the fixed coefficient of \(\delta\), we obtain
\[
|H_{\mathrm{sel}}(w(t))-a|
\le
\frac{
\bar\chi_{\mathrm{sel}}^{\mathrm{out}}
+
C_{\mathrm{sel}}\delta
}{Y_*}
\qquad
(t\in I_{\mathrm{sel}}^{\mathrm{hold},\vartheta}(j)).
\]
This proves \ref{SEL.1}.

\medskip
\noindent\textbf{Reset bounds.}
By \ref{SB2} of Proposition~\ref{prop:app-sigma-block}, applied to the \(\sigma(h)\)-component with reset error tolerance \(\bar\chi_{\mathrm{sel}}^{\mathrm{rst}}/10\), we have \begin{align}
\|u_h(S_j^\vartheta)-(0,0,1)\|
\le
\frac{1}{10}\bar\chi_{\mathrm{sel}}^{\mathrm{rst}}
+
C_h\delta.
\label{SEL.reset-h}    
\end{align}

We want to prove that the two switch systems get reset on the reset interval. We first record the size of the non-reset terms during the reset interval. By the rough bound \ref{SEL.S}, and after increasing \(\Pi_{\mathrm{sel}}\) if necessary, each term in \ref{SEL.swODE} multiplied by \(g_\iota^{\mathrm{cmp}}\) or \(g_{\mathrm{sel}}^Q\) is bounded in norm by \(C\Pi_{\mathrm{sel}}(M_h+Y^*)^4\) (for \(t\in J_{\mathrm{sel}}^{\mathrm{rst},\vartheta}(j)\)). At the same time, by the hypothesis \eqref{hyp:selector-switch-gates} we have that on the reset interval, \(g_\iota^{\mathrm{cmp}}(t) + g_{\mathrm{sel}}^Q(t) \le \frac{1}{A_{\mathrm{sel}}\Pi_{\mathrm{sel}}(M_h+Y^*)^4}\). Therefore, the total contribution of the non-reset terms in \ref{SEL.swODE} to each differential equation is bounded by \(C A_{\mathrm{sel}}^{-1}\).

On \(J_{\mathrm{sel}}^{\mathrm{rst,on},\vartheta}(j)\), the reset gate satisfies
\(g_\iota^{\mathrm{rst}}\ge9/10\). Thus \ref{SEL.swODE} can be written as \begin{align*}
&\zeta_\iota' = -K_\zeta g_\iota^{\mathrm{rst}}\zeta_\iota^3 + R_{\zeta,\iota},
\qquad
|R_{\zeta,\iota}|\le C(A_{\mathrm{sel}}^{-1}+\delta),\\
&(\rho_\iota-1)' = -K_\rho g_\iota^{\mathrm{rst}}(\rho_\iota-1)^3
+ R_{\rho,\iota},
\qquad
|R_{\rho,\iota}|\le C(A_{\mathrm{sel}}^{-1}+\delta),\\
&\phi_\iota' = -K_\phi g_\iota^{\mathrm{rst}}\phi_\iota + R_{\phi,\iota},
\qquad
|R_{\phi,\iota}|\le C(A_{\mathrm{sel}}^{-1}+\delta).
\end{align*}
Here the \(R\)-terms include any leakage from the compute terms, as well as the perturbations.

First consider an equation of the form
\[
r' = -K g(t) r^3 + R(t),
\qquad
g(t)\ge \frac{9}{10},
\qquad
|R(t)|\le R_0.
\]
Fix a radius within which we want the variable \(r\) to land, \(\frac{\bar\chi_{\mathrm{sel}}^{\mathrm{rst}}}{40}\), and choose \(R_0\) small enough that \(R_0 \le \frac{9}{20}K \left(\frac{\bar\chi_{\mathrm{sel}}^{\mathrm{rst}}}{40}\right)^3\). Then, whenever \(r \ge \bar\chi_{\mathrm{sel}}^{\mathrm{rst}}/40\), we have \[
r' \le -\frac{9}{10}K r^3 + R_0 \le -(9/20)K r^3.
\]
Similarly, whenever \(r \le -\bar\chi_{\mathrm{sel}}^{\mathrm{rst}}/40\), we have \[
r' \ge
\frac{9}{10}K|r|^3-R_0
\ge
\frac{9}{20}K|r|^3.
\]
Therefore if \(r\) starts within the interval \(|r| \le \bar\chi_{\mathrm{sel}}^{\mathrm{rst}}/40\), it will stay within it, and if \(r\) starts outside this interval, one may choose \(K\) large enough so that \(r\) will enter this interval after any choice of fixed positive time.

This analysis applies directly to the equation for \(\zeta_\iota'\), with \(r = \zeta_\iota, K = K_\zeta, R=R_{\zeta,\iota}\). It also applies directly to the equation for \((\rho_\iota-1)'\), with \(r = \rho_\iota-1, K = K_\rho, R=R_{\rho,\iota}\). In both cases, one may arrange by the above analysis that, by the end of \(J_{\mathrm{sel}}^{\mathrm{rst,on},\vartheta}(j)\) (which has positive bounded length), \(|\zeta_\iota|, |\rho_\iota-1| \le \bar\chi_{\mathrm{sel}}^{\mathrm{rst}}/40 \).

Meanwhile, the equation for \(\phi_\iota'\) is linear. Let \(l_{\mathrm{rst}} = |J_{\mathrm{sel}}^{\mathrm{rst,on},\vartheta}(j)|\), the length of the reset-on interval. Let \( a = \min J_{\mathrm{sel}}^{\mathrm{rst,on},\vartheta}(j)\) and \( b = \max J_{\mathrm{sel}}^{\mathrm{rst,on},\vartheta}(j)\). Solving the differential equation on \([a,b]\) yields \[
\phi_\iota( b) = \exp\left\{-\int_{a}^{b} K_\phi g_\iota^{\mathrm{rst}}(\tau)d\tau
\right\} \phi_\iota (a) + \int_{a}^{b} \exp \left\{ -\int_{s}^{b} K_\phi g_\iota^{\mathrm{rst}}(\tau)d\tau \right\} R_{\phi,\iota}(s) ds.
\]
Take the absolute value of both sides. Note that \( \int_{a}^{b} K_\phi g_\iota^{\mathrm{rst}}(\tau)d\tau \ge (9/10)K_\phi(b-a)\ge (9/10)K_\phi l_{\mathrm{rst}}\). Recall that \(|\phi_\iota(a)|\le 1+T_{\mathrm{cyc}}\) by \ref{SEL.phiS}, and therefore \[
\exp\left\{-\int_{a}^{b} K_\phi g_\iota^{\mathrm{rst}}(\tau)d\tau
\right\} |\phi_\iota (a)| \le (1+T_{\mathrm{cyc}}) e^{-(9/10)K_\phi l_{\mathrm{rst}}}.
\]
Meanwhile, \[
\int_{a}^{b} \exp \left\{ -\int_{s}^{b} K_\phi g_\iota^{\mathrm{rst}}(\tau)d\tau \right\} |R_{\phi,\iota}(s)| ds \le R_0 \int_a^b e^{-(9/10)K_\phi (b-s)}ds \le \frac{10}{9K_\phi}R_0.
\]
Overall, then, \[
|\phi_\iota(b)|\le (1+T_{\mathrm{cyc}}) e^{-(9/10)K_\phi l_{\mathrm{rst}}} + \frac{10}{9K_\phi}C(A_{\mathrm{sel}}^{-1}+\delta).
\]
One may then choose \(K_\phi\) large enough that \((1+T_{\mathrm{cyc}}) e^{-(9/10)K_\phi l_{\mathrm{rst}}} \le \frac{\bar\chi_{\mathrm{sel}}^{\mathrm{rst}}}{40}\), and increase \(A_{\mathrm{sel}}\) and decrease \(\delta_{\mathrm{sel}}\) so that \(T_{\mathrm{cyc}}C(A_{\mathrm{sel}}^{-1}+\delta) \le \frac{\bar\chi_{\mathrm{sel}}^{\mathrm{rst}}}{40}\). Thus, by the end of \(J_{\mathrm{sel}}^{\mathrm{rst,on},\vartheta}(j)\), \(|\phi_\iota| \le \bar\chi_{\mathrm{sel}}^{\mathrm{rst}}/20\). Combining all of our estimates so far, we have \begin{align}
|\zeta_\iota| + |\rho_\iota -1| + |\phi_\iota| \le \frac{\bar\chi_{\mathrm{sel}}^{\mathrm{rst}}}{10}
\label{SEL.reset-on}    
\end{align}
by the end of \(J_{\mathrm{sel}}^{\mathrm{rst,on},\vartheta}(j)\).

We also need to control any drift of the dynamical variables between the end of \(J_{\mathrm{sel}}^{\mathrm{rst,on},\vartheta}(j)\) and the midpoint. On \([\max J_{\mathrm{sel}}^{\mathrm{rst},\vartheta}(j),S_j^\vartheta]\), outside both \(I_2^{\mathrm{work},\vartheta}(j)\) and \(J_{\mathrm{sel}}^{\mathrm{rst},\vartheta}(j)\), the first line of \eqref{hyp:selector-switch-gates} gives both \(g_\iota^{\mathrm{cmp}}(t)+g_\iota^{\mathrm{rst}}(t) \le \frac{1}{A_{\mathrm{sel}}\Pi_{\mathrm{sel}}(M_h+Y^*)^4},\) and \(g_{\mathrm{sel}}^Q(t) \le \frac{1}{A_{\mathrm{sel}}\Pi_{\mathrm{sel}}(M_h+Y^*)^4}\). As a result, now all terms (except the perturbation terms) in \ref{SEL.swODE}, which (as above, by \ref{SEL.S}) are bounded in norm by \(C\Pi_{\mathrm{sel}}(M_h+Y^*)^4\) are also bounded by a factor of \(\frac{1}{A_{\mathrm{sel}}\Pi_{\mathrm{sel}}(M_h+Y^*)^4}\), and therefore \(\|z_\iota'(t)\|\le C(A_{\mathrm{sel}}^{-1}+\delta)\) for a.e. \(t\). On the part of \(J_{\mathrm{sel}}^{\mathrm{rst},\vartheta}(j)\) after the reset-on subinterval and before \(\max J_{\mathrm{sel}}^{\mathrm{rst},\vartheta}(j)\), the reset terms do not increase \(|\zeta_\iota|+|\rho_\iota-1|+|\phi_\iota|\) except through any leakage of the compute terms and the perturbation terms. Hence the same estimate adds only \(C(A_{\mathrm{sel}}^{-1}+\delta)\) before the midpoint. Increasing \(A_{\mathrm{sel}}\), if necessary, so that \(C A_{\mathrm{sel}}^{-1}\le \bar\chi_{\mathrm{sel}}^{\mathrm{rst}}/20 \), and combining this with \eqref{SEL.reset-on}, we get at the midpoint \begin{align}
\|z_\iota(S_j^\vartheta)-(0,1,0)\|
\le
\frac{\bar\chi_{\mathrm{sel}}^{\mathrm{rst}}}{5}
+
C\delta.
\label{SEL.reset-z}    
\end{align}
Finally choose \(\delta_{\mathrm{sel}}\) small enough for the preceding estimates. Using \ref{SEL.reset-h} and \ref{SEL.reset-z}, and then increasing \(C_{\mathrm{sel}}\), we have \(\|w(S_j^\vartheta)-w_*\| \le \bar\chi_{\mathrm{sel}}^{\mathrm{rst}} + C_{\mathrm{sel}}\delta\).
This proves \ref{SEL.2}.

We now prove the derivative estimate after reset. Fix some time \(t\in J_2^\vartheta(j)\), and write \(M_{\mathrm{sel},2}(t) := 1 + \max_{\tau\in[S_j^\vartheta,t]}|h(\tau)|\). First we estimate the magnitudes of the dynamical variables on \([S_j^\vartheta,t]\). By \ref{SB6} of Proposition~\ref{prop:app-sigma-block} for the \(\sigma(h)\)-component,
\[
\|u_h(\tau)\|+|\Sigma_h(\tau)|
\le
C M_{\mathrm{sel},2}(t)
\qquad(S_j^\vartheta\le \tau\le t).
\]
Consequently, since \(U_0\) is affine in \(\Sigma_h\) and \(U_1\) is quadratic in
\(\Sigma_h\), after enlarging \(\Pi_{\mathrm{sel}}\),\begin{align}
1+|U_0(\tau)|+|U_1(\tau)|
\le
\Pi_{\mathrm{sel}}(M_{\mathrm{sel},2}(t))
\qquad(S_j^\vartheta\le \tau\le t).
\label{SEL.post-U}    
\end{align}

Starting from the midpoint estimate \ref{SEL.2}, we next bound the two switch states on \([S_j^\vartheta,t]\). 
By the last line of \eqref{hyp:selector-switch-gates}, \(g_\iota^{\mathrm{cmp}}+g_{\mathrm{sel}}^Q+g_\iota^{\mathrm{rst}}\le Y^{-4} \qquad(S_j^\vartheta\le \tau\le t)\). The equation for \(\zeta_\iota\) is \[
\zeta_\iota' = K_\zeta g_\iota^{\mathrm{cmp}}(YU_\iota-\zeta_\iota)^3
-K_\zeta g_\iota^{\mathrm{rst}}\zeta_\iota^3
+
\xi_{\zeta,\iota}.
\]
Suppose first that \(\zeta_\iota(\tau)\ge0\). If \(Y(\tau)U_\iota(\tau)-\zeta_\iota(\tau)\le0\), then the compute term in the equation for \(\zeta_\iota\) is nonpositive. The reset term is also nonpositive, since \(\zeta_\iota(\tau)^3\ge0\). Hence \(\zeta_\iota'(\tau)\le \delta\). If instead \(Y(\tau)U_\iota(\tau)-\zeta_\iota(\tau)>0\), then \(U_\iota(\tau)>0\), and \(0<Y(\tau)U_\iota(\tau)-\zeta_\iota(\tau) \le Y(\tau)U_\iota(\tau)\). Using that \(g_\iota^{\mathrm{cmp}}+g_{\mathrm{sel}}^Q+g_\iota^{\mathrm{rst}}\le Y^{-4}\), we get \(K_\zeta Y^{-1}U_\iota^3 \le K_\zeta U_\iota^3.\) The reset term is again nonpositive. Therefore, in both cases, \begin{align}
\zeta_\iota'(\tau)
\le
C(1+|U_\iota(\tau)|^3)
\le
\Pi_{\mathrm{sel}}(M_{\mathrm{sel},2}(t))
\qquad
(\zeta_\iota(\tau)\ge0),
\label{SEL.post-zeta-upper}    
\end{align}

Now suppose that \(\zeta_\iota(\tau)\le0\). If \(Y(\tau)U_\iota(\tau)-\zeta_\iota(\tau)\ge0\), then the compute term is nonnegative. The reset term is also nonnegative, since \(\zeta_\iota(\tau)^3\le0\). Hence \(\zeta_\iota'(\tau)\ge -\delta\). If instead \(Y(\tau)U_\iota(\tau)-\zeta_\iota(\tau)<0\), then \(U_\iota(\tau)<0\), and \(0<\zeta_\iota(\tau)-Y(\tau)U_\iota(\tau) \le Y(\tau)|U_\iota(\tau)|\). Again using that \(g_\iota^{\mathrm{cmp}}+g_{\mathrm{sel}}^Q+g_\iota^{\mathrm{rst}}\le Y^{-4}\), we get \(-K_\zeta Y^{-1}|U_\iota|^3 \ge -K_\zeta |U_\iota|^3.\) The reset term is again nonnegative. Therefore, in both cases, \begin{align}
\zeta_\iota'(\tau)
\ge
-C(1+|U_\iota(\tau)|^3)
\ge
-\Pi_{\mathrm{sel}}(M_{\mathrm{sel},2}(t))
\qquad
(\zeta_\iota(\tau)\le0),
\label{SEL.post-zeta-lower}    
\end{align}
after enlarging \(\Pi_{\mathrm{sel}}\).

The midpoint reset estimate \ref{SEL.2} gives a constant bound on \(\zeta_\iota(S_j^\vartheta)\). Since \(M_{\mathrm{sel},2}(t)\ge1\), we can enlarge \(\Pi_{\mathrm{sel}}\) above that constant, and we may write \(|\zeta_\iota(S_j^\vartheta)| \le \Pi_{\mathrm{sel}}(M_{\mathrm{sel},2}(t))\).

The interval \([S_j^\vartheta,t]\) has length at most \(T_{\mathrm{cyc}}\). From \ref{SEL.post-zeta-upper} and \ref{SEL.post-zeta-lower}, if \(\zeta_\iota\ge0\) it cannot increase faster than \(\Pi_{\mathrm{sel}}(M_{\mathrm{sel},2}(t))\), and if \(\zeta_\iota\le 0\) it cannot decrease faster than the same quantity. Therefore \(|\zeta_\iota(\tau)| \le |\zeta_\iota(S_j^\vartheta)| + T_{\mathrm{cyc}}\Pi_{\mathrm{sel}}(M_{\mathrm{sel},2}(t))\). After enlarging \(\Pi_{\mathrm{sel}}\) once more, we obtain \begin{align}
|\zeta_\iota(\tau)|
\le
\Pi_{\mathrm{sel}}(M_{\mathrm{sel},2}(t))
\qquad
(S_j^\vartheta\le \tau\le t).
\label{SEL.post-zeta}    
\end{align}

For \(\rho_\iota\), suppose first that \(\rho_\iota \ge 2\). Then \(\rho_\iota^2(1+\zeta_\iota^2) -1 \ge \frac{3}{4}\rho_\iota^2(1+\zeta_\iota^2),\) and so the second term in the equation for \(\rho_\iota'\) is at most \[
-\frac{3}{4}K_\rho (g_\iota^{\mathrm{cmp}}+g_{\mathrm{sel}}^Q)
Y^3(1+U_\iota^2)^2(1+\zeta_\iota^2)^2\rho_\iota^3.
\]
The possible positive part of the first term in the equation for \(\rho_\iota'\) is bounded above by \(K_\zeta g_\iota^{\mathrm{cmp}} |\zeta_\iota\|YU_\iota-\zeta_\iota|^3 \rho_\iota^3.\) Then by \ref{SEL.rho-dom} and \( g_\iota^{\mathrm{cmp}}+g_{\mathrm{sel}}^Q\ge g_\iota^{\mathrm{cmp}} \), this possible positive part is absorbed by the negative term above. The reset term in the equation for \(\rho_\iota'\) is also nonpositive when \(\rho_\iota \ge 2\), because \( (\rho_\iota -1)^3 \ge 0\). Thus \(\rho_\iota' \le |\xi_{\rho,\iota}|\le \delta \le 1\) (for \(\rho_\iota \ge 2\)). Similarly, when \(\rho_\iota \le -2\), the second term in the equation for \(\rho_\iota'\) is positive and absorbs the possible negative part of the first term, while the reset term is also nonnegative, and therefore it's easy to see that \(\rho_\iota' \ge -1\) for \(\rho_\iota \le -2\). As above, from \ref{SEL.2} we have a constant bound on \(|\rho_\iota(S_j^\vartheta)|\), so by enlarging \(\Pi_{\mathrm{sel}}\) we obtain \begin{align}
|\rho_\iota(\tau)| \le \Pi_{\mathrm{sel}}(M_{\mathrm{sel},2}(t)) 
\qquad(S_j^\vartheta\le \tau\le t). 
\label{SEL.post-rho}     
\end{align}

For \(\phi_\iota\), the signs of the unperturbed terms give the same estimate as in \ref{SEL.phiS}, i.e. if \(\phi_\iota \ge 1\) then \(\phi_\iota' \le |\xi_{\phi,\iota}|\le \delta \le 1\), and if \(\phi_\iota \le 0\), then \(\phi_\iota' \ge -1\). As above, from \ref{SEL.2} we have a constant bound on \(|\phi_\iota(S_j^\vartheta)|\), so by enlarging \(\Pi_{\mathrm{sel}}\) we obtain \begin{align}
|\phi_\iota(\tau)| \le \Pi_{\mathrm{sel}}(M_{\mathrm{sel},2}(t)) \qquad(S_j^\vartheta\le \tau\le t). 
\label{SEL.post-phi}
\end{align}
Combining \ref{SEL.post-zeta}, \ref{SEL.post-rho}, and \ref{SEL.post-phi}, and enlarging \(\Pi_{\mathrm{sel}}\), gives \begin{align} \|z_\iota(\tau)\| \le \Pi_{\mathrm{sel}}(M_{\mathrm{sel},2}(t)) \qquad(S_j^\vartheta\le \tau\le t,\ \iota=0,1). 
\label{SEL.post-z}     
\end{align}

We now estimate the derivative at time \(t\), using the fact that every occurrence of \(U_\iota, \zeta_\iota, \rho_\iota, \phi_\iota\) is already bounded by \(\Pi_{\mathrm{sel}}(M_{\mathrm{sel},2}(t))\). The \(\sigma(h)\)-component is controlled by \ref{SB7} of Proposition~\ref{prop:app-sigma-block}: \begin{align}
\|u_h'(t)\|
\le
C\bigl(M_{\mathrm{sel},2}(t)^3Y(t)^{-4}+\delta\bigr)
\le
C\bigl(\Pi_{\mathrm{sel}}(M_{\mathrm{sel},2}(t))Y(t)^{-1}+\delta\bigr),
\label{SEL.postder-h}    
\end{align}
after enlarging \(\Pi_{\mathrm{sel}}\), since \(Y\ge1\).

For the switch variables, use the last line of \ref{hyp:selector-switch-gates}. For \(\zeta_\iota\), \(|\zeta_\iota'(t)| \le C\left( Y^{-4}|YU_\iota-\zeta_\iota|^3 + Y^{-4}|\zeta_\iota|^3 +\delta \right)\). Since \(|YU_\iota-\zeta_\iota|^3 \le C(Y^3|U_\iota|^3 + |\zeta_\iota|^3)\), we have \begin{align}
|\zeta_\iota'(t)|
\le
C\left(\Pi_{\mathrm{sel}}(M_{\mathrm{sel},2}(t))Y(t)^{-1}+\delta\right).
\label{SEL.postder-zeta}    
\end{align}

For \(\rho_\iota\), the three unperturbed terms in \ref{SEL.rho-eq} give
\[
\begin{aligned}
|\rho_\iota'(t)|
\le C\Bigl(&
Y^{-4}|\zeta_\iota|\,|YU_\iota-\zeta_\iota|^3|\rho_\iota|^3\\
&+
Y^{-1}(1+U_\iota^2)^2(1+\zeta_\iota^2)|\rho_\iota|
\bigl|\rho_\iota^2(1+\zeta_\iota^2)-1\bigr|\\
&+
Y^{-4}|\rho_\iota-1|^3
+\delta
\Bigr).
\end{aligned}
\]
Using \ref{SEL.post-U}, \ref{SEL.post-z}, \ref{hyp:selector-switch-gates}, and \(Y\ge1\), the right-hand side is bounded by \begin{align}
C\left(\Pi_{\mathrm{sel}}(M_{\mathrm{sel},2}(t))Y(t)^{-1}+\delta\right),
\label{SEL.postder-rho}    
\end{align}
after enlarging \(\Pi_{\mathrm{sel}}\).

For \(\phi_\iota\), using \(g_\iota^{\mathrm{cmp}},g_\iota^{\mathrm{rst}}\le Y^{-4}\) after the reset interval, \(|\phi_\iota'(t)| \le C\left(
Y^{-3}(|G_\iota^+|+|G_\iota^-|)(1+|\phi_\iota|) + Y^{-4}|\phi_\iota| +\delta \right)\). Since \(G_\iota^\pm\) are polynomials in \(\zeta_\iota,\rho_\iota\), \ref{SEL.post-z} gives \begin{align}
|\phi_\iota'(t)|
\le
C\left(\Pi_{\mathrm{sel}}(M_{\mathrm{sel},2}(t))Y(t)^{-1}+\delta\right).
\label{SEL.postder-phi}    
\end{align}

Combining \ref{SEL.postder-h}, \ref{SEL.postder-zeta}, \ref{SEL.postder-rho}, and \ref{SEL.postder-phi}, and increasing \(C_{\mathrm{sel}}\), gives \(\|w'(t)\| \le C_{\mathrm{sel}} \Bigl(\Pi_{\mathrm{sel}}(M_{\mathrm{sel},2}(t))Y(t)^{-1}+\delta\Bigr)\). This proves \ref{SEL.3} and completes the proof. 

To review, the choices of parameters made in the proof can be ordered as follows. First choose \(C_\phi\); then choose \(\eta_{\mathrm{sel}}\) from \(\bar\chi_{\mathrm{sel}}^{\mathrm{out}}\); and then choose \(\rho_{\mathrm{sel}}\) and \(r_{\mathrm{sel}}^0(\bar\chi_{\mathrm{sel}}^{\mathrm{out}})\) as above. These choices are made before \(\bar\chi_{\mathrm{sel}}^{\mathrm{rst}}\) is fixed. Once \(\bar\chi_{\mathrm{sel}}^{\mathrm{rst}}\) is fixed, take the remaining constants by the \(\sigma(h)\)-component for this value of \(\eta_{\mathrm{sel}}\). Next choose \(K_\zeta\), then \(K_\rho\), then \(K_\phi\), each large enough for the finitely many inequalities in which it appears. Then enlarge \(A_{\mathrm{sel}}\), shrink \(\delta_{\mathrm{sel}}\), enlarge \(\Pi_{\mathrm{sel}}\), and finally enlarge \(C_{\mathrm{sel}}\). Later enlargements of \(A_{\mathrm{sel}},\Pi_{\mathrm{sel}},C_{\mathrm{sel}}\) and shrinkings of \(\delta_{\mathrm{sel}}\) only strengthen the earlier estimates.
\end{proof}

\subsection{Assembly of the dynamical Turing machine}
The previous sections described the clock and gates used by the dynamical computation, as well as the systems of polynomial ODEs used to simulate various components of the Turing machine transition function \(\psi\). In this section we first assemble the various previously-described components into one system of polynomial ODEs which computes one step of \(M\) (Proposition~\ref{prop:poly-aux-fM-cycle}). We next describe the two principal registers \(x_1,x_2\) in detail (Proposition~\ref{prop:poly-cycle-bootstrap}). Finally, we combine the auxiliary system of ODEs which computes the transition function \(\psi\) with the two principal registers \(x_1,x_2\) into a robust, dynamical simulation of the Turing machine \(M\) (Proposition~\ref{prop:poly-growth-closure}).

\subsubsection{Dynamical computation of one step of \(M\)}
Previous propositions provided systems of polynomial ODEs simulating the individual pieces of the transition function \(\psi\). The proposition below assembles these pieces into a single system whose readout is close to \(\psi(x_*)\) during the first half of a computational cycle, provided that the input \(x(t)\) remains close to \(x_*\) on the required work intervals. We will refer to this large single system as the auxiliary system.

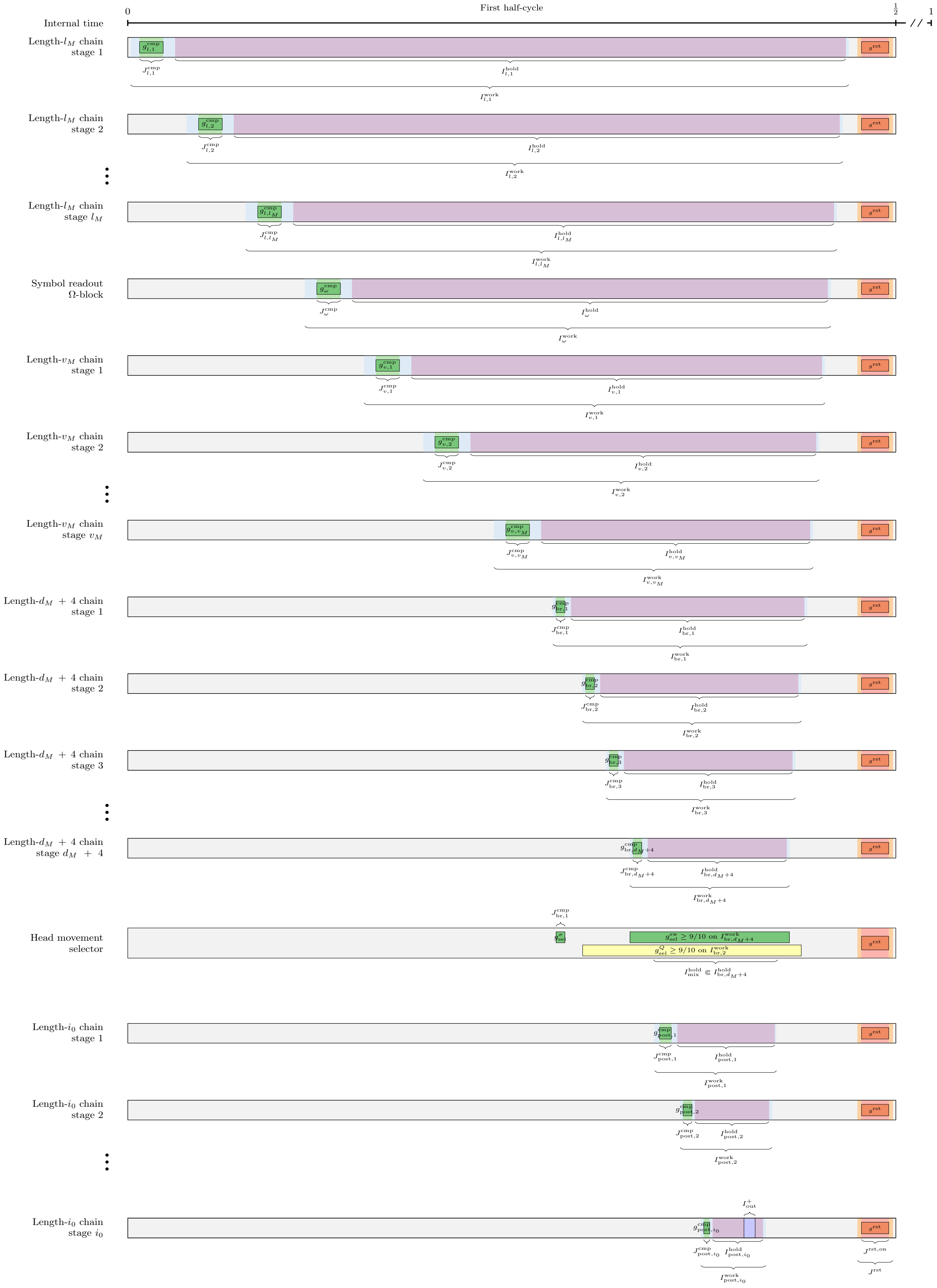
\begin{figure}
  \centering
\def\xT{0.000}
\def\xS{1.300}
\def\xBreak{1.335}
\def\xTp{1.360}
\def\yAxis{0.00}

\def\xJrstL{1.235}
\def\xJrstR{1.295}
\def\xJrstonL{1.242}
\def\xJrstonR{1.288}

\def\barH{0.72}
\def\gateInset{0.15}
\def\gateH{0.42}

\def\ylone{-1.25}
\def\yltwo{-4.05}
\def\yldots{-5.65}
\def\ylast{-7.25}
\def\yomega{-10.05}
\def\yvone{-12.85}
\def\yvtwo{-15.65}
\def\yvdots{-17.25}
\def\yvlast{-18.85}
\def\ybrone{-21.65}
\def\ybrtwo{-24.45}
\def\ybrthree{-27.25}
\def\ybrdots{-28.85}
\def\ybrlast{-30.45}
\def\yselMix{-34.10}
\def\ypostone{-37.20}
\def\yposttwo{-40.00}
\def\ypostdots{-41.60}
\def\ypostlast{-44.30}

\resizebox{\textwidth}{\textheight}{%
  \begin{tikzpicture}[x=20cm,y=1.0cm,>=Latex]
\phaseaxisaux
\stagebar{\ylone}
 {Length-\(l_M\) chain\\stage \(1\)}
 {0.005}{1.220}
 {0.020}{0.060}
 {0.080}{1.215}
 {l,1}

\stagebar{\yltwo}
 {Length-\(l_M\) chain\\stage \(2\)}
 {0.100}{1.210}
 {0.120}{0.160}
 {0.180}{1.205}
 {l,2}

\dotsrow{\yldots}

\stagebar{\ylast}
 {Length-\(l_M\) chain\\stage \(l_M\)}
 {0.200}{1.200}
 {0.220}{0.260}
 {0.280}{1.195}
 {l,l_M}

\stagebar{\yomega}
 {Symbol readout\\\(\Omega\)-block}
 {0.300}{1.190}
 {0.320}{0.360}
 {0.380}{1.185}
 {\omega}

\stagebar{\yvone}
 {Length-\(v_M\) chain\\stage \(1\)}
 {0.400}{1.180}
 {0.420}{0.460}
 {0.480}{1.175}
 {v,1}

\stagebar{\yvtwo}
 {Length-\(v_M\) chain\\stage \(2\)}
 {0.500}{1.170}
 {0.520}{0.560}
 {0.580}{1.165}
 {v,2}

\dotsrow{\yvdots}

\stagebar{\yvlast}
 {Length-\(v_M\) chain\\stage \(v_M\)}
 {0.620}{1.160}
 {0.640}{0.680}
 {0.700}{1.155}
 {v,v_M}

\stagebar{\ybrone}
 {Length-\(d_M+4\) chain\\stage \(1\)}
 {0.720}{1.150}
 {0.725}{0.740}
 {0.750}{1.145}
 {\mathrm{br},1}

\stagebar{\ybrtwo}
 {Length-\(d_M+4\) chain\\stage \(2\)}
 {0.770}{1.140}
 {0.775}{0.790}
 {0.800}{1.135}
 {\mathrm{br},2}

\stagebar{\ybrthree}
 {Length-\(d_M+4\) chain\\stage \(3\)}
 {0.810}{1.130}
 {0.815}{0.830}
 {0.840}{1.125}
 {\mathrm{br},3}

\dotsrow{\ybrdots}

\stagebar{\ybrlast}
 {Length-\(d_M+4\) chain\\stage \(d_M+4\)}
 {0.850}{1.120}
 {0.855}{0.870}
 {0.880}{1.115}
 {\mathrm{br},d_M+4}

\node[anchor=east,font=\normalsize,align=right,text width=4.7cm]
 at (-0.035,{\yselMix+0.55}) {Head movement\\selector};
\fill[barbg] (\xT,\yselMix) rectangle (\xS,{\yselMix+1.10});

\fill[gatecmp] (0.725,{\yselMix+0.56}) rectangle (0.740,{\yselMix+0.96});
\draw[line width=0.40pt] (0.725,{\yselMix+0.56}) rectangle (0.740,{\yselMix+0.96});
\node[font=\scriptsize] at (0.7325,{\yselMix+0.76})
 {\(g_{\mathrm{sel}}^{\sigma}\)};
\braceabove{0.725}{0.740}{\yselMix+1.16}
 {\(J_{\mathrm{br},1}^{\mathrm{cmp}}\)}

\fill[selcol] (0.770,{\yselMix+0.08}) rectangle (1.140,{\yselMix+0.48});
\draw[line width=0.40pt] (0.770,{\yselMix+0.08}) rectangle (1.140,{\yselMix+0.48});
\node[font=\scriptsize] at (0.955,{\yselMix+0.28})
 {\(g_{\mathrm{sel}}^Q\ge9/10\) on \(I_{\mathrm{br},2}^{\mathrm{work}}\)};

\fill[gatecmp] (0.850,{\yselMix+0.56}) rectangle (1.120,{\yselMix+0.96});
\draw[line width=0.40pt] (0.850,{\yselMix+0.56}) rectangle (1.120,{\yselMix+0.96});
\node[font=\scriptsize] at (0.985,{\yselMix+0.76})
 {\(g_{\mathrm{sel}}^{\mathrm{sw}}\ge9/10\) on \(I_{\mathrm{br},d_M+4}^{\mathrm{work}}\)};

\fill[rstcol] (\xJrstL,\yselMix) rectangle (\xJrstR,{\yselMix+1.10});
\fill[rstoncol] (\xJrstonL,\yselMix) rectangle
 (\xJrstonR,{\yselMix+1.10});
\fill[gaterst] (\xJrstonL,{\yselMix+0.30}) rectangle
 (\xJrstonR,{\yselMix+0.80});
\draw[line width=0.40pt] (\xJrstonL,{\yselMix+0.30}) rectangle
 (\xJrstonR,{\yselMix+0.80});
\node[font=\tiny] at ({(\xJrstonL+\xJrstonR)/2},{\yselMix+0.55})
 {$g^{\mathrm{rst}}$};

\draw[line width=0.45pt] (\xT,\yselMix) rectangle (\xS,{\yselMix+1.10});
\bracebelow{0.890}{1.100}{\yselMix-0.06}
 {$I_{\mathrm{mix}}^{\mathrm{hold}}\Subset I_{\mathrm{br},d_M+4}^{\mathrm{hold}}$}
\stagebar{\ypostone}
 {Length-\(i_0\) chain\\stage \(1\)}
 {0.892}{1.098}
 {0.900}{0.920}
 {0.930}{1.095}
 {\mathrm{post},1}

\stagebar{\yposttwo}
 {Length-\(i_0\) chain\\stage \(2\)}
 {0.935}{1.090}
 {0.940}{0.955}
 {0.960}{1.085}
 {\mathrm{post},2}

\dotsrow{\ypostdots}

\stagebar{\ypostlast}
 {Length-\(i_0\) chain\\stage \(i_0\)}
 {0.970}{1.080}
 {0.975}{0.985}
 {0.990}{1.075}
 {\mathrm{post},i_0}
\fullsegment{1.043}{1.062}{mixcol}{\ypostlast}
\draw[line width=0.40pt] (1.043,\ypostlast) rectangle
 (1.062,{\ypostlast+\barH});
\draw[line width=0.45pt] (\xT,\ypostlast) rectangle
 (\xS,{\ypostlast+\barH});
\braceabove{1.043}{1.062}{\ypostlast+\barH+0.08}{$\Joutp$}
\bracebelow{\xJrstonL}{\xJrstonR}{\ypostlast-0.06}{$J^{\mathrm{rst,on}}$}
\bracebelow{\xJrstL}{\xJrstR}{\ypostlast-0.82}{$J^{\mathrm{rst}}$}

\end{tikzpicture}%
  }
  \caption{Scheduling of the auxiliary computation during the first half-cycle. Each row represents one family of components: two length-\(l_M\) chains for \(y_1,y_2\), two \(\sigma\)-block computations for \(\Omega^\sharp\), two length-\(v_M\) chains, five length-\(d_M+4\) chains, and three length-\(i_0\) chains. Blue intervals are work intervals, green intervals are compute intervals, and violet intervals are hold intervals. The output \(R_{\mathrm{aux}}(x,a)\) is accurate on \((\Joutp)^{(1),\vartheta}(j)\). }
  \label{fig:aux}
\end{figure}

The structure of the auxiliary system is almost identical to the structure of \(f_M\) in \cite{graca}, with the provision that, of course, most of its components are dynamical systems rather than static functions. First, two length-\(l_M\) \(\sigma\)-chains compute error-corrected versions of the two tape coordinates \(y_1\) and \(y_2\). These corrected values are then used to evaluate the two symbols \(\Omega_1^\#\approx \Omega_M(y_{1,*})\) and \(\Omega_2^\#\approx \Omega_M(y_{2,*})\). The \(\Omega^\sharp\) readout itself is a static polynomial, but its inputs are sine and cosine variables supplied by two \(\sigma\)-blocks; this is the role of the \(\Omega\)-block row in Figure~\ref{fig:aux}.

Next, two length-\(v_M\) \(\sigma\)-chains are applied to \(\Omega_1^\#\) and to the state \(q\). Their outputs are used to determine the approximate next state, next symbol, and next head movement via the polynomial interpolation formulae Eq. \ref{S.next}, yielding the readouts \(Q_{\mathrm{next}}^\#, S_{\mathrm{next}}^\#\), and \(H_{\mathrm{next}}^\#\). After this, five length-\(d_M+4\) \(\sigma\)-chains are run in parallel, with inputs \(y_1, y_2, \Omega_1^\#, \Omega_2^\#\), and \(S_{\mathrm{next}}^\#\). Their intermediate readouts are combined to form the six candidate next values of the two tape coordinates, \(\bar P_0,\bar P_1,\bar P_2\) and \(\bar Q_0,\bar Q_1,\bar Q_2\).

The head-move-direction selector \(H_{\mathrm{sel}}\) is scheduled during the same part of the cycle. It takes \(H_{\mathrm{next}}^\#\) as input and produces \(H_{\mathrm{sel}}\), which is needed to compute Eq. \ref{S.ynext} and obtain the next tape coordinates. The gate \(g_{\mathrm{sel}}^{\sigma}\) is active on \(J_{\mathrm{br},1}^{\mathrm{cmp}}\), where the selector computes the initial \(\sigma(H_{\mathrm{next}}^\#)\) value. The gate \(g_{\mathrm{sel}}^Q\) is active on \(I_{\mathrm{br},2}^{\mathrm{work}}\), where the selector maintains normalization. Finally, the switch gate \(g_{\mathrm{sel}}^{\mathrm{sw}}\) is active on \(I_{\mathrm{br},d_M+4}^{\mathrm{work}}\). Note that the selector doesn't use the output of the \(d_M+4\)th \(\sigma\)-block in the chain as input, but only quantities produced much earlier.

On the interval \(I_{\mathrm{mix}}^{\mathrm{hold}}\), the head-move-direction and candidates \(\bar P_a\) and \(\bar Q_a\) are all guaranteed to be accurate. The two new tape coordinates are formed via Eq. \ref{S.ynext}. Finally, three length-\(i_0\) \(\sigma\)-chains are applied to the two new tape coordinates and to \(Q_{\mathrm{next}}^\#\). Their final readouts define \(R_{\mathrm{aux}}(x,a)\), which is shown below to approximate \(\psi(x_*)\) on \((\Joutp)^{(1),\vartheta}(j)\). Note that all of these components share the same reset gate \(g^{\mathrm{rst}}\).

The proof involves composing the bounds of the earlier propositions: the intervals are ordered so that the output of each component is guaranteed to be accurate before it is used as input to a subsequent component (see Figure~\ref{fig:aux}). The auxiliary computation is robust to perturbations in its initialization: it will proceed accurately as long as the input to the computation –– the current configuration of the Turing machine –– lies within a radius \(\rho\) of the ideal configuration. This robustness to error in the input is guaranteed by several error-correcting \(\sigma\)-chains interspersed throughout the computation. The lengths of these \(\sigma\)-chains (\(l_M, v_M, d_M+4\), and \(i_0\)) are chosen so that the input error is contracted, rather than amplified, over the course of the computation.

As usual, the Proposition below first proves a rough bound on the magnitude of the auxiliary system assuming only rough bounds on the gates used in that system. Then, it is shown under stronger assumptions that \(R_{\mathrm{aux}}(x,a)\) approximates \(\psi(x_*)\). Finally, it is shown that the entire auxiliary system is reset by the midpoint \(S_j^\vartheta\), and remains close to its reset state throughout the second half-cycle.

\begin{proposition}[Dynamical computation of one step of \(M\)]
\label{prop:poly-aux-fM-cycle}
Fix \(0< \rho < \frac14\).  For every desired output error \(\bar\chi_{\mathrm{aux}}^{\mathrm{out}}>0\) there exist integers \(l_M,v_M,i_0\ge1, d_M\ge0,\) and compact internal time intervals in \((0,1/2)\) satisfying \begin{enumerate}
    \item \textbf{For the initial error-correcting computation:} \(J_{l,r}^{\mathrm{cmp}}\subset \Int I_{l,r}^{\mathrm{work}}, I_{l,r}^{\mathrm{hold}}\subset \Int I_{l,r}^{\mathrm{work}}, \max J_{l,r}^{\mathrm{cmp}}<\min I_{l,r}^{\mathrm{hold}}\) for \(\left(1\le r\le l_M\right),\) \(I_{l,r+1}^{\mathrm{work}}\subset \Int I_{l,r}^{\mathrm{hold}}\) for \(1\le r<l_M,\) and \(I_{\omega}^{\mathrm{work}}\subset \Int I_{l,l_M}^{\mathrm{hold}}\);
    \item \textbf{For the symbol-reading computation:} \(J_{\omega}^{\mathrm{cmp}}\subset \Int I_{\omega}^{\mathrm{work}}, I_{\omega}^{\mathrm{hold}}\subset \Int I_{\omega}^{\mathrm{work}}, \max J_{\omega}^{\mathrm{cmp}}<\min I_{\omega}^{\mathrm{hold}}\);
    \item \textbf{For a subsequent error-correcting computation:} \(I_{v,1}^{\mathrm{work}}\subset \Int I_{\omega}^{\mathrm{hold}}, J_{v,r}^{\mathrm{cmp}}\subset \Int I_{v,r}^{\mathrm{work}}, I_{v,r}^{\mathrm{hold}}\subset \Int I_{v,r}^{\mathrm{work}}, \max J_{v,r}^{\mathrm{cmp}}<\min I_{v,r}^{\mathrm{hold}}\) for \(1\le r\le v_M\), and \(I_{v,r+1}^{\mathrm{work}}\subset \Int I_{v,r}^{\mathrm{hold}}\) for \(1\le r<v_M\);
    \item \textbf{For the head-movement selector computation:} \(J_{\mathrm{br},r}^{\mathrm{cmp}}\subset \Int I_{\mathrm{br},r}^{\mathrm{work}}, I_{\mathrm{br},r}^{\mathrm{hold}}\subset \Int I_{\mathrm{br},r}^{\mathrm{work}}, \max J_{\mathrm{br},r}^{\mathrm{cmp}} < \min I_{\mathrm{br},r}^{\mathrm{hold}}\) for \(1\le r\le d_M+4\), \(I_{\mathrm{br},1}^{\mathrm{work}}\subset \Int I_{v,v_M}^{\mathrm{hold}}, I_{\mathrm{br},r+1}^{\mathrm{work}} \subset \Int I_{\mathrm{br},r}^{\mathrm{hold}}\) for \(1\le r<d_M+4\), and \(I_{\mathrm{mix}}^{\mathrm{hold}} \subset \Int I_{\mathrm{br},d_M+4}^{\mathrm{hold}},\)
    \item \textbf{For the final error-correcting computation:} \(I_{\mathrm{post},1}^{\mathrm{work}} \subset \Int I_{\mathrm{mix}}^{\mathrm{hold}}, J_{\mathrm{post},k}^{\mathrm{cmp}} \subset \Int I_{\mathrm{post},k}^{\mathrm{work}}, I_{\mathrm{post},k}^{\mathrm{hold}} \subset \Int I_{\mathrm{post},k}^{\mathrm{work}}, \max J_{\mathrm{post},k}^{\mathrm{cmp}} < \min I_{\mathrm{post},k}^{\mathrm{hold}}\) for \(1\le k\le i_0\), \(I_{\mathrm{post},k+1}^{\mathrm{work}} \subset \Int I_{\mathrm{post},k}^{\mathrm{hold}}\) for \(1\le k<i_0\), and \(\Joutp \subset \Int I_{\mathrm{post},i_0}^{\mathrm{hold}}\),
    \item \textbf{For the reset of all gadgets:} \(J^{\mathrm{rst,on}}\subset \Int J^{\mathrm{rst}}\) satisfying \(\max I^{\mathrm{work}} < \min J^{\mathrm{rst}} < \max J^{\mathrm{rst}} < \frac12\) for every work interval \(I^{\mathrm{work}}\) listed above,
\end{enumerate}
and there exists a radius \(r_{\mathrm{aux}}^0(\bar\chi_{\mathrm{aux}}^{\mathrm{out}})>0\) such that, for every fixed \(C_{\mathrm{aux},g}\ge1\) and every desired reset error \(\bar\chi_{\mathrm{aux}}^{\mathrm{rst}}>0\), there exist constants \(\Gamma_{\mathrm{aux}}\ge1, A_{\mathrm{aux}}\ge1, C_{\mathrm{aux}}>1, 0<\delta_{\mathrm{aux}}\le1,\) a polynomial \(\Pi_{\mathrm{aux}}\in\mathbb R[s]\) with nonnegative coefficients, a polynomial vector field \[
P_{\mathrm{aux}}:
\mathbb R^3\times\mathbb R\times
\mathbb R^{l_M+v_M+d_M+i_0+9}
\times
\mathbb R^{6l_M+6v_M+15(d_M+4)+9i_0+15}
\to
\mathbb R^{6l_M+6v_M+15(d_M+4)+9i_0+15},
\]
a reset state \(a_*\in \mathbb R^{6l_M+6v_M+15(d_M+4)+9i_0+15},\) and a polynomial readout \(R_{\mathrm{aux}}: \mathbb R^3\times \mathbb R^{6l_M+6v_M+15(d_M+4)+9i_0+15} \to \mathbb R^3,\) with the following property.

Let \(j\in\mathbb N\), and let \(Y: \left[T_j^\vartheta,T_{j+1}^\vartheta\right]\to[1,\infty)\) and \(x=(x_1,x_2,x_3): \left[T_j^\vartheta,T_{j+1}^\vartheta\right]\to\mathbb R^3\) both be absolutely continuous.

Let \(\gamma\) denote the ordered tuple of the following gate functions: \(g_{l,1}^{\mathrm{cmp}},\ldots,g_{l,l_M}^{\mathrm{cmp}}\), \( g_{\omega}^{\mathrm{cmp}},\) \(g_{v,1}^{\mathrm{cmp}},\ldots,g_{v,v_M}^{\mathrm{cmp}},\) \( g_{\mathrm{br},1}^{\mathrm{cmp}}, \ldots, g_{\mathrm{br},d_M+4}^{\mathrm{cmp}},\) \(g_{\mathrm{sel}}^{\sigma},\) \(g_{\mathrm{sel}}^Q,\) \(g_{\mathrm{sel}}^{\mathrm{sw}},\) \(g_{\mathrm{post},1}^{\mathrm{cmp}},\ldots,g_{\mathrm{post},i_0}^{\mathrm{cmp}}, g^{\mathrm{rst}}\). All these functions are assumed measurable on \(\left[T_j^\vartheta,T_{j+1}^\vartheta\right]\). Assume first only that every displayed gate satisfies \begin{align}
0\le g(t)\le C_{\mathrm{aux},g}
\qquad
\left(t\in
\left[T_j^\vartheta,T_{j+1}^\vartheta\right]\right).
\label{AUX.gate0}    
\end{align}
Let \(e\) be measurable, let \(0<\delta\le\delta_{\mathrm{aux}},\) and let \(a: \left[T_j^\vartheta,T_{j+1}^\vartheta\right] \to \mathbb R^{6l_M+6v_M+15(d_M+4)+9i_0+15}\) solve
\[
a'(t)
=
P_{\mathrm{aux}}
\bigl(x(t),Y(t),\gamma(t),a(t)\bigr)
+
e(t).
\]
Assume \(\|e\|_{L^\infty(\left[T_j^\vartheta,T_{j+1}^\vartheta\right])} \le \delta,\) and \(\|a(T_j^\vartheta)-a_*\| \le r_{\mathrm{aux}}^0(\bar\chi_{\mathrm{aux}}^{\mathrm{out}}).\)

\textbf{Rough bounds:} Write \(X_j^* :=  \max_{t\in\left[T_j^\vartheta,T_{j+1}^\vartheta\right]}\|x(t)\|,\) and \(Y_j^* := \max_{t\in\left[T_j^\vartheta,T_{j+1}^\vartheta\right]}Y(t).\) Then \begin{align}
\max_{t\in\left[T_j^\vartheta,T_{j+1}^\vartheta\right]}
\left(
\|a(t)\|
+
\|R_{\mathrm{aux}}(x(t),a(t))\|
\right)
\le
\Pi_{\mathrm{aux}}\bigl(1+X_j^*+Y_j^*\bigr).
\label{AUX.S}    
\end{align}
Note that the same estimate holds with \(T_{j+1}^\vartheta\) replaced by any \(T\in[T_j^\vartheta,T_{j+1}^\vartheta]\), and with the maxima defining \(X_j^*\) and \(Y_j^*\) taken over \([T_j^\vartheta,T]\).

\textbf{Accuracy bounds:} Assume now, in addition, that \begin{align}
|Y'(t)|\le 1+Y(t)^{3/2}
\qquad
\text{for a.e. }t\in
\left[T_j^\vartheta,T_{j+1}^\vartheta\right].
\label{AUX.Y}    
\end{align}
Let \(x_*=(y_{1,*},y_{2,*},q_*)\in\mathcal C_M\). Assume further that \begin{align}
\max_{t\in\left[T_j^\vartheta,S_j^\vartheta\right]}
\|x(t)-x_*\|
\le
\rho.
\label{AUX.x}    
\end{align}
and that \begin{align}
Y(t)\ge
\Gamma_{\mathrm{aux}}
\left(
1+\Pi_{\mathrm{aux}}(1+\|x_*\|)
\right)
\qquad
\left(t\in\left[T_j^\vartheta,S_j^\vartheta\right]\right).
\label{AUX.Yaux}    
\end{align}
On the whole first half-cycle, one has the stronger bound \begin{align}
\max_{t\in J_1^\vartheta(j)}
\|R_{\mathrm{aux}}(x(t),a(t))\|
\le
\Pi_{\mathrm{aux}}(1+\|x_*\|).
\label{AUX.mag}    
\end{align}

The following six displayed estimates will be used for several gate pairs \((g^{\mathrm{cmp}},g^{\mathrm{rst}})\) where the second member is always the common reset gate \(g^{\mathrm{rst}}\). The compute and work intervals are \(J^{\mathrm{cmp}}\subset \Int I^{\mathrm{work}},\) with the reset intervals \(J^{\mathrm{rst,on}}\subset \Int J^{\mathrm{rst}},\) and with \(M\ge1\) specified below: \begin{equation}
    \begin{aligned}
&g^{\mathrm{cmp}}(t)\ge \frac9{10}
\qquad
\left(t\in J^{\mathrm{cmp},\vartheta}(j)\right),\\
&g^{\mathrm{rst}}(t)\le \frac{1}{A_{\mathrm{aux}}M^4}
\qquad
\left(t\in I^{\mathrm{work},\vartheta}(j)\right),\\
&g^{\mathrm{rst}}(t)\ge \frac9{10}
\qquad
\left(t\in J^{\mathrm{rst,on},\vartheta}(j)\right),\\
&g^{\mathrm{cmp}}(t)\le \frac{1}{A_{\mathrm{aux}}M^4}
\qquad
\left(t\in J^{\mathrm{rst},\vartheta}(j)\right),\\
&g^{\mathrm{cmp}}(t)+g^{\mathrm{rst}}(t)
\le
\frac{1}{A_{\mathrm{aux}}M^4}
    \end{aligned}
\label{AUX.G1G5}
\end{equation}
for \(t\in \left[T_j^\vartheta,T_{j+1}^\vartheta\right] \setminus \left( I^{\mathrm{work},\vartheta}(j) \cup J^{\mathrm{rst},\vartheta}(j) \right)\), and \begin{align}
g^{\mathrm{cmp}}(t)+g^{\mathrm{rst}}(t) \le Y(t)^{-4}
\qquad
\left( t\in \left[\max J^{\mathrm{rst},\vartheta}(j), T_{j+1}^\vartheta\right] \right).
\label{AUX.G6}    
\end{align}

Assume that these six estimates hold for the following gate pairs.

For every \(1\le r\le l_M\), the pair \((g_{l,r}^{\mathrm{cmp}},g^{\mathrm{rst}})\) satisfies \ref{AUX.G1G5}-\ref{AUX.G6} with \(M=1+\max\{|y_{1,*}|,\ |y_{2,*}|\}+\rho, J^{\mathrm{cmp}}=J_{l,r}^{\mathrm{cmp}},I^{\mathrm{work}}=I_{l,r}^{\mathrm{work}},\) and \(J^{\mathrm{rst,on}}=J^{\mathrm{rst,on}},J^{\mathrm{rst}}=J^{\mathrm{rst}}.\)

The pair \((g_{\omega}^{\mathrm{cmp}},g^{\mathrm{rst}})\) satisfies \ref{AUX.G1G5}-\ref{AUX.G6} with \(M=1+\max\{|y_{1,*}|,\ |y_{2,*}|\}+\rho, J^{\mathrm{cmp}}=J_{\omega}^{\mathrm{cmp}}, I^{\mathrm{work}}=I_{\omega}^{\mathrm{work}},\) and \(J^{\mathrm{rst,on}}=J^{\mathrm{rst,on}}, J^{\mathrm{rst}}=J^{\mathrm{rst}}\).

For every \(1\le r\le v_M\), the pair \((g_{v,r}^{\mathrm{cmp}},g^{\mathrm{rst}})\) satisfies \ref{AUX.G1G5}-\ref{AUX.G6} with \(M=1+\max\{9,m_M\}, J^{\mathrm{cmp}}=J_{v,r}^{\mathrm{cmp}}, I^{\mathrm{work}}=I_{v,r}^{\mathrm{work}},\) and \(J^{\mathrm{rst,on}}=J^{\mathrm{rst,on}}, J^{\mathrm{rst}}=J^{\mathrm{rst}}.\)

For every \(1\le r\le d_M+4\), the pair \((g_{\mathrm{br},r}^{\mathrm{cmp}},g^{\mathrm{rst}})\) satisfies \ref{AUX.G1G5}-\ref{AUX.G6} with \begin{align}
&M=\Pi_{\mathrm{aux}}(1+\|x_*\|+\rho+\bar\chi_{\mathrm{aux}}^{\mathrm{out}}+\delta),
\qquad
J^{\mathrm{cmp}}=J_{\mathrm{br},r}^{\mathrm{cmp}},
\qquad
I^{\mathrm{work}}=I_{\mathrm{br},r}^{\mathrm{work}},\\
&J^{\mathrm{rst,on}}=J^{\mathrm{rst,on}},
\qquad
J^{\mathrm{rst}}=J^{\mathrm{rst}}.
\label{AUX.brgate}
\end{align}

For the selector's \(\sigma\)-computation, assume that \((g_{\mathrm{sel}}^{\sigma},g^{\mathrm{rst}})\) satisfies \ref{AUX.G1G5}-\ref{AUX.G6} with \begin{align}
&M=\Pi_{\mathrm{aux}}(1+X_j^*+Y_j^*),
\qquad
J^{\mathrm{cmp}}=J_{\mathrm{br},1}^{\mathrm{cmp}},
\qquad
I^{\mathrm{work}}=I_{\mathrm{br},1}^{\mathrm{work}},\\
&J^{\mathrm{rst,on}}=J^{\mathrm{rst,on}},
\qquad
J^{\mathrm{rst}}=J^{\mathrm{rst}}.
\label{AUX.hselgate}
\end{align}

For every \(1\le k\le i_0\), the pair \((g_{\mathrm{post},k}^{\mathrm{cmp}},g^{\mathrm{rst}})\) satisfies \ref{AUX.G1G5}-\ref{AUX.G6} with \begin{align}
&M=\Pi_{\mathrm{aux}}(1+\|x_*\|+\rho+\bar\chi_{\mathrm{aux}}^{\mathrm{out}}+\delta),
\qquad
J^{\mathrm{cmp}}=J_{\mathrm{post},k}^{\mathrm{cmp}},
\qquad
I^{\mathrm{work}}=I_{\mathrm{post},k}^{\mathrm{work}},\\
&J^{\mathrm{rst,on}}=J^{\mathrm{rst,on}},
\qquad
J^{\mathrm{rst}}=J^{\mathrm{rst}}.
\label{AUX.postgate}
\end{align}

Finally, assume that the selector gates satisfy \begin{equation}
    \begin{aligned}
&g_{\mathrm{sel}}^{\mathrm{sw}}(t)
+
g^{\mathrm{rst}}(t)
\le
\frac{1}{A_{\mathrm{aux}}\Pi_{\mathrm{aux}}(1+X_j^*+Y_j^*)^4}
\qquad
\left(t\in
\left[T_j^\vartheta,S_j^\vartheta\right]
\setminus
\left(
I_{\mathrm{br},2}^{\mathrm{work},\vartheta}(j)
\cup
J^{\mathrm{rst},\vartheta}(j)
\right)\right),\\
&g_{\mathrm{sel}}^Q(t)\ge\frac9{10}
\qquad
\left(t\in I_{\mathrm{br},2}^{\mathrm{work},\vartheta}(j)\right),\\
&g_{\mathrm{sel}}^{\mathrm{sw}}(t)\ge\frac9{10}
\qquad
\left(t\in I_{\mathrm{br},d_M+4}^{\mathrm{work},\vartheta}(j)\right),\\
&g^{\mathrm{rst}}(t)\le Y(t)^{-4}
\qquad
\left(t\in I_{\mathrm{br},2}^{\mathrm{work},\vartheta}(j)\right),\\
&g^{\mathrm{rst}}(t)\ge\frac9{10}
\qquad
\left(t\in J^{\mathrm{rst,on},\vartheta}(j)\right),\\
&g_{\mathrm{sel}}^{\mathrm{sw}}(t)
+
g_{\mathrm{sel}}^Q(t)
\le
\frac{1}{A_{\mathrm{aux}}\Pi_{\mathrm{aux}}(1+X_j^*+Y_j^*)^4}
\qquad
\left(t\in J^{\mathrm{rst},\vartheta}(j)\right),\\
&g_{\mathrm{sel}}^Q(t)
\le
\frac{1}{A_{\mathrm{aux}}\Pi_{\mathrm{aux}}(1+X_j^*+Y_j^*)^4}
\qquad
\left(
t\in
\left[
\max J^{\mathrm{rst},\vartheta}(j),
S_j^\vartheta
\right]
\right),\\
&g_{\mathrm{sel}}^{\mathrm{sw}}(t)
+
g_{\mathrm{sel}}^Q(t)
+
g^{\mathrm{rst}}(t)
\le
Y(t)^{-4}
\qquad
\left(t\in
\left[
\max J^{\mathrm{rst},\vartheta}(j),
T_{j+1}^\vartheta
\right]\right).
\label{AUX.sgate}
    \end{aligned}
\end{equation}

Then the auxiliary readout satisfies \begin{align}
\|R_{\mathrm{aux}}(x(t),a(t))-\psi(x_*)\| \le \bar\chi_{\mathrm{aux}}^{\mathrm{out}} + C_{\mathrm{aux}}\delta
\qquad
\left(t\in(\Joutp)^{(1),\vartheta}(j)\right).
\label{AUX.out}    
\end{align}
The same conclusion holds for a solution defined only on \([T_j^\vartheta,T]\) for some \(T\in[T_j^\vartheta,T_{j+1}^\vartheta]\), with every hypothesis above imposed on its intersection with \([T_j^\vartheta,T]\), and with \((\Joutp)^{(1),\vartheta}(j)\) replaced by \((\Joutp)^{(1),\vartheta}(j)\cap[T_j^\vartheta,T]\).

At the midpoint, \begin{align}
\|a(S_j^\vartheta)-a_*\| \le \bar\chi_{\mathrm{aux}}^{\mathrm{rst}} + C_{\mathrm{aux}}\delta.
\label{AUX.R}    
\end{align}

For \(t\in J_2^\vartheta(j)\), define \(M_2(t) := 1+\max_{\tau\in\left[S_j^\vartheta,t\right]} \|x(\tau)\|.\) Then, in the second half-cycle, \begin{align}
\|R_{\mathrm{aux}}(x(t),a(t))\| \le \Pi_{\mathrm{aux}}\bigl(M_2(t)\bigr) 
\qquad
\left(t\in J_2^\vartheta(j)\right).
\label{AUX.post}    
\end{align}
Moreover, \begin{align}
\|a'(t)\| \le C_{\mathrm{aux}} \left( \Pi_{\mathrm{aux}}\bigl(M_2(t)\bigr)Y(t)^{-1} + \delta \right)
\qquad
\text{for a.e. }t\in J_2^\vartheta(j).
\label{AUX.tail}    
\end{align}

Finally, for any fixed \(\qwr\ge 1\), at every time in the second half-cycle satisfying \begin{align}
Y(t)^{\qwr} \ge \Pi_{\mathrm{aux}}\bigl(M_2(t)\bigr)
\label{AUX.2off0}    
\end{align}
one has \begin{align}
Y(t)^{-\qwr}\|R_{\mathrm{aux}}(x(t),a(t))\|^3\le1
\qquad
\text{for a.e. such }t.
\label{AUX.2off}    
\end{align}
\end{proposition}

\begin{proof}
Write \(x = (y_1,y_2,q)\).

\medskip
\noindent\textbf{Construction and error tolerances.}
The state \(a\) is the product of all of the variables belonging to the following components: two error correcting length-\(l_M\) \(\sigma\)-chains applied to \(y_1,y_2\); two dynamical computations of sine and cosine used (via Proposition~\ref{prop:app-omega-readouts}) to read the two tape symbols from the outputs of those chains; two further error correcting length-\(v_M\) \(\sigma\)-chains applied to these tape symbol and state readouts; one head-move selector gadget, taking all of the above as input; five additional error correcting length-\(d_M +4\) \(\sigma\)-chains; and three final length-\(i_0\) \(\sigma\)-chains. Thus \[
a\in
\mathbb R^{6l_M+6v_M+15(d_M+4)+9i_0+15}.
\]

To actually invoke the Propositions~\ref{prop:app-sigma-block}-\ref{prop:app-omega-readouts} which supply the above components, one needs to fix desired output and reset error-tolerances for each component. Before doing so, however, it is useful to run through the construction of the auxiliary system in detail. 

To begin, one obtains two error correcting length-\(l_M\) \(\sigma\)-chains from Proposition~\ref{prop:app-sigma-chain}, applied on the intervals \((J_{l,r}^{\mathrm{cmp}},I_{l,r}^{\mathrm{work}},I_{l,r}^{\mathrm{hold}})\) for \(1\le r\le l_M\)
with reset intervals \(J^{\mathrm{rst,on}}\subset \Int J^{\mathrm{rst}}\). We will refer to the output error tolerance and reset error tolerance of these chains as \(\bar\chi_l^{\mathrm{out}}\) and \(\bar\chi_l^{\mathrm{rst}}\), respectively. The two inputs to these chains are the two tape coordinates \(y_1(t)\) and \(y_2(t)\). Denote the final readouts from these chains by \(Y_{1,l}^{\#}(t)\) and \(Y_{2,l}^{\#}(t)\).

Next, one applies Proposition~\ref{prop:app-sigma-block} twice on the intervals \(J_{\omega}^{\mathrm{cmp}}\subset \Int I_{\omega}^{\mathrm{work}}, I_{\omega}^{\mathrm{hold}}\subset \Int I_{\omega}^{\mathrm{work}},\) with reset intervals \(J^{\mathrm{rst,on}}\subset \Int J^{\mathrm{rst}},\) with output error tolerance \(\bar\chi_\omega^{\mathrm{out}}\) and reset error tolerance \(\bar\chi_\omega^{\mathrm{rst}}\). As inputs to these, we feed (respectively) \(\frac{1}{10}Y_{1,l}^{\#}(t),\) \(\frac{1}{10}Y_{2,l}^{\#}(t).\) Write the two corresponding \(\sigma\)-block states as \(u_{\omega,r} = (x_{\omega,r},q_{\omega,r}^{\sin},q_{\omega,r}^{\cos})\) for \(r=1,2\). Then, using Proposition~\ref{prop:app-omega-readouts}, define the tape symbol readouts \begin{align}
\Omega_r^{\#}(t)
:=
\Omega^\sharp
\bigl(q_{\omega,r}^{\sin}(t),q_{\omega,r}^{\cos}(t)\bigr)
\qquad
(r=1,2).
\label{AUX.omega}    
\end{align}

Now one applies Proposition~\ref{prop:app-sigma-chain} twice again with \(L=v_M\), on the intervals \((J_{v,r}^{\mathrm{cmp}},I_{v,r}^{\mathrm{work}},I_{v,r}^{\mathrm{hold}})\) for \(1\le r\le v_M\), with reset intervals \(J^{\mathrm{rst,on}}\subset \Int J^{\mathrm{rst}},\) with output error tolerance \(\bar\chi_v^{\mathrm{out}}\) and reset error tolerance \(\bar\chi_v^{\mathrm{rst}}\). We feed as inputs to these chains (respectively) \(\Omega_1^{\#}(t)\) and \(q(t)\). Denote the final readouts from these chains by \(Y_v^{\#}(t)\) and \(Q_v^{\#}(t)\).

Define the transition-table polynomials \begin{equation}
    \begin{aligned}
&Q_{\mathrm{next}}^{\#} := \sum_{i=0}^{9}\sum_{j=1}^{m_M}
\left(
\prod_{\substack{0\le r\le 9\\ r\ne i}}
\frac{Y_v^{\#}-r}{i-r}
\right)
\left(
\prod_{\substack{1\le s\le m_M\\ s\ne j}}
\frac{Q_v^{\#}-s}{j-s}
\right)
q_{i,j},\\
&S_{\mathrm{next}}^{\#}
:=
\sum_{i=0}^{9}\sum_{j=1}^{m_M}
\left(
\prod_{\substack{0\le r\le 9\\ r\ne i}}
\frac{Y_v^{\#}-r}{i-r}
\right)
\left(
\prod_{\substack{1\le s\le m_M\\ s\ne j}}
\frac{Q_v^{\#}-s}{j-s}
\right)
s_{i,j},\\
&H_{\mathrm{next}}^{\#}
:=
\sum_{i=0}^{9}\sum_{j=1}^{m_M}
\left(
\prod_{\substack{0\le r\le 9\\ r\ne i}}
\frac{Y_v^{\#}-r}{i-r}
\right)
\left(
\prod_{\substack{1\le s\le m_M\\ s\ne j}}
\frac{Q_v^{\#}-s}{j-s}
\right)
h_{i,j}.
\label{AUX.tabQtabH}
    \end{aligned}
\end{equation}

Now one invokes Proposition~\ref{prop:app-selector-block}, with input \(H_{\mathrm{next}}^{\#}(t)\), output error tolerance \(\bar\chi_{\mathrm{sel}}^{\mathrm{out}}\), and reset error tolerance \(\bar\chi_{\mathrm{sel}}^{\mathrm{rst}}\), using the intervals \(I_1^{\mathrm{work}}=I_{\mathrm{br},1}^{\mathrm{work}}, J_1^{\mathrm{cmp}}=J_{\mathrm{br},1}^{\mathrm{cmp}}, I_{\sigma h}^{\mathrm{hold}}=I_{\mathrm{br},1}^{\mathrm{hold}}, I_2^{\mathrm{work}}=I_{\mathrm{br},2}^{\mathrm{work}}, J_2^{\mathrm{cmp}}=I_{\mathrm{br},d_M+4}^{\mathrm{work}}, I_{\mathrm{sel}}^{\mathrm{hold}}=I_{\mathrm{mix}}^{\mathrm{hold}}\)
and reset intervals \(J^{\mathrm{rst,on}}\subset \Int J^{\mathrm{rst}}\). In this invocation of Proposition~\ref{prop:app-selector-block}, the selector gates are \(g_h^{\mathrm{cmp}}=g_{\mathrm{sel}}^{\sigma},\) \(g_h^{\mathrm{rst}}=g^{\mathrm{rst}},\) \(g_1^{\mathrm{cmp}}=g_0^{\mathrm{cmp}}=g_{\mathrm{sel}}^{\mathrm{sw}},\) \(g_1^{\mathrm{rst}}=g_0^{\mathrm{rst}}=g^{\mathrm{rst}}.\) Let \(w_{\mathrm{sel}}\) denote the selector state. Its output is \(H_{\mathrm{sel}}(w_{\mathrm{sel}}(t))\).

Next one applies Proposition~\ref{prop:app-sigma-chain} five times, each with \(L=d_M+4\), using the intervals \((J_{\mathrm{br},r}^{\mathrm{cmp}}, I_{\mathrm{br},r}^{\mathrm{work}}, I_{\mathrm{br},r}^{\mathrm{hold}})\) for \(1\le r\le d_M+4\) reset intervals \(J^{\mathrm{rst,on}}\subset \Int J^{\mathrm{rst}},\) with output error tolerance \(\bar\chi_{\mathrm{br}}^{\mathrm{out}}\) and reset error tolerance \(\bar\chi_{\mathrm{br}}^{\mathrm{rst}}\) in each case. We feed as input to these five chains (respectively) \(y_1(t), y_2(t), \Omega_1^{\#}(t), \Omega_2^{\#}(t),\) and \(S_{\mathrm{next}}^{\#}(t)\). Denote the stage-\(r\) readouts of these five chains by \(Y_1^r, Y_2^r, W_1^r, W_2^r, S^r\).

Now define the following expressions: \begin{equation}
    \begin{aligned}
&\bar P_0(t) = 10\bigl(Y_1^{d_M+4}(t)+S^{d_M+4}(t)-W_1^{d_M+4}(t)\bigr) + W_2^{d_M+2}(t),\\
&\bar P_1(t) = Y_1^{d_M+2}(t)+S^{d_M+2}(t)-W_1^{d_M+2}(t),\\
&\bar P_2(t) = \frac{1}{10} \bigl(Y_1^{d_M+1}(t)-W_1^{d_M+1}(t)\bigr),\\
&\bar Q_0(t) = \frac{1}{10} \bigl(Y_2^{d_M+1}(t)-W_2^{d_M+1}(t)\bigr),\\
&\bar Q_1(t) = Y_2^{d_M+2}(t),\\
&\bar Q_2(t) = 10Y_2^{d_M+4}(t)+S^{d_M+2}(t).
    \end{aligned}
\label{AUX.brPQ}
\end{equation}

The approximate next Turing machine tape coordinates and state are given, on \(I_{\mathrm{mix}}^{\mathrm{hold},\vartheta}(j)\), by \begin{equation}
    \begin{aligned}
\widehat y_1(t)
&=
\bar P_0(t)\frac12
\bigl(1-H_{\mathrm{sel}}(w_{\mathrm{sel}}(t))\bigr)
\bigl(2-H_{\mathrm{sel}}(w_{\mathrm{sel}}(t))\bigr)\\
&+
\bar P_1(t)H_{\mathrm{sel}}(w_{\mathrm{sel}}(t))
\bigl(2-H_{\mathrm{sel}}(w_{\mathrm{sel}}(t))\bigr)\\
&-
\bar P_2(t)\frac12
H_{\mathrm{sel}}(w_{\mathrm{sel}}(t))
\bigl(1-H_{\mathrm{sel}}(w_{\mathrm{sel}}(t))\bigr),\\
\widehat y_2(t)
&=
\bar Q_0(t)\frac12
\bigl(1-H_{\mathrm{sel}}(w_{\mathrm{sel}}(t))\bigr)
\bigl(2-H_{\mathrm{sel}}(w_{\mathrm{sel}}(t))\bigr)\\
&+
\bar Q_1(t)H_{\mathrm{sel}}(w_{\mathrm{sel}}(t))
\bigl(2-H_{\mathrm{sel}}(w_{\mathrm{sel}}(t))\bigr)\\
&-
\bar Q_2(t)\frac12
H_{\mathrm{sel}}(w_{\mathrm{sel}}(t))
\bigl(1-H_{\mathrm{sel}}(w_{\mathrm{sel}}(t))\bigr),
    \end{aligned}
\label{AUX.mix12}
\end{equation}
and
\begin{align}\label{AUX.mix3}
\widehat q_{\mathrm{next}}(t) &= Q_{\mathrm{next}}^{\#}(t),
\end{align}
respectively.

As the last step, apply Proposition~\ref{prop:app-sigma-chain} three more times with \(L=i_0\) each time, using the intervals \((J_{\mathrm{post},k}^{\mathrm{cmp}}, I_{\mathrm{post},k}^{\mathrm{work}}, I_{\mathrm{post},k}^{\mathrm{hold}})\) for \(1\le k\le i_0\), and reset intervals \(J^{\mathrm{rst,on}}\subset \Int J^{\mathrm{rst}},\)
with output error tolerance \(\bar\chi_{\mathrm{post}}^{\mathrm{out}}\) and reset error tolerance \(\bar\chi_{\mathrm{post}}^{\mathrm{rst}}\). We feed as input to these three chains (respectively) \(\widehat y_1(t), \widehat y_2(t), \widehat q_{\mathrm{next}}(t).\) Denote the final readouts of these three chains by \(T_1^{\#}(t), T_2^{\#}(t), T_3^{\#}(t)\). Set \(R_{\mathrm{aux}}(x(t),a(t)) := \bigl(T_1^{\#}(t),T_2^{\#}(t),T_3^{\#}(t)\bigr).\)

The auxiliary state \(a\) is the product of all component states above, and \(a_*\) is the corresponding product of their reset states. The vector field \(P_{\mathrm{aux}}\) is obtained by writing the differential equations for each component in this order, with the polynomial expressions \eqref{AUX.omega}--\eqref{AUX.mix3} substituted into the later inputs. Hence \(P_{\mathrm{aux}}\) is polynomial in \(x,Y,\gamma,a\). 

We now describe how the output and reset error-tolerances for each component are chosen so as to make \(R_{\mathrm{aux}}(x(t),a(t))\) faithfully approximate \(\psi(x_*)\). Each stage of the computation outputs a quantity with some error which can be made small by tuning various parameters listed below. The six individual output-error tolerances listed above, \(\bar\chi_l^{\mathrm{out}}, \bar\chi_\omega^{\mathrm{out}}, \bar\chi_v^{\mathrm{out}}, \bar\chi_{\mathrm{sel}}^{\mathrm{out}}, \bar\chi_{\mathrm{br}}^{\mathrm{out}}, \bar\chi_{\mathrm{post}}^{\mathrm{out}}\) are chosen in reverse order. 

First choose \(\bar\chi_{\mathrm{post}}^{\mathrm{out}}\). This determines \(i_0\), i.e., how long the three final length-\(i_0\) error correcting \(\sigma\)-chains should be in order for the final output-error of the entire auxiliary computation to be less than \(\bar \chi_{\rm aux}^{\rm out} + C_{\rm aux}\delta\). In particular, after choosing \(\bar\chi_{\mathrm{post}}^{\mathrm{out}}\), choose \(i_0\ge1\) so that \((0.4\pi-1)^{i_0}\rho \le \bar\chi_{\mathrm{post}}^{\mathrm{out}}\). The inputs to the three final length-\(i_0\) \(\sigma\)-chains are \(\widehat y_1(t), \widehat y_2(t), \widehat q_{\mathrm{next}}(t),\) defined in \ref{AUX.mix12}-\ref{AUX.mix3}. Next choose \(\bar\chi_{\mathrm{br}}^{\mathrm{out}}, \bar\chi_{\mathrm{sel}}^{\mathrm{out}},\) small enough that, after \(\delta_{\rm aux}\) is subsequently chosen below, the estimates below give \(\left\| \bigl( \widehat y_1(t), \widehat y_2(t), q_{\mathrm{next},*} \bigr) - \psi(x_*) \right\| \le \frac{\rho}{2}\) for \(t\in I_{\mathrm{mix}}^{\mathrm{hold},\vartheta}(j)\).

Choose \(d_M\ge0\) so that \(\rho(0.4\pi-1)^{d_M} \left( 40(0.4\pi-1)^4 + 6(0.4\pi-1)^2 + \frac25(0.4\pi-1) \right) \le \bar\chi_{\mathrm{br}}^{\mathrm{out}}.\) Apply Proposition~\ref{prop:app-selector-block} with the intervals fixed above and desired output error \(\bar\chi_{\mathrm{sel}}^{\mathrm{out}}\), and let \(\rho_{\mathrm{sel}}\) be the error allowed in the input to the head-move-direction selector in \ref{SEL.in}.

Next choose \(\bar\chi_v^{\mathrm{out}}\) small enough that \(2C_{\mathrm{tab}}\bar\chi_v^{\mathrm{out}} \le \frac12\min\{\rho/2,\rho_{\mathrm{sel}}\}\), and then choose \(v_M\ge1\) large enough that \((0.4\pi-1)^{v_M}\rho\le\bar\chi_v^{\mathrm{out}}\). Finally choose \(\bar\chi_\omega^{\mathrm{out}}\) and \(\bar\chi_l^{\mathrm{out}}\) small enough that \(2C_\Omega(\bar\chi_\omega^{\mathrm{out}} +8\pi\bar\chi_l^{\mathrm{out}})\le\rho/2\), and then choose \(l_M\ge1\) large enough that \((0.4\pi-1)^{l_M}\rho\le\bar\chi_l^{\mathrm{out}}\).


We also choose these error tolerances so that \begin{align}
C_\chi
\left(
\bar\chi_l^{\mathrm{out}}+\bar\chi_\omega^{\mathrm{out}}+
\bar\chi_v^{\mathrm{out}}+
\bar\chi_{\mathrm{sel}}^{\mathrm{out}}+
\bar\chi_{\mathrm{br}}^{\mathrm{out}}+
\bar\chi_{\mathrm{post}}^{\mathrm{out}}
\right)
\le
\frac12\bar\chi_{\mathrm{aux}}^{\mathrm{out}}.
\label{AUX.chi-out}    
\end{align}
Here \(C_\chi\ge1\) is fixed before the six errors above are chosen and is large enough to dominate the additional multiplicative errors introduced by all the various non-dynamical polynomial formulae described below (e.g., the transition table polynomials \ref{AUX.tabQtabH}).

We also choose \(\bar\chi_l^{\mathrm{out}}, \bar\chi_v^{\mathrm{out}}, \bar\chi_{\mathrm{br}}^{\mathrm{out}}, \bar\chi_{\mathrm{post}}^{\mathrm{out}}\)
small enough that \(\rho+\bar\chi_l^{\mathrm{out}}<\frac14\), \(\rho+\bar\chi_v^{\mathrm{out}}<\frac14\), \(\rho+\bar\chi_{\mathrm{br}}^{\mathrm{out}} < \frac14 \), and \(\rho+\bar\chi_{\mathrm{post}}^{\mathrm{out}} < \frac14\).

The reset error radii (at reset/the beginning of the cycle) supplied by the component propositions for the output errors chosen above are denoted \(r_l^0(\bar\chi_l^{\mathrm{out}}), r_\omega^0(\bar\chi_\omega^{\mathrm{out}}), r_v^0(\bar\chi_v^{\mathrm{out}})\), \(r_{\mathrm{sel}}^0(\bar\chi_{\mathrm{sel}}^{\mathrm{out}}), r_{\mathrm{br}}^0(\bar\chi_{\mathrm{br}}^{\mathrm{out}}), r_{\mathrm{post}}^0(\bar\chi_{\mathrm{post}}^{\mathrm{out}})\).
Choose \(r_{\mathrm{aux}}^0(\bar\chi_{\mathrm{aux}}^{\mathrm{out}}) \le \min\{ r_l^0(\bar\chi_l^{\mathrm{out}}), r_\omega^0(\bar\chi_\omega^{\mathrm{out}}), r_v^0(\bar\chi_v^{\mathrm{out}}), r_{\mathrm{sel}}^0(\bar\chi_{\mathrm{sel}}^{\mathrm{out}}), r_{\mathrm{br}}^0(\bar\chi_{\mathrm{br}}^{\mathrm{out}}), r_{\mathrm{post}}^0(\bar\chi_{\mathrm{post}}^{\mathrm{out}})\}.\)
Then \(\|a(T_j^\vartheta)-a_*\| \le r_{\mathrm{aux}}^0(\bar\chi_{\mathrm{aux}}^{\mathrm{out}})\) implies the initial error estimate required by every component. This choice is made before \(\bar\chi_{\mathrm{aux}}^{\mathrm{rst}}\) is fixed.

Now fix \(\bar\chi_{\mathrm{aux}}^{\mathrm{rst}}>0\), and choose \(\bar\chi_l^{\mathrm{rst}}, \bar\chi_\omega^{\mathrm{rst}}, \bar\chi_v^{\mathrm{rst}}, \bar\chi_{\mathrm{sel}}^{\mathrm{rst}}, \bar\chi_{\mathrm{br}}^{\mathrm{rst}}, \bar\chi_{\mathrm{post}}^{\mathrm{rst}}\) small enough that \begin{align} C_\chi \left( \bar\chi_l^{\mathrm{rst}}+\bar\chi_\omega^{\mathrm{rst}}+ \bar\chi_v^{\mathrm{rst}}+ \bar\chi_{\mathrm{sel}}^{\mathrm{rst}}+ \bar\chi_{\mathrm{br}}^{\mathrm{rst}}+ \bar\chi_{\mathrm{post}}^{\mathrm{rst}} \right) \le \frac12 \bar\chi_{\mathrm{aux}}^{\mathrm{rst}}.
\label{AUX.chi-rst}    
\end{align}

The thresholds on perturbation error supplied by each component proposition are denoted \(\delta_l,\quad \delta_\omega, \delta_v, \delta_{\mathrm{sel}},\quad \delta_{\mathrm{br}}, \delta_{\mathrm{post}}\). Choose \(0<\delta_{\mathrm{aux}} \le \min\{ 1,\delta_l,\delta_\omega,\delta_v, \delta_{\mathrm{sel}},\delta_{\mathrm{br}},\delta_{\mathrm{post}}\}\).
Then \(\|e\|_{L^\infty(\left[T_j^\vartheta,T_{j+1}^\vartheta\right])} \le\delta\le\delta_{\mathrm{aux}}\) implies the perturbation error threshold estimate required by every component. Decrease \(\delta_{\mathrm{aux}}\), if necessary, so that \(\rho+\bar\chi_l^{\mathrm{out}}+C_l\delta_{\mathrm{aux}}\le\frac14\), \(\rho+\bar\chi_v^{\mathrm{out}}+C_v\delta_{\mathrm{aux}}\le\frac14\), \(\rho+\bar\chi_{\mathrm{br}}^{\mathrm{out}}+C_{\mathrm{br}}\delta_{\mathrm{aux}}\le\frac14\), and \(\rho+\bar\chi_{\mathrm{post}}^{\mathrm{out}}+C_{\mathrm{post}}\delta_{\mathrm{aux}}\le\frac14\). Decrease it further, if necessary, so that \(C_{\mathrm{tab}}C_v\delta_{\mathrm{aux}} \le \frac12\min\{\rho/2,\rho_{\mathrm{sel}}\}\) and \(C_\omega\delta_{\mathrm{aux}}\le\rho/2\).

The \(A\) constants are chosen as follows. The two length-\(l_M\) chains require some constant \(A_l\), the two sine-cosine computations (used for reading the tape symboles) require some constant \(A_\omega\), the two length-\(v_M\) chains require some constant \(A_v\), the selector requires some constant \(A_{\mathrm{sel}}\), the five length-\(d_M+4\) \(\sigma\)-chains require some constant \(A_{\mathrm{br}}\), and the three length-\(i_0\) chains require some constant \(A_{\mathrm{post}}\). Choose \(A_{\mathrm{aux}} \ge \max\{ A_l,A_\omega,A_v,A_{\mathrm{sel}},A_{\mathrm{br}},A_{\mathrm{post}},1 \}.\) Then every estimate in the hypotheses of the present proposition of the form \(g(t)\le \frac{1}{A_{\mathrm{aux}}M^4}\) implies the corresponding estimate with \(A_l,A_\omega,A_v,A_{\mathrm{sel}},A_{\mathrm{br}}\), or \(A_{\mathrm{post}}\), as appropriate.

Every \(\sigma\)-block and \(\sigma\)-chain is applied with
\(C_{\mathcal F}=C_{\mathrm{aux},g}\), and the selector is applied with
\(C_{\mathrm{sel},g}=C_{\mathrm{aux},g}\).

Finally, shrink \(\delta_{\mathrm{aux}}\), if necessary, so that every remaining inequality below involving \(\delta\) holds whenever \(0\le\delta\le\delta_{\mathrm{aux}}\). Choose \(C_{\mathrm{aux}}\), \(\Pi_{\mathrm{aux}}\), and \(\Gamma_{\mathrm{aux}}\) large enough to dominate all the constants, polynomials, and lower bounds on \(Y\) used below.

\medskip
\noindent\textbf{Rough bounds.}

Assume only the hypotheses used in \ref{AUX.S}. Thus \(0\le g(t)\le C_{\mathrm{aux},g}\) for \(t\in[T_j^\vartheta,T_{j+1}^\vartheta]\) for every gate \(g\), and \(\|e\|_{L^\infty(\left[T_j^\vartheta,T_{j+1}^\vartheta\right])} \le \delta \le 1\). Moreover, by the choice of \(r_{\mathrm{aux}}^0\), \(\|a(T_j^\vartheta)-a_*\| \le r_{\mathrm{aux}}^0(\bar\chi_{\mathrm{aux}}^{\mathrm{out}})\) implies the initial error threshold estimate required by every component.

Since \begin{align}
|y_1(t)|+|y_2(t)|+|q(t)| \le 3X_j^*
\qquad
\left(t\in[T_j^\vartheta,T_{j+1}^\vartheta]\right),
\label{AUX.Sx}    
\end{align}
the rough bound in Proposition~\ref{prop:app-sigma-chain} applied to the two length-\(l_M\) \(\sigma\)-chains gives \begin{align}
\max_{t\in[T_j^\vartheta,T_{j+1}^\vartheta]} \left( \|a_l(t)\|+ |Y_{1,l}^{\#}(t)|+ |Y_{2,l}^{\#}(t)| \right) \le \Pi_l(1+X_j^*+Y_j^*),
\label{AUX.Sl}    
\end{align}
for some polynomial \(\Pi_l\) with nonnegative coefficients, where \(a_l\) denotes the product of the two length-\(l_M\) chain states. The inputs to the two tape-symbol-reading \(\sigma\)-block computations are \(\frac{1}{10}Y_{1,l}^{\#}(t), \frac{1}{10}Y_{2,l}^{\#}(t),\) and therefore bounded by the right-hand-side of \ref{AUX.Sl}. Applying Proposition~\ref{prop:app-sigma-block} to the two \(\sigma\)-block states \(u_{\omega,r}\) gives \begin{align} \max_{t\in[T_j^\vartheta,T_{j+1}^\vartheta]} \left( \|u_{\omega,1}(t)\|+\|u_{\omega,2}(t)\| \right) \le \Pi_\omega(1+X_j^*+Y_j^*),
\label{AUX.Somega-state}    
\end{align}
and Proposition~\ref{prop:app-omega-readouts} gives \begin{align}
|\Omega_1^\#(t)|+|\Omega_2^\#(t)| \le \Pi_\omega(1+X_j^*+Y_j^*)
\qquad
\left(t\in[T_j^\vartheta,T_{j+1}^\vartheta]\right),
\label{AUX.Somega}    
\end{align}
after enlarging \(\Pi_\omega\).

The two length-\(v_M\) chains have inputs \(\Omega_1^\#(t),q(t),\) which by \ref{AUX.Sx} and \ref{AUX.Somega} are bounded by \( \Pi_\omega(1+X_j^*+Y_j^*)\). Therefore Proposition~\ref{prop:app-sigma-chain} gives \begin{align}
\max_{t\in[T_j^\vartheta,T_{j+1}^\vartheta]} \left( \|a_v(t)\|+ |Y_v^\#(t)|+ |Q_v^\#(t)| \right) \le \Pi_v(1+X_j^*+Y_j^*),
\label{AUX.Sv}    
\end{align}
where \(a_v\) denotes the product of the variables belonging to the two length-\(v_M\) \(\sigma\)-chains. The three transition-table quantities are fixed polynomials in \(Y_v^\#\) and \(Q_v^\#\). Hence \begin{align}
|Q_{\mathrm{next}}^\#(t)| + |S_{\mathrm{next}}^\#(t)| + |H_{\mathrm{next}}^\#(t)| \le \Pi_{\mathrm{tab}}(1+X_j^*+Y_j^*)
\label{AUX.Stab}    
\end{align}
too, for all \(t\in[T_j^\vartheta,T_{j+1}^\vartheta]\). The head-movement selector input is \(H_{\mathrm{next}}^\#(t)\). By \ref{AUX.Stab}, and by the rough bound in Proposition~\ref{prop:app-selector-block}, \begin{align}
\max_{t\in[T_j^\vartheta,T_{j+1}^\vartheta]} \left( \|w_{\mathrm{sel}}(t)\|+ |H_{\mathrm{sel}}(w_{\mathrm{sel}}(t))| \right) \le \Pi_{\mathrm{sel,aux}}(1+X_j^*+Y_j^*).
\label{AUX.Ssel}    
\end{align}
The inputs to the five length-\(d_M+4\) \(\sigma\)-chains are \(y_1(t), y_2(t), \Omega_1^\#(t), \Omega_2^\#(t),\) and \(S_{\mathrm{next}}^\#(t)\). By \ref{AUX.Sx}, \ref{AUX.Somega}, and \ref{AUX.Stab}, their absolute values are also bounded by \( \Pi_{\mathrm{br,in}}(1+X_j^*+Y_j^*).\) Applying Proposition~\ref{prop:app-sigma-chain} to the five length-\(d_M+4\) chains gives \begin{align}
\max_{t\in[T_j^\vartheta,T_{j+1}^\vartheta]}
\left(
\|a_{\mathrm{br}}(t)\|
+
\sum_{r=1}^{d_M+4} \bigl( |Y_1^r(t)|+|Y_2^r(t)|+|W_1^r(t)|+|W_2^r(t)|+|S^r(t)| \bigr) \right) \le \Pi_{\mathrm{br}}(1+X_j^*+Y_j^*),
\label{AUX.Sbr}    
\end{align}
where \(a_{\mathrm{br}}\) denotes the product of the variables belonging to the five chains. The six expressions \ref{AUX.brPQ} are fixed polynomials in \(Y_1^r,Y_2^r,W_1^r,W_2^r,S^r\). Thus we also have \begin{align}
|\bar P_0(t)|+|\bar P_1(t)|+|\bar P_2(t)| + |\bar Q_0(t)|+|\bar Q_1(t)|+|\bar Q_2(t)| \le \Pi_{\mathrm{brP}}(1+X_j^*+Y_j^*)
\label{AUX.SbrP}    
\end{align}
for all \(t\in[T_j^\vartheta,T_{j+1}^\vartheta]\). \ref{AUX.mix12}-\ref{AUX.mix3} are also polynomials in \(\bar P_0,\bar P_1,\bar P_2, \bar Q_0,\bar Q_1,\bar Q_2, H_{\mathrm{sel}}(w_{\mathrm{sel}}), Q_{\mathrm{next}}^\#.\) Therefore \ref{AUX.Ssel}, \ref{AUX.Stab}, and \ref{AUX.SbrP} give \begin{align}
|\widehat y_1(t)|+ |\widehat y_2(t)|+ |\widehat q_{\mathrm{next}}(t)| \le \Pi_{\mathrm{mix}}(1+X_j^*+Y_j^*)
\label{AUX.Smix}    
\end{align}
for all \(t\in[T_j^\vartheta,T_{j+1}^\vartheta]\). Finally, the three final length-\(i_0\) \(\sigma\)-chains take as inputs \(\widehat y_1(t),  \widehat y_2(t), \widehat q_{\mathrm{next}}(t),\) respectively. By \ref{AUX.Smix} and Proposition~\ref{prop:app-sigma-chain}, \begin{align}
\max_{t\in[T_j^\vartheta,T_{j+1}^\vartheta]}
\left(
\|a_{\mathrm{post}}(t)\|+ |T_1^\#(t)|+ |T_2^\#(t)|+ |T_3^\#(t)| \right) \le \Pi_{\mathrm{post}}(1+X_j^*+Y_j^*),
\label{AUX.Spost}    
\end{align}
where \(a_{\mathrm{post}}\) denotes the product of the variables belonging to the final length-\(i_0\) \(\sigma\) chains. Combining \ref{AUX.Sl}, \ref{AUX.Somega-state}, \ref{AUX.Sv}, \ref{AUX.Ssel}, \ref{AUX.Sbr}, \ref{AUX.Spost}, and using the choice of \(\Pi_{\mathrm{aux}}\), we obtain \ref{AUX.S}: \begin{align*}
\max_{t\in[T_j^\vartheta,T_{j+1}^\vartheta]} \left( \|a(t)\|+ \|R_{\mathrm{aux}}(x(t),a(t))\| \right) \le \Pi_{\mathrm{aux}}(1+X_j^*+Y_j^*).   
\end{align*}

We now prove \ref{AUX.mag}: \(\max_{t\in J_1^\vartheta(j)} \|R_{\mathrm{aux}}(x(t),a(t))\| \le \Pi_{\mathrm{aux}}(1+\|x_*\|)\). On \(J_1^\vartheta(j)\), \eqref{AUX.x} and \(\rho<1/4\) give \(\|x(t)\|\le \|x_*\|+\rho\le 1+\|x_*\|\). Hence \begin{align}
|y_1(t)|+|y_2(t)|+|q(t)| \le 3(1+\|x_*\|)
\label{AUX.m1}    
\end{align}
for \(t\in J_1^\vartheta(j)\). We will repeatedly use the following consequence of the proof of \ref{SC1}: if a length-\(L\) \(\sigma\)-chain lies within its prescribed radius of its reset value at \(T_j^\vartheta\), if its gates satisfy the bounded-gate hypothesis, and if its input is bounded by \(M\) on \([T_j^\vartheta,S_j^\vartheta]\), then its state and all its readouts are bounded by \(C_{L,\mathrm{chain}}M\) on \([T_j^\vartheta,S_j^\vartheta]\). This is the induction in the proof of \ref{SC1}, restricted to the first half-cycle.

Applying this estimate to the two length-\(l_M\) chains, with input bound supplied by \ref{AUX.m1}, gives \begin{align}
|Y_{1,l}^{\#}(t)|+|Y_{2,l}^{\#}(t)| \le \Pi_l(1+\|x_*\|)
\label{AUX.m2}    
\end{align}
for \(t\in J_1^\vartheta(j)\). The two \(\sigma\)-block computations for tape and symbol readouts take as inputs \(Y_{r,l}^\#/10\), which are therefore bounded by the same sort of polynomial. The rough bound for the two \(\sigma\)-blocks gives \begin{align}
|\Omega_1^{\#}(t)|+|\Omega_2^{\#}(t)| \le \Pi_\omega(1+\|x_*\|)
\label{AUX.m3}    
\end{align}
also for \(t\in J_1^\vartheta(j)\). The inputs to the two length-\(v_M\) chains are \(\Omega_1^\#\) and \(q\). By \ref{AUX.m1} and \ref{AUX.m3}, these are polynomially bounded in \(1+\|x_*\|\) on \(J_1^\vartheta(j)\). Applying the same logic used to obtain \ref{AUX.m2}, we have again \(|Y_v^{\#}(t)|+|Q_v^{\#}(t)| \le \Pi_v(1+\|x_*\|)\) for \(t\in J_1^\vartheta(j)\). Since \(Q_{\mathrm{next}}^\#,S_{\mathrm{next}}^\#,H_{\mathrm{next}}^\#\) are fixed polynomials in \(Y_v^\#,Q_v^\#\), we also have \begin{align}
|Q_{\mathrm{next}}^{\#}(t)|
+
|S_{\mathrm{next}}^{\#}(t)|
+
|H_{\mathrm{next}}^{\#}(t)|
\le
\Pi_{\mathrm{tab}}(1+\|x_*\|) 
\label{AUX.m5}
\end{align}
for \(t\in J_1^\vartheta(j)\). \ref{SEL.phiS} gives a uniform bound on \(\phi_0,\phi_1\), hence \begin{align}
|H_{\mathrm{sel}}(w_{\mathrm{sel}}(t))| \le C
\label{AUX.m6}    
\end{align}
for \(t\in J_1^\vartheta(j)\). The five length-\(d_M+4\) \(\sigma\)-chains have inputs \(y_1, y_2, \Omega_1^\#, \Omega_2^\#, S_{\mathrm{next}}^\#,\) and by the estimates above, these inputs are polynomially bounded in \(1+\|x_*\|\) on \(J_1^\vartheta(j)\). Applying the same logic used to obtain \ref{AUX.m2}, we have \(\sum_{r=1}^{d_M+4} \bigl( |Y_1^r(t)|+|Y_2^r(t)|+ |W_1^r(t)|+|W_2^r(t)|+ |S^r(t)| \bigr) \le \Pi_{\mathrm{corr}}(1+\|x_*\|)\) for \(t\in J_1^\vartheta(j)\). Consequently the six quantities \(\bar P_0,\bar P_1,\bar P_2, \bar Q_0,\bar Q_1,\bar Q_2\) are bounded by \(\Pi_{\mathrm{coord}}(1+\|x_*\|)\) on \(t\in J_1^\vartheta(j)\). Using \ref{AUX.m5}, \ref{AUX.m6}, and this bound on \(\bar P_i,\bar Q_i\) in the formulas \ref{AUX.mix12}-\ref{AUX.mix3}, we obtain \(|\widehat y_1(t)|+ |\widehat y_2(t)|+ |\widehat q_{\mathrm{next}}(t)| \le \Pi_{\mathrm{mix}}(1+\|x_*\|)\) for \(t\in J_1^\vartheta(j)\). Applying the same logic used to obtain \ref{AUX.m2} to the final three length-\(i_0\) \(\sigma\)-chains, with inputs \(\widehat y_1,\widehat y_2,\widehat q_{\mathrm{next}}\), gives \(|T_1^{\#}(t)|+ |T_2^{\#}(t)|+ |T_3^{\#}(t)| \le \Pi_{\mathrm{out}}(1+\|x_*\|)\) for \(t\in J_1^\vartheta(j)\). Since \(R_{\mathrm{aux}}(x(t),a(t)) = (T_1^\#(t),T_2^\#(t),T_3^\#(t)),\) the choice of \(\Pi_{\mathrm{aux}}\) gives \ref{AUX.mag}.

\medskip
\noindent\textbf{Accuracy bounds.}
Assume now the hypotheses in the accuracy bounds section of the present proposition. Let \(x_*=(y_{1,*},y_{2,*},q_*)\in\mathcal C_M\). Then \begin{align}
|y_1(t)-y_{1,*}|\le\rho,
\qquad
|y_2(t)-y_{2,*}|\le\rho,
\qquad
|q(t)-q_*|\le\rho
\qquad
\left(t\in[T_j^\vartheta,S_j^\vartheta]\right).
\label{AUX.a0}    
\end{align}

The inputs to the two length-\(l_M\) chains are \(s(t)=y_r(t)\), with exact values \(s_*=y_{r,*}\). By \ref{AUX.a0} and \(\rho <1/4\), they satisfy \(|s(t)|\le 1+\max\{|y_{1,*}|,|y_{2,*}|\}\) and \(|s(t)-s_*|\le \rho\) on the first work interval of each chain. Meanwhile, the gate hypotheses for these two chains follow from \ref{AUX.G1G5}-\ref{AUX.G6}, applied to \((g_{l,r}^{\mathrm{cmp}},g^{\mathrm{rst}})\), after choosing \(A_{\mathrm{aux}}\) large enough to dominate the finitely many chain constants. Therefore \ref{SC2} of Proposition~\ref{prop:app-sigma-chain} applies to the two length-\(l_M\) chains. Since \(I_{\omega}^{\mathrm{work}}\subset \Int I_{l,l_M}^{\mathrm{hold}},\) we have, on \(I_{\omega}^{\mathrm{work},\vartheta}(j)\), \begin{align}
|Y_{r,l}^{\#}(t)-y_{r,*}|
\le E_l
\qquad
\left(r=1,2\right),
\label{AUX.a1'}    
\end{align}
where \begin{align}
E_l
:=
(0.4\pi-1)^{l_M}\rho
+
\bar\chi_l^{\mathrm{out}}
+
C_l\delta
\le
2\bar\chi_l^{\mathrm{out}}+C_l\delta.
\label{AUX.El}
\end{align}
The inputs to the two sine-cosine computations are \(\frac{1}{10}Y_{1,l}^{\#}(t)\), \(\frac{1}{10}Y_{2,l}^{\#}(t)\). Thus \ref{AUX.a1'} gives \begin{align}
\left|
\frac{1}{10}Y_{r,l}^{\#}(t)-\frac{1}{10}y_{r,*}
\right|
\le
E_l
\qquad
\left(t\in I_{\omega}^{\mathrm{work},\vartheta}(j),\ r=1,2\right).
\label{AUX.a2}
\end{align}
The estimate \ref{AUX.a2} satisfies the input accuracy requirement of the two \(\sigma\)-blocks with input error bound \(E_l\) and \(s_*=y_{r,*}/10\) for \(r=1,2\). The gate hypotheses required by the two \(\sigma\)-blocks follow from \ref{AUX.gate0} and \ref{AUX.G1G5}-\ref{AUX.G6}, applied to \((g_{\omega}^{\mathrm{cmp}},g^{\mathrm{rst}})\), by the choice of \(A_{\mathrm{aux}}\). Thus Proposition~\ref{prop:app-sigma-block} applies to the two \(\omega\)-blocks. More precisely, the estimates \ref{SB.a1}--\ref{SB.a2} in the proof of Proposition~\ref{prop:app-sigma-block} give \(|q_{\omega,r}^{\sin}(t)-\sin(2\pi y_{r,*}/10)| + |q_{\omega,r}^{\cos}(t)-\cos(2\pi y_{r,*}/10)|\le \bar\chi_\omega^{\mathrm{out}} + 4\pi E_l + C_\omega\delta\) for \(r=1,2\). Applying Proposition~\ref{prop:app-omega-readouts}, and using \ref{AUX.El}, gives, on \(I_{\omega}^{\mathrm{hold},\vartheta}(j)\), \begin{align}
|\Omega_1^{\#}(t)-\Omega_M(y_{1,*})| + |\Omega_2^{\#}(t)-\Omega_M(y_{2,*})| \le E_\omega,
\label{AUX.a3}    
\end{align}
where \(E_\omega := 2C_\Omega \left( \bar\chi_\omega^{\mathrm{out}} + 8\pi\bar\chi_l^{\mathrm{out}} \right) + C_\omega\delta.\) By the choices of \(\bar\chi_l^{\mathrm{out}}, \bar\chi_\omega^{\mathrm{out}}, \delta_{\mathrm{aux}}\), we have \(E_\omega\le\rho\).

Since \(I_{v,1}^{\mathrm{work}}\subset \Int I_{\omega}^{\mathrm{hold}},\) the first length-\(v_M\) \(\sigma\)-chain receives an input satisfying \(|\Omega_1^{\#}(t)-\Omega_M(y_{1,*})| \le E_\omega\) for \(t\in I_{v,1}^{\mathrm{work},\vartheta}(j)\). The second \(v_M\)-chain receives \(q(t)\), and by \ref{AUX.a0}, \(|q(t)-q_*|\le \rho\) for \(t\in I_{v,1}^{\mathrm{work},\vartheta}(j)\). The exact inputs to the two \(v_M\)-chains are \(\Omega_M(y_{1,*})\in\{0,\ldots,9\}\) and \(q_*\in\{1,\ldots,m_M\}\). From the fact that \(E_\omega\le\rho\) and \(|q(t)-q_*|\le \rho\), both inputs are within a distance \(\rho\) of their exact integer values, as required by \ref{SC2}. The gate hypotheses follow from \ref{AUX.G1G5}-\ref{AUX.G6}, applied to \((g_{v,r}^{\mathrm{cmp}},g^{\mathrm{rst}})\). Therefore \ref{SC2} applies to the two length-\(v_M\) chains. Applying \ref{SC2} to the two length-\(v_M\) \(\sigma\)-chains gives (since \(\sigma(n)=n\) for \(n\in\Z\)), \(|Y_v^{\#}(t)-\Omega_M(y_{1,*})| \le E_v\) and \(|Q_v^{\#}(t)-q_*| \le E_v\) on \(I_{v,v_M}^{\mathrm{hold},\vartheta}(j)\), where \(E_v := (0.4\pi-1)^{v_M}\rho + \bar\chi_v^{\mathrm{out}} + C_v\delta \le 2\bar\chi_v^{\mathrm{out}}+C_v\delta.\)

Let \((q_{\mathrm{next},*},s_{\mathrm{next},*},h_{\mathrm{next},*})\) be the transition-table value at \((\Omega_M(y_{1,*}),q_*)\). Since the polynomials \ref{AUX.tabQtabH} are fixed, \(|Y_v^{\#}(t)-\Omega_M(y_{1,*})| \le E_v\) and \(|Q_v^{\#}(t)-q_*| \le E_v\) gives, on \(I_{v,v_M}^{\mathrm{hold},\vartheta}(j)\), 
\begin{align}
|Q_{\mathrm{next}}^{\#}(t)-q_{\mathrm{next},*}| + |S_{\mathrm{next}}^{\#}(t)-s_{\mathrm{next},*}| + |H_{\mathrm{next}}^{\#}(t)-h_{\mathrm{next},*}| \le E_{\mathrm{tab}},
\label{AUX.a10}    
\end{align}
where \(E_{\mathrm{tab}} := C_{\mathrm{tab}}E_v \le 2C_{\mathrm{tab}}\bar\chi_v^{\mathrm{out}} + C_{\mathrm{tab}}C_v\delta\). By the choices of \(\bar\chi_v^{\mathrm{out}}\) and \(\delta_{\mathrm{aux}}\), \(E_{\mathrm{tab}} \le \min\left\{\frac{\rho}{2},\rho_{\mathrm{sel}}\right\}\).

The head-movement selector takes as input \(H_{\mathrm{next}}^{\#}(t)\). Since \( I_{\mathrm{br},1}^{\mathrm{work}}\subset \Int I_{v,v_M}^{\mathrm{hold}}, \) \ref{AUX.a10} gives \begin{align}
|H_{\mathrm{next}}^{\#}(t)-h_{\mathrm{next},*}|
\le
E_{\mathrm{tab}}
\qquad
\left(t\in I_{\mathrm{br},1}^{\mathrm{work},\vartheta}(j)\right).
\label{AUX.a11}    
\end{align}
By \(E_{\mathrm{tab}} \le \min\left\{\frac{\rho}{2},\rho_{\mathrm{sel}}\right\}\), the right-hand side in \ref{AUX.a11} is at most \(\rho_{\mathrm{sel}}\), as required by Proposition~\ref{prop:app-selector-block}. The lower bound on \(Y\) required by the same proposition follows from \ref{AUX.Yaux} and the choice of \(\Gamma_{\mathrm{aux}}\). \ref{AUX.Y} is exactly the same hypothesis required by the proposition on the derivative of \(Y\). The proposition's gate hypotheses follow from \ref{AUX.hselgate} and \ref{AUX.sgate}, and the choices of \(A_{\mathrm{aux}}\) and \(\Pi_{\mathrm{aux}}\). Therefore Proposition~\ref{prop:app-selector-block} applies. Hence, on \(I_{\mathrm{mix}}^{\mathrm{hold},\vartheta}(j)\),\begin{align}
|H_{\mathrm{sel}}(w_{\mathrm{sel}}(t))-h_{\mathrm{next},*}|
\le
\frac{\bar\chi_{\mathrm{sel}}^{\mathrm{out}}+C_{\mathrm{sel}}\delta}
{Y_{\min,j}},
\label{AUX.a12}    
\end{align}
where \(Y_{\min,j}:= \min_{t\in[T_j^\vartheta,S_j^\vartheta]}Y(t)\).

The five length-\(d_M+4\) \(\sigma\)-chains used in \ref{AUX.brPQ} take as inputs \(y_1(t), y_2(t), \Omega_1^{\#}(t), \Omega_2^{\#}(t), S_{\mathrm{next}}^{\#}(t),\) the corresponding exact values of which are \(y_{1,*}, y_{2,*}, \Omega_M(y_{1,*}), \Omega_M(y_{2,*}), s_{\mathrm{next},*}\). By \ref{AUX.a0}, \ref{AUX.a3}, and \ref{AUX.a10}, \(|y_1(t)-y_{1,*}|, |y_2(t)-y_{2,*}|, |\Omega_1^{\#}(t)-\Omega_M(y_{1,*})|, |\Omega_2^{\#}(t)-\Omega_M(y_{2,*})|, |S_{\mathrm{next}}^{\#}(t)-s_{\mathrm{next},*}|\le\rho\) on \(I_{\mathrm{br},1}^{\mathrm{work},\vartheta}(j)\). By the choice of \(\Pi_{\mathrm{aux}}\), these five inputs are bounded on the first half-cycle by \(M_{\mathrm{br}}:=\Pi_{\mathrm{aux}}(1+\|x_*\|+\rho+\bar\chi_{\mathrm{aux}}^{\mathrm{out}}+\delta).\) The gate hypotheses for the five chains follow from \ref{AUX.brgate}, applied to \((g_{\mathrm{br},r}^{\mathrm{cmp}},g^{\mathrm{rst}})\), after choosing \(A_{\mathrm{aux}}\) large enough to dominate the corresponding chain constants. Thus \ref{SC2} applies to the five length-\((d_M+4)\) chains. Since all five exact inputs are integers, for \(k\in\{d_M+1,d_M+2,d_M+4\}\) and \(t\in I_{\mathrm{mix}}^{\mathrm{hold},\vartheta}(j)\), we have \begin{equation}
\begin{aligned}
|Y_1^k(t)-y_{1,*}| &\le (0.4\pi-1)^k\rho+\bar\chi_{\mathrm{br}}^{\mathrm{out}}+C_{\mathrm{br}}\delta,\\
|Y_2^k(t)-y_{2,*}| &\le (0.4\pi-1)^k\rho+\bar\chi_{\mathrm{br}}^{\mathrm{out}}+C_{\mathrm{br}}\delta,\\
|W_1^k(t)-\Omega_M(y_{1,*})| &\le (0.4\pi-1)^k\rho+\bar\chi_{\mathrm{br}}^{\mathrm{out}}+C_{\mathrm{br}}\delta,\\
|W_2^k(t)-\Omega_M(y_{2,*})| &\le (0.4\pi-1)^k\rho+\bar\chi_{\mathrm{br}}^{\mathrm{out}}+C_{\mathrm{br}}\delta,\\
|S^k(t)-s_{\mathrm{next},*}| &\le (0.4\pi-1)^k\rho+\bar\chi_{\mathrm{br}}^{\mathrm{out}}+C_{\mathrm{br}}\delta.
\end{aligned}
\label{AUX.a14}    
\end{equation}

Let \(\bar P_0^*,\bar P_1^*,\bar P_2^*\) and \(\bar Q_0^*,\bar Q_1^*,\bar Q_2^*\) denote the exact quantities obtained by replacing, in \ref{AUX.brPQ}, each of the length-\(d_M+4\) \(\sigma\)-chain readouts by the corresponding exact value among \(y_{1,*}, y_{2,*}, \Omega_M(y_{1,*}), \Omega_M(y_{2,*}), s_{\mathrm{next},*}\): \[
\begin{aligned}
\bar P_0^*
&=
10\bigl(
y_{1,*}+s_{\mathrm{next},*}-\Omega_M(y_{1,*})
\bigr)
+
\Omega_M(y_{2,*}),\\
\bar P_1^*
&=
y_{1,*}+s_{\mathrm{next},*}-\Omega_M(y_{1,*}),\\
\bar P_2^*
&=
\frac1{10}
\bigl(
y_{1,*}-\Omega_M(y_{1,*})
\bigr),
\end{aligned}
\]
and
\[
\begin{aligned}
\bar Q_0^*
&=
\frac1{10}
\bigl(
y_{2,*}-\Omega_M(y_{2,*})
\bigr),\\
\bar Q_1^*
&=
y_{2,*},\\
\bar Q_2^*
&=
10y_{2,*}+s_{\mathrm{next},*}.
\end{aligned}
\]
Substituting \ref{AUX.a14} into \ref{AUX.brPQ}
gives
\[
\begin{aligned}
&\sum_{a=0}^2
\left(
|\bar P_a(t)-\bar P_a^*|
+
|\bar Q_a(t)-\bar Q_a^*|
\right)\\
&\quad\le
\rho(0.4\pi-1)^{d_M}
\left(
40(0.4\pi-1)^4
+
6(0.4\pi-1)^2
+
\frac25(0.4\pi-1)
\right)\\
&\qquad+
C_{\mathrm{form}}\bar\chi_{\mathrm{br}}^{\mathrm{out}}
+
C_{\mathrm{form}}C_{\mathrm{br}}\delta.
\end{aligned}
\]
By the choice of \(d_M\), the first term on the right is at most
\(\bar\chi_{\mathrm{br}}^{\mathrm{out}}\). Therefore \begin{align}
\sum_{a=0}^2
\left(
|\bar P_a(t)-\bar P_a^*|
+
|\bar Q_a(t)-\bar Q_a^*|
\right)
\le
E_{\mathrm{corr}},
\label{AUX.a16}    
\end{align}
where \(E_{\mathrm{corr}} := (1+C_{\mathrm{form}}) \bar\chi_{\mathrm{br}}^{\mathrm{out}} + C_{\mathrm{form}}C_{\mathrm{br}}\delta.\)

The lower bound \ref{AUX.Yaux} gives \(Y_{\min,j} \ge \Gamma_{\mathrm{aux}} \left( 1+\Pi_{\mathrm{aux}}(1+\|x_*\|) \right).\) By the choice of \(\Pi_{\mathrm{aux}}\),
\[
1+\sum_{a=0}^2
\left(
|\bar P_a^*|+|\bar Q_a^*|
\right)
\le
1+\Pi_{\mathrm{aux}}(1+\|x_*\|).
\]
Hence \begin{align}
\left(
1+\sum_{a=0}^2
\left(
|\bar P_a^*|+|\bar Q_a^*|
\right)
\right)
\frac{1}{Y_{\min,j}}
\le
\Gamma_{\mathrm{aux}}^{-1}.
\label{AUX.a17}    
\end{align}

The six exact quantities above are the tape coordinates obtained from the three possible head movements. More precisely,
\[
\psi(x_*)
=
\begin{cases}
\bigl(\bar P_0^*,\bar Q_0^*,q_{\mathrm{next},*}\bigr),
&
h_{\mathrm{next},*}=0,\\[3pt]
\bigl(\bar P_1^*,\bar Q_1^*,q_{\mathrm{next},*}\bigr),
&
h_{\mathrm{next},*}=1,\\[3pt]
\bigl(\bar P_2^*,\bar Q_2^*,q_{\mathrm{next},*}\bigr),
&
h_{\mathrm{next},*}=2.
\end{cases}
\]
These are the formulae for moving the head left, not moving the head at all, and moving the head right, respectively. Moreover,
\[
\left(
\frac12(1-h)(2-h),
\ h(2-h),
\ -\frac12h(1-h)
\right)
=
\begin{cases}
(1,0,0),&h=0,\\
(0,1,0),&h=1,\\
(0,0,1),&h=2.
\end{cases}
\]

We now compare the objects \ref{AUX.mix12} with their exact values. There are two contributions. First, the computed alternatives \(\bar P_a(t),\bar Q_a(t)\) differ from the exact alternatives \(\bar P_a^*,\bar Q_a^*\), with error controlled by \ref{AUX.a16}. Second, the coefficients in \ref{AUX.mix12} are evaluated at \(H_{\mathrm{sel}}(t)\) rather than at the exact value \(h_{\mathrm{next},*}\in\{0,1,2\}\). These coefficients are fixed quadratic polynomials, hence Lipschitz on a fixed bounded interval, so \ref{AUX.a12} controls their error; the factor \(Y_{\min,j}^{-1}\) in \ref{AUX.a12} is precisely what prevents this error from being amplified by the possibly large quantities \(\bar P_a^*,\bar Q_a^*\), as seen in \ref{AUX.a17}. Therefore, on \(I_{\mathrm{mix}}^{\mathrm{hold},\vartheta}(j)\), \(\left\|\bigl( \widehat y_1(t), \widehat y_2(t), q_{\mathrm{next},*} \bigr) - \psi(x_*) \right\| \le C_{\mathrm{mix}} \left( E_{\mathrm{corr}} + \bar\chi_{\mathrm{sel}}^{\mathrm{out}} + C_{\mathrm{sel}}\delta \right)=:E_{\mathrm{mix}}\). By \ref{AUX.mix3} and \ref{AUX.a10}, \(|\widehat q_{\mathrm{next}}(t)-q_{\mathrm{next},*}|\le E_{\mathrm{tab}}\) on \(I_{\mathrm{mix}}^{\mathrm{hold},\vartheta}(j)\).

Since \(I_{\mathrm{post},1}^{\mathrm{work}}\subset\Int I_{\mathrm{mix}}^{\mathrm{hold}}\), the three final length-\(i_0\) \(\sigma\)-chains receive inputs satisfying \(\|(\widehat y_1(t),\widehat y_2(t),\widehat q_{\mathrm{next}}(t))-\psi(x_*)\|\le E_{\mathrm{mix}}+E_{\mathrm{tab}}\le\rho\) on \(I_{\mathrm{post},1}^{\mathrm{work},\vartheta}(j)\) (the last inequality follows from \(E_{\mathrm{mix}},E_{\mathrm{tab}}\le\rho/2\), by the choices of \(\bar\chi_{\mathrm{br}}^{\mathrm{out}},\bar\chi_{\mathrm{sel}}^{\mathrm{out}},\bar\chi_v^{\mathrm{out}}\), and \(\delta_{\mathrm{aux}}\)).By the choice of \(\Pi_{\mathrm{aux}}\), these three inputs are bounded on \([T_j^\vartheta,S_j^\vartheta]\) by \(M_{\mathrm{post}}:=\Pi_{\mathrm{aux}}(1+\|x_*\|+\rho+\bar\chi_{\mathrm{aux}}^{\mathrm{out}}+\delta)\).

The gate hypotheses for the three chains follow from \ref{AUX.postgate}, applied to \((g_{\mathrm{post},k}^{\mathrm{cmp}},g^{\mathrm{rst}})\), after choosing \(A_{\mathrm{aux}}\) large enough. Thus \ref{SC2} applies to the three final length-$i_0$ chains, and gives on \((\Joutp)^{(1),\vartheta}(j)\)
\[
\begin{aligned}
\|R_{\mathrm{aux}}(x(t),a(t))-\psi(x_*)\|
&\le 3\left((0.4\pi-1)^{i_0}\rho+\bar\chi_{\mathrm{post}}^{\mathrm{out}}+C_{\mathrm{post}}\delta\right)\\
&\le 6\bar\chi_{\mathrm{post}}^{\mathrm{out}}+3C_{\mathrm{post}}\delta.
\end{aligned}
\]

The second inequality uses \((0.4\pi-1)^{i_0}\rho\le\bar\chi_{\mathrm{post}}^{\mathrm{out}}\), by the choice of \(i_0\). The choices of \(C_\chi\) and \(C_{\mathrm{aux}}\), together with \ref{AUX.chi-out}, give \(6\bar\chi_{\mathrm{post}}^{\mathrm{out}}+3C_{\mathrm{post}}\delta\le\bar\chi_{\mathrm{aux}}^{\mathrm{out}}+C_{\mathrm{aux}}\delta\). This proves \ref{AUX.out}. Note that the same argument also applies to a solution defined only on \([T_j^\vartheta,T]\), with \(T\in[T_j^\vartheta,T_{j+1}^\vartheta]\), after intersecting every interval with \([T_j^\vartheta,T]\).

\medskip
\noindent\textbf{Return to the reset state and estimates on the second half-cycle.}

Write \(a=(a_l,a_\omega,a_v,w_{\mathrm{sel}},a_{\mathrm{corr}},a_{\mathrm{fin}})\) –– where these are, respectively, the states of the two length-{\(l_M\)} chains (i.e., {\((u_1, \dots, u_L)\)} with {\(u_k = (x_k,q_{1,k},q_{2,k})\)}, for each), the two {\(\sigma\)}-block computations for symbol and tape readings (i.e., two copies of {\(u_k = (x_k,q_{1,k},q_{2,k})\)}), the two length-{\(v_M\)} chains, the selector, the five length-{\(d_M+4\)} chains used in {\ref{AUX.brPQ}}, and the final three length-{\(i_0\)} chains. Let \(a_*=(a_{l,*},a_{\omega,*},a_{v,*},w_{\mathrm{sel},*},a_{\mathrm{corr},*},a_{\mathrm{fin},*})\) be the corresponding reset state.

The bounds \ref{SC3mid}, \ref{SB2}, and \ref{SEL.2}, as well as the choices of \(C_\chi\) and \(C_{\mathrm{aux}}\), give (at the midpoint \(S_j\)) \[\begin{aligned}
\|a(S_j^\vartheta)-a_*\|
&\le C_\chi\left(\bar\chi_l^{\mathrm{rst}}+\bar\chi_\omega^{\mathrm{rst}}+\bar\chi_v^{\mathrm{rst}}+\bar\chi_{\mathrm{sel}}^{\mathrm{rst}}+\bar\chi_{\mathrm{br}}^{\mathrm{rst}}+\bar\chi_{\mathrm{post}}^{\mathrm{rst}}\right)+C_{\mathrm{aux}}\delta\\
&\le\bar\chi_{\mathrm{aux}}^{\mathrm{rst}}+C_{\mathrm{aux}}\delta,
\end{aligned}\]
where the last inequality follows from \ref{AUX.chi-rst}. This proves \ref{AUX.R}.

Fix \(t\in J_2^\vartheta(j)\) and recall \(M_2(t):=1+\max_{\tau\in[S_j^\vartheta,t]}\|x(\tau)\|\). Since \(|y_1(\tau)|+|y_2(\tau)|+|q(\tau)|\le3M_2(t)\) for \(S_j^\vartheta\le\tau\le t\), applying \ref{SC.post} to the two length-\(l_M\) chains gives \(|Y_{1,l}^{\#}(\tau)|+|Y_{2,l}^{\#}(\tau)|\le\Pi_l(M_2(t))\). These readouts (divided by ten) are the inputs to the two symbol-reading \(\sigma\)-blocks. By \ref{SB6}, \(\|u_{\omega,1}(\tau)\|+\|u_{\omega,2}(\tau)\|\le\Pi_\omega(M_2(t))\). Since \(\Omega^\sharp\) is a fixed polynomial, \ref{AUX.omega} then gives \(|\Omega_1^{\#}(\tau)|+|\Omega_2^{\#}(\tau)|\le\Pi_\omega(M_2(t))\), after enlarging \(\Pi_\omega\). The two length-\(v_M\) chains have inputs \(\Omega_1^{\#}\) and \(q\), which are therefore bounded by a polynomial in \(M_2(t)\). Applying \ref{SC.post} gives \(|Y_v^{\#}(\tau)|+|Q_v^{\#}(\tau)|\le\Pi_v(M_2(t))\). The fixed transition-table polynomials \ref{AUX.tabQtabH} consequently satisfy \(|Q_{\mathrm{next}}^{\#}(\tau)|+|S_{\mathrm{next}}^{\#}(\tau)|+|H_{\mathrm{next}}^{\#}(\tau)|\le\Pi_{\mathrm{tab}}(M_2(t))\). 

For the selector, the input in \ref{SEL.3} is \(H_{\mathrm{next}}^{\#}\), and the corresponding bound is \(M_{\mathrm{sel},2}(t):=1+\max_{\tau\in[S_j^\vartheta,t]}|H_{\mathrm{next}}^{\#}(\tau)|\le\Pi_{\mathrm{tab}}(M_2(t))\) (after enlarging \(\Pi_{\mathrm{tab}}\)). Its midpoint state (\(w_{\mathrm{sel}}(S_j^\vartheta)\)) is bounded by \ref{SEL.2}, and \ref{SEL.3} (together with \(Y\ge1\)) gives
\[
\|w_{\mathrm{sel}}'(\tau)\|\le C_{\mathrm{sel}}\bigl(\Pi_{\mathrm{sel}}(\Pi_{\mathrm{tab}}(M_2(t)))+\delta\bigr)
\qquad\text{for a.e. }\tau\in[S_j^\vartheta,t].
\]
Integrating over \([S_j^\vartheta,t]\), whose length is uniformly bounded, and using the polynomial readout \(H_{\mathrm{sel}}\) gives \(\|w_{\mathrm{sel}}(\tau)\|+|H_{\mathrm{sel}}(w_{\mathrm{sel}}(\tau))|\le\Pi_{\mathrm{sel},2}(M_2(t))\) for a.e. \(\tau\in[S_j^\vartheta,t]\).

The five length-\(d_M+4\) chains have inputs \(y_1,y_2,\Omega_1^{\#},\Omega_2^{\#},S_{\mathrm{next}}^{\#}\), each bounded by a polynomial in \(M_2(t)\). Applying \ref{SC.post} to these chains gives
\[
\sum_{r=1}^{d_M+4}\bigl(|Y_1^r(\tau)|+|Y_2^r(\tau)|+|W_1^r(\tau)|+|W_2^r(\tau)|+|S^r(\tau)|\bigr)
\le\Pi_{\mathrm{corr}}(M_2(t)).
\]
The fixed polynomials \ref{AUX.brPQ} therefore satisfy \(\sum_{a=0}^2(|\bar P_a(\tau)|+|\bar Q_a(\tau)|)\le\Pi_{\mathrm{coord}}(M_2(t))\).

Substituting the above bounds into \ref{AUX.mix12}--\ref{AUX.mix3} gives \(|\widehat y_1(\tau)|+|\widehat y_2(\tau)|+|\widehat q_{\mathrm{next}}(\tau)|\le\Pi_{\mathrm{mix}}(M_2(t))\). These are the inputs to the final three length-\(i_0\) chains, so \ref{SC.post} gives \(|T_1^{\#}(\tau)|+|T_2^{\#}(\tau)|+|T_3^{\#}(\tau)|\le\Pi_{\mathrm{out}}(M_2(t))\). Since \(R_{\mathrm{aux}}(x(\tau),a(\tau))=(T_1^{\#}(\tau),T_2^{\#}(\tau),T_3^{\#}(\tau))\), we obtain \(\|R_{\mathrm{aux}}(x(t),a(t))\|\le\Pi_{\mathrm{out}}(M_2(t))\), which implies \ref{AUX.post} (by the choice of \(\Pi_{\mathrm{aux}}\)).

Now apply \ref{SC.der}, \ref{SB7}, and \ref{SEL.3} to the states of all the components, including the final three length-\(i_0\) chains, using the above input bounds. Summing the bounds on each of the components gives (after choosing \(C_{\mathrm{aux}}\) and \(\Pi_{\mathrm{aux}}\)) \(\|a'(t)\|\le C_{\mathrm{aux}}(\Pi_{\mathrm{aux}}(M_2(t))Y(t)^{-1}+\delta)\) for a.e. \(t\in J_2^\vartheta(j)\), proving \ref{AUX.tail}.

Finally, \(\Pi_{\mathrm{aux}}\) was chosen so that \(\Pi_{\mathrm{out}}(s)^3\le\Pi_{\mathrm{aux}}(s)\) for \(s\ge1\). Therefore at every time in the second half-cycle satisfying \(Y(t)^{\qwr}\ge\Pi_{\mathrm{aux}}(M_2(t))\), we obtain
\[
Y(t)^{-\qwr}\|R_{\mathrm{aux}}(x(t),a(t))\|^3
\le Y(t)^{-\qwr}\Pi_{\mathrm{out}}(M_2(t))^3
\le Y(t)^{-\qwr}\Pi_{\mathrm{aux}}(M_2(t))
\le1,
\]
proving \ref{AUX.2off}.

\end{proof}

\subsubsection{Principal registers}
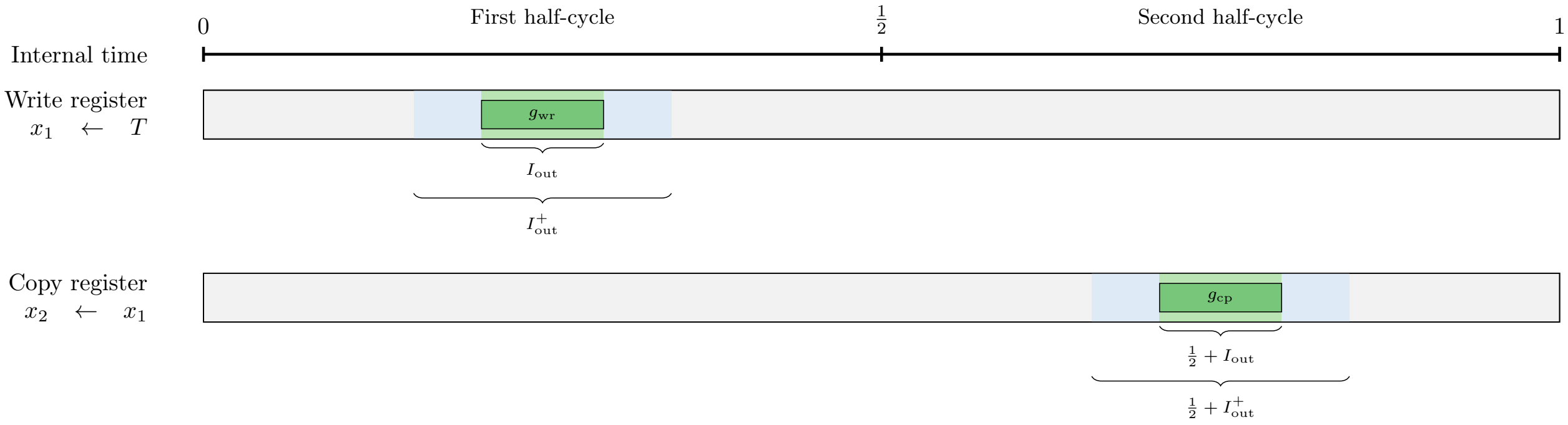
\begin{figure}
  \centering
\def\xT{0.000}
\def\xS{0.500}
\def\xTp{1.000}
\def\yAxis{0.00}

\def\xJoutpOneL{0.155}
\def\xJoutpOneR{0.345}
\def\xJoutOneL{0.205}
\def\xJoutOneR{0.295}
\def\xJoutpTwoL{0.655}
\def\xJoutpTwoR{0.845}
\def\xJoutTwoL{0.705}
\def\xJoutTwoR{0.795}

\def\xIL{0.115}
\def\xIR{0.890}
\def\xtau{0.730}

\def\barH{0.72}
\def\gateInset{0.15}
\def\gateH{0.42}

\def\yPhase{-1.25}
\def\yTarget{-3.95}
\def\yWrite{-1.25}
\def\yCopy{-3.95}
\def\yAcc{-12.05}
\def\yAux{-14.75}

\resizebox{\textwidth}{!}{%
  \begin{tikzpicture}[x=20cm,y=1.0cm,>=Latex]
\cycleaxis

\node[anchor=east,font=\normalsize,align=right,text width=3.8cm]
 at (-0.035,{\yWrite+\barH/2}) {Write register\\$x_1\leftarrow T$};
\track{\yWrite}
\fullsegment{\xJoutpOneL}{\xJoutpOneR}{outpcol}{\yWrite}
\fullsegment{\xJoutOneL}{\xJoutOneR}{outcol}{\yWrite}
\insetbox{\xJoutOneL}{\xJoutOneR}{gatecol}{\yWrite}{$g_{\mathrm{wr}}$}
\draw[line width=0.45pt] (\xT,\yWrite) rectangle (\xTp,{\yWrite+\barH});
\bracebelow{\xJoutOneL}{\xJoutOneR}{\yWrite-0.06}{$\Jout$}
\bracebelow{\xJoutpOneL}{\xJoutpOneR}{\yWrite-0.80}{$\Joutp$}

\node[anchor=east,font=\normalsize,align=right,text width=3.8cm]
 at (-0.035,{\yCopy+\barH/2}) {Copy register\\$x_2\leftarrow x_1$};
\track{\yCopy}
\fullsegment{\xJoutpTwoL}{\xJoutpTwoR}{outpcol}{\yCopy}
\fullsegment{\xJoutTwoL}{\xJoutTwoR}{outcol}{\yCopy}
\insetbox{\xJoutTwoL}{\xJoutTwoR}{gatecol}{\yCopy}{$g_{\mathrm{cp}}$}
\draw[line width=0.45pt] (\xT,\yCopy) rectangle (\xTp,{\yCopy+\barH});
\bracebelow{\xJoutTwoL}{\xJoutTwoR}{\yCopy-0.06}{$\frac12+\Jout$}
\bracebelow{\xJoutpTwoL}{\xJoutpTwoR}{\yCopy-0.80}{$\frac12+\Joutp$}

\end{tikzpicture}%
  }
  \caption{Scheduling of the two principal-register gates in Proposition~\ref{prop:poly-cycle-bootstrap}. It is assumed that the target is close to the next configuration (\(T(t) \approx c^+\)) on \((\Joutp)^{(1)}\). During the first half-cycle, the write gate \(g_{\mathrm{wr}}\) is active on \(\Jout^{(1)}\): this drives the first register \(x_1\) toward the next configuration, \(c^+\). During the second half-cycle, the copy gate \(g_{\mathrm{cp}}\) is active on \(\Jout^{(2)}\): this drives \(x_2\) toward \(x_1\). (The larger interval \((\Joutp)^{(2)}\) is available merely to provide a buffer for \(g_{\mathrm{cp}}\) to turn on and off.)}
  \label{fig:principal_reg}
\end{figure}

The auxiliary system described above, in Proposition~\ref{prop:poly-aux-fM-cycle}, computes what the next target configuration for the Turing machine should be, but the final simulator uses two principal registers, \(x_1\) and \(x_2\), to store the configuration from one half-cycle to the next. The proposition below describes these two registers. Assuming that, at the beginning a cycle, both registers are close to the current configuration \(c\), we show that during the first half-cycle a write gate \(g_{\mathrm{wr}}\) (active on \(I_{\rm out}^{(1)}\)) drives \(x_1\) toward the target \(T(t)\), which is assumed to be close to the next configuration \(c^+\) (at least, on the slightly larger interval \((I_{\rm out}^+)^{(1)}\)). Next, during the second half-cycle, a copy gate \(g_{\mathrm{cp}}\) (active on \(I_{\rm out}^{(2)}\)) drives \(x_2\) toward \(x_1\) (see Figure~\ref{fig:principal_reg}). 

\begin{proposition}[Principal register step]
\label{prop:poly-cycle-bootstrap}

Fix compact internal time intervals \(\Jout,\Joutp\subset(0,1/2)\), with \(\Jout\subset\Int\Joutp\) and \(|\Jout|>0\). Let \(\vartheta\) be the internal time, and assume \(1/2\le\vartheta'\le3/2\). Then for every \(0<\rho<\eta<1\), there are constants \(0<\alpha<\eta\), \(A>1\), \(0<\delta<1\), and \(\Lambda_{\mathrm{wr}},\Lambda_{\mathrm{cp}}>0\) with the following properties.

Let \(j\in\mathbb N\), let \(T:[T_j^\vartheta,T_{j+1}^\vartheta]\to\mathbb R^3\) be continuous, and let \(g_{\mathrm{wr}},g_{\mathrm{cp}}:[T_j^\vartheta,T_{j+1}^\vartheta]\to[0,\infty)\) be measurable. Let \(x_1,x_2:[T_j^\vartheta,T_{j+1}^\vartheta]\to\mathbb R^3\) be absolutely continuous solutions of
\[
\begin{aligned}
x_1'&=-\Lambda_{\mathrm{wr}}g_{\mathrm{wr}}(t)(x_1-T(t))^{3}+e_1(t),\\
x_2'&=-\Lambda_{\mathrm{cp}}g_{\mathrm{cp}}(t)(x_2-x_1)^{3}+e_2(t),
\end{aligned}
\]
with \(\|e_1(t)\|+\|e_2(t)\|\le\delta\) almost everywhere.

\textbf{Rough bounds:} Let \(I=[a,b]\subset[T_j^\vartheta,T_{j+1}^\vartheta]\) and \(M\ge1\). If \(\|x_1(a)\|+\sup_{t\in I}\|T(t)\|\le M\), then
\begin{equation}
\max_{t\in I}\|x_1(t)\|\le AM.
\label{PR.L1}
\end{equation}
If \(\|x_2(a)\|+\max_{t\in I}\|x_1(t)\|\le M\), then
\begin{equation}
\max_{t\in I}\|x_2(t)\|\le AM.
\label{PR.L2}
\end{equation}

\textbf{Accuracy bounds:} Let \(c,c^+\in\mathbb R^3\), and assume that, for some \(M\ge1\), \(\|c\|+\|c^+\|+\sup_{t\in[T_j^\vartheta,T_{j+1}^\vartheta]}\|T(t)\|\le M\). Assume that, at the beginning of the cycle, \(\|x_1(T_j^\vartheta)-c\|\le\rho\) and \(\|x_2(T_j^\vartheta)-c\|\le\rho\), and that \(\|T(t)-c^+\|\le\alpha\) on \((\Joutp)^{(1),\vartheta}(j)\). Finally, assume that
\[
\begin{aligned}
g_{\mathrm{wr}}(t)&\ge\frac9{10}
&&\left(t\in\Jout^{(1),\vartheta}(j)\right),\\
g_{\mathrm{wr}}(t)&\le\frac1{AM^3}
&&\left(t\in[T_j^\vartheta,T_{j+1}^\vartheta]\setminus(\Joutp)^{(1),\vartheta}(j)\right),\\
g_{\mathrm{cp}}(t)&\ge\frac9{10}
&&\left(t\in\Jout^{(2),\vartheta}(j)\right),\\
g_{\mathrm{cp}}(t)&\le\frac1{AM^3}
&&\left(t\in[T_j^\vartheta,T_{j+1}^\vartheta]\setminus(\Joutp)^{(2),\vartheta}(j)\right).
\end{aligned}
\]

Then \(\|x_2(t)-c\|\le\eta\) on \(J_1^\vartheta(j)\), \(\|x_1(t)-c^+\|\le\eta\) on \(J_2^\vartheta(j)\), and, at the end of the cycle, \(\|x_1(T_{j+1}^\vartheta)-c^+\|\le\rho\) and \(\|x_2(T_{j+1}^\vartheta)-c^+\|\le\rho\). 

Moreover, the bound \(\|x_1(t)-c^+\|\le\eta\) also holds when the solution and inputs are defined only on \([T_j^\vartheta,\tau]\), for some \(\tau\in[T_j^\vartheta,T_{j+1}^\vartheta]\), with all hypotheses for the accuracy bounds restricted to \([T_j^\vartheta,\tau]\), and the supremum of \(\|T(t)\|\) taken over this interval. In other words, \begin{equation}
\|x_1(t)-c^+\|\le\eta
\qquad\left(t\in J_2^\vartheta(j)\cap[T_j^\vartheta,\tau]\right).
\label{PR.L3}
\end{equation}

\end{proposition}

\begin{proof}
To begin, consider, on an interval \([a,b]\), the scalar equation \[y'=-\Lambda h(t)(y-u(t))^3+p(t).\] Assume, for some \(r>0\), that \(h(t)\ge9/10\), \(|u(t)|\le r/10\), and \(|p(t)|\le r^3/100\) for a.e. \(t\in[a,b]\).

If \(y(t)\ge r\), then \(y(t)-u(t)\ge y(t)-r/10\ge(9/10)y(t)\). Since \(r^3\le y(t)^3\), this gives \(y'(t)\le-\lambda y(t)^3\), where \(\lambda:=(9/10)^4\Lambda-1/100\). Similarly, if \(y(t)\le-r\), then \(y'(t)\ge\lambda|y(t)|^3\). Choose \(\Lambda\) large enough that \(\lambda>0\); then the interval \([-r,r]\) is invariant.

Now enlarge \(\Lambda\), if necessary, so that \((2\lambda(b-a))^{-1/2}\le r\). We claim that \(|y(b)|\le r\). Supposing that \(y(t)>r\) on \([a,\tau]\), then \((y^{-2})'=-2y^{-3}y'\ge2\lambda\), and hence \(y(\tau)^{-2}\ge y(a)^{-2}+2\lambda(\tau-a)\ge2\lambda(\tau-a)\). If \(\tau=b\), this gives \(y(b)\le(2\lambda(b-a))^{-1/2}\le r\), a contradiction. The same argument rules out \(y<-r\) throughout \([a,b]\). Thus the solution \(y\) enters \([-r,r]\) by time \(b\), and remains there.

Let us now consider the case of the present proposition (for which the scalar equation above is a simple example). Let \(C\ge2\) be a fixed constant large enough for the estimates below. Choose \(0<\beta<\min\{\rho/10,(\eta-\rho)/2,1\}\) and \(0<\alpha<\beta/10\).

Furthermore, choose \(0<\delta<1\) small enough that \(\delta\le\beta^3/400\) and \(2C\delta+2\beta^3/100\le\beta/2\). Since \(1/2\le\vartheta'\le3/2\), each of \(\Jout^{(1),\vartheta}(j)\) and \(\Jout^{(2),\vartheta}(j)\) has physical length at least \(2|\Jout|/3\), and the whole cycle \([T_j^\vartheta,T_{j+1}^\vartheta]\) has length at most \(2\). Choose \(\Lambda_{\mathrm{wr}},\Lambda_{\mathrm{cp}}\ge(10/9)^4(1/100+3/(4\beta^2|\Jout|))\). Finally, choose \(A>\max\{3,C\}\) large enough that \(2C((\Lambda_{\mathrm{wr}}+\Lambda_{\mathrm{cp}})/A+\delta)+2\beta^3/100\le\beta\) and \(C\Lambda_{\mathrm{wr}}/A+2\delta\le\beta^3/100\).

We first prove the rough bounds on an arbitrary subinterval \(I=[a,b]\subset[T_j^\vartheta,T_{j+1}^\vartheta]\). Suppose \(\|x_1(a)\|+\sup_{t\in I}\|T(t)\|\le M\). For each coordinate \(i\), if \(x_{1,i}(t)\ge M\), then \(x_{1,i}(t)-T_i(t)\ge0\), so \(x_{1,i}'(t)\le\delta\); similarly, if \(x_{1,i}(t)\le-M\), then \(x_{1,i}'(t)\ge-\delta\). Thus \(\max_{t\in I}\|x_1(t)\|\le M+2\delta\le3M<AM\), which proves \ref{PR.L1}. Similarly, if \(\|x_2(a)\|+\max_{t\in I}\|x_1(t)\|\le M\) then the same coordinate argument applied to the equation for \(x_2\), with \(x_1\) as its input, gives \(\max_{t\in I}\|x_2(t)\|\le M+2\delta\le3M<AM\); this proves \ref{PR.L2}.

We now assume the additional accuracy hypotheses: \(\|x_1(T_j^\vartheta)\|\le\|c\|+\rho<M+1\) and \(\sup_t\|T(t)\|\le M\). The same argument gives \(\|x_1(t)\|\le M+2+2\delta\le CM\) throughout the cycle \([T_j^\vartheta,T_{j+1}^\vartheta]\). Under the accuracy hypotheses, \(\|x_2(T_j^\vartheta)\|<M+1\). The bound on \(x_1\) then gives \(x_{2,i}'\le\delta\) whenever \(x_{2,i}\ge M+4+2\delta\), and \(x_{2,i}'\ge-\delta\) whenever \(x_{2,i}\le-M-4-2\delta\). Consequently \(\|x_2(t)\|\le M+4+4\delta\le CM\) throughout the cycle \([T_j^\vartheta,T_{j+1}^\vartheta]\). Combining these bounds gives \begin{equation}
\|x_1(t)\|+\|x_2(t)\|\le CM
\qquad(T_j^\vartheta\le t\le T_{j+1}^\vartheta).
\label{PR.9}
\end{equation}
On \(J_1^\vartheta(j)\), the copy gate \(g_{\mathrm{cp}}\) satisfies \(g_{\mathrm{cp}}\le1/(AM^3)\). By \ref{PR.9}, \(\|(x_2-x_1)^{3}\|\le CM^3\), so \(\|x_2'\|\le C\Lambda_{\mathrm{cp}}/A+\delta\) almost everywhere \(J_1^\vartheta(j)\). Integrating over an interval of length at most \(2\) gives
\[
\|x_2(t)-c\|\le\rho+2\left(C\frac{\Lambda_{\mathrm{cp}}}{A}+\delta\right)
\le\rho+\beta<\eta
\qquad(t\in J_1^\vartheta(j)),
\]
by the choices of \(A,\delta\), and \(\beta\).

We next estimate \(x_1\). On \((\Joutp)^{(1),\vartheta}(j)\), the target \(T\) satisfies \(|T_i(t)-c_i^+|\le\alpha<\beta/10\) for each coordinate \(i\). On \(\Jout^{(1),\vartheta}(j)\), we also have \(g_{\mathrm{wr}}\ge9/10\). Here \(y=x_{1,i}-c_i^+\) satisfies the scalar equation \(y^{\prime}=-\Lambda h(t)(y-u(t))^3+p(t)\) considered at the beginning of this proof, with \(\Lambda=\Lambda_{\mathrm{wr}}\), \(h=g_{\mathrm{wr}}\), \(u=T_i-c_i^+\), and \(p=e_{1,i}\). On \([a,b]=\Jout^{(1),\vartheta}(j)\), the hypotheses of that argument hold with \(r=\beta\): the bounds on \(h\) and \(u\) were just verified, \(|p|\le\delta\le\beta^3/100\), and the choice of \(\Lambda_{\mathrm{wr}}\) gives \(2((9/10)^4\Lambda_{\mathrm{wr}}-1/100)(b-a)\ge\beta^{-2}\), since \(b-a\ge2|\Jout|/3\). The endpoint estimate \(|y(b)|\le r\) proved there therefore gives, in the infinity norm, \(\left\|x_1\!\left(\max\Jout^{(1),\vartheta}(j)\right)-c^+\right\|\le\beta\).

We next want to ensure that {\(x_1\)} doesn't drift too far after {\(\Jout^{(1),\vartheta}(j)\)}. While \(t\in(\Joutp)^{(1),\vartheta}(j)\), \(|T_i(t)-c_i^+|\le\alpha<\beta/10\) for every coordinate \(i\). Thus, if \(x_{1,i}-c_i^+\ge\beta\), then \(x_{1,i}-T_i>0\) and \((x_{1,i}-c_i^+)'\le\delta\); if \(x_{1,i}-c_i^+\le-\beta\), \(x_{1,i}-T_i<0\) and \((x_{1,i}-c_i^+)'\ge-\delta\). Since \(|x_{1,i}(\max\Jout^{(1),\vartheta}(j))-c_i^+|\le\beta\) and the cycle \([T_j^\vartheta,T_{j+1}^\vartheta]\) has length at most \(2\), we have \(|x_{1,i}(t)-c_i^+|\le\beta+2\delta\) for \(\max\Jout^{(1),\vartheta}(j)\le t\le\max(\Joutp)^{(1),\vartheta}(j)\).

On \(J_1^\vartheta(j)\setminus(\Joutp)^{(1),\vartheta}(j)\), the write gate \(g_{\mathrm{wr}}\) satisfies \(g_{\mathrm{wr}}\le1/(AM^3)\). By \ref{PR.9} and \(\sup_t\|T(t)\|\le M\), \(\|(x_1-T)^{3}\|\le CM^3\), and hence \(\|x_1'\|\le C\Lambda_{\mathrm{wr}}/A+\delta\) almost everywhere there. At \(t=\max(\Joutp)^{(1),\vartheta}(j)\), we have \(\|x_1(t)-c^+\|\le\beta+2\delta\). Integrating \(\|x_1^{\prime}\|\le C\Lambda_{\mathrm{wr}}/A+\delta\) from this time to \(S_j^\vartheta\), over an interval of length at most \(2\), gives
\[
\|x_1(S_j^\vartheta)-c^+\|
\le\beta+2\delta+2\left(C\frac{\Lambda_{\mathrm{wr}}}{A}+\delta\right)
\le2\beta,
\]
by the choices of \(A\) and \(\delta\).

On the second half-cycle \(J_2^\vartheta(j)\), the write gate \(g_{\mathrm{wr}}\) is again at most \(1/(AM^3)\), so \ref{PR.9} and \(\sup_t\|T(t)\|\le M\) give \(\|x_1'\|\le C\Lambda_{\mathrm{wr}}/A+\delta\) almost everywhere. Integrating from \(S_j^\vartheta\), where \(\|x_1(S_j^\vartheta)-c^+\|\le2\beta\), gives
\[
\|x_1(t)-c^+\|
\le2\beta+2\left(C\frac{\Lambda_{\mathrm{wr}}}{A}+\delta\right)
\le3\beta<\eta
\qquad(t\in J_2^\vartheta(j)).
\]

To prove \ref{PR.L3}, let \(\tau\in[T_j^\vartheta,T_{j+1}^\vartheta]\). If \(\tau\ge S_j^\vartheta\), the derivations of \(\|x_1(t)\|\le CM\) on \([T_j^\vartheta,\tau]\) and \(\|x_1(S_j^\vartheta)-c^+\|\le2\beta\) use only the hypotheses on \([T_j^\vartheta,\tau]\). Integrating \(\|x_1^{\prime}\|\le C\Lambda_{\mathrm{wr}}/A+\delta\) from \(S_j^\vartheta\) to any \(t\in[S_j^\vartheta,\tau]\) then gives \(\|x_1(t)-c^+\|\le3\beta<\eta\) on \(J_2^\vartheta(j)\cap[T_j^\vartheta,\tau]\). If \(\tau<S_j^\vartheta\), this intersection is empty. Finally, note that taking \(t=T_{j+1}^\vartheta\) in \(\|x_1(t)-c^+\|\le3\beta\) gives \(\|x_1(T_{j+1}^\vartheta)-c^+\|\le3\beta<\rho\).

We turn to \(x_2\). For each coordinate \(i\),
\[
\frac{d}{dt}(x_{2,i}-x_{1,i})
=-\Lambda_{\mathrm{cp}}g_{\mathrm{cp}}(t)(x_{2,i}-x_{1,i})^3
+e_{2,i}(t)-x_{1,i}'(t).
\]
On the second half-cycle \(J_2^\vartheta(j)\), \(|e_{2,i}-x_{1,i}'|\le C\Lambda_{\mathrm{wr}}/A+2\delta\le\beta^3/100\), by \(\|x_1^{\prime}\|\le C\Lambda_{\mathrm{wr}}/A+\delta\) and the choice of \(A\). Apply the endpoint estimate \(|y(b)|\le r\) proved at the beginning of this proof for \(y^{\prime}=-\Lambda h(t)(y-u(t))^3+p(t)\), on \([a,b]=\Jout^{(2),\vartheta}(j)\), with \(y=x_{2,i}-x_{1,i}\), \(\Lambda=\Lambda_{\mathrm{cp}}\), \(h=g_{\mathrm{cp}}\), \(u=0\), \(p=e_{2,i}-x_{1,i}^{\prime}\), and \(r=\beta\). Here \(h\ge9/10\), the bound \(|p|\le\beta^3/100\) was just verified, and the choice of \(\Lambda_{\mathrm{cp}}\) gives \(2((9/10)^4\Lambda_{\mathrm{cp}}-1/100)(b-a)\ge\beta^{-2}\), since \(b-a\ge2|\Jout|/3\). Taking the maximum over coordinates gives
\[
\left\|x_2\!\left(\max\Jout^{(2),\vartheta}(j)\right)
-x_1\!\left(\max\Jout^{(2),\vartheta}(j)\right)\right\|\le\beta.
\]

After \(\max\Jout^{(2),\vartheta}(j)\), while \(t\in(\Joutp)^{(2),\vartheta}(j)\), the nonnegative copy gate \(g_{\mathrm{cp}}\) gives \((x_{2,i}-x_{1,i})'\le\beta^3/100\) whenever \(x_{2,i}-x_{1,i}\ge\beta\), and \((x_{2,i}-x_{1,i})'\ge-\beta^3/100\) whenever \(x_{2,i}-x_{1,i}\le-\beta\). Since \(\|x_2(t)-x_1(t)\|\le\beta\) at \(t=\max\Jout^{(2),\vartheta}(j)\) and the cycle has length at most \(2\), we have \(\|x_2(t)-x_1(t)\|\le\beta+2\beta^3/100\) for \(\max\Jout^{(2),\vartheta}(j)\le t\le\max(\Joutp)^{(2),\vartheta}(j)\).

Now, finally, on the last subinterval we need to consider –– \(J_2^\vartheta(j)\setminus(\Joutp)^{(2),\vartheta}(j)\) –– the copy gate \(g_{\mathrm{cp}}\) satisfies \(g_{\mathrm{cp}}\le1/(AM^3)\). By \ref{PR.9}, \(\|(x_2-x_1)^{3}\|\le CM^3\). Combining this with \(\|x_1^{\prime}\|\le C\Lambda_{\mathrm{wr}}/A+\delta\) gives \(\|(x_2-x_1)'\|\le C(\Lambda_{\mathrm{cp}}+\Lambda_{\mathrm{wr}})/A+C\delta\) almost everywhere there.

Now combine these estimates. At \(t=\max(\Joutp)^{(2),\vartheta}(j)\), we have \(\|x_2(t)-x_1(t)\|\le\beta+2\beta^3/100\). Integrating \(\|(x_2-x_1)^{\prime}\|\le C(\Lambda_{\mathrm{cp}}+\Lambda_{\mathrm{wr}})/A+C\delta\) from this time to \(T_{j+1}^\vartheta\), over an interval of length at most \(2\), and using the choice of \(A\), gives
\[
\|x_2(T_{j+1}^\vartheta)-x_1(T_{j+1}^\vartheta)\|
\le\beta+\frac{2\beta^3}{100}
+2C\left(\frac{\Lambda_{\mathrm{cp}}+\Lambda_{\mathrm{wr}}}{A}+\delta\right)
\le2\beta.
\]

Finally,
\[
\begin{aligned}
\|x_2(T_{j+1}^\vartheta)-c^+\|
&\le\|x_2(T_{j+1}^\vartheta)-x_1(T_{j+1}^\vartheta)\|
+\|x_1(T_{j+1}^\vartheta)-c^+\|\\
&\le2\beta+3\beta<\rho.
\end{aligned}
\]
This completes the proof.

\end{proof}

\subsubsection{Robust dynamical simulation of \(M\)}
We now assemble the auxiliary system and the principal registers into a complete, dynamical simulation of the Turing machine \(M\). The state of the full dynamical system is written as \[
Z=(\omega,g,x_1,x_2,a),
\]
where \(\omega\) is the clock state (from Proposition~\ref{prop:poly-clock-windows}), \(g\) is the collection of all gates used in both the auxiliary system and principal register system (provided by Proposition~\ref{cor:poly-gate-product}), \(x_1,x_2\in\mathbb R^3\) are the two principal registers, and \(a\) is a vector of all of the dynamical variables used in the auxiliary system (Proposition~\ref{prop:poly-aux-fM-cycle}) to compute an approximation to the transition function \(\psi\). The two gates which drive the principal registers are denoted by \(\Phi_1,\Phi_2\): the first, \(\Phi_1\), drives \(x_1\) toward the auxiliary readout \(R_{\mathrm{aux}}(x_2,a)\) during the first half of a computational cycle; the second, \(\Phi_2\), copies \(x_1\) into \(x_2\) during the second half-cycle. The intended behavior is that \(x_2\) remains close to \(c_j\) on the first half of the \(j\)-th cycle, while \(x_1\) becomes and remains close to \(c_{j+1}\) on the second half, with \(c_j=\psi^{[j]}(x_0)\).

The proof begins by describing the order and manner in which all parameters of the simulation are chosen. The chosen number \(\rho\) must bound any error in the principal registers at each step (i.e., at the beginning and end of every computational cycle), while the larger chosen number \(\eta\) must bound the error in whichever principal register is storing a configuration while the other is being updated (i.e., between steps). Proposition~\ref{prop:poly-cycle-bootstrap} is applied with these prescribed error bounds, and proves that within these bounds \(x_1\) may be driven toward a target and then copied into \(x_2\). Once the accuracy required for \(x_1\)'s target is known, Proposition~\ref{prop:poly-aux-fM-cycle} is applied with input radius \(\eta\) (i.e., inputs to the auxiliary system should lie within \(\eta\) of their ideal values) and with an output error small enough for the principal registers. Its readout \(R_{\mathrm{aux}}\) is then close to the next configuration \(\psi(c)\). Proposition~\ref{cor:poly-gate-product} supplies all gates used in Propositions~\ref{prop:poly-cycle-bootstrap} (i.e., \(\Phi_1,\Phi_2\)) and \ref{prop:poly-aux-fM-cycle}.

A central point in the proof is the choice of the gate strength
\[
Y(t)=Y_M(x_1(t),x_2(t)).
\]
This quantity will be supplied to Proposition~\ref{cor:poly-gate-product} so that it can guarantee the smallness of all gates when they're supposed to be off (Eq. \ref{FG.2} of Proposition~\ref{cor:poly-gate-product}). As discussed in the Overview, this quantity must be large enough to make all terms gated by gates which are off small, even when the tape coordinates are large. For this reason \(Y_M\) contains large (even) powers of \(x_1\), \(x_2\), and \(x_2-x_1\); it is shown in the proof below that this choice is sufficient. \(Y_M\) has three free parameters which must be chosen so that it can dominate in all relevant estimates: the exponent \(\psh\) of the terms \(x_1\), \(x_2\), and \(x_2-x_1\); the exponent \(\qwr\) to which \(Y_M\) is put in estimates like Eq. \ref{FG.2} of Proposition~\ref{cor:poly-gate-product}; and a multiplicative factor \(\Gamma_Y\).

The proof that the simulation \(Z\) is faithful to \(M\) proceeds by induction over steps of the Turing machine. The first part of the proof treats the initialization of \(Z\), which takes place before the first computational cycle begins. On a short, pre-start interval before the first step of \(M\), the second half of a cycle is run, including the reset interval, so that all auxiliary variables are reset before the first computational cycle begins. With rough bounds on \(x_1,x_2\), and \(a\), the proof derives a polynomial bound on \(Y_M(x_1,x_2)\). With this bound in hand, Proposition~\ref{cor:poly-gate-product} is used to provide a stronger bound on the gate variables, which is used to show that \(x_1,x_2\), and \(a\) remain close to their initializations by the time that the first computational cycle begins. This is used as the base case for the induction.

The actual induction step is somewhat subtler. The induction hypotheses are that, at the start of the \(j\)-th computational cycle, 
\[
\|x_1(T_j^\vartheta)-c_j\|\le\rho,
\qquad
\|x_2(T_j^\vartheta)-c_j\|\le\rho,
\qquad
\|a(T_j^\vartheta)-a_*\|\le r_{\mathrm{in}}.
\]
The goal is to prove that by the end of the cycle, the principal registers have advanced a step and the auxiliary variables are in the correct (reset) state for the next cycle to begin. Unlike in the pre-start case, the rough estimates and accuracy estimates are proved simultaneously rather than sequentially. This is because the rough bounds on components of the auxiliary system and on the auxiliary readout \(R_{\mathrm{aux}}\) itself have the wrong form needed for bounding \(Y'(t)\). In particular, to apply \ref{FG.1} and \ref{FG.2} of Proposition~\ref{cor:poly-gate-product}, we need \[
|Y_M'(t)| \le 1+Y_M(t)^{3/2}.
\]
Since \(Y_M\) is a polynomial in \(x_1,x_2\), this requires pointwise control over \(x_1'\) and \(x_2'\) in terms of the running value \(Y_M(t)\). However, when \(\Phi_1\) is on, \(x_1'\) depends on \(R_{\mathrm{aux}}(x_2,a)\), so a pointwise bound on \(Y_M'\) requires control over the target \(R_{\mathrm{aux}}(x_2,a)\). In principle this should be provided by the rough bound \eqref{AUX.S} of Proposition~\ref{prop:poly-aux-fM-cycle}: but this rough bound is a running bound written in terms of suprema of the input and of \(Y_M\) over the portion of the elapsed cycle, which is not enough (a bound involving a past maximum of \(Y_M\) doesn't imply a bound by the current value \(Y_M(t)^{3/2}\), since \(Y_M(t)\) may in principle drop very far).

Therefore, instead of proving the rough bounds and accuracy bounds sequentially, the induction step assumes that both bounds hold on a smaller subinterval of the computational cycle, then employs a bootstrap argument to improve the bounds, thus extending the subinterval to the end of the computational cycle. In particular, we define \(T_*\) as the largest time up to which the rough bounds, the bound on \(Y_M'\), and the relevant accuracy estimates all hold. Then on \([T_j^\vartheta,T_*]\), the proof improves these estimates all together: the first-half accuracy of \(x_2\) allows Proposition~\ref{prop:poly-aux-fM-cycle} to be applied; the auxiliary readout then gives the target estimate for Proposition~\ref{prop:poly-cycle-bootstrap}, which then improves the estimates on \(x_1\) and \(x_2\); these improved bounds then give the required bound on \(Y_M'(t)\). This simultaneous improvement extends \(T_*\) to \(T_{j+1}^\vartheta\), and Proposition~\ref{prop:poly-cycle-bootstrap} then gives \[
\|x_1(T_{j+1}^\vartheta)-c_{j+1}\|\le\rho,
\qquad
\|x_2(T_{j+1}^\vartheta)-c_{j+1}\|\le\rho.
\]
The reset bounds of Proposition~\ref{prop:poly-aux-fM-cycle} give that \(a(S_j^\vartheta)\approx a_*\), and similarly that \(a\) remains close to \(a_*\) until \(T_{j+1}^\vartheta\). Hence the induction hypotheses are proven for stage \(j+1\). This proves the desired simulation estimates on every completed cycle. The final part of the proof addresses global existence.

\begin{proposition}[Robust dynamical simulation]
\label{prop:poly-growth-closure}

For every \(0<\rho<\eta<1/4\), there exist an integer \(N\), a polynomial vector field \(\mathcal P_M:\mathbb R^N\to\mathbb R^N\), a constant \(\delta_{\mathrm{pol}}>0\), and fixed states \(\omega_{\mathrm{pre}},g_*,a_*\) with the following property.

Let \(Z=(\omega,g,x_1,x_2,a)\) be a local solution of \(Z'=\mathcal P_M(Z)+E(t)\), where \(E:[0,\infty)\to\mathbb R^N\) is measurable with \(\|E\|_\infty\le\delta_{\mathrm{pol}}\). Furthermore, assume that, for an exact initial configuration {\(x_0\in\mathcal C_M\)},
\[
\|x_1(0)-x_0\|_\infty\le\frac{\rho}{2},
\qquad
\|x_2(0)-x_0\|_\infty\le\frac{\rho}{2},
\]
and
\[
\left\|
\bigl(\omega(0),g(0),a(0)\bigr)
-
\bigl(\omega_{\rm pre},g_*,a_*\bigr)
\right\|_\infty
\le
\delta_{\mathrm{pol}},
\]
where {\(\omega_{\rm pre}\)} is the pre-start state of the clock, and {\(g_*,a_*\)} are the reset states of all gates and auxiliary variables.

Then {\(Z\)} exists for all time {\(t \in [0,\infty)\)}. Moreover, the clock {\(\omega\)} determines an internal time {\(\vartheta:[0,\infty)\to\mathbb R\)} according to which, for every {\(j \ge 0\)},
\[
\|x_1(T_j^\vartheta)-\psi^{[j]}(x_0)\|_\infty
\le\rho,
\qquad
\|x_2(T_j^\vartheta)-\psi^{[j]}(x_0)\|_\infty
\le\rho.
\]
Moreover, \(\max_{t\in J_1^\vartheta(j)} \|x_2(t)-\psi^{[j]}(x_0)\|_\infty \le \eta,\), while \( \max_{t\in J_2^\vartheta(j)} \|x_1(t)-\psi^{[j+1]}(x_0)\|_\infty \le \eta\).

\end{proposition}

\begin{proof}
\medskip
\noindent\textbf{Construction and parameter choices.}
We first enumerate the components of the vector field, and choose the various parameters of each component. We will leave it to subsequent sections to check whether the hypotheses of the various gadget propositions are satisfied, and therefore whether the conclusions hold.

First, set the vector field for the system's clock via the construction of Proposition~\ref{prop:poly-clock-windows}: in particular, fix \(\mu_{\mathrm{clk}}>0\), and therefore the clock's polynomial vector field \(C_{\mathrm{pol}}\). Set the clock speed bound \(V_{\mathrm{clk}}
:=
2+
\max_{\frac12\le\|\omega\|_2\le\frac32}
\|C_{\mathrm{pol}}(\omega)\|\). This bounds \(\|\omega'(t)\|\) whenever \(\frac12\le\|\omega(t)\|_2\le\frac32\) and \(\|e_\omega(t)\|\le1\).

Fix compact intervals \(\Jout,\Joutp\subset(0,2/5)\), with \(\Jout\subset\Int\Joutp\) and \(|\Jout|>0\). Next, establish the principal registers \(x_1,x_2\) by applying Proposition~\ref{prop:poly-cycle-bootstrap} with the chosen error radii \(\rho\) and \(\eta\) around configurations. This yields constants \(\alpha_{\mathrm{wr}}>0\), \(A_{\mathrm{pr}}\ge1\), \(0<\delta_{\mathrm{pr}}\le1\), and gains \(\Lambda_{\mathrm{wr}},\Lambda_{\mathrm{cp}}>0\) for the principal registers.

Next we choose the output error tolerance for the auxiliary computation: \(0<\bar\chi_{\mathrm{aux}}^{\mathrm{out}}<\alpha_{\mathrm{wr}}/20\). Now apply Proposition~\ref{prop:poly-aux-fM-cycle} (with our prescribed input-error radius \(\eta\), and the just-chosen output error \(\bar\chi_{\mathrm{aux}}^{\mathrm{out}}\)), choosing the intervals it supplies so that \(\Joutp\subset\Int I_{\mathrm{post},i_0}^{\mathrm{hold}}\), every work interval ends before internal time \(2/5\), and \(9/20 < \min J^{\mathrm{rst}} < \max J^{\mathrm{rst}} < 1/2\). It then supplies the integers \(l_M,v_M,d_M,i_0\), and a radius \(r_{\mathrm{in}}:=r_{\mathrm{aux}}^0(\bar\chi_{\mathrm{aux}}^{\mathrm{out}})>0\) around their reset state within which the auxiliary variables must start in order for the computation to proceed accurately (since shrinking this radius only improves the estimates below, we will take \(r_{\mathrm{in}}<1\)). This radius, in turn, allows one to choose the reset error tolerance for the auxiliary computation, \(0<\bar\chi_{\mathrm{aux}}^{\mathrm{rst}}<r_{\mathrm{in}}/10\). Having fixed the intended structure for the system, we are now equipped to determine the gate strength required to control it. In the proofs below, we will define the gate strength \(Y = Y_M\), as follows. With \(\psh\) a large even integer, and writing \(\Qp(z):=z_1^{\psh}+z_2^{\psh}+z_3^{\psh}\), we define
\[
Y_M(x_1,x_2)
=
\Gamma_{Y}
\left(
1+\Qp(x_1)+\Qp(x_2)+\Qp(x_2-x_1)
\right).
\]
\(Y(t) = Y_M(x_1(t),x_2(t))\) is used to upper-bound the magnitude of gates when they are supposed to be off (see the conclusions of Corollary~\ref{cor:poly-gate-product}). These upper bounds involve, in particular, a power of \(Y(t)\) –– raised to the exponent \(\qwr\) –– and a multiplicative constant \(\Gamma_{\rm gate}\). Therefore the upper bounds on gates involve four parameters: \(\psh, \qwr, \Gamma_{\rm gate}\), and \( \Gamma_Y\). These are chosen in the following order: first choose the even integer \(\psh\) large enough to dominate all of the polynomial degrees in the inequalities in which it appears below; next choose \(\qwr\) large enough for all the powers of \(Y\) appearing below. After all the gates have been constructed, choose \(\Gamma_{\rm gate}\) large enough to dominate the constants supplied by Corollary~\ref{cor:poly-gate-product}, and finally choose \(\Gamma_Y\) large enough for all the inequalities in which it appears below. 

To see why this order of choices works, first recall how the various bounds on the auxiliary system are obtained. The auxiliary estimates treat \(Y\) and the gate values as given functions; they do not substitute the formula for \(Y_M\) or the polynomial formulas for the gate readouts. For example, a \(\sigma\)-block with input bounded by \(M_\sigma\) satisfies \(\max\|u_\sigma\|\le C_\sigma M_\sigma\): the constant \(C_\sigma\) may change depending on what the given bounds are on the gates used in the \(\sigma\)-block, but the power of \(M_\sigma\) remains one. The collected auxiliary components are assembled by substituting the bound on each output into the estimate for the next component. Substituting a polynomial bound of degree \(d\) into a polynomial of degree \(m\) gives a bound of degree at most \(md\), regardless of the coefficients. Fixing \(M,l_M,v_M,d_M,i_0\) fixes the formulae for the components and the number of these substitutions. We can therefore bound the degrees of the polynomials used in all bounds on the auxiliary components before choosing \(\psh\) or \(\qwr\).

The coefficients are a separate matter. The proofs for each component use the bound \(C_{\mathcal F}\) on gate values to obtain numerical constants such as \(C_\sigma\). The gate construction depends on \(\qwr\), so \(C_{\mathcal F}\), and hence these constants, may also depend on \(\qwr\). Thus, for example, we can write \(\Pi_{\mathrm{aux}}(s)\le K(\qwr)(1+s)^D\) for \(s\ge0\), where the degree bound \(D\ge1\) is fixed independently of \(\qwr\), while the coefficient \(K(\qwr)\) may depend on \(\qwr\). However, since the choice of \(\psh\) concerns the powers of the input magnitudes, we may pick it first, and $\qwr$ later. We therefore choose the even integer \(\psh\) using these degree bounds, in particular taking \(\psh\ge D\).

After fixing \(\psh\), we count the powers of \(\Gamma_Y\) introduced by using \(Y_M\) in the bounds on \(\|a\|\) and \(\|R_{\mathrm{aux}}\|\). This includes any powers already present in the bounds on \(x_1,x_2\), those introduced by taking the third and fourth powers used in the gate construction, etc. The exponents of \(\Gamma_Y\) and of the register magnitudes can be bounded using \(\psh\) and the fixed component degrees, before choosing \(\qwr\). We can then choose \(\qwr\) as a function of \(\psh\), large enough that \(Y^{-\qwr}\) decays faster than the polynomial factors multiplying it grow. Having fixed \(\qwr\), we can apply the gate proposition to construct the gates and obtain \(C_{\mathcal F}\) (we also collect the numerical coefficients used to bound the gates into the single number \(\Gamma_{\rm gate}\)). This fixes the gate bounds needed to complete the construction of the auxiliary system and determine its numerical coefficients. Finally, with the scaling of the gates taken care of, we can choose \(\Gamma_Y\) large enough to deal with any remaining constant prefactors, forcing the magnitude of any off-gates small enough to satisfy the various auxiliary component propositions. The choices of \(\psh\) and \(\qwr\) ensure that increasing \(\Gamma_Y\) can meet these requirements, while the numerical coefficients determine how large it must be.

Having fixed the structure of the computation, we can now also fix the (finite) set of gates needed by the complete system. This set consists of the two principal register gates, whose readouts are denoted \(\Phi_1,\Phi_2\), together with all gates appearing in Proposition~\ref{prop:poly-aux-fM-cycle}: \(g_{l,1}^{\mathrm{cmp}},\ldots,g_{l,l_M}^{\mathrm{cmp}}\), \(g_{\omega}^{\mathrm{cmp}}\), \(g_{v,1}^{\mathrm{cmp}},\ldots,g_{v,v_M}^{\mathrm{cmp}}\), \(g_{\mathrm{br},1}^{\mathrm{cmp}},\ldots,g_{\mathrm{br},d_M+4}^{\mathrm{cmp}}\), \(g_{\mathrm{sel}}^{\sigma}\), \(g_{\mathrm{sel}}^Q\), \(g_{\mathrm{sel}}^{\mathrm{sw}}\), \(g_{\mathrm{post},1}^{\mathrm{cmp}},\ldots,g_{\mathrm{post},i_0}^{\mathrm{cmp}}\), \(g^{\mathrm{rst}}\).

For the first principal gate \(\Phi_1\), take \(J_{\Phi_1}^{\rm rd}=\Jout\). Choose a compact interval \(J_{\Phi_1}^{\rm on}\) such that \(\Jout\subset \Int J_{\Phi_1}^{\rm on}\subset \Int \Joutp\). The set on which this gate is required to be small is \(J_{\Phi_1}^{\rm off}=(\mathbb R/\mathbb Z)\setminus\Int\Joutp\).  Choose \(K_{\Phi_1}^{\rm off}\) slightly larger than \(J_{\Phi_1}^{\rm off}\). For the second principal gate \(\Phi_2\), take \(J_{\Phi_2}^{\rm rd}=\half+\Jout\). Choose a compact interval \(J_{\Phi_2}^{\rm on}\) such that \(\half+\Jout\subset \Int J_{\Phi_2}^{\rm on}\subset \Int \half+\Joutp\). The set on which this gate is required to be small is \(J_{\Phi_2}^{\rm off}=(\mathbb R/\mathbb Z)\setminus\Int(\half+\Joutp)\). Choose \(K_{\Phi_2}^{\rm off}\) slightly larger than \(J_{\Phi_2}^{\rm off}\).

As for the other gates, Propositions~\ref{prop:poly-bg-gate-channel} and \ref{cor:poly-gate-product} guarantee their existence and boundedness as long as we confirm that the intervals they're defined on are separated according to the standard given in Proposition~\ref{prop:poly-bg-gate-channel}. The fact that this standard is satisfied is easy to see: for each set of intervals described in the hypotheses of Proposition~\ref{prop:poly-aux-fM-cycle}, we verify the appropriate separations. The read interval \(J_\nu^{\rm rd}\) specified in Proposition~\ref{prop:poly-bg-gate-channel} is taken to be the corresponding compute or reset interval appearing in Proposition~\ref{prop:poly-aux-fM-cycle}. The interval \(J_\nu^{\rm on}\) is the larger interval on which the same gate is required to be large. The set \(J_\nu^{\rm off}\) is the union of all intervals on which the relevant gate is required to be small, together with \(\mathcal Q_{\rm pre}^{+}\) (with the exception of \(g^{\rm rst}\) and \(\Phi_2\), which may turn on during \(\mathcal Q_{\rm pre}^{+}\)). Finally \(K_\nu^{\rm off}\) is chosen slightly larger than \(J_\nu^{\rm off}\). The intervals in Proposition~\ref{prop:poly-aux-fM-cycle} were chosen with positive separation; hence, for every \(\nu\), \(J_\nu^{\rm rd}\subset\Int J_\nu^{\rm on}\), \(J_\nu^{\rm off}\subset\Int K_\nu^{\rm off}\), and there is a connected open interval \(U_\nu\subset\mathbb R/\mathbb Z\), of length \(<1/2\), such that \(J_\nu^{\rm on}\subset U_\nu\), \(K_\nu^{\rm off}\cap\overline{U_\nu}=\varnothing\). Therefore applying Corollary~\ref{cor:poly-gate-product} (with \(q_\nu = \qwr\), \(\Lambda_\nu = 1\), and the clock speed bound \(V_{\mathrm{clk}}\)) to this set of intervals (and in doing so taking the numbers \(\tau_\nu\) in its proof small enough that \(\tau_{\mathcal F}<\frac1{90}\)), we obtain a polynomial vector field \(P_{\mathrm{win}}:\mathbb R^2\times\mathbb R\times\mathbb R^{n_g}\to\mathbb R^{n_g}\) with reset state \(g_*:=((0,1,0),\ldots,(0,1,0))\),
a time \(\tau_{\mathcal F}>0\), and all polynomial gate readouts (including, e.g., \(\Phi_1,\Phi_2\)). Let \(C_{\mathcal F}\ge1\) denote the rough bound on gates supplied by this application of Corollary~\ref{cor:poly-gate-product}. 

After Corollary~\ref{cor:poly-gate-product} supplies \(\varepsilon_{\mathcal F}\), complete the choices in the proof of Proposition~\ref{prop:poly-clock-windows} by taking \(0<\varepsilon_{\mathrm{clk}}<\min\left\{\varepsilon_{\mathcal F},\frac12\right\}\) and then choosing \(\delta_{\mathrm{clk}}\le1\) as in that proof. This yields the clock annulus \(\Annpol\) and the initial condition of the clock \(\omega_{\rm pre}\). The annulus \(\Annpol\) is therefore contained, by construction, in the annulus required by Corollary~\ref{cor:poly-gate-product}. We choose the initial condition of the clock \(\omega_{\rm pre}\) in the following way. Proposition~\ref{prop:poly-clock-windows} gives \(\mathcal Q_{\mathrm{pre}}^{+}=\{\theta\bmod1:2/5\le\theta\le1\}\), \(\omega_{\rm pre}=(\cos(5\pi/6),\sin(5\pi/6))\), \(T_{\mathrm{pre}}=6/5\), as well as \(\vartheta(0) \le 13/30\). Since the clock speed is bounded above by \(\vartheta'(t)\le3/2\), and we chose the reset interval not to begin until after \(\min J^{\mathrm{rst}}>\frac{9}{20}\), the physical time taken to reach the reset interval is at least \(
\frac23
\left(
\frac{9}{20}-\frac{13}{30}
\right)
=
\frac1{90}
>
\tau_{\mathcal F}\). This ensures that \ref{FG.1} and \ref{FG.2} of Corollary~\ref{cor:poly-gate-product} are available starting from the reset interval within the pre-start interval, and, in particular, from the first computational cycle onward.

Furthermore, with \(C_{\mathcal F}\) fixed by Corollary~\ref{cor:poly-gate-product}, we can finally apply Proposition~\ref{prop:poly-aux-fM-cycle}, with \(C_{\mathrm{aux},g}:=C_{\mathcal F}\) and reset error \(\bar\chi_{\mathrm{aux}}^{\mathrm{rst}}\)). It supplies the polynomial vector field \(P_{\mathrm{aux}}\), the reset state \(a_*\), the polynomial readout \(R_{\mathrm{aux}}\), and constants \(\Gamma_{\mathrm{aux}}\ge1\), \(A_{\mathrm{aux}}\ge1\), \(C_{\mathrm{aux}}>1\), \(0<\delta_{\mathrm{aux}}\le1\), together with a polynomial \(\Pi_{\mathrm{aux}}\) with nonnegative coefficients.

At this point, we have fixed all of the polynomial degrees and numerical constants that \(\Gamma_Y\) must dominate. Now choose \(\Gamma_{\rm gate}\) large enough to dominate each of the \(\Lambda_\nu\) which appear in \ref{FG.2} of Corollary~\ref{cor:poly-gate-product} for the set of gates above, and choose \(\Gamma_Y\) large enough that all the inequalities below involving \(\Gamma_Y\) hold (these inequalities involve the already-fixed \(Y_{\mathcal F}, A_{\rm pr}, A_{\rm aux}, \Gamma_{\rm aux}, \Pi_{\rm aux}, C_{\rm aux}, \Gamma_{\rm gate}\) and \(\psh,\qwr\)). These values finally fully determine \(Y_M(x_1,x_2)\).

Altogether, then, with the final form of \(Y_M(x_1,x_2)\), we define the complete system's vector field \(\mathcal P_M\) as the collection of the following:  
\[
\begin{aligned}
\omega'&=C_{\mathrm{pol}}(\omega),\\
g'&=P_{\mathrm{win}}\bigl(\omega,Y_M(x_1,x_2),g\bigr),\\
x_1'&=-\Lambda_{\mathrm{wr}}\Phi_1(g)\bigl(x_1-R_{\mathrm{aux}}(x_2,a)\bigr)^{3},\\
x_2'&=-\Lambda_{\mathrm{cp}}\Phi_2(g)(x_2-x_1)^{3},\\
a'&=P_{\mathrm{aux}}\bigl(x_2,Y_M(x_1,x_2),\gamma_{\mathrm{aux}}(g),a\bigr),
\end{aligned}
\]
where $\gamma_{\mathrm{aux}}(g)$ is the tuple of gates used in Proposition~\ref{prop:poly-aux-fM-cycle}. Then we write \(Z\), any solution to the equation \(Z' = \mathcal P_M(Z)+E(t)\), as \(Z=(\omega,g,x_1,x_2,a)\), \(x_1,x_2\in\mathbb R^3\). For an exact initial configuration \(x_0\in\mathcal C_M\), set \(Z_{\mathrm{init}}(x_0):=(\omega_{\rm pre},g_*,x_0,x_0,a_*)\). This is the ideal initialization of the full system at the configuration \(x_0\).

Finally, choose \(\delta_{\mathrm{pol}}>0\) (the size of the perturbation in the differential equation for \(Z\)) smaller than all the upper bounds on perturbations to the component systems required above: \(\delta_{\mathrm{pol}}\le\min\{\delta_{\mathrm{pr}}/2,\delta_{\mathrm{aux}},\delta_{\mathrm{clk}},\delta_{\mathcal F}\}\). We also decrease \(\delta_{\mathrm{pol}}\), if necessary, so that \(C_{\mathrm{aux}}\delta_{\mathrm{pol}}<\alpha_{\mathrm{wr}}/20\), and \(C_{\mathrm{aux}}\delta_{\mathrm{pol}}<r_{\mathrm{in}}/20\). After all constants appearing in the estimates below have been identified, decrease \(\delta_{\mathrm{pol}}\) once more, if necessary, so that every further displayed inequality involving \(\delta_{\mathrm{pol}}\) holds. It is fixed from this point onward.

\medskip
\noindent\textbf{II. The pre-start interval.}
As discussed in Proposition~\ref{prop:poly-clock-windows}, the system requires a short interval to ``warm up'' before its first computational cycle begins. We need to know that, by the time the first computational cycle begins, the principal registers are close to the ideal configuration \(x_0\) and all auxiliary variables are close to their reset states. This will provide the base case for induction over further steps of the computation.

By \ref{W0.1}--\ref{W0.3} of Proposition~\ref{prop:poly-clock-windows}, the clock variables \(\omega\) remain in an annulus \(\Annpol\) for all time and have an internal time \(\vartheta\) with \(\frac12\le\vartheta'(t)\le\frac32\). Recall as well that the clock starts before the first computational cycle, \(\vartheta(0)\in\mathcal Q_{\rm pre}^{+}\), and that we define the start of the first computational cycle as \(T_0^\vartheta:=\inf\{t\ge0:\vartheta(t)=1\}\). In addition, we may write that the size of \(T_0^\vartheta\) (i.e., how long one must wait for the first computational cycle to start) is bounded by some constant \(T_{\mathrm{pre}}\), \(0\le T_0^\vartheta\le T_{\mathrm{pre}}\), and that the internal time before the first computational cycle satisfies \(\vartheta(t)\bmod1\in\mathcal Q_{\rm pre}^{+}\) for \(0\le t<T_0^\vartheta\).

Let \(T_*\) be the supremum of the times \(T\le T_0^\vartheta\) such that \(\|x_1(t)-x_0\|\le1\) and \(\|x_2(t)-x_0\|\le1\) for all \(0\le t\le T\). We would like to show, first, that \(T_* = T_0^\vartheta\): in other words, that the principal registers remain close to their ideal configurations while the clock is warming up.

From \(\|x_1(t)-x_0\|,\|x_2(t)-x_0\|\le1\) and the triangle inequality, we have that on \([0,T_*]\), \(\|x_1(t)\|+\|x_2(t)\|\le C(1+\|x_0\|)\). Since \(Y_M\) is polynomial, \(\|x_1(t)\|+\|x_2(t)\|\le C(1+\|x_0\|)\) gives \(Y(t):=Y_M(x_1(t),x_2(t))\le\Pi_Y(1+\|x_0\|)\) for \(0\le t\le T_*\), for some polynomial \(\Pi_Y\). Also, by the choice of the constant term in \(Y_M\), \(Y(t)\ge Y_{\mathcal F}\) for \(0\le t\le T_*\).

By the rough bound in Corollary~\ref{cor:poly-gate-product}, every gate is bounded on \([0,T_*]\): \(0\le\Phi_1(g(t)),\Phi_2(g(t)),\gamma_{\mathrm{aux},\nu}(g(t))\le C_{\mathcal F}\) for \(0\le t\le T_*\). Separately, the proof of \eqref{AUX.mag} in Proposition~\ref{prop:poly-aux-fM-cycle} uses only rough bounds on the input, rough bounds on the gates, and an initial bound on the auxiliary state. Applying the same arguments on \([0,T_*]\), using \(\|x_1(t)-x_0\|,\|x_2(t)-x_0\|\le1\), \(0\le\Phi_1(g(t)),\Phi_2(g(t)),\gamma_{\mathrm{aux},\nu}(g(t))\le C_{\mathcal F}\), and \(\|a(0)-a_*\|\le\delta_{\mathrm{pol}}<r_{\mathrm{in}}\), we have
\begin{equation}
\|R_{\mathrm{aux}}(x_2(t),a(t))\|\le\Pi_{\mathrm{pre}}(1+\|x_0\|)\qquad(0\le t\le T_*),
\label{GC.II.7}
\end{equation}
for a polynomial \(\Pi_{\mathrm{pre}}\) (which, we note, is independent of \(Y_M\)). Separately, the proof of \ref{AUX.S}, using the same rough bounds together with \(Y(t)\le\Pi_Y(1+\|x_0\|)\), bounds \(\|a(t)\|\) on \([0,T_*]\). 

Using the bounds on \(x_1,x_2,\Phi_1(g),\Phi_2(g)\), and \(R_{\mathrm{aux}}(x_2,a)\), we show now that the derivative of \(Y_M\) is bounded. First, note that the derivatives of \(x_1\) and \(x_2\) are given by their differential equations, which only involve \(x_1,x_2,\Phi_1(g),\Phi_2(g)\), and \(R_{\mathrm{aux}}(x_2,a)\), all of which have just been bounded. Therefore \(\|x_1'(t)\|+\|x_2'(t)\|\le P_{\rm pre}(1+\|x_0\|)\) for some polynomial \(P_{\rm pre}\).

Recall now that \(Y_M(x_1,x_2)=\Gamma_Y(1+\Qp(x_1)+\Qp(x_2)+\Qp(x_2-x_1))\). Then \[
Y'(t) = \nabla_{x_1}Y_M(x_1(t),x_2(t)) \cdot x_1'(t)+\nabla_{x_2}Y_M(x_1(t),x_2(t)) \cdot x_2'(t),
\]
so \[
|Y'(t)| \le \|\nabla Y_M(x_1(t),x_2(t))\|(\|x_1'(t)\| + \|x_2'(t)\|) \le \|\nabla Y_M(x_1(t),x_2(t))\|P_{\rm pre}(1+\|x_0\|)
\]

We first bound the gradient of \(Y_M\). This involves terms such as \(\frac{\partial}{\partial x_{1,m}}\Qp(x_1)=\psh x_{1,m}^{\psh -1}\) and \(\frac{\partial}{\partial x_{1,m}}\Qp(x_2-x_1)=-\psh (x_{2,m}-x_{1,m})^{\psh -1}\). Therefore \[
\|\nabla Y_M(x_1(t),x_2(t))\| \le C \Gamma_Y \left(1+ \|x_1(t)\|_\infty^{\psh -1} + \|x_2(t)\|_\infty^{\psh -1} + \|x_2(t)-x_1(t)\|_\infty^{\psh -1}\right).
\]
Using that \(\|x_1(t)\|_\infty, \|x_2(t)\|_\infty \le 1+ \|x_0\|_\infty\) and \(\|x_2(t)-x_1(t)\|_\infty \le 2\), we get \(\|\nabla Y_M(x_1(t),x_2(t))\|\le C\Gamma_Y(1+(1+\|x_0\|_\infty)^{\psh-1})\).

Now choose the largest coordinate of \(x_0\), \(|x_{0,m}|=\|x_0\|_\infty\). Since \(|x_{1,m}-x_{0,m}|\le 1\), by the reverse triangle inequality we have \(|x_{1,m}(t)| \ge \|x_0\|_\infty-1\). Now if \(\|x_0\|_\infty \ge 2\), then \(\|x_0\|_\infty-1\ge \|x_0\|_\infty/2\), and so \(|x_{1,m}(t)|^{\psh}\ge2^{-\psh}\|x_0\|_\infty^{\psh}\), and therefore for \(\|x_0\|_\infty \ge 2\), \(\Qp(x_1(t))\ge2^{-\psh}\|x_0\|_\infty^{\psh}\). If \(\|x_0\|_\infty <2\), then \(1+\|x_0\|_\infty \le 3\), so \(1+(1+\|x_0\|_\infty)^\psh\) is bounded by a constant depending only on the exponent \(\psh\). In both cases, there is a constant \(c>0\), independent of \(x_0\), such that
\begin{equation}
Y(t)=Y_M(x_1(t),x_2(t))\ge c\Gamma_Y\left(1+(1+\|x_0\|_\infty)^{\psh}\right).
\label{GC.II.Ylower}
\end{equation}

Going back to \(Y'(t)\), denote by \(d\) the degree of \(P_{\rm pre}\). Then \[
|Y'(t)| \le C\Gamma_Y (1+(1+\|x_0\|_\infty)^{\psh-1})(1+(1+\|x_0\|_\infty)^d) \le C\Gamma_Y (1+(1+\|x_0\|_\infty)^{\psh+d-1})
\]
Now compare this to \(Y(t)^{3/2}\). From \eqref{GC.II.Ylower}, we have \(Y(t)^{3/2}\ge c\Gamma_Y^{3/2}(1+(1+\|x_0\|_\infty)^{3\psh/2})\). By the choice of \(\psh\), \(\psh+d-1\le\frac32\psh\). Then \[
|Y'(t)| \le C\Gamma_Y(1+(1+\|x_0\|_\infty)^{3\psh/2}) \le C\Gamma_Y^{-1/2}Y(t)^{3/2}.
\]
By the choice of \(\Gamma_Y\) (large enough that \(C\Gamma_Y^{-1/2} \le 1/2\)), we have \(|Y'(t)|\le\frac12Y(t)^{3/2}\) for \(0\le t\le T_*\).

Since \(|Y'|\le\frac12Y^{3/2}\), and \(\Phi_1\) is defined to be off on \(\mathcal Q_{\rm pre}^{+}\), the proof of \ref{FG.3} of Corollary~\ref{cor:poly-gate-product}, applied only to the gate \(\Phi_1\) on \([0,T_*]\), gives \(\int_0^{T_*}\Phi_1(g(t))\,dt\le C_{\mathrm{pre}}\underline Y_*^{-1}\), where \(\underline Y_* := \inf_{0\le t\le T_*}Y(t)\), and \(C_{\mathrm{pre}}\) can be chosen uniformly for \(T_*\le T_{\mathrm{pre}}\). We prove a sharper bound on \(x_1'\) now. On \([0,T_*]\), the differential equation for \(x_1\) and \eqref{GC.II.7} give (after enlarging \(\Pi_{\mathrm{pre}}\) to bound \(\|x_1-R_{\mathrm{aux}}(x_2,a)\|^3\)) \(\|x_1'(t)\|\le C\Pi_{\mathrm{pre}}(1+\|x_0\|)\Phi_1(g(t))+C\delta_{\mathrm{pol}}\). Integrating from \(0\) to \(t \le T_*\) and using \(\int_0^{T_*}\Phi_1(g(t))\,dt\le C_{\mathrm{pre}}\underline Y_*^{-1}\) and \(t\le T_{\mathrm{pre}}\), we have \(\|x_1(t)-x_1(0)\|\le C\Pi_{\mathrm{pre}}(1+\|x_0\|)\underline Y_*^{-1}+CT_{\mathrm{pre}}\delta_{\mathrm{pol}}\) for \(0\le t\le T_*\).

Since \(\psh\) was chosen larger than the degree of \(\Pi_{\mathrm{pre}}\), \eqref{GC.II.Ylower} gives \(C\Pi_{\mathrm{pre}}(1+\|x_0\|)\underline Y_*^{-1}\le C/\Gamma_Y\le\rho/8\) by the choice of \(\Gamma_Y\). And by the small-enough choice of \(\delta_{\mathrm{pol}}\), \(CT_{\mathrm{pre}}\delta_{\mathrm{pol}}\le\rho/8\), so that \(\|x_1(t)-x_0\|\le3\rho/4\) for \(0\le t\le T_*\). As for \(x_2\), in each coordinate the term \(-\Lambda_{\mathrm{cp}}\Phi_2(g)(x_2-x_1)^3\) points toward \(x_1\), so that \[
\|x_2(t)-x_0\|
\le
\max\left\{
\|x_2(0)-x_0\|,
\max_{0\le s\le t}\|x_1(s)-x_0\|
\right\}
+
CT_{\mathrm{pre}}\delta_{\mathrm{pol}}
\le
\frac{7\rho}{8}.
\]
As a result, \(\|x_1(t)-x_0\|<\rho\) and \(\|x_2(t)-x_0\|<\rho\) for \(0\le t\le T_*\). These bounds strictly improve on \(\|x_1(t)-x_0\|,\|x_2(t)-x_0\|\le1\). (Note also that the bound on \(a\) obtained above from the proof of \ref{AUX.S}, together with \eqref{GC.II.7} and the rough bounds on all gates and the clock, prevent any component of the solution from blowing up before \(T_0^\vartheta\).) If \(T_*<T_0^\vartheta\), then by continuity, the bounds \(\|x_1(t)-x_0\|,\|x_2(t)-x_0\|\le1\) must actually hold on a slightly longer interval, beyond \(T_*\). This is a contradiction; hence, \(T_*=T_0^\vartheta\).

It remains to control \(a\) at \(T_0^\vartheta\). The argument leading to \eqref{AUX.R} in Proposition~\ref{prop:poly-aux-fM-cycle} applies here; it only uses the rough bounds established above, as well as the usual gate estimates on the reset interval. Since, during the pre-start interval, \(g^{\mathrm{rst}}(t)\ge9/10\) when \(\vartheta(t)\in J^{\mathrm{rst,on}}\), while every other gate in \(\gamma_{\mathrm{aux}}(g(t))\) satisfies the required small upper bounds when \(\vartheta(t)\in J^{\mathrm{rst}}\), we have (by the same argument as in \eqref{AUX.R}) \(\|a(\vartheta^{-1}(1/2))-a_*\|\le\bar\chi_{\mathrm{aux}}^{\mathrm{rst}}+C_{\mathrm{aux}}\delta_{\mathrm{pol}}\).

From \(\vartheta^{-1}(1/2)\) to \(T_0^\vartheta\), \eqref{AUX.tail} in Proposition~\ref{prop:poly-aux-fM-cycle} gives \[
\|a'(t)\|
\le
C_{\mathrm{aux}}
\left(
\Pi_{\mathrm{aux}}
\left(
1+\max_{\tau\in[\vartheta^{-1}(1/2),t]}\|x_2(\tau)\|
\right)
Y(t)^{-1}
+
\delta_{\mathrm{pol}}
\right).
\]
By \(\|x_2(t)-x_0\|<\rho<1\), \(1+\max_{\tau\in[\vartheta^{-1}(1/2),t]}\|x_2(\tau)\|\le2+\|x_0\|\). Hence, by \eqref{GC.II.Ylower} and the choices of \(\psh,\Gamma_Y\), and \(\delta_{\mathrm{pol}}\), \(\|a(T_0^\vartheta)-a(\vartheta^{-1}(1/2))\|\le r_{\mathrm{in}}/5\). Combining this with \(\|a(\vartheta^{-1}(1/2))-a_*\|\le\bar\chi_{\mathrm{aux}}^{\mathrm{rst}}+C_{\mathrm{aux}}\delta_{\mathrm{pol}}\), \(0<\bar\chi_{\mathrm{aux}}^{\mathrm{rst}}<r_{\mathrm{in}}/10\), and \(C_{\mathrm{aux}}\delta_{\mathrm{pol}}<r_{\mathrm{in}}/20\), we obtain \(\|a(T_0^\vartheta)-a_*\|<r_{\mathrm{in}}\). Since \(c_0=x_0\), we have \(\|x_1(T_0^\vartheta)-c_0\|\le\rho\), \(\|x_2(T_0^\vartheta)-c_0\|\le\rho\), and \(\|a(T_0^\vartheta)-a_*\|\le r_{\mathrm{in}}\). This will play the role of the induction hypotheses for subsequent computational cycles, below.

\medskip
\noindent\textbf{III. Bootstrap.}
We now begin the induction. For \(j\ge0\), write \(c_j:=\psi^{[j]}(x_0)\) and assume that at the beginning of the \(j\)-th computational cycle,
\begin{equation}
\|x_1(T_j^\vartheta)-c_j\|\le\rho,
\qquad
\|x_2(T_j^\vartheta)-c_j\|\le\rho,
\qquad
\|a(T_j^\vartheta)-a_*\|\le r_{\mathrm{in}}.
\label{GC.III.1}
\end{equation}

Set \(M_j:=1+\|c_j\|+\|c_{j+1}\|\). The proofs below will proceed by upper-bounding various quantities with a polynomial in \(M_j\). Denote this by \(\Pi_{\mathrm{cyc}}(M_j)\). We must fix \(\Pi_{\mathrm{cyc}}(M_j)\) now, but in doing so must make it large enough to dominate all of the inequalities in which it appears below. It suffices to look ahead and do so once, since the quantities it's meant to bound come from other propositions.

Now define \(T_*\) as the supremum of all times \(T\le T_{j+1}^{\vartheta}\) where, for every \(T_j^\vartheta\le t\le T\), the following estimates hold:
\begin{equation}
\|a(t)\|+\|R_{\mathrm{aux}}(x_2(t),a(t))\|
+\|x_1(t)\|+\|x_2(t)\|
\le
2\Pi_{\mathrm{cyc}}(M_j),
\label{GC.III.3}
\end{equation}
\(|Y'(t)|\le1+Y(t)^{3/2}\), where \(Y(t):=Y_M(x_1(t),x_2(t))\),
for a.e. \(t\), and \(\|x_2(t)-c_j\|\le\eta\) for \(t\in J_1^\vartheta(j)\cap[T_j^\vartheta,T]\), and also \(\|x_1(t)-c_{j+1}\|\le2\eta\) for \(t\in J_2^\vartheta(j)\cap[T_j^\vartheta,T]\). This set of times is nonempty: to see so, note that at \(t=T_j^\vartheta\) the estimates for \(x_1,x_2\), and \(a\) follow from \eqref{GC.III.1}, while \(R_{\mathrm{aux}}(x_2,a)\) is similarly bounded because \(R_{\mathrm{aux}}\) is a polynomial in \(x_2\) and \(a\). Therefore on a sufficiently short interval after \(T_j^\vartheta\), \(\|x_1'\|\) and \(\|x_2'\|\) are also bounded, and after integrating over that interval, so are \(x_1\) and \(x_2\). For the \(Y'(t)\) condition, as usual one writes \(|Y'(t)| \le \| \nabla Y_M\|(\|x_1'\| + \|x_2'\|)\); the first factor is bounded using the bounds on \(x_1\) and \(x_2\), and the second with the bounds on \(\|x_1'\|\) and \(\|x_2'\|\), with the precise form of the bound on \(|Y'(t)|\) obtained by the same argument as in Part II above. Thus \eqref{GC.III.3} and the bounds on \(|Y'|\), \(\|x_2-c_j\|\), and \(\|x_1-c_{j+1}\|\) continue to hold over a short interval after \(T_j^\vartheta\). Now suppose for the sake of contradiction that \(T_* \neq T_{j+1}^\vartheta\). We will show that this leads to a contradiction, and therefore that the estimates above hold over the entire cycle \([T_j^\vartheta,T_{j+1}^\vartheta]\).

To begin, we first obtain a tighter bound on \(x_2\). Recall that the differential equation for \(x_2\) is \(x_2'=-\Lambda_{\mathrm{cp}}\Phi_2(g)(x_2-x_1)^{3}+e_2(t)\). Since \(j\ge0\), all times in the \(j\)-th computational cycle are at least \(T_0^\vartheta\). By the above, they are therefore at least \(\tau_{\mathcal F}\). Also, \(|Y'(t)|\le1+Y(t)^{3/2}\) gives the required bound on \(Y'\). Hence \ref{FG.1} and \ref{FG.2} of Corollary~\ref{cor:poly-gate-product} are satisfied on \([T_j^\vartheta,T_*]\). In particular, on \(J_1^\vartheta(j)\), the principal gate \(\Phi_2\) satisfies \(\Phi_2(g(t))\le\Gamma_{\rm gate}Y(t)^{-\qwr}\).

Furthermore, since \(Y_M\) contains the term \(\Gamma_Y\Qp(x_2-x_1)\), we have \(\|x_2(t)-x_1(t)\|^3\le C\Gamma_Y^{-3/\psh}Y(t)^{3/\psh}\). Combining the differential equation for \(x_2\) with the bounds on \(\Phi_2(g(t))\) and \(\|x_2(t)-x_1(t)\|^3\), we obtain \(\|x_2'(t)\|\le C\Lambda_{\mathrm{cp}}\Gamma_{\rm gate}\Gamma_Y^{-3/\psh}Y(t)^{-\qwr+3/\psh}+\delta_{\mathrm{pol}}\) on \(J_1^\vartheta(j)\cap[T_j^\vartheta,T_*]\). By the choices of the exponents \(\qwr, \psh\) and the constant \(\Gamma_Y\), \(C\Lambda_{\mathrm{cp}}\Gamma_{\rm gate}\Gamma_Y^{-3/\psh}Y(t)^{-\qwr+3/\psh}\le(\eta-\rho)/(4T_{\rm cyc})\), where \(T_{\rm cyc}\) is an upper bound on the length of \([T_j^\vartheta,T_{j+1}^\vartheta]\). By the choice of (small) \(\delta_{\mathrm{pol}}\), \(T_{\rm cyc}\delta_{\mathrm{pol}}\le(\eta-\rho)/4\). Using \(\|x_2(T_j^\vartheta)-c_j\|\le\rho\), we get \(\|x_2(t)-c_j\|\le(\rho+\eta)/2<\eta\) for \(t\in J_1^\vartheta(j)\cap[T_j^\vartheta,T_*]\). Clearly this improves the bound \(\|x_2(t)-c_j\|\le\eta\).

We now do the same for \eqref{GC.III.3}. First, note that the hypotheses of Propositions~\ref{prop:poly-aux-fM-cycle} and~\ref{prop:poly-cycle-bootstrap} require bounds on gates involving the input and auxiliary magnitudes. We use the common bound \(M:=M_j+\Pi_{\mathrm{aux}}(1+X_j^*+Y_j^*)\), where \(X_j^*:=\max_{t\in[T_j^\vartheta,T_*]}\|x_2(t)\|\) and \(Y_j^*:=\max_{t\in[T_j^\vartheta,T_*]}Y(t)\). Since the bounds supplied by other propositions are often written in terms of pointwise values (e.g., \(Y(t)\) rather than the running maximum of \(Y\) over a given cycle), we must first confirm that pointwise bounds can be turned into bounds in \(M\). \eqref{GC.III.3} gives \(X_j^*\le2\Pi_{\mathrm{cyc}}(M_j)\), and, by the definition of \(Y_M\), \(Y_j^*\le C\Gamma_Y(1+\Pi_{\mathrm{cyc}}(M_j)^{\psh})\). Hence one can find integers \(b,d\ge0\), independent of \(\qwr\), and a constant \(C\), independent of \(\Gamma_Y\), such that \(M^4+M^3\le C\Gamma_Y^bM_j^d\). Here \(b\) includes the powers of \(\Gamma_Y\) in the coefficients of \(\Pi_{\mathrm{cyc}}\), as well as the explicit factor \(\Gamma_Y\) in the bound on \(Y_j^*\). As explained in Part I, these powers can be bounded before \(\qwr\) is chosen. Now, on the first half-cycle, \(\|x_2(t)-c_j\|\le(\rho+\eta)/2<\eta\), and on the second half-cycle, \(\|x_1(t)-c_{j+1}\|\le2\eta\), together with the fact that one cycle changes the tape encoding by at most a fixed multiplicative and additive constant, give respectively \(M_j\le C(1+\|x_2(t)\|)\) for \(t\in J_1^\vartheta(j)\cap[T_j^\vartheta,T_*]\), \(M_j\le C(1+\|x_1(t)\|)\) for \(t\in J_2^\vartheta(j)\cap[T_j^\vartheta,T_*]\). Since \(Y_M\) contains both \(\Gamma_Y\Qp(x_1)\) and \(\Gamma_Y\Qp(x_2)\), it follows throughout \([T_j^\vartheta,T_*]\) that \(M_j^d\le C\Gamma_Y^{-d/\psh}Y(t)^{d/\psh}\). Combining this with \(M^4+M^3\le C\Gamma_Y^bM_j^d\), \(M^4+M^3\le C\Gamma_Y^{b-d/\psh}Y(t)^{d/\psh}\).

By the choice of \(\qwr\) in Part I, we may assume that \(\qwr\) is larger than \(4\) and than \(b\) and \(d/\psh\). Since \(Y(t)\ge\Gamma_Y\), the subsequent choice of \(\Gamma_Y\) can therefore be made so that, in every case, \(3A_{\mathrm{aux}}\Gamma_{\rm gate}M^4Y(t)^{-\qwr}\le1\) and \(A_{\mathrm{pr}}\Gamma_{\rm gate}M^3Y(t)^{-\qwr}\le1\), and \(3\Gamma_{\rm gate}Y(t)^{-\qwr}\le Y(t)^{-4}\),
so that 
\begin{equation}
\begin{aligned}
&3\Gamma_{\rm gate}Y(t)^{-\qwr}\le\frac{1}{A_{\mathrm{aux}}M^4},\\
&3\Gamma_{\rm gate}Y(t)^{-\qwr}\le Y(t)^{-4},\\
&\Gamma_{\rm gate}Y(t)^{-\qwr}\le\frac{1}{A_{\mathrm{pr}}M^3}.
\end{aligned}
\label{GC.III.G}
\end{equation}

Now we verify that the hypotheses of Proposition~\ref{prop:poly-aux-fM-cycle} are satisfied. We use \(x(t)=x_2(t)\) and \(x_*=c_j\). The prescribed input radius is \(\eta\). The hypothesis that \(x(t)\) is close to its desired value is satisfied by \(\|x_2(t)-c_j\|\le(\rho+\eta)/2<\eta\). The hypothesis that \(a\) is close to its reset state is satisfied by the third assumption in \eqref{GC.III.1}, and \(\delta_{\mathrm{pol}}\le\delta_{\mathrm{aux}}\). The derivative condition on \(Y\) is \(|Y'(t)|\le1+Y(t)^{3/2}\), and the required bounds on gates are supplied by \ref{FG.1} and \ref{FG.2} of Corollary~\ref{cor:poly-gate-product} (together with \eqref{GC.III.G}), since \(T_j^\vartheta\ge T_0^\vartheta\ge\tau_{\mathcal F}\). Moreover, since \(\|x_2(t)-c_j\|<\eta<1\), we have \(1+\Pi_{\mathrm{aux}}(1+\|c_j\|)
\le
C\left(
1+\|x_2(t)\|^{\deg\Pi_{\mathrm{aux}}}
\right)
\le
C\bigl(1+\Qp(x_2(t))\bigr)\), where in last inequality we used the choice \(\psh\ge\deg\Pi_{\mathrm{aux}}\). So, by the definition of \(Y_M\) and the choice of \(\Gamma_Y\), \(Y(t)
\ge
\Gamma_{\mathrm{aux}}\left(
1+\Pi_{\mathrm{aux}}(1+\|c_j\|)
\right)\). Therefore the conclusions of Proposition~\ref{prop:poly-aux-fM-cycle} give, for \(t\in(\Joutp)^{(1),\vartheta}(j)\cap[T_j^\vartheta,T_*]\), the estimate \(\|R_{\mathrm{aux}}(x_2(t),a(t))-\psi(c_j)\|\le\bar\chi_{\mathrm{aux}}^{\mathrm{out}}+C_{\mathrm{aux}}\delta_{\mathrm{pol}}\). Since \(\psi(c_j)=c_{j+1}\), the choices \(0<\bar\chi_{\mathrm{aux}}^{\mathrm{out}}<\alpha_{\mathrm{wr}}/20\) and \(C_{\mathrm{aux}}\delta_{\mathrm{pol}}<\alpha_{\mathrm{wr}}/20\), together with \(\|R_{\mathrm{aux}}(x_2(t),a(t))-\psi(c_j)\|\le\bar\chi_{\mathrm{aux}}^{\mathrm{out}}+C_{\mathrm{aux}}\delta_{\mathrm{pol}}\), give
\begin{equation}
\|R_{\mathrm{aux}}(x_2(t),a(t))-c_{j+1}\|
\le
\alpha_{\mathrm{wr}}
\label{GC.III.16}
\end{equation}
on \((\Joutp)^{(1),\vartheta}(j)\cap[T_j^\vartheta,T_*]\).

We next do the same for \(\|x_1(t)-c_{j+1}\|\le2\eta\). Apply \eqref{PR.L3} from Proposition~\ref{prop:poly-cycle-bootstrap} on the interval \([T_j^\vartheta,T_*]\), with \(T(t)=R_{\mathrm{aux}}(x_2(t),a(t))\), \(c=c_j\), \(c^+=c_{j+1}\), \(g_{\mathrm{wr}}(t)=\Phi_1(g(t))\), \(g_{\mathrm{cp}}(t)=\Phi_2(g(t))\), and \(M=M_j+\Pi_{\mathrm{aux}}(1+X_j^*+Y_j^*)\).
\eqref{PR.L3} applies because its hypotheses are satisfied by the following: \eqref{GC.III.16}, with \(\alpha=\alpha_{\mathrm{wr}}\); \ref{FG.1} and \ref{FG.2} of Corollary~\ref{cor:poly-gate-product} (together with \eqref{GC.III.G}), applied to \(\Phi_1\) and \(\Phi_2\); \(\|c_j\|+\|c_{j+1}\|+\sup_{t\in[T_j^\vartheta,T_*]}\|R_{\mathrm{aux}}(x_2(t),a(t))\|\le M\), which follows from \eqref{AUX.S}; and the choice \(2\delta_{\mathrm{pol}}\le\delta_{\mathrm{pr}}\). Since Proposition~\ref{prop:poly-cycle-bootstrap} was invoked with the chosen values \(\rho\) and \(\eta\), \eqref{PR.L3} gives \(\|x_1(t)-c_{j+1}\|\le\eta\) for \(t\in J_2^\vartheta(j)\cap[T_j^\vartheta,T_*]\). Clearly this bound improves on \(\|x_1(t)-c_{j+1}\|\le2\eta\).

We now record a few rough bounds to be used below. On \(t \in J_1^\vartheta(j)\cap [T_j^\vartheta,T_*]\), \(\|x_2(t)-c_j\|\le(\rho+\eta)/2<\eta\) gives \(\|x_2(t)\|\le CM_j\). Also on \(t \in J_1^\vartheta(j)\cap [T_j^\vartheta,T_*]\), \eqref{AUX.mag} (of Proposition~\ref{prop:poly-aux-fM-cycle}), applied with \(x(t)=x_2(t)\) and \(x_*=c_j\), gives \(\|R_{\mathrm{aux}}(x_2(t),a(t))\|\le\Pi_{\mathrm{aux}}(1+\|c_j\|)\le P(M_j)\).

\(x_1\) has the same bound on \(t \in J_1^\vartheta(j)\cap [T_j^\vartheta,T_*]\). To see this, note that \eqref{PR.L1} from Proposition~\ref{prop:poly-cycle-bootstrap}, applied on \( J_1^\vartheta(j)\cap[T_j^\vartheta,T_*], \) together with \(\|R_{\mathrm{aux}}(x_2,a)\|\le P(M_j)\) and \eqref{GC.III.1}, gives
\(\|x_1(t)\|\le P(M_j)\) for \(t\in J_1^\vartheta(j)\cap[T_j^\vartheta,T_*]\). On \(J_2^\vartheta(j)\cap [T_j^\vartheta, T_*]\), \(\|x_1(t)-c_{j+1}\|\le\eta\) gives \(\|x_1(t)\|\le CM_j\). 

As for \(\|x_2\|\), \eqref{PR.L2} from Proposition~\ref{prop:poly-cycle-bootstrap}, applied on the part of \(J_2^\vartheta\) which has been reached, together with \(\|x_1\|\le CM_j\) and the bound on \(x_2\) at \(S_j^\vartheta\), \(\|x_2\|\le CM_j\), gives \(\|x_2(t)\|\le P(M_j)\) for \(t\in J_2^\vartheta(j)\cap[T_j^\vartheta,T_*]\).

Assuming \(\Pi_{\mathrm{cyc}}\) is sufficiently large (this we fix before the beginning of the proof), the bounds on \(\|x_1(t)\|\) and \(\|x_2(t)\|\) on both half-cycles give \(\|x_1(t)\|+\|x_2(t)\|\le\frac14\Pi_{\mathrm{cyc}}(M_j)\) for \(T_j^\vartheta\le t\le T_*\).

It remains to record bounds on \(\|a(t)\|\) and \(\|R_{\rm aux}\|\). The bounds on \(\|x_1(t)\|\) and \(\|x_2(t)\|\) on both half-cycles bound \(X_j^*\) by a polynomial in \(M_j\) (independently, we note, of \(\Pi_{\rm cyc}\)); by the definition of \(Y_M\), they also bound \(Y_j^*\) by a polynomial in \(M_j\) (also independently of \(\Pi_{\rm cyc}\)). Hence \ref{AUX.S} gives a fixed polynomial bound in \(M_j\), and, having chosen \(\Pi_{\rm cyc}\) at the beginning of the proof to dominate this polynomial, we obtain \(\|a(t)\|+\|R_{\mathrm{aux}}(x_2(t),a(t))\|\le\frac14\Pi_{\mathrm{cyc}}(M_j)\) for \(T_j^\vartheta\le t\le T_*\).

Altogether, combining \(\|x_1(t)\|+\|x_2(t)\|\le\Pi_{\mathrm{cyc}}(M_j)/4\) and \(\|a(t)\|+\|R_{\mathrm{aux}}(x_2(t),a(t))\|\le\Pi_{\mathrm{cyc}}(M_j)/4\),
\begin{equation}
\|a(t)\|+\|R_{\mathrm{aux}}(x_2(t),a(t))\|
+\|x_1(t)\|+\|x_2(t)\|
\le
\frac12\Pi_{\mathrm{cyc}}(M_j)
\qquad
(T_j^\vartheta\le t\le T_*).
\label{GC.III.25}
\end{equation}
Clearly this tightens \eqref{GC.III.3}.

It remains to tighten the bound \(|Y'(t)|\le1+Y(t)^{3/2}\). Differentiating \(Y(t)=Y_M(x_1(t),x_2(t))\), we have
\[
Y'(t)
=
\nabla_{x_1}Y_M(x_1(t),x_2(t))\cdot x_1'(t)
+
\nabla_{x_2}Y_M(x_1(t),x_2(t))\cdot x_2'(t).
\]
Thus, as usual, \(|Y'(t)|\le\|\nabla Y_M(x_1(t),x_2(t))\|(\|x_1'\|+\|x_2'\|)\). Now, as usual, the gradient factor includes terms like \(\Gamma_Y\psh|x_{1,i}|^{\psh-1}\). But since \(Y_M(x_1,x_2)\ge \Gamma_Y |x_{1,i}|^{\psh}\), we have \(|x_{1,i}|^{\psh-1}\le \left(\frac{Y_M(x_1,x_2)}{\Gamma_Y}^{1-1/\psh}\right)\), and so \(\Gamma_Y |x_{1,i}|^{\psh-1}\le \Gamma_Y^{1/\psh}Y_M(x_1,x_2)^{1-1/\psh}\). Therefore \(\|\nabla Y_M(x_1(t),x_2(t))\|\le C_Y\Gamma_Y^{1/\psh}Y(t)^{1-1/\psh}\). Now suppose we could show that 
\begin{equation}
\|x_1'(t)\| + \|x_2'(t)\| \le D_0 + \varepsilon \Gamma_Y^{-1/\psh}Y(t)^{1/2+1/\psh},
\label{GC.III.26}
\end{equation}
where \(D_0\) is fixed large enough to dominate the constants with which it appears below, including \(\Gamma_{\rm gate}\), and \(\varepsilon>0\) is fixed small enough in the places it appears below. Then we would have \(|Y'(t)|\le CD_0\Gamma_Y^{1/\psh}Y(t)^{1-1/\psh}+C\varepsilon Y(t)^{3/2}\). Since \(Y(t)\ge \Gamma_Y\), we have \[ \Gamma_Y^{1/\psh}Y(t)^{1-1/\psh} = Y(t)^{3/2}\Gamma_Y^{1/\psh}Y(t)^{-1/2-1/\psh} \le \Gamma_Y^{-1/2}Y(t)^{3/2},
\]
so that \(CD_0\Gamma_Y^{1/\psh}Y(t)^{1-1/\psh}\le CD_0\Gamma_Y^{-1/2}Y(t)^{3/2}\). By the (large) choice of \(\Gamma_Y\) (so that \(C D_0 \Gamma_Y^{-1/2} \le 1/4\)), we obtain \(|Y'(t)|\le\frac14Y(t)^{3/2}+\frac14Y(t)^{3/2}\le\frac12Y(t)^{3/2}\le\frac12+\frac12Y(t)^{3/2}\). Thus we need only prove \eqref{GC.III.26}.

Consider first the differential equation for \(x_2'\). The first term has a factor \(\Phi_2(g)(x_2-x_1)^{3}\). As we've shown above, because \(Y(t) \ge \Gamma_Y \Qp(x_2(t)-x_1(t))\), and since \(\psh\) is even, \(\|x_2-x_1\|^3\le C\Gamma_Y^{-3/\psh}Y(t)^{3/\psh}\). The rough bound in Corollary~\ref{cor:poly-gate-product} gives \(0\le\Phi_2(g(t))\le C_{\mathcal F}\) throughout \([T_j^\vartheta,T_*]\). Recall that to obtain \eqref{GC.III.26}, we want \[
\Phi_2(g)\|x_2-x_1\|^3 \le C\Gamma_Y^{-3/\psh}Y(t)^{3/\psh} \le \varepsilon \Gamma_Y^{-1/\psh}Y(t)^{1/2+1/\psh},
\]
or, equivalently,\(C\Gamma_Y^{-2/\psh}Y(t)^{2/\psh-1/2}\le\varepsilon\). This holds by the choices \(\psh >4\) (in which case the left-hand-side is bounded by \(C\Gamma_Y^{-1/2}\)), and \(C\Gamma_Y^{-1/2}\le\varepsilon\). 

Now consider the differential equation for \(x_1'\). The first term has a factor \(\Phi_1(g)(x_1-R_{\rm aux}(x_2,a))^{3}\). On \((\Joutp)^{(1),\vartheta}(j)\), we have \(\|R_{\rm aux}(x_2,a)-c_{j+1}\| \le \alpha_{\rm wr}\). On \(J_1^\vartheta(j)\) at large, we have \(\|x_2-c_j\|\le \eta \) by \(\|x_2(t)-c_j\|\le(\rho+\eta)/2<\eta\). We know, separately, that the map \(\psi(c_j) = c_{j+1}\) grows polynomially, i.e. that \(\|c_{j+1}\| \le P(1+\|c_j\|)\). Altogether, then, we have \(\|R_{\rm aux}(x_2,a)\|\le P(1+\|x_2\|)\) on \((\Joutp)^{(1),\vartheta}(j)\), and therefore \(\|x_1-R_{\rm aux}(x_2,a)\|^3\le P_{\rm wr}(1+\|x_1\|+\|x_2\|)\) for some polynomial \(P_{\rm wr}\). Write the degree of \(P_{\rm wr}\) as \(d_{\rm wr}\). Now, because \(Y_M\) contains \( \Gamma_Y \Qp(x_1)\) and \(\Gamma_Y \Qp(x_2)\) and so \(1+\|x_1\|+\|x_2\|\le C\Gamma_Y^{-1/\psh}Y(t)^{1/\psh}\), then, altogether, we have \(P_{\rm wr}(1+\|x_1\|+\|x_2\|)\le C(1+\Gamma_Y^{-d_{\rm wr}/\psh}Y(t)^{d_{\rm wr}/\psh})\). By the choice of (large) \(\psh\), \(d_{\rm wr}\le\psh/2+1\). Then \(\Gamma_Y^{-d_{\rm wr}/\psh}Y(t)^{d_{\rm wr}/\psh}\le\varepsilon\Gamma_Y^{-1/\psh}Y(t)^{1/2+1/\psh}\) by the choice of \(\Gamma_Y\). Therefore on \((\Joutp)^{(1),\vartheta}(j)\), \(\Phi_1(g)\|x_1-R_{\rm aux}(x_2,a)\|^3\le D_0+\varepsilon\Gamma_Y^{-1/\psh}Y(t)^{1/2+1/\psh}\), where \(D_0\) has absorbed the constant term. 

Now consider \([T_j^\vartheta,T_*]\setminus (\Joutp)^{(1),\vartheta}(j)\). Then the gate \(\Phi_1\) is off: \(\Phi_1(g(t))\le \Gamma_{\rm gate} Y(t)^{-\qwr}\). Consider \(\|x_1-R_{\rm aux}(x_2,a)\|^3\le C\|x_1\|^3+C\|R_{\rm aux}(x_2,a)\|^3\). The first term is controlled with exactly the same argument as in the \(x_2\) case: \(\Gamma_{\rm gate}Y^{-\qwr}\|x_1\|^3\le\varepsilon\Gamma_Y^{-1/\psh}Y^{1/2+1/\psh}\), by the choice of (large) \(\Gamma_Y\) (so that \( C \Gamma_{\rm gate} \Gamma_Y^{-1/2-\qwr}\le \varepsilon\)). As for the second term, consider first \(J_1^\vartheta \cap [T_j^\vartheta,T_*]\setminus (\Joutp)^{(1),\vartheta}(j)\). On this interval, \(x_2\) remains close to \(c_j\) and therefore by \eqref{AUX.mag} of Proposition~\ref{prop:poly-aux-fM-cycle}, \(\|R_{\rm aux}(x_2,a)\|\le P(1+\|c_j\|)\). Since \(x_2\) is within a fixed distance of \(c_j\), \(\|R_{\rm aux}(x_2,a)\|^3\le P_R(1+\|x_2\|)\), for some polynomial \(P_R\) (where we've also taken the cube of both sides). Denote the degree of \(P_R\) by \(d_R\). Now since \(Y \ge \Gamma_Y \Qp(x_2)\), \(P_R(1+\|x_2\|) \le C \Gamma_Y^{-d_R/\psh}Y^{d_R/\psh}\), and so \(\Gamma_{\rm gate}Y^{-\qwr}\|R_{\rm aux}(x_2,a)\|^3\le C\Gamma_{\rm gate}\Gamma_Y^{-d_R/\psh}Y^{-\qwr+d_R/\psh}\) which we want to be bounded by \(\varepsilon\Gamma_Y^{-1/\psh}Y(t)^{1/2+1/\psh}\). Rearranging, this is satisfied if \(C\Gamma_{\rm gate}\Gamma_Y^{(1-d_R)/\psh}Y^{-\qwr+(d_R-1)/\psh-1/2}\le\varepsilon\). The exponent of \(Y\) is made negative by the choice of (large) \(\qwr\), i.e. \(-\qwr+(d_R-1)/\psh-1/2<0\). The resulting expression is at most \(C\Gamma_{\rm gate}\Gamma_Y^{-\qwr-1/2}\), which is at most \(\varepsilon\) by the choice of \(\Gamma_Y\).

Now consider, finally, \(J_2^\vartheta \cap [T_j^\vartheta,T_*]\setminus (\Joutp)^{(1),\vartheta}(j)\). On the second half-cycle, set \(M_2(t):=1+\max_{\tau\in[S_j^\vartheta,t]}\|x_2(\tau)\|\). The bounds \(\|x_2(\tau)\|\le P(M_j)\) and \(M_j\le C(1+\|x_1(t)\|)\) give \(\Pi_{\mathrm{aux}}(M_2(t))\le P(1+\|x_1(t)\|)\). Writing \(D\) for the degree of this polynomial and using \(Y(t)\ge\Gamma_Y(1+\Qp(x_1(t)))\), we obtain \(\Pi_{\mathrm{aux}}(M_2(t))\le C\Gamma_Y^{-D/\psh}Y(t)^{D/\psh}\le Y(t)^{\qwr}\), by the choices \(\qwr\ge D/\psh\) and \(\Gamma_Y\) large enough. Thus \eqref{AUX.2off0} holds, and \eqref{AUX.2off} of Proposition~\ref{prop:poly-aux-fM-cycle} gives \[
\Phi_1(g(t)) \|R_{\rm aux}(x_2(t),a(t))\|^3 \le \Gamma_{\rm gate}Y(t)^{-\qwr}\|R_{\rm aux}(x_2(t),a(t))\|^3 \le \Gamma_{\rm gate} \le D_0
\]
where \(D_0\) was chosen larger than the constant \(\Gamma_{\rm gate}\) from Corollary~\ref{cor:poly-gate-product}. Therefore \[
C\Phi_1\|x_1\|^3 + C\Phi_1\|R_{\rm aux}\|^3 \le \varepsilon\Gamma_Y^{-1/\psh}Y^{1/2+1/\psh} + D_0.
\]

Putting all the above cases together, we finally obtain \(\|x_1'(t)\|+\|x_2'(t)\|\le D_0+\varepsilon\Gamma_Y^{-1/\psh}Y^{1/2+1/\psh}\). Then, as desired, we have \(|Y'(t)|\le\frac12+\frac12Y(t)^{3/2}\). This tightens the estimate \(|Y'(t)|\le1+Y(t)^{3/2}\).

We have now tightened each of the inequalities used to define the time \(T_*\): \eqref{GC.III.25} tightens \eqref{GC.III.3}, \(|Y'|\le\frac12+\frac12Y^{3/2}\) tightens \(|Y'|\le1+Y^{3/2}\), and \(\|x_2-c_j\|\le(\rho+\eta)/2<\eta\) and \(\|x_1-c_{j+1}\|\le\eta<2\eta\) tighten the two bounds on the distances from the ideal configurations. \(\|x_2(t)-c_j\|\le\eta\) and \(\|x_1(t)-c_{j+1}\|\le2\eta\) are only required on the given subintervals, and therefore if \(T_*\) lies before one of these subintervals, the corresponding condition doesn't apply. If \(T_*\) lies at the very beginning of one of these subintervals, the estimates already proved before that point yield the necessary conditions (by all the arguments given in the proofs above) for the subsequent estimates to hold on the upcoming subinterval. Away from the endpoints of these subintervals, continuity (and the above strengthening of these four inequalities) mandates that these four inequalities hold for at least some time beyond \(T_*\). Therefore \(T_*\) cannot be the supremum of times defined by these four inequalities. We have a contradiction, and therefore \(T_*\) cannot be strictly smaller than \(T_{j+1}^{\vartheta}\). Thus \(T_*=T_{j+1}^{\vartheta}\). All estimates above therefore hold on the whole \(j\)-th cycle.

\medskip
\noindent\textbf{IV. Induction.}
We now complete the induction. Now that \(T_*=T_{j+1}^{\vartheta}\), the hypotheses of Proposition~\ref{prop:poly-cycle-bootstrap} hold on the whole \(j\)-th cycle, with the same \(M=M_j+\Pi_{\mathrm{aux}}(1+X_j^*+Y_j^*)\) as in Part III: the initial principal register estimates are \eqref{GC.III.1}, the estimate on the target is \eqref{GC.III.16}, the bound on \(x_1,x_2,a\), and \(R_{\mathrm{aux}}(x_2,a)\) follows from \eqref{GC.III.25}, the bounds on \(\Phi_1\) and \(\Phi_2\) come from \ref{FG.1} and \ref{FG.2} of Corollary~\ref{cor:poly-gate-product} (together with \eqref{GC.III.G}), and \(2\delta_{\mathrm{pol}}\le\delta_{\mathrm{pr}}\). Applying Proposition~\ref{prop:poly-cycle-bootstrap} on the full cycle gives \(\max_{t\in J_1^\vartheta(j)}\|x_2(t)-c_j\|\le\eta\), and \(\max_{t\in J_2^\vartheta(j)}\|x_1(t)-c_{j+1}\|\le\eta\). The same proposition gives \(\|x_1(T_{j+1}^\vartheta)-c_{j+1}\|\le\rho\) and \(\|x_2(T_{j+1}^\vartheta)-c_{j+1}\|\le\rho\).

The reset conclusion of Proposition~\ref{prop:poly-aux-fM-cycle}, applied with \(x(t)=x_2(t)\) and \(x_*=c_j\), is available to us; Proposition~\ref{prop:poly-aux-fM-cycle} was invoked with the chosen input radius \(\eta\), and \(\|x_2(t)-c_j\|\le\eta\) for \(t\in J_1^\vartheta(j)\), so altogether we have \(\|a(S_j^\vartheta)-a_*\|\le\bar\chi_{\mathrm{aux}}^{\mathrm{rst}}+C_{\mathrm{aux}}\delta_{\mathrm{pol}}\). On the second half, the same proposition gives
\[
\|a'(t)\| \le C_{\mathrm{aux}} \left(
\Pi_{\mathrm{aux}}(M_{2,j}(t))Y(t)^{-1}
+
\delta_{\mathrm{pol}}
\right),
\qquad
S_j^\vartheta\le t\le T_{j+1}^\vartheta,
\]
where, in the present application, \(M_{2,j}(t):=1+\max_{\tau\in[S_j^\vartheta,t]}\|x_2(\tau)\|\). As shown in Part III when bounding \(\Pi_{\mathrm{aux}}(M_2(t))\), \(M_{2,j}(t)\le P_2(1+\|x_1(t)\|)\) for \(t\in J_2^\vartheta(j)\). Since \(Y_M\) contains the term \(\Gamma_Y\Qp(x_1)\), every polynomial in \(1+\|x_1(t)\|\) is controlled by a power of \(Y(t)\). Thus, for some integer \(d\) and constant \(C\), \(\Pi_{\mathrm{aux}}(M_{2,j}(t))\le C\Gamma_Y^{-d/\psh}Y(t)^{d/\psh}\) for \(t\in J_2^\vartheta(j)\). Now since \(Y(t)\ge \Gamma_Y\), and by the choices \(\psh > d\) and \(C\Gamma_Y^{-1}\bigl(T_{j+1}^\vartheta-S_j^\vartheta\bigr) \le \frac{1}{10C_{\mathrm{aux}}}r_{\mathrm{in}}\),
\[
\int_{S_j^\vartheta}^{T_{j+1}^\vartheta}
\Pi_{\mathrm{aux}}(M_{2,j}(t))Y(t)^{-1}\,dt
\le
\int_{S_j^\vartheta}^{T_{j+1}^\vartheta}
C\Gamma_Y^{-d/\psh}Y(t)^{d/\psh-1}\,dt
\le
\int_{S_j^\vartheta}^{T_{j+1}^\vartheta}
C\Gamma_Y^{-1}\,dt
\le
\frac{1}{10C_{\mathrm{aux}}}r_{\mathrm{in}}.
\]
Also by the choice of (small) \(\delta_{\mathrm{pol}}\), \(C_{\mathrm{aux}}\delta_{\mathrm{pol}}(T_{j+1}^\vartheta-S_j^\vartheta)\le r_{\mathrm{in}}/10\). Integrating \eqref{AUX.tail} from \(S_j^\vartheta\) to \(T_{j+1}^\vartheta\), and using \(\int_{S_j^\vartheta}^{T_{j+1}^\vartheta}\Pi_{\mathrm{aux}}(M_{2,j}(t))Y(t)^{-1}\,dt\le r_{\mathrm{in}}/(10C_{\mathrm{aux}})\) and \(C_{\mathrm{aux}}\delta_{\mathrm{pol}}(T_{j+1}^\vartheta-S_j^\vartheta)\le r_{\mathrm{in}}/10\), gives \(\|a(T_{j+1}^\vartheta)-a(S_j^\vartheta)\|\le r_{\mathrm{in}}/5\). Then combining \(\|a(S_j^\vartheta)-a_*\|\le\bar\chi_{\mathrm{aux}}^{\mathrm{rst}}+C_{\mathrm{aux}}\delta_{\mathrm{pol}}\) and \(\|a(T_{j+1}^\vartheta)-a(S_j^\vartheta)\|\le r_{\mathrm{in}}/5\), we obtain \(\|a(T_{j+1}^\vartheta)-a_*\|\le\bar\chi_{\mathrm{aux}}^{\mathrm{rst}}+C_{\mathrm{aux}}\delta_{\mathrm{pol}}+r_{\mathrm{in}}/5\). By \(0<\bar\chi_{\mathrm{aux}}^{\mathrm{rst}}<r_{\mathrm{in}}/10\) and \(C_{\mathrm{aux}}\delta_{\mathrm{pol}}<r_{\mathrm{in}}/20\), the right-hand side \(\bar\chi_{\mathrm{aux}}^{\mathrm{rst}}+C_{\mathrm{aux}}\delta_{\mathrm{pol}}+r_{\mathrm{in}}/5\) is strictly smaller than \(r_{\mathrm{in}}\). Hence \(\|a(T_{j+1}^\vartheta)-a_*\|\le r_{\mathrm{in}}\). The bounds on \(x_1(T_{j+1}^\vartheta)\), \(x_2(T_{j+1}^\vartheta)\), and \(a(T_{j+1}^\vartheta)\) are precisely the induction hypotheses \eqref{GC.III.1} with \(j\) replaced by \(j+1\). Thus the induction over computational cycles is complete.

\medskip
\noindent\textbf{V. Global existence.}
Let \([0,T_{\max})\) be the maximal interval to which the local solution extends. We prove that \(T_{\max}=+\infty\).

First observe that the statements proved above apply to every completed cycle whose endpoint lies in \([0,T_{\max})\). Thus, for each such cycle \(j\), \(\max_{t\in J_1^\vartheta(j)}\|x_2(t)-c_j\|\le\eta\) and \(\max_{t\in J_2^\vartheta(j)}\|x_1(t)-c_{j+1}\|\le\eta\), and \(\|x_1(T_{j+1}^\vartheta)-c_{j+1}\|\le\rho\), \(\|x_2(T_{j+1}^\vartheta)-c_{j+1}\|\le\rho\), and \(\|a(T_{j+1}^\vartheta)-a_*\|\le r_{\mathrm{in}}\).

The preceding proofs also provide a coarse bound on every completed cycle: by \eqref{GC.III.25}, \(x_1,x_2\), and \(a\) are bounded over the \(j\)-th cycle by a polynomial in \( M_j:=1+\|c_j\|+\|c_{j+1}\|. \) \(Y(t)\), since it is a polynomial in \(x_1,x_2\), is also bounded by a polynomial in \(M_j\). Meanwhile, the clock variables are bounded by their annulus (\ref{W0.1} of Proposition~\ref{prop:poly-clock-windows}), and \eqref{FG.0} of Corollary~\ref{cor:poly-gate-product} bounds \(\|g(t)\|\) in terms of \(1+\max_{0\le s\le t}Y(s)\). Hence there exists a polynomial \(\Pi_{\mathrm{grow}}\) such that for every completed cycle \(j\),
\begin{equation}
\max_{t\in[T_j^\vartheta,T_{j+1}^\vartheta]}
\|Z(t)\|
\le
\Pi_{\mathrm{grow}}
\left(
1+
\max_{0\le k\le j+1}\|c_k\|
\right).
\label{GC.V.3}
\end{equation}

It's easy to see that the same sort of bound holds during the pre-start interval: all of the estimates given in Part II apply on every truncated interval \([0,T]\) with \(T<T_0^\vartheta\). Hence there is a polynomial \(\Pi_{\mathrm{pre,grow}}\) such that \(\max_{0\le t\le T}\|Z(t)\|\le\Pi_{\mathrm{pre,grow}}(1+\|x_0\|)\) for \(0\le T<T_0^\vartheta\).

Similarly, if the final computational cycle (before the solution \(Z\) ceases to exist) is only partially contained in \([0,T_{\max})\), the bounds on \(x_1,x_2\), and \(a\) in Part III apply on each truncated subinterval of that cycle. More precisely, if \( T_j^\vartheta<T<T_{j+1}^\vartheta \) and \(T<T_{\max}\), repeat the bootstrap in Part III on \([T_j^\vartheta,T]\), keeping the same half-cycle and gate intervals, restricted to \([T_j^\vartheta,T]\). Together with \eqref{FG.0} for \(g\) and the fact that \(\omega\) remains within an annulus, this gives
\begin{equation}
\max_{t\in[T_j^\vartheta,T]}
\|Z(t)\|
\le
\Pi_{\mathrm{grow}}
\left(
1+\max_{0\le k\le j+1}\|c_k\|
\right).
\label{GC.V.5}
\end{equation}

Now suppose for the sake of contradiction that \(T_{\max}<+\infty.\) Since the clock satisfies \( \frac12\le \vartheta'(t)\le \frac32,\) only finitely many full computational cycles can occur before \(T_{\max}\). If the solution does not reach \(T_0^\vartheta\) before \(T_{\max}\), then \(\max_{0\le t\le T}\|Z(t)\|\le\Pi_{\mathrm{pre,grow}}(1+\|x_0\|)\) gives \(\sup_{0\le t<T_{\max}}\|Z(t)\|<\infty\). Otherwise, only finitely many completed cycles occur before \(T_{\max}\), and \eqref{GC.V.3} bounds \(Z(t)\) on all of them. On the final incomplete cycle, \eqref{GC.V.5} gives the corresponding bound on each truncated subinterval. Hence in all cases \(\sup_{0\le t<T_{\max}}\|Z(t)\|<\infty\).

But since \(\mathcal P_M\) is a polynomial, it's bounded on bounded subsets of
\(\mathbb R^N\); and since
\(
\|E\|_\infty\le\delta_{\mathrm{pol}},
\)
the equation
\(
Z'=\mathcal P_M(Z)+E(t)
\)
implies that \(Z'\) is bounded on \([0,T_{\max})\). Therefore \(Z(t)\) has a
finite limit as \(t\) approaches \(T_{\max}\). Starting the system from this finite limit, the solution must extend at least a little way past \(T_{\max}\). This is a contradiction –– thus it must be the case that \(T_{\max}=+\infty\). Together with the bounds on \(x_1,x_2\), and \(a\) proved in Part IV, this completes the proof.
\end{proof}

\section{Robust reaction-diffusion simulation of \(M\)}
We now take the robust polynomial ODE simulation of the Turing machine \(M\), given by Proposition~\ref{prop:poly-growth-closure}, and turn it into a reaction-diffusion system which robustly simulates \(M\). The construction has three main steps. 

First, note that the state space of the polynomial ODE simulator from Proposition~\ref{prop:poly-growth-closure} is unbounded: the principal registers $x_1$ and $x_2$, for instance, can take arbitrarily large values as the Turing machine tape grows in length. However, in a reaction diffusion system we would like the concentration variables to remain bounded and positive. We therefore compactify the state \(Z\in\mathbb R^N\) by representing it as a point \(X=(s,z)=(1,Z)/\sqrt{1+\|Z\|_2^2}\) on the upper hemisphere of the unit hypersphere (e.g., large values of \(\|Z\|_2\) are represented by points close to the equator \(s=0\) –– the original state may be recovered by projection, \(Z=z/s\)). We then construct polynomial equations for motion on the hypersphere which reproduce the original computation, with only its speed changed. These equations have extra terms which dampen perturbations away from the sphere, and drive the solution back toward the sphere's surface. This yields a polynomial ODE simulation whose variables can be interpreted as bounded concentrations.

Second, we cast this compactified system of polynomial ODEs as the reaction part of a reaction-diffusion system. If the concentrations are initially spatially constant, the diffusion part of the PDEs leaves them unchanged, and they follow the compactified ODEs. A perturbed initial condition, however, will naturally not be spatially constant. Since diffusion counteracts these spatial variations (while the reaction terms can amplify them), we show that by making the reaction sufficiently slow compared to diffusion, the spatial variations can be forced to decay. 

Third, we must show that, as diffusion makes the concentrations more uniform, they continue to carry out the simulation accurately. To do so, we study their spatial mean, and show that this mean, when decoded, carries out the desired computation. One subtle issue here is that when the simulated Turing machine's tape grows large, the corresponding point on the sphere lies close to the equator $s=0$, where a small error in the concentration can become a large error after decoding by projection. Thus, it is not enough to show that the spatial variation decays; it must decay quickly enough to compensate for the increasing sensitivity of the decoding. Again by making the reaction sufficiently slow, and assuming sufficiently small initial perturbations, we ensure that the error in the decoded ODE stays within the bounds tolerated by the robust simulator of Proposition~\ref{prop:poly-growth-closure}, for arbitrarily many computational cycles. We also show that this slowing of the computation still allows every step of $M$ to be simulated. Finally, we specify how a configuration of $M$ is encoded in the initial concentrations and recovered from their spatial averages (both in linear time).

\subsection{Compactification of the vector field \(\mathcal P_M\)}

Fix, for the moment, desired simulation accuracies $0<\rho_{\rm pol} < \eta_{\mathrm{pol}}<1/4$, and let \(\mathcal P_M:\R^N\to\R^N,\) \(N,\) \(\delta_{\mathrm{pol}}>0\) be the vector field, vector field dimension, and maximum forcing magnitude supplied by Proposition~\ref{prop:poly-growth-closure} with $\rho = \rho_{\rm pol}$ and $\eta = \eta_{\mathrm{pol}}$. In the present section we use only that $\mathcal P_M$ is an autonomous polynomial vector field; the robustness conclusions of Proposition~\ref{prop:poly-growth-closure} will enter after the reaction-diffusion system has been constructed.

The state space $\R^N$ of the simulator is unbounded –– the encoding of the tape variables given in Eq.~\ref{encoding} allow for certain simulation variables, such as \(x_1, x_2\), to take arbitrarily large values –– whereas the reaction-diffusion construction below requires a bounded state space (in particular, the ``concentration'' variables must remain in a fixed bounded subset of the positive orthant). We therefore must compactify the state $Z\in\R^N$ –– a simple way to do so is by projecting onto the hypersphere. 
\(\mathbb S^N:=\{X\in\R^{N+1}:\|X\|=1\},\) \(\mathbb S_+^N:=\{(s,z)\in\mathbb S^N:s>0\}.\)

Every $Z\in\R^N$ is represented by the point \(\frac{(1,Z)}{\sqrt{1+\|Z\|^2}}\in\mathbb S_+^N,\) and is recovered on the chart $s>0$ by the projective map \(\Pi(s,z):=\frac{z}{s}.\)
Large values of $\|Z\|$ are represented by points with small $s$, close to the equator $s=0$. 

Throughout this section, unless otherwise labeled, every norm and inner product is Euclidean. Because Proposition~\ref{prop:poly-growth-closure} is stated using the infinity norm, when we invoke Proposition~\ref{prop:poly-growth-closure} below we will lower the relevant perturbation radius by a constant relating the two norms.

\subsubsection{Projection onto the hypersphere}
Our first task is to construct a polynomial vector field on \(\mathbb{R}^{N+1}\) whose trajectories, after being projected back off of the hypersphere onto \(\mathbb{R}^{N}\), follow the trajectories of $\mathcal P_M$. Constructing this vector field involves two steps: first, homogenizing the polynomial vector field \(\mathcal P_M\); and second, removing \(\mathcal P_M\)'s radial component, so that the resulting field is tangent to every centered sphere. 

Choose an integer \(D\ge \max\{1,\deg \mathcal P_M\},\) where $\deg \mathcal P_M$ denotes the maximum of the degrees of its components. Write points in $\R^{N+1}$ as \(X=(s,z),\) \(s\in\R,\) \(z\in\R^N.\)

Let $\mathcal P_M^{\mathrm h}:\R^{N+1}\to\R^N$ be the degree-$D$ homogenization of $\mathcal P_M$. Thus, if \((\mathcal P_M)_i(Z) = \sum_{|\beta|\le D}c_{i,\beta}Z^\beta,\) then \((\mathcal P_M^{\mathrm h})_i(s,z) := \sum_{|\beta|\le D}c_{i,\beta}z^\beta s^{D-|\beta|}.\)
Equivalently, whenever $s\ne0$, \(\mathcal P_M^{\mathrm h}(s,z) = s^D\mathcal P_M\!\left(\frac{z}{s}\right).\)

Now define the (scalar) polynomial \(\mathcal A_M(s,z) := \left\langle z,\mathcal P_M^{\mathrm h}(s,z)\right\rangle,\) and define the polynomial vector field $\mathcal W_M:\R^{N+1}\to\R^{N+1}$ by
\[
\mathcal W_M(s,z)
:=
\left(
-s\mathcal A_M(s,z),
\bigl(s^2+\|z\|^2\bigr)\mathcal P_M^{\mathrm h}(s,z)-z\mathcal A_M(s,z)
\right).
\]
The first component of $\mathcal W_M$ is scalar and the second lies in $\R^N$. Since $\mathcal P_M^{\mathrm h}$ is homogeneous of degree $D$, the field $\mathcal W_M$ is homogeneous of degree $D+2$.

The following lemma records three algebraic identities needed by this construction. First, that $\mathcal W_M$ is orthogonal to the radial direction $X$, and hence is tangent to every centered sphere; second, that applying the derivative of the projective map $\Pi$ to $\mathcal W_M$ recovers the original vector field $\mathcal P_M$, multiplied only by a scalar factor; finally, that the radial direction itself lies in the kernel of $D\Pi$ (this last identity will allow us to add radial attraction to the encoded vector field without changing the decoded dynamics). 

\begin{lemma}[Tangency and projection of \(\mathcal W_M\)]
\label{lem:rd-projective-field}
For every $X=(s,z)\in\R^{N+1}$,
\begin{equation}
X\cdot\mathcal W_M(X)=0.
\label{eq:rd-W-tangent}
\end{equation}
Consequently, $\mathcal W_M$ is tangent to every centered sphere $\{\|X\| = \text{constant} \}\subset \R^{N+1}$.

On the chart \(s >0\), define the projection \(\Pi(s,z) := \frac{z}{s}.\)
Then for every $X=(s,z)$ with \(s>0\),
\begin{equation}
D\Pi_X[\mathcal W_M(X)]
=
\|X\|^2s^{D-1}\mathcal P_M(\Pi(X)).
\label{eq:rd-W-projective}
\end{equation}
Moreover,
\begin{equation}
D\Pi_X[X]=0.
\label{eq:rd-Pi-radial-kernel}
\end{equation}

\end{lemma}

\begin{proof}
By the definition of $\mathcal A_M$,
\begin{align*}
X\cdot\mathcal W_M(X)
&=
-s^2\mathcal A_M
+
\left\langle z,
\bigl(s^2+\|z\|^2\bigr)\mathcal P_M^{\mathrm h}-z\mathcal A_M
\right\rangle \\
&=
-s^2\mathcal A_M
+
\bigl(s^2+\|z\|^2\bigr)\mathcal A_M
-
\|z\|^2\mathcal A_M \\
&=0.
\end{align*}
This proves \eqref{eq:rd-W-tangent}.

For a tangent vector $(\xi,\zeta)\in\R\times\R^N$, the derivative of $\Pi$ is
\begin{equation}
D\Pi_{(s,z)}(\xi,\zeta)
=
\frac{s\zeta-z\xi}{s^2}.
\label{eq:rd-Pi-derivative}
\end{equation}

Applying this identity to $\mathcal W_M$ gives
\begin{align*}
D\Pi_X[\mathcal W_M(X)]
&=
\frac{s\left(\bigl(s^2+\|z\|^2\bigr)\mathcal P_M^{\mathrm h}-z\mathcal A_M\right)
-z(-s\mathcal A_M)}{s^2} \\
&=
\frac{s\bigl(s^2+\|z\|^2\bigr)\mathcal P_M^{\mathrm h}}{s^2} \\
&=
\bigl(s^2+\|z\|^2\bigr)s^{D-1}
\mathcal P_M\!\left(\frac{z}{s}\right) \\
&=
\|X\|^2s^{D-1}\mathcal P_M(\Pi(X)).
\end{align*}
This proves \eqref{eq:rd-W-projective}.

Finally, applying \eqref{eq:rd-Pi-derivative} to the radial vector $X=(s,z)$ gives \(D\Pi_X[X] = \frac{sz-zs}{s^2} =0,\) which proves \eqref{eq:rd-Pi-radial-kernel}.
\end{proof}

\subsubsection{Adding radial attraction}

Since the vector field \(\mathcal W_M\) is tangent to every centered sphere, any trajectory initialized on $\mathbb S^N$ will remain on $\mathbb S^N$. However, in the interest of robustness to noise, we would like to add a mechanism which returns slightly perturbed trajectories to $\mathbb S^N$. This will take the form of a polynomial term, added to the vector field, which points toward $\mathbb S^N$; by \eqref{eq:rd-Pi-radial-kernel}, since this term is purely radial, it won't affect the projective decoding. 

Fix \(\alpha>0,\) \(\kappa>0.\)
\(\kappa\) will be used to control the radial attraction –– later, when we formulate the reaction-diffusion equations, \(\alpha\) will be used to control the balance of reaction and diffusion.

Define another polynomial vector field on $\R^{N+1}$, \(G_{\alpha,\kappa}(X) := \alpha\mathcal W_M(X) - \kappa\bigl(\|X\|^2-1\bigr)X.\)
The next lemma shows that the first term of $G_{\alpha,\kappa}$ (the tangential part) produces the original polynomial ODE simulator of \(M\), after a reparameterization of time; and that the second term (the radial part) drives \(\|X\|\) toward 1. The result is that the unit sphere is invariant under the flow of \(G\), and that on that sphere the decoded trajectory is exactly a trajectory of \(\mathcal P_M\), with only its speed changed. 

\begin{lemma}[Radially stabilized compactification]
\label{lem:rd-radial-compactification}
Let $X(t)=(s(t),z(t))$ solve \(X'=G_{\alpha,\kappa}(X)\) on an interval on which $s(t)>0$, and set \(Z(t):=\Pi(X(t))=\frac{z(t)}{s(t)}.\)
Then \(Z'(t) = \alpha\|X(t)\|^2s(t)^{D-1}\mathcal P_M(Z(t)).\)
Furthermore, if $\|X(0)\|=1$, then $\|X(t)\|=1$ throughout the interval of existence.

Consequently, after the time change \(\frac{d\tau}{dt} = \alpha s(t)^{D-1},\) the decoded trajectory satisfies \(\frac{dZ}{d\tau} = \mathcal P_M(Z).\)
\end{lemma}

\begin{proof}
By Lemma~\ref{lem:rd-projective-field},
\begin{align*}
Z'
&=
D\Pi_X[G_{\alpha,\kappa}(X)] \\
&=
\alpha D\Pi_X[\mathcal W_M(X)]
-
\kappa\bigl(\|X\|^2-1\bigr)D\Pi_X[X] \\
&=
\alpha\|X\|^2s^{D-1}\mathcal P_M(Z).
\end{align*}
This proves \(Z'=\alpha\|X\|^2s^{D-1}\mathcal P_M(Z)\).

Using \eqref{eq:rd-W-tangent},
\begin{align*}
\frac{d}{dt}\|X\|^2
&=
2X\cdot G_{\alpha,\kappa}(X) \\
&=
2\alpha X\cdot\mathcal W_M(X)
-
2\kappa\bigl(\|X\|^2-1\bigr)\|X\|^2 \\
&=
-2\kappa\bigl(\|X\|^2-1\bigr)\|X\|^2.
\end{align*}
Thus the unit sphere is invariant: if \(\| X(0)\| = 1\), then \(\| X(t)\| = 1\) as long as the solution exists.

When $\|X\|=1$, \(Z'=\alpha\|X\|^2s^{D-1}\mathcal P_M(Z)\) becomes \(Z' = \alpha s^{D-1}\mathcal P_M(Z).\)
Since $s>0$, the time change \(d\tau/dt=\alpha s(t)^{D-1}\) is strictly increasing. Dividing the last equation by $d\tau/dt$ gives \(dZ/d\tau=\mathcal P_M(Z)\).
\end{proof}

\subsubsection{Shifting the sphere into the positive orthant}
The compactified vector field \(G\) now evolves on the unit sphere, but because its coordinates can take negative values, they can't yet be interpreted as concentrations (as we would like, in a reaction-diffusion system). We therefore apply an affine shift and rescaling which places the entire unit sphere (and therefore \(G\)) strictly inside the positive orthant of \(\mathbb{R}^{N+1}\) (an affine change of variables preserves polynomiality, so the transformed vector field remains polynomial). 

Choose constants \(\beta_{\mathrm{rd}}>\rho_{\mathrm{rd}}>0,\) \(b_{\mathrm{rd}} := \beta_{\mathrm{rd}}(1,\ldots,1) \in\R^{N+1}.\)
We will often take \(\beta_{\mathrm{rd}}=2,\) \(\rho_{\mathrm{rd}}=1.\)
Define the physical concentration variable \(r := b_{\mathrm{rd}}+\rho_{\mathrm{rd}}X\) and the shifted sphere
\[
\mathcal S_{\mathrm{rd}}
:=
b_{\mathrm{rd}}+\rho_{\mathrm{rd}}\mathbb S^N
=
\left\{r\in\R^{N+1}:\|r-b_{\mathrm{rd}}\|=\rho_{\mathrm{rd}}\right\}.
\]

Define the polynomial vector field in the concentration coordinates by
\begin{equation}
F_{\alpha,\kappa}(r)
:=
\rho_{\mathrm{rd}}
G_{\alpha,\kappa}\!\left(
\frac{r-b_{\mathrm{rd}}}{\rho_{\mathrm{rd}}}
\right).
\label{eq:rd-F-def}
\end{equation}
Because $\rho_{\mathrm{rd}}>0$ is fixed and $(r-b_{\mathrm{rd}})/\rho_{\mathrm{rd}}$ is affine in $r$, the field $F_{\alpha,\kappa}$ is polynomial.

The final lemma of this section records that, after the affine change of variables above, compactified trajectories remain on the shifted sphere and every coordinate of the shifted sphere lies in one fixed positive interval. The eventual reaction-diffusion system will be constructed using this bounded positive invariant set.

\begin{lemma}[Positive shifted sphere]
\label{lem:rd-positive-shifted-sphere}
The shifted sphere $\mathcal S_{\mathrm{rd}}$ is invariant under $F_{\alpha,\kappa}$: if \(r:I\to\R^{N+1}\) solves \(r'=F_{\alpha,\kappa}(r)\) and $r(0)\in\mathcal S_{\mathrm{rd}}$, then \(r(t)\in\mathcal S_{\mathrm{rd}} \quad (t\in I).\)

Write \(X(t):=\frac{r(t)-b_{\mathrm{rd}}}{\rho_{\mathrm{rd}}} =(s(t),z(t)).\)
On every subinterval of $I$ on which $s(t)>0$, the decoded state \(Z(t):=\frac{z(t)}{s(t)}\) satisfies \(Z'(t) = \alpha s(t)^{D-1}\mathcal P_M(Z(t)).\)
Consequently, under the time change \(\frac{d\tau}{dt} = \alpha s(t)^{D-1},\) one has \(\frac{dZ}{d\tau} = \mathcal P_M(Z).\)

Moreover, \(\mathcal S_{\mathrm{rd}} \subset [\beta_{\mathrm{rd}}-\rho_{\mathrm{rd}}, \beta_{\mathrm{rd}}+\rho_{\mathrm{rd}}]^{N+1}.\)
In particular, if $\beta_{\mathrm{rd}}>\rho_{\mathrm{rd}}$, then \(\mathcal S_{\mathrm{rd}} \subset (0,\infty)^{N+1}.\)
\end{lemma}

\begin{proof}
Since \(r(t)=b_{\mathrm{rd}}+\rho_{\mathrm{rd}}X(t),\) we have \(r'(t)=\rho_{\mathrm{rd}}X'(t).\)
On the other hand, by the definition of $F_{\alpha,\kappa}$, \(r'(t) = F_{\alpha,\kappa}(r(t)) = \rho_{\mathrm{rd}} G_{\alpha,\kappa}(X(t)).\)
Since $\rho_{\mathrm{rd}}>0$, it follows that \(X'(t)=G_{\alpha,\kappa}(X(t)).\)

The condition $r(0)\in\mathcal S_{\mathrm{rd}}$ is equivalent to \(\|r(0)-b_{\mathrm{rd}}\|=\rho_{\mathrm{rd}},\) and hence to \(\|X(0)\|=1.\)
By the proof of Lemma~\ref{lem:rd-radial-compactification}, the function \(q(t):=\|X(t)\|^2\) satisfies \(q'(t)=-2\kappa(q(t)-1)q(t).\)
The constant function $q(t)=1$ is the unique solution with initial condition $q(0)=1$ of this differential equation. Therefore \(\|X(t)\|=1 \quad (t\in I).\)
Consequently, \(\|r(t)-b_{\mathrm{rd}}\| = \rho_{\mathrm{rd}}\|X(t)\| = \rho_{\mathrm{rd}},\) so \(r(t)\in\mathcal S_{\mathrm{rd}} \quad (t\in I).\)
This proves the invariance of $\mathcal S_{\mathrm{rd}}$.

Now let $I_0\subset I$ be a subinterval on which \(X(t)=(s(t),z(t)),\) \(s(t)>0,\) and define \(Z(t):=\Pi(X(t))=\frac{z(t)}{s(t)}.\)
Since $\|X(t)\|=1$ on $I_0$, the radial term in \(G_{\alpha,\kappa}(X) = \alpha\mathcal W_M(X) - \kappa(\|X\|^2-1)X\) vanishes there. Hence \(X'(t)=\alpha\mathcal W_M(X(t)).\)

Applying Eq.~\eqref{eq:rd-W-projective}, we obtain
\begin{align*}
Z'(t)
&=
D\Pi_{X(t)}[X'(t)] \\
&=
\alpha D\Pi_{X(t)}[\mathcal W_M(X(t))] \\
&=
\alpha\|X(t)\|^2s(t)^{D-1}
\mathcal P_M(Z(t)) \\
&=
\alpha s(t)^{D-1}\mathcal P_M(Z(t)).
\end{align*}
This proves \(Z'(t)=\alpha s(t)^{D-1}\mathcal P_M(Z(t))\). \(d\tau/dt=\alpha s(t)^{D-1}\) and \(dZ/d\tau=\mathcal P_M(Z)\) also follow trivially.

Finally, let $r\in\mathcal S_{\mathrm{rd}}$ and write \(X:=\frac{r-b_{\mathrm{rd}}}{\rho_{\mathrm{rd}}}.\)
Then $\|X\|=1$. Writing \(X=(X_1,\ldots,X_{N+1}),\) we have \(X_i^2\leq\sum_{k=1}^{N+1}X_k^2=1,\) and therefore \(-1\leq X_i\leq1 \quad (1\leq i\leq N+1).\)
Since every component of $b_{\mathrm{rd}}$ is $\beta_{\mathrm{rd}}$, \(r_i = \beta_{\mathrm{rd}} + \rho_{\mathrm{rd}}X_i,\) and hence \(\beta_{\mathrm{rd}}-\rho_{\mathrm{rd}} \leq r_i \leq \beta_{\mathrm{rd}}+\rho_{\mathrm{rd}} \quad (1\leq i\leq N+1).\)
It follows that \(\mathcal S_{\mathrm{rd}} \subset [\beta_{\mathrm{rd}}-\rho_{\mathrm{rd}}, \beta_{\mathrm{rd}}+\rho_{\mathrm{rd}}]^{N+1}.\)
If $\beta_{\mathrm{rd}}>\rho_{\mathrm{rd}}$, then the lower endpoint is strictly positive, and therefore \(\mathcal S_{\mathrm{rd}} \subset (0,\infty)^{N+1}.\)
\end{proof}

We have therefore converted the polynomial simulation given by $\mathcal P_M$ into a polynomial vector field $F_{\alpha,\kappa}$ on ``concentration space,'' i.e., a bounded and positive subset of \(\mathbb{R}^{N+1}\). In the next section, $F_{\alpha,\kappa}$ will be used as the reaction term in a Neumann reaction-diffusion system.

\subsection{The reaction-diffusion system}
\label{sec:rd-system}

The preceding section constructed a polynomial vector field \(F_{\alpha,\kappa}:\R^{N+1}\to\R^{N+1}\) whose trajectories on the shifted sphere $\mathcal S_{\mathrm{rd}}$ remain bounded and strictly positive, and whose decoding (via projection onto \(\mathbb{R}^N\)) reproduces the polynomial ODE simulator $\mathcal P_M$ after a positive reparameterization of time. We now use $F_{\alpha,\kappa}$ as the reaction term in a reaction-diffusion equation.

The diffusion term, in addition to leaving every spatially constant state unchanged, will also counteract sufficiently small spatial perturbations of a constant state and force them to remain close to their spatial mean. The present section establishes only that spatially constant states are invariant under the flow of the described reaction-diffusion system, leaving the latter fact for later. We also add an advection (stirring) term, which we similarly show leaves spatially constant states unchanged –– the purpose of this is only to show that persistent stirring doesn't affect the simulation. This section also proves a bound on radial deviations, showing that all solutions of the reaction-diffusion system under consideration remain in a fixed bounded subset of the positive ``concentration'' orthant.

Fix a side length $L>0$ for a cube, and set \(\Omega_L:=[0,L]^3.\)
Fix any continuously differentiable velocity field \(u:\overline{\Omega_L}\times[0,\infty)\to\R^3\) satisfying \(\nabla_y\cdot u(y,t)=0\) in \(\Omega_L\) and \(u(y,t)\cdot\nu(y)=0\) on \(\partial\Omega_L\), for every \(t\ge0\).
No bound on the magnitude or time-dependence of \(u\) is imposed.

We consider the Neumann problem
\[
\partial_t r(y,t) +u(y,t)\cdot\nabla_y r(y,t)
=
\Delta_y r(y,t)+F_{\alpha,\kappa}(r(y,t)),
\qquad
y\in\Omega_L,
\qquad
t>0,
\]
with boundary condition \(\partial_\nu r(y,t)=0,\) \(y\in\partial\Omega_L,\) \(t>0.\)
Here the Laplacian and the normal derivative act componentwise.

Recall that the concentration and compactified variables are related by \(r=b_{\mathrm{rd}}+\rho_{\mathrm{rd}}X,\) \(b_{\mathrm{rd}} = \beta_{\mathrm{rd}}(1,\ldots,1).\)
Thus \(X(y,t) := \frac{r(y,t)-b_{\mathrm{rd}}}{\rho_{\mathrm{rd}}}.\)
By the definition of $F_{\alpha,\kappa}$ in \eqref{eq:rd-F-def}, the equation for $X$ is
\begin{equation}
\partial_tX(y,t) +u(y,t)\cdot\nabla_yX(y,t)
=
\Delta_y X(y,t)+G_{\alpha,\kappa}(X(y,t)),
\qquad
y\in\Omega_L,
\qquad
t>0,
\label{eq:rd-X}
\end{equation}
with
\begin{equation}
\partial_\nu X(y,t)=0,
\qquad
y\in\partial\Omega_L,
\qquad
t>0.
\label{eq:rd-X-Neumann}
\end{equation}
All work below will be carried out in the normalized variable $X$.

Since \(G_{\alpha,\kappa}\) is polynomial, it is locally Lipschitz. Also, \(u\) is \(C^1\). Therefore (see, e.g., \cite[Theorem~51.7]{QuittnerSouplet2007}), for every initial condition \(X^0\in C(\overline{\Omega_L};\R^{N+1}),\) there is a unique maximal mild solution of \eqref{eq:rd-X}--\eqref{eq:rd-X-Neumann}. Below we will use time and spatial derivatives of these solutions (one can see that such derivatives exist from the arguments in \cite[Example~51.12]{QuittnerSouplet2007}, applied on the cube \(\Omega_L\) –– the fact that \(\Omega_L\) has sharp edges and corners isn't a problem; one may simply reflect \(X\) evenly across each face of the cube, reflect \(u\) as a vector field, and identify the resulting space with a torus, then study the solution on the subset corresponding to the original cube).

\subsubsection{Spatially homogeneous solutions}

We first verify that the reaction-diffusion system \eqref{eq:rd-X}--\eqref{eq:rd-X-Neumann} contains the compactified ODE constructed in the preceding section. To do so, we note that if the initial condition is spatially constant, then its Laplacian and spatial gradient vanish: therefore the spatially constant solution of the compactified ODE is also a solution of the reaction-diffusion equation.

For the exact simulation, the constant initial state lies on the upper unit hemisphere. Lemma~\ref{lem:rd-radial-compactification} then keeps the trajectory on the unit sphere, and one need only verify that the chart coordinate $s$ cannot reach zero at any finite (physical) time, so that all solutions are globally defined in physical time.

\begin{lemma}[Spatially homogeneous solutions]
\label{lem:rd-homogeneous-reduction}
Let $X_0\in\R^{N+1}$, and suppose that the initial condition for \eqref{eq:rd-X} is spatially constant: \(X(y,0)=X_0\) for \(y\in\Omega_L\).
Then the solution remains spatially constant: \(X(y,t)=X_*(t),\) where $X_*$ solves \(X_*'=G_{\alpha,\kappa}(X_*),\) \(X_*(0)=X_0.\)

Suppose in addition that \(X_0=(s_0,z_0)\in\mathbb S_+^N.\)
Then $X_*$ is globally defined, \(X_*(t)\in\mathbb S_+^N\) for \(t\ge0\), and the decoded state \(Z_*(t):=\Pi(X_*(t))\) is defined for every $t\ge0$ and satisfies \(Z_*'(t) = \alpha s_*(t)^{D-1}\mathcal P_M(Z_*(t)),\) so that after the time change \(d\tau/dt=\alpha s_*(t)^{D-1}\) one has \(dZ_*/d\tau=\mathcal P_M(Z_*)\).
\end{lemma}

\begin{proof}
Let $X_*$ be the solution of \(X_*'=G_{\alpha,\kappa}(X_*),\) \(X_*(0)=X_0\). The function \(X(y,t):=X_*(t)\) has vanishing Laplacian and spatial gradient, and satisfies the homogeneous Neumann boundary condition. It is therefore a spatially constant solution of \eqref{eq:rd-X}--\eqref{eq:rd-X-Neumann}. Uniqueness in the general setting of \eqref{eq:rd-X}--\eqref{eq:rd-X-Neumann}, as discussed above, then gives \(X(y,t)=X_*(t)\).

Suppose now that $X_0\in\mathbb S_+^N$. By Lemma~\ref{lem:rd-radial-compactification}, \(\|X_*(t)\|=1\) as long as the solution exists. Since the trajectory remains in the compact set $\mathbb S^N$ and $G_{\alpha,\kappa}$ is polynomial, no finite-time blowup is possible. Hence $X_*$ is globally defined.

On the unit sphere, the radial term in $G_{\alpha,\kappa}$ vanishes, leaving only the term \(\alpha \mathcal W_M(X)\). By definition, the first component of $\mathcal W_M$ yields \(s_*'(t) = -\alpha s_*(t)\mathcal A_M(X_*(t)).\)
But the function $\mathcal A_M$ is continuous, and $\mathbb S^N$ is compact, so $\mathcal A_M$ is bounded on the trajectory, and therefore we may write
\[
s_*(t)
=
s_0
\exp\left(
-\alpha\int_0^t
\mathcal A_M(X_*(v))\,dv
\right).
\]
Since $s_0>0$, this proves that \(s_*(t)>0\) for \(t\ge0\).
Thus $X_*(t)\in\mathbb S_+^N$ for every $t\ge0$. Equation \(Z_*'(t) = \alpha s_*(t)^{D-1}\mathcal P_M(Z_*(t))\) and the time-reparameterized conclusion follow directly from Lemma~\ref{lem:rd-radial-compactification}.
\end{proof}

Thus the spatially constant reaction-diffusion solution directly reproduces the compactified ODE trajectory. The remaining task is to understand what happens when, due to perturbations, the initial concentration is not exactly spatially constant. We first prove that such perturbations cannot drive the solution to arbitrarily large values or out of the positive orthant.

\subsubsection{Maintaining positivity}
The term \(-\kappa(\|X\|^2 -1)X\) was added to $G_{\alpha,\kappa}$ precisely in order to drive \(\|X\|\) toward 1, even in the presence of arbitrary bounded perturbations. We must now check that the introduction of the diffusion and advection terms in \eqref{eq:rd-X} doesn't spoil our ability to keep solutions within the positive orthant. 

For a solution $X$ of \eqref{eq:rd-X}, define \(q(y,t):=\|X(y,t)\|^2.\)
We use the notation \(\|\nabla X\|^2 := \sum_{i=1}^{N+1}|\nabla X_i|^2.\)

The following lemma shows that \(\|X\|\) must remain within a ball –– the affine relation between $r$ and $X$ then gives both a positive lower bound and a finite upper bound for every concentration. This prevents finite-time blowup and therefore makes the reaction-diffusion solution global.

\begin{lemma}[Radial bound and positive concentrations]
\label{lem:rd-radial-barrier}
Let \(X^0\in C(\overline{\Omega_L};\R^{N+1}),\) and let $X$ be the maximal mild solution of \eqref{eq:rd-X}--\eqref{eq:rd-X-Neumann} with \(X(\cdot,0)=X^0.\)
For every positive time at which the solution is classical, \(q(y,t):=\|X(y,t)\|^2\) satisfies \(\partial_tq + u\cdot\nabla q = \Delta q - 2\|\nabla X\|^2 - 2\kappa(q-1)q\) and \(\partial_\nu q=0\) on \(\partial\Omega_L\).

Suppose that, for some $R>1$, \(\|X^0\|_{L^\infty(\Omega_L)} \le R.\)
Then \(\|X(\cdot,t)\|_{L^\infty(\Omega_L)} \le R\) for \(t\ge0\).
If in addition \(\beta_{\mathrm{rd}} > \rho_{\mathrm{rd}}R,\) then the corresponding concentration \(r=b_{\mathrm{rd}}+\rho_{\mathrm{rd}}X\) satisfies \(\beta_{\mathrm{rd}}-\rho_{\mathrm{rd}}R \le r_i(y,t) \le \beta_{\mathrm{rd}}+\rho_{\mathrm{rd}}R\) for every $1\le i\le N+1$, every $y\in\Omega_L$, and every $t\ge0$. In particular, every concentration remains strictly positive.
\end{lemma}

\begin{proof}
For positive times, the regularity of the mild solution permits us to write:
\begin{align*}
\partial_tq + u\cdot\nabla q
&=
2X\cdot\bigl(\partial_tX+u\cdot\nabla X\bigr) \\
&=
2X\cdot\Delta X
+
2X\cdot G_{\alpha,\kappa}(X).
\end{align*}
The first term satisfies \(2X\cdot\Delta X = \Delta\|X\|^2 - 2\|\nabla X\|^2.\)
For the reaction term, the tangency of \(\mathcal W_M\) (\eqref{eq:rd-W-tangent}) gives
\begin{align*}
2X\cdot G_{\alpha,\kappa}(X)
&=
2\alpha X\cdot\mathcal W_M(X)
-
2\kappa(\|X\|^2-1)\|X\|^2 \\
&=
-2\kappa(q-1)q.
\end{align*}
This yields \(\partial_tq + u\cdot\nabla q = \Delta q - 2\|\nabla X\|^2 - 2\kappa(q-1)q\). Meanwhile, the Neumann boundary condition for $X$ gives \(\partial_\nu q = 2X\cdot\partial_\nu X = 0,\) which is \(\partial_\nu q=0\) on \(\partial\Omega_L\).

We next apply the scalar parabolic maximum principle to \(\partial_tq + u\cdot\nabla q = \Delta q - 2\|\nabla X\|^2 - 2\kappa(q-1)q\). Since \(-2\|\nabla X\|^2\le0,\) one has \(\partial_tq + u\cdot\nabla q \le \Delta q-2\kappa(q-1)q.\)

If $q>1$, the reaction term on the right-hand side of \(\partial_tq + u\cdot\nabla q \le \Delta q-2\kappa(q-1)q\) is strictly negative. At a spatial maximum, \(u\cdot\nabla q=0\) and \(\Delta q \le 0\); consequently, a spatial maximum of $q$ cannot cross upward through a value larger than \(\max\left\{1,\sup_{y\in\Omega_L}q(y,0)\right\}.\)
The Neumann maximum principle therefore gives \(\sup_{y\in\Omega_L}q(y,t) \le \max\left\{ 1, \sup_{y\in\Omega_L}q(y,0) \right\}\) throughout the maximal interval of existence.

Since $R>1$ and \(\|X^0\|_{L^\infty(\Omega_L)} \le R\) holds, the right-hand side of \(\sup_{y\in\Omega_L}q(y,t) \le \max\left\{ 1, \sup_{y\in\Omega_L}q(y,0) \right\}\) is at most $R^2$. Hence \(\|X(\cdot,t)\|_{L^\infty(\Omega_L)} \le R\) throughout the maximal interval of existence.

The trajectory therefore remains in the compact ball \(\{X\in\R^{N+1}:\|X\|\le R\}.\)
$G_{\alpha,\kappa}$ is bounded on this ball. Since a finite maximal existence time will only exist if we have a finite-time blow-up, which is ruled out by the above, the solution is global, and \(\|X(\cdot,t)\|_{L^\infty(\Omega_L)} \le R\) holds for every $t\ge0$.

Finally, as usual we write \(r_i(y,t) = \beta_{\mathrm{rd}} + \rho_{\mathrm{rd}}X_i(y,t).\)
Since \(|X_i(y,t)| \le \|X(y,t)\| \le R,\) we obtain \(\beta_{\mathrm{rd}}-\rho_{\mathrm{rd}}R \le r_i(y,t) \le \beta_{\mathrm{rd}}+\rho_{\mathrm{rd}}R\). The lower endpoint is positive by \(\beta_{\mathrm{rd}} > \rho_{\mathrm{rd}}R\).
\end{proof}

(Note that the preceding maximum-principle argument is justified by \cite[Proposition~52.8 and Remark~52.9]{QuittnerSouplet2007}.)

Lemma~\ref{lem:rd-radial-barrier} tells us that after choosing $R>1$ and \(\beta_{\mathrm{rd}}>\rho_{\mathrm{rd}}R\), every solution starting sufficiently close to the shifted unit sphere remains globally defined, bounded, and strictly positive. It remains to prove that diffusion keeps the spatially nonconstant part of such a solution small. This is the purpose of the next section.

\subsection{Damping of spatially nonconstant modes}
\label{sec:rd-spatial-damping}

An exact simulation will be initialized with a spatially constant concentration, and will remain spatially constant by Lemma~\ref{lem:rd-homogeneous-reduction}. However, a perturbed initial condition need not remain spatially constant. To compare the perturbed reaction-diffusion trajectory with the compactified ODE, we separate the solution into its spatial mean and a spatially nonconstant remainder.

The spatial mean will later provide the trajectory to which Proposition~\ref{prop:poly-growth-closure} is applied. The purpose of the present section is to show that the remaining spatial variation decays exponentially. Diffusion produces this decay, while the reaction term can oppose it by amplifying differences between nearby spatial points. We will choose $\alpha$ and $\kappa$ so that the diffusion is stronger than this possible amplification. Lemma~\ref{lem:rd-radial-barrier} is essential here: it confines the full solution to a fixed ball \(\|X(y,t)\|\le R\), on which the derivative of the polynomial reaction field is uniformly bounded. 

\subsubsection{Spatial mean and advection--diffusion estimate}

For a spatially dependent vector-valued function $H:\Omega_L\to\R^{N+1}$, write \(\overline H := \frac{1}{|\Omega_L|} \int_{\Omega_L}H(y)\,dy.\)
When $H$ also depends on time, the average is taken at each fixed time. For a solution $X$ of \eqref{eq:rd-X}, define its spatial mean by \(\overline X(t) := \frac{1}{|\Omega_L|} \int_{\Omega_L}X(y,t)\,dy,\) and define the spatial fluctuation \(\widetilde X(y,t) := X(y,t)-\overline X(t).\)

For \(0\le v\le t\), let \(\mathsf S_L(t,v)f\) denote the value at time \(t\) of the solution \(h\) of \(\partial_t h+u(y,t)\cdot\nabla h=\Delta h\), \(\partial_\nu h=0\), and \(h(y,v)=f(y)\).
(Note that this is similar to the Neumann heat semigroup, but for the inclusion of the advection term.) Constant functions are unchanged by \(\mathsf S_L(t,v)\). Spatial averages are also preserved, since the diffusion term has zero average by the Neumann boundary condition, while tangency to the boundary and incompressibility give \( \int_{\Omega_L}u\cdot\nabla h\,dy = \int_{\partial\Omega_L} h\, u\cdot\nu \,dS - \int_{\Omega_L} h\, \nabla_y \cdot u \,dy = 0\).


Let \(\Phi_k(y) = c_k \prod_{\ell=1}^3 \cos\left(\frac{k_\ell\pi y_\ell}{L}\right)\), with \(k=(k_1,k_2,k_3)\in\{0,1,2,\ldots\}^3\), be the orthonormal eigenfunctions of \(-\Delta_N\) on \(\Omega_L\), where \(\Delta_N\) denotes the Laplacian equipped with the Neumann boundary condition \(\partial_\nu u=0\) on \(\partial \Omega_L\). Their eigenvalues are \(\lambda_k = \frac{\pi^2}{L^2} \left(k_1^2+k_2^2+k_3^2\right)\). The mode $k=0$ is constant and has eigenvalue $0$, and \(\lambda_k\ge\lambda_1\) for \(k\ne0\) –– furthermore, \(\lambda_1 = \pi^2/L^2\). Every bounded scalar function \(h \in L^2(\Omega_L)\) can be expanded in a basis of these eigenfunctions: \(h=\sum_k\widehat h_k\Phi_k\). If \(h\) has zero spatial mean, then its constant coefficient vanishes, and \[
\|\nabla h\|_{L^2(\Omega_L)}^2
=
\sum_{k\ne0}\lambda_k|\widehat h_k|^2
\ge
\lambda_1\sum_{k\ne0}|\widehat h_k|^2
=
\lambda_1\|h\|_{L^2(\Omega_L)}^2.
\]
Now let \(h(\cdot,t):=\mathsf S_L(t,v)f\). Without the stirring term, each eigenfunction would evolve independently under the usual heat equation. However, the additional stirring term mixes the modes under time evolution, so that even if, for example, \(h\) started as a single \(\Phi_k\), it will generally not remain proportional to that \(\Phi_k\). However, a weaker statement is available: stirring may move \(L^2\) energy between modes, but it may not create energy from scratch. In particular, if \(f\) has zero spatial mean, then so does \(h(\cdot,t)\), and integration by parts gives \( \frac12\frac{d}{dt}\|h(\cdot,t)\|_{L^2(\Omega_L)}^2 = -\|\nabla h(\cdot,t)\|_{L^2(\Omega_L)}^2 - \int_{\Omega_L} h \,u \cdot \nabla h \,dy = -\|\nabla h(\cdot,t)\|_{L^2(\Omega_L)}^2 \), since \( \int_{\Omega_L} h \,u \cdot \nabla h \,dy = \frac12 \int_{\Omega_L} u \cdot \nabla(h^2) \,dy = 0 \) by incompressibility and tangency to the boundary. Hence \(\|\mathsf S_L(t,v)f\|_{L^2(\Omega_L)} \le e^{-\lambda_1(t-v)} \|f\|_{L^2(\Omega_L)}.\)
A short argument, omitted here (one uses the same cancellation of \(\int_{\Omega_L} h \,u \cdot \nabla h \,dy\), which holds in the corresponding estimates for \(|h|^p\), as well as the Sobolev inequality) upgrades this statement from the \(L^2\) norm to the \(L^\infty\) norm. One obtains the result that there exists a constant $C_L\ge1$ (independent of \(u\)) such that, for every bounded scalar function $f$ with zero spatial mean,
\begin{equation}
\|\mathsf S_L(t,v)f\|_{L^\infty(\Omega_L)}
\le
C_Le^{-\lambda_1(t-v)}
\|f\|_{L^\infty(\Omega_L)}
\qquad
(t\ge v\ge0).
\label{eq:rd-heat-gap}
\end{equation} 
\(\mathsf S_L(t,v)\) acts componentwise on functions with values in $\R^{N+1}$, so the same estimate holds for bounded functions \(f:\Omega_L\to\R^{N+1}\) with zero spatial mean (one need only enlarge $C_L$ by a fixed factor depending on the dimension $N$).




\subsubsection{Controlling the reaction term}

Diffusion counteracts the fluctuation $\widetilde X$ and drives the solution toward its spatial average, but the reaction term need not preserve spatial averages. Fix $R>1$, and set \(C_{\mathcal W,R} := \sup_{\|X\|\le R} \|D\mathcal W_M(X)\|.\)
This constant is finite because $\mathcal W_M$ is polynomial and the radius-$R$ ball is compact. Then define \(K_R := \sup_{\|X\|\le R} \|DG_{\alpha,\kappa}(X)\|.\) 

Clearly $G_{\alpha,\kappa}$ is $K_R$-Lipschitz on the radius-$R$ ball. To bound $K_R$, consider the radial term in $G_{\alpha,\kappa}$, \(\mathcal R(X) := \bigl(\|X\|^2-1\bigr)X.\)
For every $V\in\R^{N+1}$, \(D\mathcal R(X)[V] = 2\langle X,V\rangle X + \bigl(\|X\|^2-1\bigr)V.\)
If $\|X\|\le R$, then (dividing out by \(V\)) \(\|D\mathcal R(X)\| \le 2R^2+(R^2+1) = 3R^2+1.\)
Consequently,
\begin{equation}
K_R
\le
\alpha C_{\mathcal W,R}
+
\kappa(3R^2+1).
\label{eq:rd-KR-bound}
\end{equation}

The right-hand side of \eqref{eq:rd-KR-bound} tends to zero as $\alpha,\kappa\to0$. Thus, after $R$ and $L$ have been fixed, we will control the strength of the reaction term relative to the diffusion term by tuning $\alpha,\kappa\to0$, ensuring that the decay of fluctuations enforced by the diffusion term is stronger than any amplification of fluctuations by the reaction term.

\subsubsection{Balancing diffusion and reaction}

We now study fluctuations in the solution to \eqref{eq:rd-X}. These fluctuations are evolved by advection--diffusion together with the difference between the reaction term and its spatial average. The passive contribution decays at rate $\lambda_1$, while the reaction contribution is at most $2K_R\|\widetilde X\|_{L^\infty}$. If the decay exceeds this reaction contribution, then the fluctuation decays exponentially for all time, yielding the result needed later: the spatial mean fosters the computation, and every spatial point is guaranteed to approach that mean sufficiently rapidly.

\begin{lemma}[Damping of spatial fluctuations]
\label{lem:rd-diffusion-damping}
Let $X$ be a global solution of \eqref{eq:rd-X}--\eqref{eq:rd-X-Neumann} satisfying \(\|X(\cdot,t)\|_{L^\infty(\Omega_L)}\le R\) for \(t\ge0\).
Suppose that
\begin{equation}
2C_LK_R<\lambda_1.
\label{eq:rd-diffusion-dominance}
\end{equation}
Then
\begin{equation}
\|\widetilde X(\cdot,t)\|_{L^\infty(\Omega_L)}
\le
C_Le^{-\gamma t}
\|\widetilde X(\cdot,0)\|_{L^\infty(\Omega_L)}
\qquad
(t\ge0),
\label{eq:rd-fluctuation-decay}
\end{equation}
where \(\gamma := \lambda_1-2C_LK_R>0.\)
\end{lemma}

\begin{proof}
Averaging the reaction-diffusion equation \eqref{eq:rd-X} over $\Omega_L$ and using the Neumann boundary condition gives \(\overline X'(t) = \overline{G_{\alpha,\kappa}(X(t))},\) since the diffusion term vanishes by Stokes' theorem, and, componentwise, \( \int_{\Omega_L}u\cdot\nabla X\,dy = \int_{\partial\Omega_L}X(u\cdot\nu)\,dS - \int_{\Omega_L}X(\nabla_y\cdot u)\,dy = 0\).

Subtracting the spatial mean \(\overline X'(t) = \overline{G_{\alpha,\kappa}(X(t))}\) from the reaction-diffusion equation \eqref{eq:rd-X}, we obtain a differential equation for the fluctuation
\[
\partial_t\widetilde X + u\cdot\nabla\widetilde X
=
\Delta\widetilde X
+
G_{\alpha,\kappa}(X)
-
\overline{G_{\alpha,\kappa}(X)},
\qquad
\partial_\nu\widetilde X=0,
\]
where we note that \(\Delta\widetilde X =\Delta X- \Delta\overline X = \Delta X\) and \(u\cdot\nabla\widetilde X=u\cdot\nabla X\), since \(\overline X\) is spatially constant.

Duhamel's formula gives
\begin{align}
\widetilde X(t)
&=
\mathsf S_L(t,0)\widetilde X(0) \nonumber\\
&\quad+
\int_0^t
\mathsf S_L(t,v)
\left(
G_{\alpha,\kappa}(X(v))
-
\overline{G_{\alpha,\kappa}(X(v))}
\right)\,dv.
\label{eq:rd-fluctuation-Duhamel}
\end{align}
By definition, \(\|G_{\alpha,\kappa}(X(y,t)) - G_{\alpha,\kappa}(\overline X(t))\| \le K_R\|\widetilde X(y,t)\|.\)
(Note that the line segment joining $X(y,t)$ to $\overline X(t)$ remains inside the radius-$R$ ball, since the latter is convex; furthermore, \(\|\overline X(t)\| \le \frac{1}{|\Omega_L|} \int_{\Omega_L}\|X(y,t)\|\,dy \le R\).)

We write
\begin{align*}
G_{\alpha,\kappa}(X)
-
\overline{G_{\alpha,\kappa}(X)}
&=
G_{\alpha,\kappa}(X)
-
G_{\alpha,\kappa}(\overline X)\\
&\quad-
\overline{
G_{\alpha,\kappa}(X)
-
G_{\alpha,\kappa}(\overline X)
}.
\end{align*}
Using \(\|G_{\alpha,\kappa}(X(y,t)) - G_{\alpha,\kappa}(\overline X(t))\| \le K_R\|\widetilde X(y,t)\|\) for the first term and then averaging the same estimate for the second gives \(\|G_{\alpha,\kappa}(X) - \overline{G_{\alpha,\kappa}(X)}\|_{L^\infty} \le 2K_R \|\widetilde X\|_{L^\infty}.\)

Applying the passive estimate \eqref{eq:rd-heat-gap} to \eqref{eq:rd-fluctuation-Duhamel} (since both terms on the right hand side have zero mean) and using \(\|G_{\alpha,\kappa}(X) - \overline{G_{\alpha,\kappa}(X)}\|_{L^\infty} \le 2K_R \|\widetilde X\|_{L^\infty}\), we obtain
\begin{align}
\|\widetilde X(\cdot,t)\|_{L^\infty}
&\le
C_Le^{-\lambda_1t}
\|\widetilde X(\cdot,0)\|_{L^\infty} \nonumber\\
&\quad+
2C_LK_R
\int_0^t
e^{-\lambda_1(t-v)}
\|\widetilde X(\cdot,v)\|_{L^\infty}\,dv.
\label{eq:rd-fluctuation-integral-inequality}
\end{align}

Now let \(\phi(t) := \|\widetilde X(\cdot,t)\|_{L^\infty}.\)
Multiplying \eqref{eq:rd-fluctuation-integral-inequality} by $e^{\lambda_1t}$ gives
\[
e^{\lambda_1t}\phi(t)
\le
C_L\phi(0)
+
2C_LK_R
\int_0^t
e^{\lambda_1v}\phi(v)\,dv.
\]
Gronwall's inequality therefore yields \(e^{\lambda_1t}\phi(t) \le C_L\phi(0)e^{2C_LK_Rt}.\)
Equivalently, \(\phi(t) \le C_Le^{-(\lambda_1-2C_LK_R)t}\phi(0),\) which is \eqref{eq:rd-fluctuation-decay}.
\end{proof}

The condition \eqref{eq:rd-diffusion-dominance} can always be arranged after $L$ and $R$ have been fixed. Indeed, $\lambda_1>0$ is fixed, while \eqref{eq:rd-KR-bound} shows that $K_R$ can be made arbitrarily small by decreasing $\alpha$ and $\kappa$. We will enforce \eqref{eq:rd-diffusion-dominance}, among other conditions, below.

Lemma~\ref{lem:rd-diffusion-damping} shows that every sufficiently small spatial perturbation loses its spatial variation exponentially. In the next section, we show that the spatial mean evolves according to the compactified polynomial ODE, up to an additive error whose size is controlled by the decaying fluctuations.

\subsection{The spatial mean as simulator}
\label{sec:rd-mean-ode}

The preceding section showed that the spatially varying part of the solution to the reaction diffusion equation \eqref{eq:rd-X} decays exponentially, provided that the reaction is sufficiently slow compared to diffusion. We now study the spatial mean itself: this is the part of the reaction-diffusion solution which will carry the simulated computation.

If $G_{\alpha,\kappa}$ were linear, then averaging the reaction-diffusion equation would give \(\overline X' = G_{\alpha,\kappa}(\overline X).\)
The field $G_{\alpha,\kappa}$ is polynomial and need not be linear, so in general \(\overline{G_{\alpha,\kappa}(X)} \ne G_{\alpha,\kappa}(\overline X).\)
The difference between these two quantities will constitute an additive error in the evolution of the spatial mean; Lemma~\ref{lem:rd-diffusion-damping} makes this error exponentially small. After projecting the spatial mean out via \(\Pi(s,z)=\frac{z}{s}\), the resulting decoded equation has the same polynomial vector field $\mathcal P_M$ as Proposition~\ref{prop:poly-growth-closure}, together with an additive perturbation. The remaining sections, following the present one, will show that this perturbation stays uniformly small for all time.

\subsubsection{The equation for the spatial mean}

Throughout this section, let $X$ be a global solution of \eqref{eq:rd-X}--\eqref{eq:rd-X-Neumann} satisfying \(\|X(\cdot,t)\|_{L^\infty(\Omega_L)}\le R\) for \(t\ge0\), and suppose that the condition \eqref{eq:rd-diffusion-dominance} enforcing the dominance of diffusion over reaction holds. Thus Lemma~\ref{lem:rd-diffusion-damping} applies.

As above, averaging \eqref{eq:rd-X} over $\Omega_L$ and using incompressibility and tangency to the boundary yields \(\overline X'(t) = \overline{G_{\alpha,\kappa}(X(t))}.\)
Define \(e(t) := \overline{G_{\alpha,\kappa}(X(t))} - G_{\alpha,\kappa}(\overline X(t)),\) and write
\begin{equation}
\overline X'(t)
=
G_{\alpha,\kappa}(\overline X(t))
+
e(t).
\label{eq:rd-mean-X-ODE}
\end{equation}

The error $e(t)$ is controlled by the spatial fluctuation. We have
\[
e(t)
=
\frac{1}{|\Omega_L|}
\int_{\Omega_L}
\left(
G_{\alpha,\kappa}(X(y,t))
-
G_{\alpha,\kappa}(\overline X(t))
\right)\,dy.
\]
By definition of $K_R$ (and since both $X(y,t)$ and $\overline X(t)$ lie in the radius-$R$ ball),
\begin{align*}
\|e(t)\|
&\le
\frac{1}{|\Omega_L|}
\int_{\Omega_L}
\left\|
G_{\alpha,\kappa}(X(y,t))
-
G_{\alpha,\kappa}(\overline X(t))
\right\|\,dy \\
&\le
\frac{K_R}{|\Omega_L|}
\int_{\Omega_L}
\|X(y,t)-\overline X(t)\|\,dy \\
&\le
K_R
\|\widetilde X(\cdot,t)\|_{L^\infty(\Omega_L)}.
\end{align*}
Hence \(\|e(t)\| \le K_R \|\widetilde X(\cdot,t)\|_{L^\infty(\Omega_L)}.\)

Suppose now that the initial condition has the form \(X(y,0)=X_0+\zeta(y)\), with \(\|\zeta\|_{L^\infty(\Omega_L)}\le\varepsilon\), where $X_0\in\R^{N+1}$ is independent of $y$. Since \(\overline X(0)=X_0+\overline\zeta,\) one has \(\widetilde X(y,0) = \zeta(y)-\overline\zeta.\)
Moreover, \(\|\overline\zeta\| \le \frac{1}{|\Omega_L|} \int_{\Omega_L}\|\zeta(y)\|\,dy \le \varepsilon.\)
Therefore \(\|\widetilde X(\cdot,0)\|_{L^\infty(\Omega_L)} \le 2\varepsilon.\)

Applying Lemma~\ref{lem:rd-diffusion-damping} and then \(\|e(t)\| \le K_R \|\widetilde X(\cdot,t)\|_{L^\infty(\Omega_L)}\), we obtain
\begin{equation}
\|\widetilde X(\cdot,t)\|_{L^\infty(\Omega_L)}
\le
2C_L\varepsilon e^{-\gamma t}
\label{eq:rd-fluctuation-epsilon-bound}
\end{equation}
and
\begin{equation}
\|e(t)\|
\le
2K_RC_L\varepsilon e^{-\gamma t}
\qquad
(t\ge0).
\label{eq:rd-mean-error-epsilon-bound}
\end{equation}
Thus the equation governing the evolution of the spatial mean has an additive error which decays exponentially in (physical) time $t$. We now show that the decoded spatial mean follows a perturbed trajectory of the original polynomial simulator. 

\subsubsection{Projective decoding of the spatial mean}

Write the spatial mean as \(\overline X(t)=\bigl(\overline s(t),\overline z(t)\bigr)\), with \(\overline s(t)\in\R\) and \(\overline z(t)\in\R^N\), and set \(\overline q(t) := \|\overline X(t)\|^2.\)
Note that, here and below, $\overline q$ denotes the squared norm of the spatial mean, not the spatial mean of the squared norm $q(y,t)=\|X(y,t)\|^2$.

On every interval on which \(\overline s(t)>0,\) define the decoded spatial mean by \(\overline Z(t) := \Pi(\overline X(t)) = \frac{\overline z(t)}{\overline s(t)}.\)

We also decompose the error according to the same two scalar and vector coordinates: \(e(t)=\bigl(e_s(t),e_z(t)\bigr)\), with \(e_s(t)\in\R\) and \(e_z(t)\in\R^N\).

The below lemma gives the equation for $\overline Z$. The contribution of $G_{\alpha,\kappa}$ is the original polynomial field $\mathcal P_M$, multiplied by a positive scalar. The contribution of $e$ is obtained by differentiating the quotient $\overline z/\overline s$. After using the scalar multiplier as a change of time, the decoded mean satisfies an equation of exactly the form covered by Proposition~\ref{prop:poly-growth-closure}.

\begin{lemma}[The decoded equation for the spatial mean]
\label{lem:rd-decoded-mean-equation}
On every interval on which $\overline s(t)>0$, the decoded spatial mean satisfies
\begin{equation}
\overline Z'(t)
=
\alpha\overline q(t)\overline s(t)^{D-1}
\mathcal P_M(\overline Z(t))
+
\frac{e_z(t)-\overline Z(t)e_s(t)}
{\overline s(t)}.
\label{eq:rd-decoded-mean-t}
\end{equation}
Define $\tau$ by \(\tau(0)=0\) and \(\frac{d\tau}{dt}=\alpha\overline q(t)\overline s(t)^{D-1}\).
Then $\tau$ is strictly increasing on that interval, and \(\frac{d\overline Z}{d\tau} = \mathcal P_M(\overline Z) + \mathcal E(\tau),\) where
\begin{equation}
\mathcal E(\tau(t))
=
\frac{
e_z(t)-\overline Z(t)e_s(t)
}{
\alpha\overline q(t)\overline s(t)^D
}.
\label{eq:rd-induced-error-def}
\end{equation}
\end{lemma}

\begin{proof}
By \eqref{eq:rd-mean-X-ODE}, \(\overline Z' = D\Pi_{\overline X} \left[ G_{\alpha,\kappa}(\overline X) \right] + D\Pi_{\overline X}[e].\)
Recall that \(G_{\alpha,\kappa}(\overline X) = \alpha\mathcal W_M(\overline X) - \kappa\bigl(\|\overline X\|^2-1\bigr)\overline X.\)
By \eqref{eq:rd-W-projective} and \eqref{eq:rd-Pi-radial-kernel},
\begin{align*}
D\Pi_{\overline X}
\left[
G_{\alpha,\kappa}(\overline X)
\right]
&=
\alpha
D\Pi_{\overline X}
\left[
\mathcal W_M(\overline X)
\right] \\
&\quad-
\kappa(\overline q-1)
D\Pi_{\overline X}[\overline X] \\
&=
\alpha\overline q\,\overline s^{D-1}
\mathcal P_M(\overline Z).
\end{align*}

For the error term, the derivative formula \eqref{eq:rd-Pi-derivative} gives
\begin{align*}
D\Pi_{\overline X}[e]
&=
\frac{
\overline s e_z-\overline z e_s
}{
\overline s^2
} \\
&=
\frac{
e_z-(\overline z/\overline s)e_s
}{
\overline s
} \\
&=
\frac{
e_z-\overline Z e_s
}{
\overline s
}.
\end{align*}
Adding these two results proves \eqref{eq:rd-decoded-mean-t}.

Since $\overline s>0$, \(\overline q = \overline s^2+\|\overline z\|^2 \ge \overline s^2 >0.\)
Therefore the right-hand side of \(d\tau/dt=\alpha\overline q(t)\overline s(t)^{D-1}\) is positive, and $\tau$ is strictly increasing. Dividing \eqref{eq:rd-decoded-mean-t} by \(\frac{d\tau}{dt} = \alpha\overline q\,\overline s^{D-1}\) gives
\begin{align*}
\frac{d\overline Z}{d\tau}
&=
\mathcal P_M(\overline Z)
+
\frac{
e_z-\overline Z e_s
}{
\overline s
}
\frac{1}{
\alpha\overline q\,\overline s^{D-1}
} \\
&=
\mathcal P_M(\overline Z)
+
\frac{
e_z-\overline Z e_s
}{
\alpha\overline q\,\overline s^D
}.
\end{align*}
This proves \(\frac{d\overline Z}{d\tau} = \mathcal P_M(\overline Z) + \mathcal E(\tau)\) and \eqref{eq:rd-induced-error-def}.
\end{proof}

Equation \(\frac{d\overline Z}{d\tau} = \mathcal P_M(\overline Z) + \mathcal E(\tau)\) has the form required by Proposition~\ref{prop:poly-growth-closure}. It is not yet enough, however, to know only that $e(t)$ decays. The denominator in \eqref{eq:rd-induced-error-def} contains $\overline s(t)^D$, and the factor $\overline Z=\overline z/\overline s$ in the numerator introduces one additional inverse power of $\overline s$. Thus, if $\overline s$ becomes small, the induced error $\mathcal E$ can be much larger than $e$.

The next section therefore proves that the mean radius remains bounded away from zero and that $\overline s(t)$ has an explicit positive lower bound. Combining that lower bound with the exponential decay in \eqref{eq:rd-mean-error-epsilon-bound} will give a uniform bound on $\mathcal E$ for all reparametrized times $\tau$.

\subsection{Uniform control for all time}
\label{sec:rd-uniform-control}

We have shown that the decoded spatial mean satisfies \(\frac{d\overline Z}{d\tau} = \mathcal P_M(\overline Z)+\mathcal E(\tau),\) where $\mathcal E$ is given by \eqref{eq:rd-induced-error-def}. To apply Proposition~\ref{prop:poly-growth-closure}, we must prove that $\mathcal E$ remains uniformly small for as long as the reaction-diffusion solution exists.

The estimate \eqref{eq:rd-mean-error-epsilon-bound} shows that the error $e(t)$ in the equation for the spatial mean decays like $e^{-\gamma t}$. This does not by itself give a uniform bound on $\mathcal E$. The formula
\[
\mathcal E(\tau(t))
=
\frac{
e_z(t)-\overline Z(t)e_s(t)
}{
\alpha\overline q(t)\overline s(t)^D
}
\]
contains powers of $1/\overline s(t)$, and \(\overline Z(t)=\frac{\overline z(t)}{\overline s(t)}\) introduces one additional power of $1/\overline s(t)$. We therefore need two estimates. First, the squared norm \(\overline q(t)=\|\overline X(t)\|^2\) must remain bounded above and bounded away from zero. Second, $\overline s(t)$ must remain positive and must not decrease faster than a known exponential rate. The first lemma below proves both facts.

\subsubsection{Bounds for \(\overline q\) and for $\overline s$}

Using \(\overline X' = G_{\alpha,\kappa}(\overline X) + e\) and writing \(\overline X = (\overline s, \overline z)\), we may write \(\overline s' = -\alpha \overline s \mathcal A_M(\overline X) -\kappa(\overline q -1)\overline s + e_s.\)
Fix $R>1$, and define \(A_R := \sup_{\|X\|\le R} |\mathcal A_M(X)|.\)
This number is finite because $\mathcal A_M$ is polynomial and the ball \(\|X\|\le R\) is compact.

Now define \(B := \alpha A_R+\kappa.\)
Suppose $\overline q \in [1/2,2]$. Then \(|\overline q-1|\le1\). Therefore (as long as \(\overline s >0\)),  \(-\alpha\overline s\mathcal A_M(\overline X) - \kappa(\overline q-1)\overline s \ge -B\overline s.\)
The number $B$ controls the worst possible rate at which the terms in $G_{\alpha,\kappa}$ can decrease the chart coordinate $\overline s$, once $\overline q \in [1/2,2]$. The remaining term in the equation for $\overline s$ is the decaying error $e_s$.

The next lemma begins with a point on the shifted sphere, \(X_0=(s_0,z_0)\in\mathbb S_+^N,\) from which the initial condition of the reaction-diffusion system is allowed to deviate (by a spatially-varying function of size at most $\varepsilon$). It shows that if the deviation from the initial condition is sufficiently small, $\overline q \in [1/2,2]$ and the possible decay of \(\overline s\) is at most exponential in \(B\).

\begin{lemma}[Bounds for the mean radius and for $\overline s$]
\label{lem:rd-mean-radius-chart}
Let $X$ be a global solution of \eqref{eq:rd-X}--\eqref{eq:rd-X-Neumann} satisfying \(\|X(\cdot,t)\|_{L^\infty(\Omega_L)}\le R\) for \(t\ge0\), and suppose that the condition \eqref{eq:rd-diffusion-dominance} holds.

Suppose furthermore that \(X(y,0)=X_0+\zeta(y)\), with \(X_0=(s_0,z_0)\in\mathbb S_+^N\) and \(\|\zeta\|_{L^\infty(\Omega_L)}\le\varepsilon\).

Assume that the following conditions hold: \(\frac34 \le \overline q(0) \le \frac54,\) \(4RK_RC_L\varepsilon\le\frac{\kappa}{2}\), \(\varepsilon \le \frac{s_0}{4},\) \(\gamma>B,\) and \(\frac{2K_RC_L\varepsilon}{\gamma-B} \le \frac{s_0}{4}.\)

Then \(\frac12\le\overline q(t)\le2\) for \(t\ge0\), and \(\overline s(t)\ge\frac{s_0}{2}e^{-Bt}\) for \(t\ge0\).
In particular, \(\overline s(t)>0\) for all \(t>0\).
\end{lemma}

\begin{proof}
We first estimate $\overline q$. By \eqref{eq:rd-mean-X-ODE}, \(\overline X' = G_{\alpha,\kappa}(\overline X)+e.\)
Therefore \(\overline q' = 2\overline X\cdot\overline X' = 2\overline X\cdot G_{\alpha,\kappa}(\overline X) + 2\overline X\cdot e.\)
The tangency of \(X\) and \(\mathcal W_M\) (\eqref{eq:rd-W-tangent}) gives \(2\overline X\cdot G_{\alpha,\kappa}(\overline X) = -2\kappa(\overline q-1)\overline q.\)
Hence \(\overline q' = -2\kappa(\overline q-1)\overline q + 2\overline X\cdot e.\)

By definition ($\overline X$ is the spatial average of points in the radius-$R$ ball), \(\|\overline X(t)\| \le \frac{1}{|\Omega_L|} \int_{\Omega_L} \|X(y,t)\|\,dy \le R.\)

Using \eqref{eq:rd-mean-error-epsilon-bound}, we obtain
\begin{align*}
|2\overline X(t)\cdot e(t)|
&\le
2\|\overline X(t)\|\,\|e(t)\| \\
&\le
4RK_RC_L\varepsilon e^{-\gamma t} \\
&\le
\frac{\kappa}{2},
\end{align*}
where in the last line we used the assumption \(4RK_RC_L\varepsilon \le \frac{\kappa}{2}\).
Thus
\[
-2\kappa(\overline q-1)\overline q-\frac{\kappa}{2}
\le
\overline q'
\le
-2\kappa(\overline q-1)\overline q+\frac{\kappa}{2}.
\]
Note that at \(\overline q = 1/2\), the lower bound is 0, and that at \(\overline q = 2\) the upper bound is negative. Since \(\overline q(0)\in [3/4,5/4]\subset [1/2,2]\) from the start by assumption \(\frac34 \le \overline q(0) \le \frac54\), it must therefore stay in \([1/2,2]\): \(\frac12\le\overline q(t)\le2\) for \(t\ge0\).
This proves the asserted bounds on \(\overline q(t)\).

We next prove the lower bound for $\overline s$. Since \(\overline X(0) = X_0+\overline\zeta,\) one has \(|\overline s(0)-s_0| \le \|\overline\zeta\| \le \varepsilon.\)
Therefore, by the assumption \(\varepsilon \le \frac{s_0}{4}\), \(\overline s(0) \ge s_0-\varepsilon \ge \frac{3s_0}{4}>0.\)

Let
\[
T_s
:=
\sup\left\{
T>0:
\overline s(t)>0
\text{ for every }0\le t<T
\right\}.
\]
By \(\overline s(0)\ge\frac{3s_0}{4}>0\), we must at least have $T_s>0$.

On $[0,T_s)$, as written above, the first coordinate of \(\overline X'\) satisfies \(\overline s' = -\alpha\overline s\mathcal A_M(\overline X) - \kappa(\overline q-1)\overline s + e_s.\)
By \(\frac12\le\overline q(t)\le2\), \(|\overline q-1|\le1.\)
Since $\overline s>0$ on $[0,T_s)$ and $|\mathcal A_M(\overline X)|\le A_R$, it follows that \(\overline s' \ge -B\overline s-\|e(t)\|.\)

Multiplying both sides of \(\overline s' \ge -B\overline s-\|e(t)\|\) by $e^{Bt}$ and integrating in time gives
\[
\overline s(t)
\ge
e^{-Bt}\overline s(0)
-
\int_0^t
e^{-B(t-v)}
\|e(v)\|\,dv
\qquad
(0\le t<T_s).
\]
Using \eqref{eq:rd-mean-error-epsilon-bound}, we obtain
\[
\overline s(t)
\ge
e^{-Bt}\overline s(0)
-
2K_RC_L\varepsilon
\int_0^t
e^{-B(t-v)}e^{-\gamma v}\,dv.
\]
Since $\gamma>B$ by assumption,
\begin{align*}
\int_0^t
e^{-B(t-v)}e^{-\gamma v}\,dv
&=
e^{-Bt}
\int_0^t
e^{-(\gamma-B)v}\,dv \\
&\le
\frac{e^{-Bt}}{\gamma-B}.
\end{align*}
Therefore \(\overline s(t) \ge e^{-Bt} \left( \overline s(0) - \frac{2K_RC_L\varepsilon}{\gamma-B} \right).\)

By \(\overline s(0)\ge\frac{3s_0}{4}>0\) and \(\frac{2K_RC_L\varepsilon}{\gamma-B} \le \frac{s_0}{4}\),
\[
\overline s(t)
\ge
e^{-Bt}
\left(
\frac{3s_0}{4}-\frac{s_0}{4}
\right)
=
\frac{s_0}{2}e^{-Bt}
\qquad
(0\le t<T_s).
\]
If $T_s<\infty$, then continuity and \(\overline s(t)\ge\frac{s_0}{2}e^{-Bt}\) give \(\overline s(T_s) \ge \frac{s_0}{2}e^{-BT_s}>0.\)
This is a contradiction (of the definition of $T_s$). Hence \(T_s=\infty\), as desired. The estimate \(\overline s(t)\ge\frac{s_0}{2}e^{-Bt}\) therefore holds for all $t\ge0$, which is the asserted lower bound on \(\overline s(t)\).
\end{proof}

\subsubsection{The perturbation $\mathcal E$ after reparameterizing time}

Lemma~\ref{lem:rd-mean-radius-chart} gives \(\overline q(t)\ge\frac12\) and \(\overline s(t) \ge \frac{s_0}{2}e^{-Bt}\).
Returning to the perturbation $\mathcal E$ in \eqref{eq:rd-induced-error-def}, we see that its numerator contains both $e$ and $\overline Z e_s$. Since \(\overline Z=\frac{\overline z}{\overline s}\), this numerator can grow by one power of $1/\overline s$. The denominator already contains $\overline s^D$. Thus the worst possible factor is \(\overline s^{-(D+1)}\).

The error $e(t)$ decays like $e^{-\gamma t}$, while the preceding lemma allows $\overline s^{-(D+1)}$ to grow like $e^{(D+1)Bt}$. We therefore require \(\gamma>(D+1)B.\)
Under this condition, the decay of $e$ is faster than the possible growth caused by division by $\overline s^{D+1}$.

At this point, we know that the time change $\tau(t)$ is strictly increasing, but we have not yet proved that $\tau(t)\to\infty$. Define \(\tau_\infty := \lim_{t\to\infty}\tau(t) \in(0,\infty].\)
The function $\mathcal E$ is presently defined on the interval \([0,\tau_\infty).\)
A later lemma will prove that $\tau_\infty=\infty$.

\begin{lemma}[Uniform bound for the induced ODE perturbation]
\label{lem:rd-uniform-induced-error}
Assume the conclusions of Lemma~\ref{lem:rd-mean-radius-chart}. Suppose in addition that \(\gamma>(D+1)B.\)

Then \(\|\mathcal E\|_{L^\infty([0,\tau_\infty))} \le C_{\mathrm{ODE}}(X_0)\varepsilon,\) where
\begin{equation}
C_{\mathrm{ODE}}(X_0)
:=
\frac{
8RK_RC_L
}{
\alpha(s_0/2)^{D+1}
}.
\label{eq:rd-C-ODE-def}
\end{equation}
\end{lemma}

\begin{proof}
By \eqref{eq:rd-induced-error-def},
\[
\|\mathcal E(\tau(t))\|
\le
\frac{
\|e_z(t)\|
+
\|\overline Z(t)\|\,|e_s(t)|
}{
\alpha\overline q(t)\overline s(t)^D
}.
\]
Since \(\|e_z(t)\|\le\|e(t)\|\), \(|e_s(t)|\le\|e(t)\|\), and \(\overline q(t)\ge\frac12\), we obtain
\begin{equation}
\|\mathcal E(\tau(t))\|
\le
\frac{
2\bigl(1+\|\overline Z(t)\|\bigr)\|e(t)\|
}{
\alpha\overline s(t)^D
}.
\label{eq:rd-induced-error-second-bound}
\end{equation}

Moreover, \(\|\overline z(t)\| \le \|\overline X(t)\| \le R.\)
Therefore \(\|\overline Z(t)\| = \frac{\|\overline z(t)\|}{\overline s(t)} \le \frac{R}{\overline s(t)}.\)
Since \(0<\overline s(t) \le \|\overline X(t)\| \le R,\) one has \(1+\frac{R}{\overline s(t)} \le \frac{2R}{\overline s(t)}.\)
Combining \eqref{eq:rd-induced-error-second-bound}, \(\|\overline Z(t)\|\le R/\overline s(t)\), and \(1+R/\overline s(t)\le2R/\overline s(t)\) gives \(\|\mathcal E(\tau(t))\| \le \frac{ 4R\|e(t)\| }{ \alpha\overline s(t)^{D+1} }.\)

Using \eqref{eq:rd-mean-error-epsilon-bound} and \(\overline s(t)\ge\frac{s_0}{2}e^{-Bt}\), we obtain
\begin{align*}
\|\mathcal E(\tau(t))\|
&\le
\frac{
4R
\left(
2K_RC_L\varepsilon e^{-\gamma t}
\right)
}{
\alpha
\left(
(s_0/2)e^{-Bt}
\right)^{D+1}
} \\
&=
\frac{
8RK_RC_L
}{
\alpha(s_0/2)^{D+1}
}
\varepsilon
e^{-(\gamma-(D+1)B)t}.
\end{align*}

By the assumption \(\gamma>(D+1)B\), \(\gamma-(D+1)B>0.\)
Hence \(e^{-(\gamma-(D+1)B)t}\le1\) for \(t\ge0\).
It follows that \(\|\mathcal E(\tau(t))\|\le C_{\mathrm{ODE}}(X_0)\varepsilon\) for \(t\ge0\).
Since $t\mapsto\tau(t)$ is strictly increasing and has image $[0,\tau_\infty)$, this is equivalent to \(\|\mathcal E\|_{L^\infty([0,\tau_\infty))} \le C_{\mathrm{ODE}}(X_0)\varepsilon.\)
This is the asserted bound on \(\|\mathcal E\|_{L^\infty([0,\tau_\infty))}\).
\end{proof}

The encoding of a configuration \(x_0\) onto the shifted sphere is dependent on the configuration in the sense that \(s_0\) depends on \(x_0\). Thus the constant $C_{\mathrm{ODE}}(X_0)$, and consequently the allowed size of the initial spatial perturbation, also depend on $x_0$. However, once the initial point has been fixed, Lemma~\ref{lem:rd-uniform-induced-error} makes the decoded (mean) perturbation as small as is required by Proposition~\ref{prop:poly-growth-closure}, provided $\varepsilon$ is chosen sufficiently small.

Two facts remain to be proven before Proposition~\ref{prop:poly-growth-closure} can be applied and the reaction-diffusion system can be used to simulate a Turing machine \(M\): a final estimate on the difference between the decoded state at each spatial point and the decoded spatial mean, and the fact that the reparameterization of time extends to infinity. These are the subjects of the next two lemmas.

\subsubsection{Decoding at each spatial point}

The previous lemmas control the spatial mean \(\overline X\) of the compactified state. After projective decoding, this mean will be the trajectory to which Proposition~\ref{prop:poly-growth-closure} is applied. The final reaction-diffusion simulation theorem, however, must control the decoded state at every spatial point, not only its spatial mean. The purpose of the next lemma is to pass from the estimate for $\overline X(t)$ to an estimate for $X(y,t)$.

In particular, the diffusion term gives us \eqref{eq:rd-fluctuation-epsilon-bound}, \(\|X(y,t)-\overline X(t)\| \leq 2C_L\varepsilon e^{-\gamma t}.\)
To compare the corresponding decoded variables, we must estimate \(\Pi(X(y,t))-\Pi(\overline X(t))\), where \(\Pi(s,z)=\frac{z}{s}\).
The only difficulty is that $\Pi$ becomes sensitive to perturbations when $s$ is small. 

Lemma~\ref{lem:rd-mean-radius-chart} gives a lower bound for the mean coordinate $\overline s(t)$. Together with \eqref{eq:rd-fluctuation-epsilon-bound}, this gives a similar lower bound for the pointwise coordinate \(s(y,t)\) along the line segment joining $X(y,t)$ to $\overline X(t)$. One finds that the derivative of $\Pi$ grows at most like $s^{-2}$. Thus the possible growth caused by projective decoding is at most $e^{2Bt}$, while spatial fluctuations of course decay like $e^{-\gamma t}$. The condition \(\gamma>2B\) ensures that the decay is faster than this possible growth.

\begin{lemma}[Spatial decoding error]
\label{lem:rd-spatial-decoding-error}
Assume the hypotheses and conclusions of Lemma~\ref{lem:rd-mean-radius-chart}. Suppose in addition that \(2C_L\varepsilon \le \frac{s_0}{4}\) and \(\gamma>2B.\)
Then 
\begin{equation}
\sup_{y\in\Omega_L}
\left\|
\Pi(X(y,t))
-
\Pi(\overline X(t))
\right\|
\le
C_{\mathrm{sp}}(X_0)\varepsilon
\qquad
(t\ge0),
\label{eq:rd-spatial-decoding-bound}
\end{equation}
where one may take
\begin{equation}
C_{\mathrm{sp}}(X_0)
:=
2C_L
\left(
\frac{4}{s_0}
+
\frac{16R}{s_0^2}
\right).
\label{eq:rd-C-sp-def}
\end{equation}
\end{lemma}

\begin{proof}
By \eqref{eq:rd-fluctuation-epsilon-bound}, \(\|\widetilde X(\cdot,t)\|_{L^\infty(\Omega_L)} \le 2C_L\varepsilon e^{-\gamma t}.\)
In particular, \(|s(y,t)-\overline s(t)| \le 2C_L\varepsilon e^{-\gamma t}.\)

Using the lower bound \(\overline s(t)\ge\frac{s_0}{2}e^{-Bt}\), we obtain
\begin{align*}
s(y,t)
&\ge
\overline s(t)
-
|s(y,t)-\overline s(t)| \\
&\ge
\frac{s_0}{2}e^{-Bt}
-
2C_L\varepsilon e^{-\gamma t}.
\end{align*}

Since $\gamma>2B$, one also has $\gamma>B$. Therefore \(e^{-\gamma t} \le e^{-Bt}.\)
Together with \(2C_L\varepsilon \le \frac{s_0}{4}\), this gives
\begin{align*}
s(y,t)
&\ge
\frac{s_0}{2}e^{-Bt}
-
2C_L\varepsilon e^{-Bt} \\
&\ge
\frac{s_0}{4}e^{-Bt}.
\end{align*}
Thus \(s(y,t)\ge\frac{s_0}{4}e^{-Bt}>0\) for \(y\in\Omega_L\) and \(t\ge0\).
In particular, $\Pi(X(y,t))$ is defined for every $y$ and $t$. For fixed $y$ and $t$, consider the line segment \(X_\theta(y,t):=\overline X(t)+\theta\bigl(X(y,t)-\overline X(t)\bigr)\), with \(0\le\theta\le1\).
Since both $X(y,t)$ and $\overline X(t)$ lie in a (convex) radius-$R$ ball, \(\|X_\theta(y,t)\|\le R\) for \(0\le\theta\le1\).

Let $s_\theta(y,t)$ denote the first coordinate of $X_\theta(y,t)$. By \(\overline s(t)\ge\frac{s_0}{2}e^{-Bt}\) and \(s(y,t)\ge\frac{s_0}{4}e^{-Bt}>0\),
\begin{align*}
s_\theta(y,t)
&=
(1-\theta)\overline s(t)
+
\theta s(y,t) \\
&\ge
\frac{s_0}{4}e^{-Bt}.
\end{align*}

For $X=(s,z)$ with $s>0$, the derivative formula \eqref{eq:rd-Pi-derivative} gives \(D\Pi_{(s,z)}(\xi,\zeta) = \frac{\zeta}{s} - \frac{z\xi}{s^2},\) so
\begin{equation}
\|D\Pi_{(s,z)}\|
\le
\frac{1}{s}
+
\frac{\|z\|}{s^2}.
\label{eq:rd-Pi-derivative-bound}
\end{equation}
Along the segment \(X_\theta(y,t)\), one has \(\|z_\theta(y,t)\| \le \|X_\theta(y,t)\| \le R\) and \(s_\theta(y,t) \ge \frac{s_0}{4}e^{-Bt}.\)
Therefore \(\|D\Pi_{X_\theta(y,t)}\| \le \frac{4}{s_0}e^{Bt} + \frac{16R}{s_0^2}e^{2Bt}.\)

Using the mean value theorem, \(\|D\Pi_{X_\theta(y,t)}\| \le \frac{4}{s_0}e^{Bt} + \frac{16R}{s_0^2}e^{2Bt}\), and \eqref{eq:rd-fluctuation-epsilon-bound}, we can finally write
\begin{align*}
\left\|
\Pi(X(y,t))
-
\Pi(\overline X(t))
\right\|
&\le
\left(
\frac{4}{s_0}e^{Bt}
+
\frac{16R}{s_0^2}e^{2Bt}
\right)
\|X(y,t)-\overline X(t)\| \\
&\le
2C_L\varepsilon
\left(
\frac{4}{s_0}e^{-(\gamma-B)t}
+
\frac{16R}{s_0^2}e^{-(\gamma-2B)t}
\right).
\end{align*}

Since $\gamma>2B$, both exponential factors in the last line are at most $1$. Hence
\[
\left\|
\Pi(X(y,t))
-
\Pi(\overline X(t))
\right\|
\le
2C_L
\left(
\frac{4}{s_0}
+
\frac{16R}{s_0^2}
\right)
\varepsilon.
\]
Taking the supremum over $y\in\Omega_L$ yields \eqref{eq:rd-spatial-decoding-bound}.
\end{proof}

Lemma~\ref{lem:rd-spatial-decoding-error} shows that every spatial point has the same decoded state as the spatial mean, up to an error of order $\varepsilon$, uniformly for all time. When the lemma is used below, the stronger condition \(\gamma>(D+1)B\) from Lemma~\ref{lem:rd-uniform-induced-error} will already be in force. Since $D\ge1$, that condition also implies $\gamma>2B$.

It remains to show that the reparameterized time $\tau(t)$ stretches to infinity. The reaction-diffusion solution is global in the physical time $t$, but this alone does not show that it simulates the polynomial ODE for every $\tau\ge0$. If $\overline s(t)$ became small sufficiently rapidly, we might in principle see that \(\int_0^\infty \alpha\overline q(t)\overline s(t)^{D-1}\,dt <\infty.\)
The next lemma rules this out.

\subsubsection{The reparameterized time stretches to infinity}
The proof uses the global existence of solutions provided by Proposition~\ref{prop:poly-growth-closure}: suppose, for contradiction, that the reparameterized time has a maximum, \(0\le\tau<\tau_\infty.\)
One may then extend the perturbation $\mathcal E$ beyond $\tau_\infty$, without increasing its size, and Proposition~\ref{prop:poly-growth-closure} still gives a global perturbed ODE solution. On the compact interval $[0,\tau_\infty]$, this global ODE solution is bounded. Since \(\overline q\) is bounded away from zero, boundedness of the solution provided by Proposition~\ref{prop:poly-growth-closure} forces $\overline s$ to be bounded away from zero. The derivative $d\tau/dt$ is then bounded below by a positive constant, which is incompatible with a finite value of $\tau_\infty$.

The estimates in the preceding lemmas were written using the Euclidean norm. In the following lemma, the allowed value of $\varepsilon$ will be decreased by a fixed norm-equivalence factor so that the perturbation and initial-condition bounds are also at most $\delta_{\mathrm{pol}}$ in the infinity norm used by Proposition~\ref{prop:poly-growth-closure}.

\begin{lemma}[No finite loss of ODE time]
\label{lem:rd-no-finite-loss-time}
Let \(\overline X(t)=\bigl(\overline s(t),\overline z(t)\bigr)\) for \(t\ge0\) be globally defined, and suppose that \(\overline s(t)>0\) and \(\overline q(t)=\|\overline X(t)\|^2\ge q_->0\) for \(t\ge0\).
Define \(\overline Z(t) = \frac{\overline z(t)}{\overline s(t)}\) and \(\tau\) by \(\tau(0)=0\) and \(\frac{d\tau}{dt}=\alpha\overline q(t)\overline s(t)^{D-1}\).
Let \(\tau_\infty = \lim_{t\to\infty}\tau(t).\)
Suppose that, when regarded as a function of $\tau\in[0,\tau_\infty)$, the decoded mean \(\overline Z\) satisfies \(\frac{d\overline Z}{d\tau} = \mathcal P_M(\overline Z)+\mathcal E(\tau).\)
Suppose also that, for some exactly encoded initial configuration $x_0$, \(\sup_{0\le\tau<\tau_\infty} \|\mathcal E(\tau)\|_\infty \le \delta_{\mathrm{pol}}\) and
\[
\|\overline Z(0)-Z_{\mathrm{init}}(x_0)\|_\infty
\le
\min\left\{
\delta_{\mathrm{pol}},
\frac{\rho_{\mathrm{pol}}}{2}
\right\}.
\]
Then \(\tau(t)\longrightarrow\infty\) as \(t\to\infty\).
\end{lemma}

\begin{proof}
Suppose, for the sake of contradiction, that \(\tau_\infty<\infty.\)
Extend $\mathcal E$ to a measurable function \(\widehat{\mathcal E}:[0,\infty)\to\R^N\) by setting
\[
\widehat{\mathcal E}(\tau)
:=
\begin{cases}
\mathcal E(\tau),
&
0\le\tau<\tau_\infty,
\\[2mm]
0,
&
\tau\ge\tau_\infty.
\end{cases}
\]
This extension satisfies \(\|\widehat{\mathcal E}\|_{L^\infty([0,\infty))} \le \delta_{\mathrm{pol}}\) in the sup norm. Proposition~\ref{prop:poly-growth-closure}, applied with the initial condition $\overline Z(0)$, therefore gives a globally defined solution \(\widehat Z:[0,\infty)\to\R^N\) of \(\frac{d\widehat Z}{d\tau}=\mathcal P_M(\widehat Z)+\widehat{\mathcal E}(\tau)\), with \(\widehat Z(0)=\overline Z(0)\).
On the interval $[0,\tau_\infty)$, by the assumption \(\frac{d\overline Z}{d\tau} = \mathcal P_M(\overline Z)+\mathcal E(\tau)\), the functions $\widehat Z$ and $\overline Z$ solve the same perturbed ODE with the same initial condition. Since $\mathcal P_M$ is polynomial and therefore locally Lipschitz, uniqueness gives \(\overline Z(\tau)=\widehat Z(\tau)\) for \(0\le\tau<\tau_\infty\).

The function $\widehat Z$ is continuous on the compact interval $[0,\tau_\infty]$. Hence there is a finite constant \(K_\tau := \max_{0\le\tau\le\tau_\infty} \|\widehat Z(\tau)\| <\infty.\)
By \(\overline Z(\tau)=\widehat Z(\tau)\) for \(0\le\tau<\tau_\infty\), \(\|\overline Z(t)\|\le K_\tau\) for \(t\ge0\).
Since \(\overline z(t) = \overline s(t)\overline Z(t),\) one has \(\overline q(t) = \overline s(t)^2 + \|\overline z(t)\|^2 = \overline s(t)^2 \left( 1+\|\overline Z(t)\|^2 \right).\)
Using \(\overline q(t)\ge q_->0\) and \(\|\overline Z(t)\|\le K_\tau\), we obtain \(q_- \le \overline s(t)^2 \left( 1+K_\tau^2 \right).\)
Therefore \(\overline s(t)\ge s_-:=\sqrt{\frac{q_-}{1+K_\tau^2}}>0\) for \(t\ge0\).

It follows from \(d\tau/dt=\alpha\overline q(t)\overline s(t)^{D-1}\) that
\begin{align*}
\frac{d\tau}{dt}
&=
\alpha\overline q(t)\overline s(t)^{D-1} \\
&\ge
\alpha q_-s_-^{D-1}
=:c_\tau>0.
\end{align*}
Thus \(\tau(t)\ge c_\tau t\) for \(t\ge0\).
This tends to infinity as $t\to\infty$, which is a contradiction (of the assumption that $\tau(t)$ has a maximum $\tau_\infty$). Hence \(\tau_\infty=\infty,\) which is \(\tau(t)\longrightarrow\infty\) as \(t\to\infty\).
\end{proof}

\subsection{Robust reaction-diffusion simulation}
\label{sec:rd-main-theorem}

We now combine all the preceding estimates with Proposition~\ref{prop:poly-growth-closure}, which supplies the system of polynomial ODEs which form the reaction part of the reaction-diffusion system, and which carry out the Turing machine simulation. Fix a target accuracy $0<\eta<1/4$, and apply Proposition~\ref{prop:poly-growth-closure} with \(\rho=\frac{\eta}{4}\) and \(\eta=\frac{\eta}{2}\). Let \(N\), \(\mathcal P_M:\R^N\to\R^N\), and \(\delta_{\mathrm{pol}}>0\) be the objects supplied by that proposition. In the compactification constructed above, take \(D\ge \max\{1,\deg\mathcal P_M\}.\)
The remaining parameters (relating to the compactification) can be chosen freely. Since $\beta_{\mathrm{rd}}>\rho_{\mathrm{rd}}$, choose \(1<R<\frac{\beta_{\mathrm{rd}}}{\rho_{\mathrm{rd}}}.\)
For example, one may take $\beta_{\mathrm{rd}}=2$, $\rho_{\mathrm{rd}}=1$, and $R=3/2$. Recall the constants \(K_R=\sup_{\|X\|\le R}\|DG_{\alpha,\kappa}(X)\|\), \(B=\alpha A_R+\kappa\), and \(\gamma=\lambda_1-2C_LK_R\). 
By \eqref{eq:rd-KR-bound}, one has that $K_R\to0$ as $\alpha,\kappa\to0$, and clearly $B\to0$ as well. We may therefore choose $\alpha,\kappa>0$ so that \(2C_LK_R<\lambda_1\) and \(\gamma>(D+1)B\).
These choices fix the polynomial reaction part of the system, $F_{\alpha,\kappa}$ (note that these choices depend on $M$, $L$, and $\eta$, but not on the initial configuration or on \(u\)).

In the below, we initialize the reaction-diffusion system near a compactified and then shifted version of the ideal ODE initialization. The preceding propositions ensure that the concentrations remain in a fixed positive range, and that diffusion makes any spatially nonconstant part decay, so that the spatial mean of the field satisfies the compactified ODE up to a small error which, by Lemmas~\ref{lem:rd-mean-radius-chart} and \ref{lem:rd-uniform-induced-error}, remains smaller than the magnitude of perturbations tolerated by Proposition~\ref{prop:poly-growth-closure}.

\begin{theorem}[Robust reaction-diffusion simulation]
\label{thm:rd-robust-simulation}
Fix a Turing machine $M$, a length $L>0$, and an accuracy $0<\eta<1/4$. Apply Proposition~\ref{prop:poly-growth-closure} with accuracy \(\rho_{\mathrm{pol}}=\frac{\eta}{4}\) and \(\eta_{\mathrm{pol}}=\frac{\eta}{2}\), and construct the polynomial reaction field \(F_{\alpha,\kappa}:\R^{N+1}\to\R^{N+1}\) as above, with the choices \(1<R<\frac{\beta_{\mathrm{rd}}}{\rho_{\mathrm{rd}}}\), \(2C_LK_R<\lambda_1\), and \(\gamma>(D+1)B\). 

For every exact initial configuration $x_0\in\mathcal C_M$, there is a constant \(\varepsilon_{\mathrm{rd}} = \varepsilon_{\mathrm{rd}}(M,L,\eta,x_0)>0\) with the following property (uniformly over every velocity field $u$ satisfying the assumptions in Section~\ref{sec:rd-system}).

Define
\[
X_{\mathrm{rd}}^0(x_0)
:=
\frac{(1,Z_{\mathrm{init}}(x_0))}
{\sqrt{1+\|Z_{\mathrm{init}}(x_0)\|^2}}
=:
(s_0,z_{\mathrm{rd}}^0)
\in\mathbb S_+^N,
\]
so that \(s_0 = \frac{1}{\sqrt{1+\|Z_{\mathrm{init}}(x_0)\|^2}} >0.\)
Set \(r_{\mathrm{rd}}^0(x_0) := b_{\mathrm{rd}} + \rho_{\mathrm{rd}}X_{\mathrm{rd}}^0(x_0).\)
Let \(\xi\in C(\overline{\Omega_L};\R^{N+1})\) satisfy \(\|\xi\|_{L^\infty(\Omega_L)} \le \rho_{\mathrm{rd}}\varepsilon_{\mathrm{rd}},\) and consider the Neumann problem
\begin{equation}
\partial_t r + u(y,t)\cdot\nabla r
=
\Delta r+F_{\alpha,\kappa}(r),
\qquad
\partial_\nu r=0,
\qquad
r(y,0)=r_{\mathrm{rd}}^0(x_0)+\xi(y).
\label{eq:rd-final-PDE}
\end{equation}

Then \eqref{eq:rd-final-PDE} has a unique global mild solution \(r\in C\bigl([0,\infty);C(\overline{\Omega_L};\R^{N+1})\bigr).\)
Moreover, every component satisfies \(\beta_{\mathrm{rd}}-\rho_{\mathrm{rd}}R \le r_\ell(y,t) \le \beta_{\mathrm{rd}}+\rho_{\mathrm{rd}}R\) for every $1\le\ell\le N+1$, every $y\in\Omega_L$, and every $t\ge0$.

Furthermore, define \(X(y,t):=\frac{r(y,t)-b_{\mathrm{rd}}}{\rho_{\mathrm{rd}}}\) and \(\overline X(t):=\frac{1}{|\Omega_L|}\int_{\Omega_L}X(y,t)\,dy=:(\overline s(t),\overline z(t))\).
Then $\overline s(t)>0$ for every $t\ge0$. Set \(\overline Z(t):=\frac{\overline z(t)}{\overline s(t)}\), \(\tau(0)=0\), and
\begin{equation}
\frac{d\tau}{dt}
=
\alpha\|\overline X(t)\|^2
\overline s(t)^{D-1}.
\label{eq:rd-final-time-change}
\end{equation}
The map $\tau:[0,\infty)\to[0,\infty)$ is strictly increasing and onto. Let $t=t(\tau)$ denote its inverse and define \(\widehat Z(\tau) := \overline Z(t(\tau)).\)
Then there is a measurable function \(\mathcal E:[0,\infty)\to\R^N\) such that
\begin{equation}
\frac{d\widehat Z}{d\tau}
=
\mathcal P_M(\widehat Z)+\mathcal E(\tau),
\qquad
\|\mathcal E\|_{L^\infty([0,\infty))}
\le
\delta_{\mathrm{pol}},
\label{eq:rd-final-mean-perturbed-ODE}
\end{equation}
and \(\|\widehat Z(0)-Z_{\mathrm{init}}(x_0)\|_\infty \le \delta_{\mathrm{pol}}.\)

Furthermore, if \(Z(y,t) := \Pi(X(y,t)),\) then
\begin{equation}
\sup_{y\in\Omega_L}
\|Z(y,t)-\widehat Z(\tau(t))\|
\le
\frac{\eta}{2}
\qquad
(t\ge0).
\label{eq:rd-final-spatial-state-error}
\end{equation}
Write \(Z(y,t) = (\omega,g,x_1,x_2,a)(y,t)\) and \(\widehat Z(\tau) = (\widehat\omega,\widehat g,\widehat x_1,\widehat x_2,\widehat a)(\tau),\) and let $\widehat\vartheta$ be the internal time determined by the clock component $\widehat\omega$ of the decoded mean trajectory. For $i\in\{1,2\}$ and $j\ge0$, define the corresponding physical-time windows by \(J_{i,\mathrm{rd}}(j) := \left\{ t\ge0: \tau(t)\in J_i^{\widehat\vartheta}(j) \right\}.\)
Then
\begin{equation}
\sup_{y\in\Omega_L}
\|x_2(y,t)-\psi^{[j]}(x_0)\|_\infty
\le
\eta
\qquad
\left(t\in J_{1,\mathrm{rd}}(j)\right),
\label{eq:rd-final-x2-simulation}
\end{equation}
and
\begin{equation}
\sup_{y\in\Omega_L}
\|x_1(y,t)-\psi^{[j+1]}(x_0)\|_\infty
\le
\eta
\qquad
\left(t\in J_{2,\mathrm{rd}}(j)\right).
\label{eq:rd-final-x1-simulation}
\end{equation}
Thus the reaction-diffusion system simulates every step of $M$ from sufficiently small spatially-dependent perturbations of the encoded initial concentration.
\end{theorem}

\begin{proof}
Fix $x_0\in\mathcal C_M$, and abbreviate \(X_0:=X_{\mathrm{rd}}^0(x_0)\). Write the initial condition in normalized variables as \(X(y,0)=X_0+\zeta(y)\), with \(\zeta(y):=\frac{\xi(y)}{\rho_{\mathrm{rd}}}\).
Then \(\|\zeta\|_{L^\infty(\Omega_L)} \le \varepsilon_{\mathrm{rd}}\).

Let $C_{\mathrm{ODE}}(x_0)$ and $C_{\mathrm{sp}}(x_0)$ denote the constants in \eqref{eq:rd-C-ODE-def} and \eqref{eq:rd-C-sp-def}, evaluated at $X_0$. Define also \(C_{\Pi,0}(x_0) := \frac{2}{s_0} + \frac{4R}{s_0^2}.\)

Since \(\gamma>(D+1)B\) implies $\gamma>B$, shrink $\varepsilon_{\mathrm{rd}}>0$ small enough for all of the following to hold: \(\varepsilon_{\mathrm{rd}}\le R-1\), \(\varepsilon_{\mathrm{rd}}\le\frac{1}{10}\), \(4RK_RC_L\varepsilon_{\mathrm{rd}}\le\frac{\kappa}{2}\), \(\varepsilon_{\mathrm{rd}}\le\frac{s_0}{4}\), \(\frac{2K_RC_L\varepsilon_{\mathrm{rd}}}{\gamma-B}\le\frac{s_0}{4}\), \(2C_L\varepsilon_{\mathrm{rd}}\le\frac{s_0}{4}\), \(C_{\mathrm{ODE}}(x_0)\varepsilon_{\mathrm{rd}}\le\delta_{\mathrm{pol}}\), \(C_{\mathrm{sp}}(x_0)\varepsilon_{\mathrm{rd}}\le\frac{\eta}{2}\), and finally \(C_{\Pi,0}(x_0)\varepsilon_{\mathrm{rd}} \le \min\left\{ \delta_{\mathrm{pol}}, \frac{\rho_{\mathrm{pol}}}{2} \right\}.\)

Since the constant \(C_L\) in \eqref{eq:rd-heat-gap} is independent of the particular field \(u\), so are all other constants in these conditions. Hence the same $\varepsilon_{\mathrm{rd}}$ works uniformly for every $u$. Since $\|X_0\|=1$, \(X(y,0)=X_0+\zeta(y)\) and \(\varepsilon_{\mathrm{rd}}\le R-1\) give \(\|X(\cdot,0)\|_{L^\infty(\Omega_L)} \le 1+\varepsilon_{\mathrm{rd}} \le R.\)
Lemma~\ref{lem:rd-radial-barrier} therefore gives a unique global mild solution and \(\|X(\cdot,t)\|_{L^\infty(\Omega_L)}\le R\) for \(t\ge0\).
The upper and lower bounds on the concentrations, \(\beta_{\mathrm{rd}}-\rho_{\mathrm{rd}}R \le r_\ell(y,t) \le \beta_{\mathrm{rd}}+\rho_{\mathrm{rd}}R\), also follow from Lemma~\ref{lem:rd-radial-barrier} and the choice \( 1 < R < \beta_{\rm rd}/\rho_{\rm rd}\).

Let the spatially-averaged perturbation be denoted \(\overline\zeta := \frac{1}{|\Omega_L|} \int_{\Omega_L}\zeta(y)\,dy.\)
Then \(\overline X(0)=X_0+\overline\zeta\) and \(\|\overline\zeta\|\le\varepsilon_{\mathrm{rd}}\).
Since $\|X_0\|=1$, \(1-\varepsilon_{\mathrm{rd}} \le \|\overline X(0)\| \le 1+\varepsilon_{\mathrm{rd}}.\)
Using $\varepsilon_{\mathrm{rd}}\le1/10$, we can write \(\frac34 \le \|\overline X(0)\|^2 \le \frac54.\)
Along with the conditions \(2C_LK_R<\lambda_1\), \(\gamma>(D+1)B\), \(4RK_RC_L\varepsilon_{\mathrm{rd}}\le\frac{\kappa}{2}\), \(\varepsilon_{\mathrm{rd}}\le\frac{s_0}{4}\), \(\frac{2K_RC_L\varepsilon_{\mathrm{rd}}}{\gamma-B}\le\frac{s_0}{4}\), \(2C_L\varepsilon_{\mathrm{rd}}\le\frac{s_0}{4}\), and \(\frac34\le\|\overline X(0)\|^2\le\frac54\), every hypothesis of Lemma~\ref{lem:rd-mean-radius-chart} is therefore verified. Hence \(\frac12\le\|\overline X(t)\|^2\le2\) and \(\overline s(t)\ge\frac{s_0}{2}e^{-Bt}>0\) for \(t\ge0\).
Thus the decoded mean is defined for all \(t \ge 0\).

We next want to prove \(\|\widehat Z(0)-Z_{\mathrm{init}}(x_0)\|_\infty \le \delta_{\mathrm{pol}}\). By Lemma~\ref{lem:rd-uniform-induced-error} and \(C_{\mathrm{ODE}}(x_0)\varepsilon_{\mathrm{rd}}\le\delta_{\mathrm{pol}}\), the perturbation satisfies \(\|\mathcal E\|_{L^\infty([0,\tau_\infty))} \le C_{\mathrm{ODE}}(x_0)\varepsilon_{\mathrm{rd}} \le \delta_{\mathrm{pol}},\) where \(\tau_\infty := \lim_{t\to\infty}\tau(t)\).
As for the decoded mean, with $0\le\theta\le1$ set \(X_\theta^0 := X_0+\theta\overline\zeta.\)
By \(\varepsilon_{\mathrm{rd}}\le R-1\) and \(\varepsilon_{\mathrm{rd}}\le\frac{s_0}{4}\), \(\|X_\theta^0\|\le1+\varepsilon_{\mathrm{rd}}\le R\) and \(s_\theta^0\ge s_0-\varepsilon_{\mathrm{rd}}\ge\frac{s_0}{2}\).
The derivative estimate \eqref{eq:rd-Pi-derivative-bound} then gives \(\|D\Pi_{X_\theta^0}\| \le \frac{2}{s_0} + \frac{4R}{s_0^2} = C_{\Pi,0}(x_0).\)
Since \(\Pi(X_0)=Z_{\mathrm{init}}(x_0)\), the mean value theorem and \(C_{\Pi,0}(x_0)\varepsilon_{\mathrm{rd}} \le \min\left\{ \delta_{\mathrm{pol}}, \frac{\rho_{\mathrm{pol}}}{2} \right\}\) give \(\|\overline Z(0)-Z_{\mathrm{init}}(x_0)\| \le \min\left\{ \delta_{\mathrm{pol}}, \frac{\rho_{\mathrm{pol}}}{2} \right\}.\)
Since \(\|\cdot\|_\infty \le \|\cdot\|_2\) for a finite-dimensional vector, this satisfies the hypothesis of Proposition~\ref{prop:poly-growth-closure}.

As a result, Lemma~\ref{lem:rd-no-finite-loss-time}, with $q_-=1/2$, gives \(\tau(t)\longrightarrow\infty\) as \(t\to\infty\).
Thus $\tau$ is onto $[0,\infty)$, and \eqref{eq:rd-final-mean-perturbed-ODE} and \(\|\widehat Z(0)-Z_{\mathrm{init}}(x_0)\|_\infty\le\delta_{\mathrm{pol}}\) follow from Lemma~\ref{lem:rd-decoded-mean-equation}, Lemma~\ref{lem:rd-uniform-induced-error}, and \(\|\overline Z(0)-Z_{\mathrm{init}}(x_0)\| \le \min\left\{ \delta_{\mathrm{pol}}, \frac{\rho_{\mathrm{pol}}}{2} \right\}\).

Applying Proposition~\ref{prop:poly-growth-closure} to $\widehat Z$ gives \(\|\widehat x_2(\tau)-\psi^{[j]}(x_0)\|_\infty\le\frac{\eta}{2}\) for \(\tau\in J_1^{\widehat\vartheta}(j)\) and \(\|\widehat x_1(\tau)-\psi^{[j+1]}(x_0)\|_\infty\le\frac{\eta}{2}\) for \(\tau\in J_2^{\widehat\vartheta}(j)\).

Finally, \(\gamma>(D+1)B\) implies $\gamma>2B$, because $D\ge1$. This fact, together with \(2C_L\varepsilon_{\mathrm{rd}}\le\frac{s_0}{4}\), satisfy the hypotheses of Lemma~\ref{lem:rd-spatial-decoding-error}. Together with \(C_{\mathrm{sp}}(x_0)\varepsilon_{\mathrm{rd}}\le\frac{\eta}{2}\), this implies
\begin{equation}
\sup_{y\in\Omega_L}
\|Z(y,t)-\overline Z(t)\|
\le
C_{\mathrm{sp}}(x_0)\varepsilon_{\mathrm{rd}}
\le
\frac{\eta}{2}
\qquad
(t\ge0).
\label{eq:rd-final-spatial-transfer}
\end{equation}
Since \(\overline Z(t)=\widehat Z(\tau(t))\), this is \eqref{eq:rd-final-spatial-state-error}.

Finally, if $t\in J_{1,\mathrm{rd}}(j)$, then $\tau(t)\in J_1^{\widehat\vartheta}(j)$. Hence \(\|\widehat x_2(\tau)-\psi^{[j]}(x_0)\|_\infty\le\frac{\eta}{2}\) for \(\tau\in J_1^{\widehat\vartheta}(j)\) and \eqref{eq:rd-final-spatial-transfer} give
\begin{align*}
\|x_2(y,t)-\psi^{[j]}(x_0)\|_\infty
&\le
\|x_2(y,t)-\widehat x_2(\tau(t))\|_\infty \\
&\quad+
\|\widehat x_2(\tau(t))-\psi^{[j]}(x_0)\|_\infty \\
&\le
\frac{\eta}{2}
+
\frac{\eta}{2}
=
\eta.
\end{align*}
Taking the supremum over $y$ gives \eqref{eq:rd-final-x2-simulation}. The same argument, using \(\|\widehat x_1(\tau)-\psi^{[j+1]}(x_0)\|_\infty\le\frac{\eta}{2}\) for \(\tau\in J_2^{\widehat\vartheta}(j)\), gives \eqref{eq:rd-final-x1-simulation} on $J_{2,\mathrm{rd}}(j)$. This completes the proof.
\end{proof}

\subsection{Reaction-diffusion systems as computational dynamical systems}
\label{subsec:PDE-CDS}

In what sense does a reaction-diffusion system simulate a Turing machine? As in the case of finite-dimensional dynamical systems \cite{cotler_computational_2024}, we need to specify an encoder and a decoder and constrain their computational complexity. For a system described by a PDE we also have to specify how one prepares and observes the fields. A further consideration is how to identify the times at which the configuration of the Turing machine is to be decoded. Otherwise, part of the computation that we attribute to the reaction-diffusion dynamics could be performed in determining these times. In our construction, the dynamics of the clock specify when one step of the Turing machine has been simulated.

Let $M$ be a Turing machine with configuration space $S_M$ and transition map $T_M : S_M \to S_M$ (which we take to act trivially on halted configurations). Consider a reaction-diffusion system with $m$ concentration fields on a bounded domain $\Omega \subset \mathbb R^d$, and let $\mathcal X = C(\overline\Omega;\mathbb R^m)$ be equipped with the supremum norm $\|\cdot\|_{\mathcal X}$. We will consider encoders which prepare concentration profiles that are polynomial in the spatial coordinates. By the Stone--Weierstrass theorem, polynomial maps restricted to $\overline\Omega$ are dense in $\mathcal X$. On a box, even if we require the polynomial profiles to satisfy homogeneous Neumann boundary conditions, they are still dense in $\mathcal X$. For instance, on $[0,1]^d$, we can compose arbitrary polynomials with the coordinate-wise homeomorphism $y_i \mapsto 3y_i^2 - 2y_i^3$, whose derivative vanishes at both endpoints.

Rather than specifying all of the coefficients of the polynomials, the encoder may specify an arithmetic circuit which evaluates the polynomials at a given spatial coordinate. Let $\mathcal A_{d,m}$ denote the set of finite arithmetic circuit descriptions with $d$ real inputs, $m$ real outputs, and gates for addition, subtraction, and multiplication, with real constants supplied as additional inputs to the gates. For $A \in \mathcal A_{d,m}$, let $p_A : \mathbb R^d \to \mathbb R^m$ be the polynomial map computed by $A$. We define the preparation map $\mathcal J$ by
\begin{equation*}
    \mathcal J(A)(y) = p_A(y) .
\end{equation*}
The encoder must generate the circuit description, including its constants. Although the circuit computes a polynomial in the spatial coordinates, the computation that generates the circuit need not itself be polynomial in its inputs. The number of gates may grow with the length of the configuration of $M$, and we do not impose a fixed bound on the degree of the polynomials. In particular, the range of admissible encoders is not restricted to a fixed finite-dimensional space of functions. The density of polynomials in $\mathcal X$ is a statement about approximation, not about the complexity of finding an approximating polynomial.

To decode a configuration from a concentration profile $r$, we allow the decoder to measure the average concentrations over open rectangular boxes $U \subseteq \Omega$, as well as over the entire domain. We take the boxes to be of the form $U = \prod_{i=1}^d (a_i,b_i)$, with $a_i < b_i$ for every $i$, so that a measurement over a box is specified by $2d$ real numbers. We write $\mathcal Q_r$ for the oracle with these two types of queries,
\begin{equation*}
    \mathcal Q_r(U) = \frac{1}{|U|}\int_U r(y)\,dy\,,
    \qquad
    \mathcal Q_r(\mathrm{av}) = \mathcal O(r)
    = \frac{1}{|\Omega|}\int_\Omega r(y)\,dy .
\end{equation*}
Here $\mathrm{av}$ denotes a query for the global spatial averages. The boxes over which the decoder measures the concentrations may depend on the outcomes of previous queries. The decoder must specify boxes contained in $\Omega$; we do not supply a separate oracle for testing this containment. All of the queries in an invocation of the decoder refer to the same instantaneous concentration profile; the decoder does not have access to the subsequent evolution of the fields or to the circuit used to prepare them. More generally, one could consider averages of the concentrations against a fixed parametrized family of normalized test functions, with a query specifying, for instance, the location and spatial scale of the smearing function.

As in Ref.~\cite{cotler_computational_2024}, we use BSS$_{\mathsf C}$ machines with fixed semialgebraic transition maps and computable constants, augmenting the machine which implements the decoder by the observation primitives described above. Since $d$ and $m$ are fixed, we count each query to $\mathcal Q_r$ as one operation, in addition to counting the operations needed to specify the query and process its result. We regard the preparation of concentration profiles from their circuit descriptions and the measurement of spatial averages of the concentrations as given operations. In particular, we do not quantify the physical resources needed to prepare or measure the concentrations, including the precision of the preparation or measurements and the spatial resolution of the measurements.

\begin{definition}[Clocked PDE computational dynamical system]
\label{def:PDE-CDS}
Let $M = (S_M,T_M)$ be a Turing machine. A \textbf{clocked PDE computational dynamical system} (PDE-CDS) for $M$ consists of:
\begin{enumerate}
    \item A forward-invariant set $K \subseteq \mathcal X$ on which the PDE defines a global semiflow $\Phi_t : K \to K$.
    \item An encoder $\mathcal E : S_M \to K$ and a partial decoder $\mathcal D : K \rightharpoonup S_M$ of the form
    \begin{equation}
        \mathcal E(s) = \mathcal J(\mathcal E_{\mathrm{fin}}(s)),
        \label{eq:PDE-CDS-encoder}
    \end{equation}
    \begin{equation}
        \mathcal D(r) = \mathcal D_{\mathrm{fin}}^{\mathcal Q_r}(\varnothing),
        \label{eq:PDE-CDS-decoder}
    \end{equation}
    where $\mathcal E_{\mathrm{fin}} : S_M \to \mathcal A_{d,m}$ is implemented by a BSS$_{\mathsf C}$ machine, and $\mathcal D_{\mathrm{fin}}^{\mathcal Q_r}(\varnothing)$ denotes the output of a fixed BSS$_{\mathsf C}$ machine run with access to $\mathcal Q_r$ and no other input. If the decoder does not produce a configuration of $M$, then $\mathcal D(r)$ is undefined. For some prescribed complexity function $t(n)$, the encoder runs in time $O(t(n))$ in the length $n$ of its input, and the decoder, whenever it produces a configuration, runs in time $O(t(n))$ in the length $n$ of its output, including its queries to $\mathcal Q_r$. The circuit description output by $\mathcal E_{\mathrm{fin}}$ is explicit, with its gates, wiring, and constants counted toward the output length. In particular, the resulting polynomial profile can be evaluated at any spatial point in $O(t(n))$ arithmetic operations.
    \item A \emph{ready section}
    \begin{equation*}
        \Sigma = \{r \in K : h(\mathcal O_\Sigma(r)) = 0,\ g(\mathcal O_\Sigma(r)) > 0\},
    \end{equation*}
    where $\mathcal O_\Sigma : \mathcal X \to \mathbb R^k$ is a fixed collection of observations of the type specified by $\mathcal Q_r$, with the endpoints of any boxes used in these observations fixed and computable, and $h,g : \mathbb R^k \to \mathbb R$ are fixed polynomials with computable coefficients. A ready event at positive time is a crossing of $\Sigma$ at which $h(\mathcal O_\Sigma(\Phi_t(r)))$ is strictly negative immediately before the crossing and strictly positive immediately afterwards. If $r \in \Sigma$ and this quantity is strictly positive immediately after $t = 0$, we also count $t = 0$ as a ready event. For each encoded initial condition $r = \mathcal E(s)$, the set of ready times consists of an infinite sequence
    \begin{equation*}
        0 \leq t_0(r) < t_1(r) < \cdots,\qquad \lim_{j \to \infty} t_j(r) = \infty .
    \end{equation*}
\end{enumerate}
We interpret the first ready event as completing the initialization of the system and each subsequent event as completing one step of the Turing machine. Let $H(r) = \Phi_{t_0(r)}(r)$ and, for $q \in \Sigma$, let $\delta_\Sigma(q)$ denote the strictly positive time until the next positive crossing of $\Sigma$, when it exists. We define the partial map
\begin{equation}
    P_{\mathrm{cyc}}(q) = \Phi_{\delta_\Sigma(q)}(q) .
    \label{eq:PDE-CDS-clocked-map}
\end{equation}
We require that
\begin{equation}
    \mathcal D \circ \mathcal E = \operatorname{Id}_{S_M}, \qquad
    \mathcal D(P_{\mathrm{cyc}}^j(H(\mathcal E(s)))) = T_M^j(s)
    \label{eq:PDE-CDS-simulation}
\end{equation}
for all $s \in S_M$ and $j \geq 0$.

We say that the PDE-CDS is \textbf{robust} if for each $s \in S_M$ there exists a neighborhood $U_s \subseteq K$ of $\mathcal E(s)$, open in $\mathcal X$, such that for every $r \in U_s$ the set of ready times is an infinite sequence as above, and
\begin{equation}
    \mathcal D(r) = s, \qquad
    \mathcal D(\Phi_{t_j(r)}(r)) = T_M^j(s)
    \label{eq:PDE-CDS-robust}
\end{equation}
for all $j \geq 0$.
\end{definition}

Let us make a few comments about the definition. While the observations made by the decoder may depend on the configuration of the fields, the observations used to determine when to decode are fixed independently of the size of the configuration of $M$ and of the number of steps of $M$ that have been simulated. In particular, one does not have to compute the times $t_j(r)$ in advance: it suffices to monitor the two functions in the definition of $\Sigma$. We do not impose an upper bound on $t_j(r)$ as a function of $j$, though one could consider such a bound in quantifying the efficiency of the simulation. Furthermore, the same neighborhood $U_s$ must suffice for arbitrarily many steps of $M$, and we allow for arbitrary continuous perturbations of $\mathcal E(s)$ in this neighborhood, not only polynomial perturbations.

To make contact with the usual formulation of a computational dynamical system, in the robust case let $\mathcal R$ be the set of ready states attained by trajectories initialized in the neighborhoods $U_s$, and define $C_s = \{q \in \mathcal R : \mathcal D(q) = s\}$. Then $\mathcal R$ is forward-invariant under $P_{\mathrm{cyc}}$ and Eq.~\eqref{eq:PDE-CDS-robust} implies that
\begin{equation*}
    P_{\mathrm{cyc}}(C_s) \subseteq C_{T_M(s)} .
\end{equation*}
Importantly, $C_s$ need not have interior in $\mathcal X$: it is a subset of the ready section. Nor do we require that any field which decodes to $s$ can be used as an initial condition for the simulation of $M$ starting from $s$, since the decoder need not determine whether the clock and other auxiliary variables have been initialized appropriately.

\begin{proposition}
\label{prop:our-system-is-PDE-CDS}
Fix a Turing machine $M$, $L > 0$, and $0 < \eta < 1/4$. The reaction-diffusion system in Eq.~\eqref{eq:rd-final-PDE} of Theorem~\ref{thm:rd-robust-simulation}, with $u = 0$, is a robust clocked PDE-CDS for $M$ with $t(n) = n$. It suffices for the encoder to prepare spatially homogeneous fields, and for the decoder to make a single query for the global spatial averages of the $N+1$ concentration fields.
\end{proposition}

\begin{proof}
Let $\Omega = \Omega_L$ and $m = N+1$. Let $\iota_M : S_M \to \mathcal C_M$ denote the base-$10$ encoding of Eq.~\eqref{encoding}, which satisfies $\psi \circ \iota_M = \iota_M \circ T_M$. For $s \in S_M$, let $x_0 = \iota_M(s)$ and define the encoder by
\begin{equation*}
    \mathcal E(s)(y) = r_{\mathrm{rd}}^0(x_0)
    = b_{\mathrm{rd}} + \rho_{\mathrm{rd}}
    \frac{(1,Z_{\mathrm{init}}(x_0))}{\sqrt{1 + \|Z_{\mathrm{init}}(x_0)\|_2^2}} .
\end{equation*}
Computing the two integers representing the tape of $M$ takes $O(n)$ arithmetic operations, where $n$ is the length of $s$. We recall that $Z_{\mathrm{init}}(x_0) = (\omega_{\rm pre},g_*,x_0,x_0,a_*)$, where the clock and reset states consist of fixed computable constants. We take $b_{\mathrm{rd}}$ and $\rho_{\mathrm{rd}}$ to be computable, e.g., as in the choice of parameters preceding Theorem~\ref{thm:rd-robust-simulation}. The remaining operations, including the square-root normalization, are semialgebraic and of fixed complexity. Thus $\mathcal E_{\mathrm{fin}}(s)$ outputs a circuit with no dependence on its spatial inputs, whose $N+1$ constant outputs are the coordinates of $r_{\mathrm{rd}}^0(x_0)$. The encoder has linear time complexity.

The decoder first queries the global spatial averages $\mathcal O(r)$. Let
\begin{equation*}
    \overline X(r) = \frac{\mathcal O(r) - b_{\mathrm{rd}}}{\rho_{\mathrm{rd}}}
    = (\overline s(r),\overline z(r))\,,\qquad
    \mathscr Z(r) = \frac{\overline z(r)}{\overline s(r)}
\end{equation*}
where we take $\mathscr Z(r)$ to be defined for $\overline s(r) > 0$. Writing $\mathscr Z(r) = (\omega(r),g(r),x_1(r),x_2(r),a(r))$, we set $\mathcal D(r) = s'$ if $s' \in S_M$ and
\begin{equation*}
    \|x_2(r) - \iota_M(s')\|_\infty < \frac{1}{4},
\end{equation*}
and leave $\mathcal D(r)$ undefined otherwise. Since the image of $\iota_M$ consists of integer triples, $s'$ is unique if it exists. To implement the decoder, consider one of the two real numbers $v$ representing the tape in $x_2(r)$. If $v$ is within $1/4$ of a nonnegative integer $k$, then the integer part of $v+1/2$ is $k$. We find the smallest power of $10$ exceeding $v+1/2$, and extract the digits of $k$ from most to least significant by arithmetic operations and comparisons, without taking the integer part as a primitive operation. We then check that $|v-k| < 1/4$. If $v+1/2$ is negative, the decoder rejects the input. The state of $M$ can be recovered by comparison with its finitely many allowed values. Extracting the digits, checking the rounding margins and the validity of the configuration, and outputting the tape take $O(n)$ operations on every successful decoding, where now $n$ is the length of $s'$. Thus the decoder has linear time complexity, and by construction $\mathcal D \circ \mathcal E = \operatorname{Id}_{S_M}$.

For each $s \in S_M$, let $U_s$ be an open ball about $\mathcal E(s)$ of radius smaller than $\rho_{\mathrm{rd}}\varepsilon_{\mathrm{rd}}(M,L,\eta,\iota_M(s))/2$. By continuity of the projective readout near $\mathcal E(s)$, we can choose the radius sufficiently small that $\mathcal D(r) = s$ and the initial phase of the mean clock has a lift strictly between $0$ and $1$ for all $r \in U_s$. By Theorem~\ref{thm:rd-robust-simulation} the solutions starting in the neighborhoods $U_s$ exist for all positive times. We take $K = \bigcup_{s \in S_M}\bigcup_{t \geq 0}\Phi_t(U_s)$, which is forward-invariant.

We choose the ready section to be
\begin{equation*}
    \Sigma = \{r \in K : \omega_2(r) = 0,\ \omega_1(r) > 0\},
\end{equation*}
with crossings in the positive angular direction. Since $\overline s(r) > 0$ on $K$, the two conditions defining $\Sigma$ can equivalently be imposed on the corresponding components of $\overline z(r)$, and are thus affine conditions on $\mathcal O(r)$. In particular, we take $\mathcal O_\Sigma = \mathcal O$.

It remains to show that each successive crossing of $\Sigma$ corresponds to a step of $M$. Fix $s \in S_M$ and $r \in U_s$. By Theorem~\ref{thm:rd-robust-simulation}, the projected mean trajectory is $\widehat Z$ with the time reparametrization $\tau_r$ of Eq.~\eqref{eq:rd-final-time-change}. Let $\widehat\vartheta_r$ be the lifted phase of the clock in $\widehat Z$ and write $\Theta_r(t) = \widehat\vartheta_r(\tau_r(t))$. By Proposition~\ref{prop:poly-clock-windows}, $1/2 \leq d\widehat\vartheta_r/d\tau \leq 3/2$ almost everywhere, and by Theorem~\ref{thm:rd-robust-simulation}, $\tau_r$ is strictly increasing and maps $[0,\infty)$ onto itself. Hence the successive crossings occur at the finite times
\begin{equation*}
    t_j(r) = \Theta_r^{-1}(1+j),\qquad j \geq 0,
\end{equation*}
where the crossing at $t_0(r)$ corresponds to the end of the initialization. Moreover, using the bounds $\|\overline X\| \leq R$ and $0 < \overline s \leq R$ from the proof of Theorem~\ref{thm:rd-robust-simulation}, together with $D \geq 1$, we find
\begin{equation*}
    \frac{d\tau_r}{dt} = \alpha \|\overline X\|^2 \overline s^{D-1} \leq \alpha R^{D+1} .
\end{equation*}
Combining this bound with the upper bound on $d\widehat\vartheta_r/d\tau$, we have $t_{j+1}(r) - t_j(r) \geq 2/(3\alpha R^{D+1})$, so in particular $t_j(r) \to \infty$.

Finally, by Proposition~\ref{prop:poly-growth-closure} as applied in Theorem~\ref{thm:rd-robust-simulation}, for every $j \geq 0$ we have
\begin{equation*}
    \|x_2(\Phi_{t_j(r)}(r)) - \psi^{[j]}(x_0)\|_\infty
    \leq \rho_{\mathrm{pol}} = \frac{\eta}{4} < \frac{1}{4} .
\end{equation*}
It follows that
\begin{equation*}
    \mathcal D(\Phi_{t_j(r)}(r)) = \iota_M^{-1}(\psi^{[j]}(x_0)) = T_M^j(s)
\end{equation*}
for all $r \in U_s$ and $j \geq 0$, as desired.
\end{proof}

It is instructive to compare the use of global spatial averages with the use of spatially resolved measurements in the definition of a PDE-CDS. Suppose that the encoded concentration profiles are uniformly bounded and that the decoder only has access to their global spatial averages. Then the neighborhoods $U_s$ cannot all contain balls of a common positive radius $\delta$. Indeed, consider perturbing each $\mathcal E(s)$ by a spatially constant vector $a$ with $|a| < \delta$. The spatial averages are perturbed by the same vector $a$. Since the decoder must recover $s$ throughout $U_s$, the balls of radius $\delta$ about $\mathcal O(\mathcal E(s))$ for distinct configurations must be disjoint. There cannot be infinitely many such balls in a bounded subset of $\mathbb R^m$. Thus allowing for spatially inhomogeneous encodings does not by itself obviate the need for an input-dependent preparation tolerance if one restricts the decoder to global spatial averages.

By contrast, if the decoder can measure the average concentrations over boxes of its choosing, there need not be such an obstruction even with bounded polynomial profiles. As a simple example of an encoding of binary strings on $[0,1]$, consider the polynomials
\begin{equation*}
    p_0(y) = (1 - y^2)^2\,,\qquad p_j(y) = p_{j-1}(y)^{256}\,,\quad j \geq 1 .
\end{equation*}
Given a string $a_1,\ldots,a_n \in \{0,1\}$, append the symbol $a_{n+1} = 1/2$ marking the end of the string, and prepare the concentration profile
\begin{equation*}
    r(y) = 1 + \sum_{j=1}^{n+1} a_j (p_{j-1}(y) - p_j(y)) .
\end{equation*}
The differences $p_{j-1} - p_j$ are nonnegative and their sum is at most one, so $1 \leq r \leq 2$. Furthermore, the profile satisfies homogeneous Neumann boundary conditions at both ends of the interval. Let $y_j = 2 \cdot 16^{-j}$ and consider the open intervals $U_j = (3y_j/4,5y_j/4)$. For every $y \in U_j$, we have
\begin{equation*}
    p_{j-1}(y) \geq 1 - \frac{25}{512}\,,\qquad p_j(y) \leq e^{-9/2} .
\end{equation*}
Indeed, $p_j(y) = (1 - y^2)^{2 \cdot 256^j}$, and the two inequalities follow from Bernoulli's inequality and $1 - y^2 \leq e^{-y^2}$, respectively. It follows that $|r(y) - 1 - a_j| \leq 25/512 + e^{-9/2} < 1/8$ throughout $U_j$, and hence
\begin{equation*}
    |\mathcal Q_r(U_j) - 1 - a_j| < \frac18 .
\end{equation*}
The decoder queries the averages over the successive intervals $U_j$, distinguishes the three symbols by comparison with the thresholds $5/4$ and $7/4$ for the average concentration, and terminates upon reading the end-of-string symbol. In particular, since the change in the average over any $U_j$ is bounded by the supremum norm of a perturbation of the profile, the entire string can be recovered in the presence of any continuous perturbation of supremum norm less than $1/8$, independently of $n$. The encoder and decoder both take linear time: each $p_j$ requires eight additional multiplication gates, and the endpoints of each successive query interval can be obtained by dividing those of the previous interval by $16$. One can similarly encode a configuration of $M$ as a binary string, with linear overhead in the length of the configuration.

This example concerns the preparation and decoding of fields, rather than their evolution under a PDE. It illustrates how one can trade precision in the values of the concentrations for spatial resolution (in this example, on exponentially small length scales). It would be interesting to realize computations in which the fields retain and manipulate such spatially encoded memory. In our construction, the memory of the Turing machine is encoded instead in the precision of the concentrations: configurations with large tape registers are encoded closer to the boundary of the projective chart. Accordingly, the sizes of the neighborhoods $U_s$ can depend on $s$. For a given $s$, however, the same neighborhood suffices for arbitrarily many steps of $M$.

We have formulated the definition for autonomous PDEs, but can readily adapt it to the case of stirring by a time-dependent velocity field. For each admissible $u$ in Theorem~\ref{thm:rd-robust-simulation}, let $\Phi^u(t,t_0)$ be the solution operator from time $t_0$ to time $t$. We retain the encoder, decoder, and ready section specified in the proof, and by the theorem the same initial neighborhoods $U_s$ can be chosen independently of $u$. If $t_j^u(r)$ are the successive ready times in the presence of stirring, we have
\begin{equation*}
    \mathcal D(\Phi^u(t_j^u(r),0)r) = T_M^j(s)
\end{equation*}
for all $r \in U_s$, $j \geq 0$, and admissible $u$. Thus neither the encoding nor the decoding of the Turing machine has to be adapted to the particular choice of stirring field.

\putbib
\end{bibunit}

\end{document}